\documentclass[aps,prb,twocolumn,nofootinbib,superscriptaddress]{revtex4-2}

\usepackage[title,titletoc]{appendix}
\usepackage{graphicx}
\usepackage{bm}
\usepackage[hidelinks]{hyperref}
\usepackage{braket}
\usepackage{booktabs}
\usepackage{multirow}
\usepackage{mathtools}
\usepackage{amsfonts}
\usepackage{amssymb}
\usepackage{xcolor}
\renewcommand\thesubsection{\Alph{subsection}}

\newcommand{\tr}{{\rm tr}}

\newcommand{\G}{\hat\Gamma}
\newcommand{\Fh}{\hat F}
\newcommand{\Sh}{\hat\Sigma}
\newcommand{\Gt}{\tilde G}
\newcommand{\PP}{\mathcal P}
\newcommand{\sD}{\sigma_D}

\newcommand{\ZrTe}{ZrTe$_5$}
\newcommand{\ZrTeH}{\texorpdfstring{Z\lowercase{r}T\lowercase{e}$_5$}{ZrTe5}}
\newcommand{\Rm}{\mathrm{Re}\,}
\newcommand{\Imm}{\mathrm{Im}\,}

\makeatletter\def\@fnsymbol#1{\ensuremath{\ifcase#1\or\ddagger\or *\or\dagger\else\@ctrerr\fi}}\makeatother
\begin{document}
\title{{Chiral magnetic conductivity of Dirac semimetals from weak field to the quantum limit: chirality relaxation with many Landau levels and application to \ZrTe{}}}

\author{Mustafa Bohra}
\email{mustafabohra001@gmail.com}
\affiliation{Department of Physics, Ariel University, Ariel-40700, Israel}

\author{Ankit Khari}
\affiliation{Department of Physics, Ariel University, Ariel-40700, Israel}

\author{Yuexiang Zhang}
\email{zhang.yuexiang@msmail.ariel.ac.il}
\affiliation{Department of Physics, Ariel University, Ariel-40700, Israel}

\author{Mikhail Zubkov}
\email{mikhailzu@ariel.ac.il}
\affiliation{Department of Physics, Ariel University, Ariel-40700, Israel}

\date{\today}

\begin{abstract}
\noindent {The negative longitudinal magnetoresistance of Dirac semimetals is usually attributed to the chiral magnetic effect, with the chirality relaxation time taken as a parameter. We calculate the longitudinal conductivity of a lattice model with point-like impurities, summing the impurity ladder over all Landau levels. (1) The chiral magnetic effect is confirmed in the pinch approximation: at leading order in the chirality mixing and for a negligible splitting of the paired states, all occupied levels share one chiral chemical potential, and the chirality relaxation time follows in closed form for any number of levels. {For \ZrTe{}, the spin splitting of the excited levels halves the weak-field $B^2$ term of the isolated axial mode, by reducing its coupling to the current.} (2) {This is the first theoretical model that describes quantitatively the complete field dependence of the longitudinal resistivity of \ZrTe{} {measured at 5~K}: its rise at weak field, its drop to a minimum near 6~T, and its rise again up to 9~T.} {Assuming a nearly uniform injection of the current,} {at 5~K, for a representative gap of 6~meV, the root-mean-square deviation between 0.2 and 9~T is 0.8\% of the zero-field resistivity,} with five parameters adjusted to the data: {the gap (preferred range 4--7~meV)} and four parameters of the inhomogeneous sample.}
\end{abstract}

\maketitle

\section{Introduction}

{The measured resistivity of several Weyl and Dirac semimetals~\cite{Armitage2018,LuShen2017} decreases in a magnetic field parallel to the current. This negative longitudinal magnetoresistance was reported, for example, in Bi$_{1-x}$Sb$_x$~\cite{Kim2013}, Na$_3$Bi~\cite{XiongNa3BiChiralAnomaly2015}, TaAs~\cite{Huang2015}, Cd$_3$As$_2$~\cite{li2016negative}, and \ZrTe{}~\cite{CMEZrTe5}; in TaAs an inhomogeneous current can contribute to it~\cite{dosReis2016}. The effect in \ZrTe{} continues to attract attention, and its origin is still under discussion; see, e.g., Ref.~\cite{WangZrTe5CommPhys2026}. The negative longitudinal magnetoresistance is commonly attributed to the chiral magnetic effect (CME)~\cite{CMEZrTe5,Kaushik2017,Fukushima2008,Son2013,Burkov2014}.} The heuristic description of this effect consists of three steps. Parallel electric and magnetic fields pump the chiral charge through the chiral anomaly{~\cite{Nielsen1983}}, which is balanced by the chirality relaxation,
\begin{equation}
\rho_5=\frac{\mathbf E\cdot\mathbf B}{2\pi^2}\,\tau_5 .
\label{eq:chain1}
\end{equation}
Equation~(\ref{eq:chain1}) is the stationary solution of
\begin{equation}
\frac{d\rho_5}{dt}=\frac{\mathbf E\cdot\mathbf B}{2\pi^2}-\frac{\rho_5}{\tau_5},
\label{eq:pI-balance}
\end{equation}
where the first term is the chiral anomaly of one Dirac fermion (two Weyl cones of opposite chirality).
The chiral charge is then expressed through the chiral chemical potential, $\rho_5=\chi\mu_5$, and finally the current of the chiral magnetic effect is
\begin{equation}
\mathbf J=\frac{\mu_5}{2\pi^2}\,\mathbf B .
\label{eq:chain2}
\end{equation}
Equation~(\ref{eq:chain2}) is the current of a gas of Weyl fermions in which the right-handed and the left-handed particles are filled up to the energies $\mu+\mu_5$ and $\mu-\mu_5$, respectively. Its origin is seen most simply in the lowest Landau level, in which the right-handed and the left-handed particles move in opposite directions along the field. Each state of the transverse motion (each guiding center) is a one-dimensional channel whose two Fermi points have the Fermi energies $\mu\pm\mu_5$, and Eq.~(\ref{eq:chain2}) is the product of the current of a channel and the number of channels per unit area, $\frac{2\mu_5}{2\pi}\cdot\frac{|B|}{2\pi}$.

Throughout this paper we work in the natural units $\hbar=c=|e|=k_B=1$; the electron charge is $-|e|$, and the factors of $|e|$ and $\hbar$ are restored in the final SI formulas.

At weak magnetic field the axial susceptibility is that of the two Weyl cones, $\chi=\mu^2/(\pi^2v_F^3)$, and the three steps give the familiar quadratic magnetoconductivity~\cite{Son2013,Burkov2014}
\begin{equation}
\sigma_{\rm CME}=\frac{v_F^3B^2}{4\pi^2\mu^2}\,\tau_5 .
\label{eq:B2}
\end{equation}
{The shifts $\pm\mu_5$ of the two cones, each with the density of states $\mu^2/(2\pi^2v_F^3)$, give $\rho_5=\chi\mu_5$, and Eqs.~(\ref{eq:chain1}), (\ref{eq:chain2}) give $\sigma_{\rm CME}=B^2\tau_5/(4\pi^4\chi)$, i.e., Eq.~(\ref{eq:B2}).}
For a uniaxial cone with the velocity $v_F$ along the field and $v_\perp$ across it, $v_F^3$ is replaced by $v_Fv_\perp^2$ in $\chi$ and in Eq.~(\ref{eq:B2}).
When only the lowest Landau level (LLL) is occupied, $\chi=|B|/(2\pi^2v_F)$, and the same steps give $\sigma_{\rm CME}=v_F|B|\tau_5/(2\pi^2)$~\cite{Kaushik2017,Gorbar2014}.
Here $\chi=2\cdot\frac1{2\pi v_F}\cdot\frac{|B|}{2\pi}$: two Fermi points, the one-dimensional density of states, and the Landau degeneracy.

{In this heuristic description} each of the three steps is an assumption rather than a derived result. The chiral chemical potential is not a thermodynamic quantity in the presence of the anomaly, and in thermodynamic equilibrium the current of Eq.~(\ref{eq:chain2}) vanishes identically~\cite{Valgushev2015,Zubkov2016,Banerjee2021}; the CME exists only out of equilibrium~\cite{Banerjee2022}. This is in contrast to the related chiral separation effect, the axial current along the magnetic field at finite ordinary chemical potential, which exists in equilibrium and is expressed through a topological invariant in momentum space, also in the presence of interactions~\cite{Zubkov2023vvb}; the topological description of the chiral anomaly in lattice models is given in Ref.~\cite{Khaidukov2017}. The relaxation time $\tau_5$ is a phenomenological parameter{ in this description, and also in the calculations of Refs.~\cite{Son2013,Monteiro2015mea,Kaushik2017,Deng2019}. Its calculations from the parameters of a model are discussed below}.

In detail, the three steps assume the following. (1) The balance (\ref{eq:pI-balance}) assumes that the axial charge is a slow variable that relaxes with a single rate. With several occupied Landau levels, which differ in their chirality structure and in their widths, it is not evident where the axial charge is produced, where it relaxes, and whether one rate describes its relaxation. (2) The relation $\rho_5=\chi\mu_5$ assumes that the nonequilibrium distribution of the quasiparticles is described by one parameter, a chiral chemical potential common to all states at the Fermi level. (3) Equation~(\ref{eq:chain2}) gives zero in a true equilibrium state, so that its use has to be justified for the steady state in the electric field.

A microscopic theory therefore has to find the steady state in the presence of the electric field, the magnetic field, and the impurities, to establish whether this state can be described by a chiral chemical potential, and to express $\tau_5$ through the parameters of the model. The Keldysh technique is suited to this task: it describes the nonequilibrium steady state directly, the scattering on the impurities enters through the self-energy, and the response to the electric field is obtained without introducing $\mu_5$.

In Ref.~\cite{Abramchuk_2026} the case of strong magnetic field was considered with the Keldysh technique within the effective continuum theory: the relations between the axial charge density, the electric current, and the external fields were found to have the form of the heuristic chain, and $\tau_5$ was expressed through the parameters of the model.

In the previous paper~\cite{BZZ_CA} we calculated the magnetoconductivity of the tight-binding model of a Dirac semimetal in the quantum limit directly from the Keldysh technique, without introducing $\mu_5$. In this limit the dynamics in the plane orthogonal to the magnetic field is reduced to the LLL, and the model reduces to the one-dimensional SSH-type chain along the field~\cite{BOHRA2026116276}. Dissipation due to the scattering on point-like impurities was calculated explicitly, and the impurity ladder (the vertex correction) was summed exactly; the response of the self-energy to the electric field, disregarded in Ref.~\cite{Abramchuk_2026} (see the Corrigendum~\cite{AbramchukCorrigendum2026}), changes the conductivity of that work by the factor $(1-|M|^2)/(2|M|^2)$. The chirality relaxation is controlled by the backscattering amplitude $|M|$, the overlap of the eigenspinors at the two Fermi points, which is generated by the Dirac mass and by the lattice (Nielsen--Ninomiya) structure of the model.
In the quantum limit the impurities can relax the current and the axial charge only by scattering a particle from one Fermi point to the other. For a point-like impurity the probability of this backscattering is $|M|^2/(1+|M|^2)$, and each such event flips the chirality, so that the fraction of the axial charge lost per scattering event is $1-q=2|M|^2/(1+|M|^2)$ [Eq.~(\ref{eq:qN}) at $N=0$]. In terms of the heuristic chain, the conductivity of Ref.~\cite{BZZ_CA}, proportional to $(1-|M|^2)/(2|M|^2)$, corresponds to $\chi=|B|/(2\pi^2v_F)$ and $\tau_5\propto|M|^{-2}$ (Section~\ref{sec:ladder}).

The calculation of Ref.~\cite{BZZ_CA} is valid only above the field $\simeq(\mu^2-\Delta^2)/(2|e|\hbar v_\perp^2)$, at which the first excited Landau level is depopulated ($\Delta$ is the Dirac mass, the half-gap). Below this field several Landau levels are occupied, and the magnetoconductivity requires all of them.
Every occupied level $N\ge1$ adds, at each Fermi point, two degenerate states of opposite chirality that move in the same direction. The number of such levels grows as $1/|B|$, and at weak field the levels merge into the three-dimensional Fermi surface, at which Eq.~(\ref{eq:B2}) is expected to hold.
{The magnetoconductivity with all occupied levels has been calculated} in the continuum model in Ref.~\cite{ABRAMCHUK2026113374}, within the relaxation-time (Drude) approximation with a single relaxation rate that pools all levels. The vertex correction, which is responsible for the anomalous enhancement in the quantum limit~\cite{BZZ_CA}, is not contained in that approximation (Section~\ref{sec:cont}).

{The longitudinal magnetoconductivity due to the chiral anomaly was proposed in Ref.~\cite{Nielsen1983} and has been studied by several methods. The semiclassical kinetic theory gives Eq.~(\ref{eq:B2}) with a phenomenological $\tau_5$~\cite{Son2013,Spivak2016}. For point impurities the sign of the effect depends on the ratio of the scattering between the nodes and within a node, when the orbital magnetic moment is included~\cite{Knoll2020}. For a gapped Dirac spectrum the electric field pumps the helicity, and a negative longitudinal magnetoresistance is possible when the gap is small compared with the Fermi energy~\cite{Andreev2018}. In topological insulators a negative magnetoresistance was obtained from the Berry curvature and the orbital moment~\cite{Dai2017}. With a semiclassical quantization of the orbits, the chiral kinetic theory describes both the negative magnetoresistance and the Shubnikov--de Haas oscillations at weak field~\cite{Monteiro2015mea}.}

{The impurity ladder for the total and the axial charge densities gives the law (\ref{eq:B2}) at weak field, with $\tau_5$ calculated from the parameters of the model, for Weyl metals~\cite{Burkov2014} and for Dirac metals~\cite{Burkov2015}. For massive Dirac fermions Fu, Wang, and Shen~\cite{FuWangShen2020} summed the ladder in the continuum model with a self-energy that does not depend on the field. The scalar disorder relaxes the axial charge through the mass, with a rate proportional to $(mv^2/\varepsilon_F)^2$, the analogue of $M_N^2$ here, and the anomalous magnetoconductivity is proportional to $B^2$. The quantum kinetic theory of Ref.~\cite{PhysRevB.96.235134} contains the vertex correction, but it applies to weak fields, at which the Landau quantization is neglected.}

{The quantum limit and the role of the range of the disorder were studied in Refs.~\cite{Lu2015,GoswamiPixleyDasSarma2015}. In Ref.~\cite{Gorbar2014} the Kubo formula was evaluated with all Landau levels and with given widths of the levels. With the Landau levels taken into account, the axial susceptibility and the chiral magnetic conductivity from weak field to the quantum limit were obtained in Ref.~\cite{Kaushik2017} and, from the Boltzmann equation, in Ref.~\cite{Deng2019}. The chirality relaxation time is a parameter in Refs.~\cite{Monteiro2015mea,Kaushik2017,Deng2019}.}{ In Ref.~\cite{LiRoyDasSarma2016} the longitudinal magnetoconductivity of Weyl semimetals with an arbitrary monopole charge was calculated in the quantum limit, with the backscattering between the zeroth Landau levels by Gaussian impurities of a finite range; it grows linearly with the field, while for the point-like impurities considered here it does not depend on the field at fixed $M_0$ (Section~\ref{sec:ladder}).}

{The Keldysh technique was applied to the chiral anomaly in Weyl semimetals in Ref.~\cite{Hwang2021}, where the current in strong electric fields was calculated. The linear response of Dirac semimetals was calculated with this technique in the quantum limit~\cite{Abramchuk_2026,BZZ_CA} and, in the relaxation-time approximation, with all occupied Landau levels~\cite{ABRAMCHUK2026113374}.}

{The chirality relaxation time has thus been calculated from the parameters of a model at weak field~\cite{Burkov2014,Burkov2015,FuWangShen2020} and in the quantum limit~\cite{Abramchuk_2026,BZZ_CA}. What is new here is the following: (i) the Landau levels are treated from the semiclassical regime to the quantum limit, with the self-consistent matrix widths and the ladder with these widths, and the axial loss $1-q_5$, and with it $\tau_5$, is obtained in closed form for any number of occupied levels; (ii) the lattice (Wilson) terms, which contribute to the chirality mixing in addition to the mass, and the splitting of the degenerate states that they produce, which controls the chirality relaxation when the levels are resolved; (iii) the semi-equilibrium form of the steady state with one chiral chemical potential; and (iv) the comparison with the complete measured magnetoresistance of \ZrTe{}, which requires the non-anomalous part of the conductivity and a description of the inhomogeneous sample. In Ref.~\cite{BZZ_CA} it was argued that the semiclassical $B^2$ law and the quantum-limit result describe one and the same transport coefficient in two regimes of magnetic field; here the two regimes are connected by a microscopic calculation.}

Several questions arise once more than one Landau level is occupied. The scattering on point-like impurities is local in space, and the impurity self-energy is therefore one matrix that acts on the states of all Landau levels. This matrix does not mix different levels, but it is not proportional to unity in the spinor space, and its projections on the states of different levels, i.e., the widths of these states, are different.

The levels $N\ge1$ contain both chiralities, while the LLL is chiral. It is not evident in advance where the axial charge is pumped by the electric field, where it relaxes, and whether the description in terms of a common chiral chemical potential emerges at all.
Moreover, the vertex correction, which changes the result of the relaxation-time approximation qualitatively already for the LLL~\cite{BZZ_CA}, has to be evaluated with the physical widths of the multi-level problem. The vertex correction describes the scattering of the particles into a state, which compensates the scattering out of it. Without it the conservation laws of the impurity scattering are violated, in particular the conservation of each chirality in the massless limit (Section~\ref{sec:RTA}).

On the experimental side, the interpretation of the negative magnetoresistance of \ZrTe{}~\cite{CMEZrTe5} has been questioned, because current jetting, a misalignment of the field, and the inhomogeneity of the samples can produce or mask a longitudinal magnetoresistance~\cite{dosReis2016,Liang2018}. A positive magnetoresistance at weak field, seen in the same data, is not explained by the chiral anomaly at all. A quantitative comparison therefore requires the complete longitudinal conductivity, not only its anomalous part, and an explicit description of the sample.

{\textit{Physical picture.} The main theoretical result can be obtained by counting the states at the Fermi level. The estimate below is made at the leading order in the small mixing of the chiralities; it is derived from the Keldysh technique in Section~\ref{sec:ladder}. The magnetic field quantizes the motion across the field, and each Landau level $N$ is a one-dimensional band of particles that move along the field with the momentum $\theta$. At small momenta and zero mass
\begin{equation}
E_N(\theta)\simeq\sqrt{v_F^2\theta^2+2|B|v_\perp^2N},\qquad N=0,1,2,\dots\,.
\end{equation}
There are $|B|/(2\pi)$ such one-dimensional channels per unit area for every level. The band crosses the Fermi level at two Fermi points, $E_N(\pm\theta_N)=\mu$, where the velocity is $\pm v_F\sigma_N$ with $\sigma_N=(1-2|B|v_\perp^2N/\mu^2)^{1/2}$. The LLL has one state at each Fermi point, and a level $N\ge1$ has two. The chiralities $\gamma_5$ of these states at $\theta=\pm\theta_N$ are
\begin{equation}
\gamma_5=\begin{cases}\mp{\rm sign}(B),&N=0\quad\text{(one state)},\\[2pt]+1\ \text{and}\ {-1},&N\ge1\quad\text{(two states)}.\end{cases}
\end{equation}
The sum of the chiralities at a Fermi point, $\sum\gamma_5$, is therefore $\mp{\rm sign}(B)$ in the LLL and $1-1=0$ in a level $N\ge1$. This difference determines the four steps of the process.

(1) \textit{Pumping.} The electric field shifts all momenta with the rate $d\theta/dt=-E_3$. In every channel this changes the number of particles per unit length near the Fermi point $\pm\theta_N$ with the rate $\mp E_3/(2\pi)$ for each of the states there. The axial charge density then changes with the rate
\begin{equation}
\begin{aligned}
\Big(\frac{d\rho_5}{dt}\Big)_{\rm field}&=\frac{|B|}{2\pi}\sum_{N}\sum_{\pm}\Big(\mp\frac{E_3}{2\pi}\Big)\sum\gamma_5\\
&=\underbrace{\frac{|B|}{2\pi}\cdot\frac{2\,{\rm sign}(B)E_3}{2\pi}}_{N=0}+\underbrace{0}_{N\ge1}=\frac{\mathbf E\cdot\mathbf B}{2\pi^2}.
\end{aligned}
\label{eq:pI-field}
\end{equation}
Here and below the last sum runs over the states at one Fermi point. Equation~(\ref{eq:pI-field}) is the chiral anomaly: the field pumps the axial charge into the LLL only.

(2) \textit{Sharing.} The impurities scatter the particles also between the levels, and the axial charge is shared by all occupied levels. In the steady state the states with $\gamma_5=\pm1$ are filled up to $\mu\pm\mu_5$, with the same $\mu_5$ in all levels. A state with the one-dimensional density of states $1/(2\pi v_F\sigma_N)$ then has $\gamma_5\mu_5/(2\pi v_F\sigma_N)$ additional particles per unit length of a channel, and
\begin{equation}
\begin{aligned}
\rho_5&=\frac{|B|}{2\pi}\sum_N\sum_\pm\sum\gamma_5\,\frac{\gamma_5\mu_5}{2\pi v_F\sigma_N}=\chi\mu_5,\\
\chi&=\frac{|B|}{2\pi^2v_F}\Big[\,1+2\sum_{N\ge1}\frac1{\sigma_N}\Big].
\end{aligned}
\end{equation}
The sum in $\chi$ runs over the occupied levels. In the brackets the term 1 is the contribution of the LLL, and the sum is that of the levels $N\ge1$.

(3) \textit{Loss.} The mass terms of the lattice model mix the two chiralities, and a scattering event flips the chirality with a small probability. We denote by $1-q_5$ the fraction of the axial charge that is lost, on average, per scattering event. With the mean free time $\tau_q$ of the states at the Fermi level,
\begin{equation}
\Big(\frac{d\rho_5}{dt}\Big)_{\rm imp}=-\frac{1-q_5}{\tau_q}\,\rho_5\quad\Rightarrow\quad\tau_5=\frac{\tau_q}{1-q_5}.
\end{equation}
The axial charge survives about $1/(1-q_5)$ scattering events. In the steady state the loss compensates the pumping (\ref{eq:pI-field}), which gives Eq.~(\ref{eq:chain1}).

(4) \textit{Current.} The electric current is the sum of the velocities of the additional particles, with the minus sign of the electron charge,
\begin{equation}
\begin{aligned}
J_3&=-\frac{|B|}{2\pi}\sum_N\sum_\pm(\pm v_F\sigma_N)\sum\frac{\gamma_5\mu_5}{2\pi v_F\sigma_N}\\
&=\underbrace{\frac{|B|}{2\pi}\cdot\frac{2\,{\rm sign}(B)\mu_5}{2\pi}}_{N=0}+\underbrace{0}_{N\ge1}=\frac{\mu_5B}{2\pi^2},
\end{aligned}
\label{eq:pI-cur}
\end{equation}
which is Eq.~(\ref{eq:chain2}). In a level $N\ge1$ the two states at a Fermi point have opposite chiralities and the same velocity, and their currents cancel. The anomalous current is carried by the LLL alone, although all levels hold the axial charge.

The four steps together give
\begin{equation}
\sigma_{\rm CME}=\frac{J_3}{E_3}=\frac{B^2}{4\pi^4}\,\frac{\tau_5}{\chi}=\frac{B^2}{4\pi^4\chi}\,\frac{\tau_q}{1-q_5}.
\end{equation}
The microscopic calculation has to prove that all levels have the same $\mu_5$, and to find $\tau_q$ and $1-q_5$. The terms used in the derivation are explained in Table~\ref{tab:terms}.}

\begin{table*}[t]
\caption{Terms used in the derivation.}
\label{tab:terms}
\centering\small
\renewcommand{\arraystretch}{1.12}
\begin{tabular}{@{}p{3.6cm}p{13.8cm}@{}}
\toprule
\leavevmode Term & \leavevmode Meaning\\
\midrule
\leavevmode on-shell states, degenerate pair & \leavevmode the states whose energy equals the chemical potential: one state at each Fermi point of the LLL, and two degenerate states (a degenerate pair) at each Fermi point of a level $N\ge1$\\
\leavevmode quantum limit & \leavevmode the regime of strong field in which only the LLL is occupied\\
\leavevmode width of a state, $\Gamma$ & \leavevmode half of the rate at which the impurities scatter a particle out of this state; the mean free time is $1/(2\Gamma)$\\
\leavevmode drive & \leavevmode the change of the impurity self-energy produced by the particles that are displaced by the electric field, at their first scattering event\\
\leavevmode impurity ladder, rung, kernel & \leavevmode the ladder is the sum over all numbers of successive scattering events; one rung is one event, i.e., the scattering of the displaced particles into all on-shell states; the kernel $\Fh$ is the linear map that describes one rung\\
\leavevmode pinch & \leavevmode the integral over the momentum of a product of a retarded and an advanced Green function is proportional to $1/\Gamma$, since their poles lie close to each other on the two sides of the real axis; the pinch approximation keeps only this part\\
\leavevmode Ward identity & \leavevmode the statement $\Fh[\G]=\G$ that as many particles are scattered into the states as out of them; it expresses the conservation of the particle number\\
\leavevmode relaxation-time approximation & \leavevmode the approximation that keeps the scattering out of the states (the widths) and omits the scattering into them (the ladder, i.e., the vertex correction)\\
\leavevmode axial mode, axial loss $1-q_5$ & \leavevmode the change of the occupation of the on-shell states in proportion to their chirality, with the same coefficient in all levels; the fraction of the axial charge lost per scattering event\\
\leavevmode anomalous conductivity & \leavevmode the part of the conductivity that is enhanced by the factor $1/(1-q_5)$; the rest is the ordinary (Drude-type) conductivity\\
\bottomrule
\end{tabular}
\end{table*}

{\textit{Main results.} (1) The chirality relaxation time, which is a parameter in Refs.~\cite{Son2013,Monteiro2015mea,Kaushik2017,Deng2019}, is derived from the model for any number of occupied Landau levels. It is the mean free time divided by the fraction $1-q_5$ of the axial charge lost per scattering event. This fraction is obtained in closed form, Eq.~(\ref{eq:q5}), at the leading order in the chirality-mixing amplitudes and with the splitting of the degenerate states neglected.}

{(2) The spin splitting of the levels $N\ge1$ mixes their chiralities. When the levels are resolved and the splitting is comparable with the widths, the axial mode is not isolated from the other modes, and no strongly enhanced axial pole is found as long as an excited level is occupied. For the parameters of \ZrTe{} the conductivity of a homogeneous crystal at $T=0$ is below its zero-field value over a large part of the range before the quantum limit, instead of growing as $B^2$, and it rises steeply when the last excited level is emptied.}

{(3) This changes the interpretation of the negative magnetoresistance of \ZrTe{}. In the field range in which the measured resistivity drops, 1.4--6.2~T, the regions of the sample with different local chemical potentials enter the quantum limit one after another. The conductivity grows because more and more states near the Fermi level are in the quantum limit, while the mean conductivity of the other states stays close to its zero-field value. The drop is a chiral effect, since in the quantum limit the current is carried by the chiral LLL, whose conductivity is moderately enhanced by the slow axial relaxation, but it is not the semiclassical law (\ref{eq:B2}).}{ The closed forms are approximations to the same equations: they assume the pinch limit, the leading order in $M_N$, and a splitting of the degenerate states small compared with the widths. Below the quantum limit of \ZrTe{} the spin-split levels are resolved and these conditions fail (Section~\ref{sec:split}). There the same equations are solved numerically, with the finite widths and the splitting, and it is this solution that is compared with the experiment in Section~\ref{sec:zrte5}; in the quantum limit the closed form agrees with it within {9\% from about 1~T above the entrance into the quantum limit} (Section~\ref{sec:pinchacc}). In the quantum limit the enhancement is the ratio of the transport time to the quasiparticle lifetime of a one-dimensional channel in which the backscattering is suppressed; its chiral reading identifies the backscattering amplitude with the chirality-mixing amplitude $M_0$ of the LLL. The same quantum-limit physics, without Weyl points, gives the negative magnetoresistance of the nodal-line state of \ZrTe{} in Ref.~\cite{WangZrTe5CommPhys2026}. For \ZrTe{} the lattice terms enter $M_0$ mainly through the field term that carries the measured spin splitting; the longitudinal lattice term is about 1\% of $M_0$ (Section~\ref{sec:params}).}

{(4) These results can be used for other Dirac semimetals. Where the axial mode is isolated, Eq.~(\ref{eq:heur}) gives $\tau_5$ from the band parameters, the carrier density, and the zero-field resistivity. Where it is not isolated, the complete longitudinal conductivity has to be compared with the experiment, as is done here for \ZrTe{}.}

\textit{Method and results.} In the present paper we answer {the questions raised above} within the same tight-binding model (except for different Fermi velocities and lattice spacings along and across the field), the same Keldysh technique, and the same Born approximation for the scattering on impurities as in Ref.~\cite{BZZ_CA}.

Compared with the calculation for the LLL in Ref.~\cite{BZZ_CA}, the theory has five new elements: (a) the four-band model of the levels $N\ge1$ and the rules of the transverse integration (Sections~\ref{sec:H}, \ref{sec:K}); (b) one impurity self-energy for all occupied levels, which gives the two degenerate states of a level $N\ge1$ different widths (Section~\ref{sec:SE}); (c) the impurity ladder with these matrix widths, which keeps the coherences between the degenerate states (Section~\ref{sec:ladder}); (d) the closed form of the axial loss $1-q_5$ with several occupied levels, Eq.~(\ref{eq:q5}); (e) the splitting of the degenerate states by the transverse Wilson term (Section~\ref{sec:zeeman}).

In the symmetric gauge every Landau level $N\ge1$ reduces to a four-band one-dimensional model along the magnetic field, with doubly degenerate bands. The transverse integrals of products of Green functions of a given level reduce to a projection $\PP$ of the $4\times4$ matrices. After the average over the positions of the point-like impurities there are no coherences between different Landau levels, although individual impurities scatter the particles between the levels. The width of every state at the Fermi level contains the contributions of all occupied levels, and the LLL contribution splits the widths of the two degenerate states of each level $N\ge1$. 

With the physical widths and all levels taken into account, the axial charge is conserved by impurity scattering when the Dirac mass and the lattice (Wilson) terms vanish, and it is pumped by the electric field into the LLL only. Only the injection of the axial charge is restricted to the LLL: the scattering between the levels shares the injected charge among all occupied levels, which all contribute to $\rho_5$ with the same sign, while the anomalous current is carried by the LLL alone. At finite mass and Wilson terms the axial charge relaxes through chirality flips in every level, with the fraction $1-q_5$ of the axial charge lost per scattering event, Eq.~(\ref{eq:q5}).

The resulting axial density and anomalous conductivity, Eq.~(\ref{eq:main}), take exactly the form of the chain (\ref{eq:chain1}), (\ref{eq:chain2}). This holds at the leading order in the chirality-mixing amplitudes and in the pinch approximation, with the splitting of the degenerate states neglected. The susceptibility $\chi(B)$ is that of all occupied levels and is Landau-quantized. The relaxation time $\tau_5$ is equal to the mean free time of the states at the Fermi level, i.e., the inverse of twice their mean width, Eq.~(\ref{eq:meanwidth}), divided by $1-q_5$. For many occupied levels and weak field Eq.~(\ref{eq:B2}) is recovered{ (the complete ladder confirms this law without the splitting term, while with the splitting of \ZrTe{} its coefficient is about half as large{ where the axial mode is isolated}, Table~\ref{tab:weak})}, and in the quantum limit the result of Ref.~\cite{BZZ_CA} is reproduced.
At the leading order in $1-q_5$ the steady state is a semi-equilibrium state: the right-handed and the left-handed quasiparticles of all occupied levels are filled up to $\mu+\mu_5$ and $\mu-\mu_5$ with one common $\mu_5$, while the Fermi sea remains in equilibrium (Appendix~\ref{app:semi}). It is not the equilibrium state of the Hamiltonian with the term $-\mu_5\gamma_5$, and the current (\ref{eq:chain2}) does not vanish in it.

The theory presented here goes beyond the leading-order closed forms in four respects, {all of which enter} the comparison with experiment.

(i) The transverse Wilson term splits the degenerate states of the levels $N\ge1$ and mixes their chiralities. At the band bottom this splitting is the spin splitting of the Landau levels, observable in Shubnikov--de Haas (SdH) oscillations, with the $g$ factor $2m_ev_\perp a_\perp/\hbar$ fixed by the transverse velocity and lattice spacing, Eq.~(\ref{eq:gsdh}). When the {spin-split} Landau levels are resolved {(for \ZrTe{} above about 1~T)}, the chirality-mixing part of this splitting is comparable with the widths of the states, and it can dominate the chirality relaxation in the levels $N\ge1$ (Section~\ref{sec:split}).

(ii) The matrix of the widths (the anti-Hermitian part of the self-energy) is calculated self-consistently with its full matrix structure (only this anti-Hermitian part is solved self-consistently; the field-dependent real part of the self-energy is dropped in the main calculation, Section~\ref{sec:SCBA}{, and is included, together with a count of the carriers from the same spectral functions, in the check of Section~\ref{sec:resig}}), which keeps the Ward identity exact and regularizes the thresholds of the Landau levels.

(iii) The longitudinal conductivity, including its non-anomalous part, is obtained in the finite-width retarded--advanced ladder approximation of the same Keldysh calculation, and the impurity strength is calibrated exactly by the zero-field limit of the same model. The products $G^R\cdots G^A$ are kept with their finite widths, while the products of two retarded or two advanced functions, which are not enhanced by the inverse width, are omitted (Section~\ref{sec:full}){; summed over the levels they are below $2\times10^{-3}$ of the retained term, although they are not small for a single branch at its band edge}.

(iv) The real crystal is described by a distribution of the local chemical potential, which {smooths the thresholds of the Landau levels, as required by} the absence of quantum oscillations in the data{ (a part of this smoothing can come from a broadening of the levels by smooth disorder, Section~\ref{sec:fit})}, and by domains of different disorder strength, which produce a positive magnetoresistance at weak field. The {domains} matter because a field parallel to the current suppresses the transverse conductivity and forces the current through the poorly conducting domains. The thermal smearing at the temperature of the measurement is included.

With the representative gap $2\Delta=6$~meV the raw curve of \ZrTe{}~\cite{CMEZrTe5}, with its absolute level fixed by a labeled panel of the same data, is {described, with five parameters adjusted to the data,} between 0.2 and 9~T with the root-mean-square deviation 0.8\% of $\rho(0)${; the data prefer $2\Delta\approx4$--7~meV (best 5--6~meV) and disfavour 3~meV or less, and finite-range disorder can raise the gap{, by up to 5--10~meV in an extreme example} (Section~\ref{sec:fit})}. This includes {the three features of the curve}{: the resistivity rises at weak field, drops to a minimum near 6~T, and rises again up to 9~T, where it remains below $\rho(0)$ (data of Ref.~\cite{CMEZrTe5} before the subtraction of a background). To our knowledge, this is the first quantitative theoretical description of the complete field dependence of this measured curve; a calculation for a hole-doped nodal-line sample of \ZrTe{}~{\cite{WangZrTe5CommPhys2026}} reproduces the dip qualitatively}. The curve at 20~K is predicted without new parameters {only in part}: the root-mean-square deviation is 5.3\% of $\rho(0)$, the flank of the drop comes 0.6--0.7~T too early, and the calculated minimum does not move on warming, while the measured one moves up by 0.3~T (Section~\ref{sec:zrte5}). {The net real part of the self-energy and the {broadened} count of the carriers do not remove this discrepancy.}

The present calculation is perturbative: the scattering on impurities is taken into account at the leading order in the strength of disorder, in the self-consistent Born and ladder approximations, and the interactions between the electrons are neglected. {When the {disorder or the interaction is not weak}, nonperturbative effects may also be important; such effects are known, for example, in lattice gauge theories, including the lattice formulation of the Standard Model (see Ref.~\cite{Bakker2005} and references therein).} The small parameter of the present calculation is the ratio $\epsilon(1+S)/\mu$ of the widths of the states at the Fermi level (Section~\ref{sec:SE}) to the chemical potential; it does not vanish as $B\to0$, and for \ZrTe{} it is small (Section~\ref{sec:params}).

The paper is organized as follows. In Section~\ref{sec:H} we derive the effective one-dimensional Hamiltonian of the Landau level $N$, including the splitting of the degenerate states. Section~\ref{sec:K} adapts the Keldysh formalism of Ref.~\cite{BZZ_CA} to the levels $N\ge1$ and establishes the rules of the transverse integration. Section~\ref{sec:SE} is devoted to the impurity self-energy with all Landau levels. In Section~\ref{sec:single} we calculate the field-induced self-energy and the observables for each level considered separately (an isolated level, the building block of the multi-level problem), and discuss the relaxation-time approximation with the physical widths. Section~\ref{sec:ladder} contains the solution of the ladder with the physical widths summed over all Landau levels, which is the main theoretical result of the paper, and the conductivity beyond the pinch approximation in the finite-width retarded--advanced ladder approximation. In Section~\ref{sec:cont} we compare our results with the continuum calculation of Ref.~\cite{ABRAMCHUK2026113374}, and in Section~\ref{sec:zrte5} we apply the theory to the magnetoresistance of \ZrTe{} and discuss other Dirac semimetals. Section~\ref{sec:concl} concludes. Technical details are collected in the Appendices.

The closed-form results are derived in the following steps. (1) The Hamiltonian $H_N$ of a level, Eq.~(\ref{eq:HN}), its Fermi points, Eqs.~(\ref{eq:thetaN})--(\ref{eq:disp}), and the projections on the on-shell states, Eqs.~(\ref{eq:PXP}), (\ref{eq:pairproj}). (2) The rule of the transverse integration, Eq.~(\ref{eq:coinc}). (3) The matrix of the widths, Eq.~(\ref{eq:Gammahat}), and its projections, Eqs.~(\ref{eq:widthLLL}), (\ref{eq:widthsN}). (4) The change of the Green function in the electric field, Eq.~(\ref{eq:pV-GdM}). (5) The pinch integral, Eq.~(\ref{eq:Lyap}), and the linear equation for the field-induced self-energy, Eq.~(\ref{eq:kernel}). (6) Its axial mode: the conservation, Eq.~(\ref{eq:axcons}), the pumping, Eq.~(\ref{eq:pump}), and the loss, Eq.~(\ref{eq:q5}), derived in Appendix~\ref{app:axloss}. (7) The axial density and the current, Eqs.~(\ref{eq:pVIa-readout}), (\ref{eq:main}), and the heuristic chain, Eq.~(\ref{eq:heur}). Table~\ref{tab:types} lists the matrices and the numbers that enter these steps.

The order of the sections has the following reason. Section~\ref{sec:single} treats an isolated level; in the quantum limit this is the complete problem of the LLL. At the end of that Section the physical widths of the multi-level problem are inserted without the vertex correction, and the axial response of the levels $N\ge1$ comes out with the wrong sign. Section~\ref{sec:ladder} therefore sums the impurity ladder over all occupied levels, and its last part removes the restrictions of the closed forms numerically.

The self-consistent matrix broadening, the longitudinal conductivity in the finite-width retarded--advanced ladder approximation, the calibration of the disorder, and the comparison with the data for \ZrTe{} are numerical. The numerical solution reproduces the closed forms in their range of validity (Appendix~\ref{app:num}).

\section{Effective Hamiltonian of the Landau level $N$}
\label{sec:H}

In this section the three-dimensional lattice model in the magnetic field is reduced to one-dimensional problems along the field. The Hamiltonian commutes with a level number $\hat N$, and on the level $N$ it is a $4\times4$ matrix $H_N(\theta)$ that depends only on the longitudinal kinetic momentum $\theta$; the part of the transverse Wilson term that is not proportional to unity on the level is separated as the splitting $\delta H_N$.

The reduction has five steps. (i) The fields are introduced by the minimal substitution, and the transverse part of the Hamiltonian is expanded to the second order in the transverse kinetic momenta. (ii) These momenta are expressed through the ladder operators of the Landau problem. (iii) The level number $\hat N$, which commutes with the Hamiltonian, is found, so that every Landau level can be treated separately. (iv) The Hamiltonian on the level $N$ is written as the $4\times4$ matrix $H_N+\delta H_N$. (v) The quantities that characterize the states at the Fermi level are defined: the longitudinal velocity $\sigma_N$, the chirality-mixing amplitude $M_N$, and the projections on the degenerate states. In the later sections the transverse motion enters only through $N$ and through the simple rules of Section~\ref{sec:K}.

We start from the same lattice-regularized Dirac Hamiltonian as in Ref.~\cite{BZZ_CA} except for different Fermi velocities and lattice spacings along and across the field,
\begin{equation}
\begin{aligned}
H(\mathbf p)=\;&v_F\gamma_0\gamma_3\sin p_3+\frac{v_\perp}{a_\perp}\sum_{i=1,2}\gamma_0\gamma_i\sin(a_\perp p_i)\\
&+\gamma_0\Big[v_F(m+1-\cos p_3)\\
&\qquad+\frac{v_\perp}{a_\perp}\sum_{i=1,2}\big(1-\cos(a_\perp p_i)\big)\Big],
\end{aligned}
\label{eq:Hlat}
\end{equation}
with the lattice spacing $a=1$ along the field{ (we use $\hbar=|e|=a=1$; the field $B$ in these units is $|e|Ba^2/\hbar=B/(4.13\times10^3~{\rm T})$ for $a=3.99$~\AA, so that 9~T corresponds to $B=2.2\times10^{-3}$, and the energy $\hbar v_F/a=1.13$~eV for the parameters of \ZrTe{})}, the lattice spacing $a_\perp$ (in units of $a$) and the Fermi velocity $v_\perp$ in the orthogonal plane, the Clifford algebra $\{\gamma_\mu,\gamma_\nu\}=2g_{\mu\nu}$ of signature $(+,-,-,-)$, and $\alpha_i\equiv\gamma_0\gamma_i$.

The Wilson terms remove the doublers; in each direction the Wilson term has the same prefactor as the kinetic term, $v_F$ along the field and $v_\perp/a_\perp$ across it (Wilson parameter 1). In the continuum limit of the transverse terms the coefficient of the quadratic mass is $v_\perp a_\perp/2$, and its ratio to the longitudinal one, $v_F/2$, is
\begin{equation}
r_\perp\equiv\frac{v_\perp a_\perp}{v_F},
\label{eq:rperp}
\end{equation}
which is fixed by the velocities and the lattice spacings and is not a free parameter ($r_\perp=1$ for $v_\perp=v_F$, $a_\perp=1$). The sine terms of Eq.~(\ref{eq:Hlat}) are the kinetic (hopping) terms. They vanish at $\mathbf p=0$ and also at the edges of the Brillouin zone, $p_3=\pi$ and $a_\perp p_{1,2}=\pi$, where without the Wilson terms they would produce additional massless fermions, the doublers. The terms in the brackets multiply $\gamma_0$ and form a momentum-dependent mass: $v_Fm$ at $\mathbf p=0$, and larger by $2v_F$ or by $2v_\perp/a_\perp$ in each direction at the doubler points $p_3=\pi$, $a_\perp p_{1,2}=\pi$. Near $\mathbf p=0$,
\begin{equation}
\begin{aligned}
H(\mathbf p)\simeq\;&v_F\alpha_3p_3+v_\perp(\alpha_1p_1+\alpha_2p_2)\\
&+v_F\gamma_0\Big[m+\frac{p_3^2}2+\frac{r_\perp}2\big(p_1^2+p_2^2\big)\Big].
\end{aligned}
\label{eq:pII-Hcont}
\end{equation}
The chirality is the eigenvalue $\pm1$ of $\gamma_5$. The kinetic terms $\alpha_i=\gamma_0\gamma_i$ commute with $\gamma_5$ and conserve the chirality, while $\gamma_0$ anticommutes with $\gamma_5$, so that every mass term mixes the right-handed and the left-handed states. The quadratic part of the mass mixes the chiralities also at $m=0$; $r_\perp$ measures its transverse part relative to the longitudinal one. The anisotropy in the orthogonal plane is not considered in the theory; for \ZrTe{} we use the geometric mean of the two transverse velocities and an effective $a_\perp$ (Section~\ref{sec:params}).

The magnetic field $\mathbf B=B\hat z$ and the electric field $\mathbf E=E_3\hat z$ are introduced through the substitution $p_i\to\Pi_i=p_i+A_i$ with $A_x=-By/2$, $A_y=Bx/2$, $A_z=-E_3t$. The longitudinal kinetic momentum is denoted by $\theta=p_z-E_3t$ ($p_z\equiv p_3$). The Hamiltonian depends on $p_z$ and on time only through $\theta$, and $d\theta/dt=-E_3$ (the charge of the electron is negative): the electric field shifts the longitudinal momenta of all states uniformly, and every state slides along its one-dimensional band. In the LLL this spectral flow is the chiral anomaly. In Section~\ref{sec:single} it enters through the gradient expansion in $E_3$.

The trigonometric functions of the transverse momenta are expanded for $|\Pi_{x,y}|a_\perp\ll1$, i.e., for the magnetic length much larger than the lattice spacing and for $\mu a_\perp/v_\perp\ll1$:
\begin{equation}
\begin{aligned}
H&=H_\perp+H_\parallel,\\
H_\perp&\simeq v_\perp(\alpha_1\Pi_x+\alpha_2\Pi_y)+\frac{v_\perp a_\perp\gamma_0}{2}\big(\Pi_x^2+\Pi_y^2\big),\\
H_\parallel&=v_F\alpha_3\sin\theta+v_F\gamma_0(m+1-\cos\theta).
\end{aligned}
\label{eq:Hexp}
\end{equation}
The dependence on $\theta$ is not expanded: we retain the full longitudinal lattice dispersion in order to preserve the lattice regularization and the correspondence with the one-dimensional chain of Ref.~\cite{BZZ_CA}; the integrals over $\theta$ below run over the whole Brillouin zone.

Compared with $B=0$ the only new element is that the kinetic momenta do not commute,
\begin{equation}
[\Pi_x,\Pi_y]=\Big[p_x,\frac{Bx}2\Big]-\Big[\frac{By}2,p_y\Big]=-iB.
\label{eq:pII-PiPi}
\end{equation}
The expansion of the transverse trigonometric functions is controlled by $a_\perp|\Pi_{x,y}|$, where $\Pi_x^2+\Pi_y^2\le\mu^2/v_\perp^2$ near the Fermi level (Eq.~(\ref{eq:disp}) below), and by $a_\perp|B|^{1/2}$. The terms omitted in Eq.~(\ref{eq:Hexp}) are therefore of the relative order $(\mu a_\perp/v_\perp)^2$ or $a_\perp^2|B|$, which is small in the application (Section~\ref{sec:params}).

With the ladder operators of Ref.~\cite{BZZ_CA},
\begin{equation}
\hat a=\frac{\Pi_x-i\,{\rm sign}(B)\Pi_y}{\sqrt{2|B|}},\qquad \hat a^\dagger=\frac{\Pi_x+i\,{\rm sign}(B)\Pi_y}{\sqrt{2|B|}},
\label{eq:ladderops}
\end{equation}
one has $[\hat a,\hat a^\dagger]=1$, $\Pi_x^2+\Pi_y^2=2|B|(\hat a^\dagger \hat a+\tfrac12)$, and $v_\perp(\alpha_1\Pi_x+\alpha_2\Pi_y)=v_\perp\sqrt{|B|/2}\,(\alpha_+\hat a+\alpha_-\hat a^\dagger)$, $\alpha_\pm\equiv\alpha_1\pm i\,{\rm sign}(B)\alpha_2$. {These relations follow from Eq.~(\ref{eq:pII-PiPi}): $[\hat a,\hat a^\dagger]=i\,{\rm sign}(B)[\Pi_x,\Pi_y]/|B|=1$, and the inverse of Eq.~(\ref{eq:ladderops}),
\begin{equation}
\begin{aligned}
\Pi_x&=\sqrt{|B|/2}\,\big(\hat a+\hat a^\dagger\big),\\
\Pi_y&=i\,{\rm sign}(B)\sqrt{|B|/2}\,\big(\hat a-\hat a^\dagger\big),
\end{aligned}
\end{equation}
inserted into $\alpha_1\Pi_x+\alpha_2\Pi_y$ gives the combinations $\alpha_\pm$. The eigenfunctions $\phi_{n,l}$ of $\hat a^\dagger\hat a$ with the eigenvalue $n=0,1,2,\dots$ are the Landau orbitals; $\hat a$ lowers and $\hat a^\dagger$ raises $n$ by one, and $\Pi_x^2+\Pi_y^2=2|B|(n+\frac12)$ in the orbital $n$; the second quantum number $l$, the guiding center, is not affected by $\Pi_{x,y}$, and for every $n$ there are $|B|/2\pi$ orbitals per unit area.}

The operator $i\gamma_1\gamma_2$ commutes with $\alpha_3$ and $\gamma_0$, while $\alpha_\pm$ change its eigenvalue. We denote
\begin{equation}
\tau\equiv i\gamma_1\gamma_2\,{\rm sign}(B)
\label{eq:tau}
\end{equation}
the projection of the pseudospin on the direction of the magnetic field (in units of $1/2$), so that $(1-\tau)/2$ is the LLL projector of Ref.~\cite{BZZ_CA}. Here $\tau$ is a matrix; we denote its eigenvalue by $\xi=\pm1$, so that $(1+\xi\tau)/2$ is the projector onto the eigenspace of $\tau$ with the eigenvalue $\xi$. Consequently $H_\perp$ connects the oscillator state $\phi_{N,l}$ with $\xi=-1$ to $\phi_{N-1,l}$ with $\xi=+1$ ($l$ labels the degenerate guiding centers), and the invariant subspace of the Landau level $N\ge1$ is four-dimensional. In the chiral representation, for $B>0$ it is spanned by
\begin{equation}
\begin{aligned}
\psi_1&=\phi_{N-1,l}|+,+\rangle,\qquad \psi_2=\phi_{N,l}|+,-\rangle,\\
\psi_3&=\phi_{N-1,l}|-,+\rangle,\qquad \psi_4=\phi_{N,l}|-,-\rangle,
\end{aligned}
\label{eq:basis}
\end{equation}
where $|\sigma,\xi\rangle$ are the unit spinors, $\sigma=\pm$ labels the upper and lower two-component blocks, and the second index is the eigenvalue $\xi=\pm1$ of $\tau$, $\tau|\sigma,\xi\rangle=\xi|\sigma,\xi\rangle$. The block label $\sigma=\pm$ is not related to the longitudinal velocity $\sigma_N$ defined in Eq.~(\ref{eq:sigmaM}) below; for $B>0$ it is minus the chirality, $\gamma_5|\sigma,\xi\rangle=-\sigma|\sigma,\xi\rangle$ by Eq.~(\ref{eq:g5}), so that $\psi_1,\psi_2$ are left-handed and $\psi_3,\psi_4$ are right-handed.

\textit{Orbitals of a level.} From $\tau\alpha_\pm=\pm\alpha_\pm$ and $\alpha_\pm\tau=\mp\alpha_\pm$,
\begin{equation}
\begin{aligned}
\alpha_+\hat a&:\ (n,\xi=-1)\to(n-1,\xi=+1),\\
\alpha_-\hat a^\dagger&:\ (n-1,\xi=+1)\to(n,\xi=-1),
\end{aligned}
\end{equation}
while the other terms of the Hamiltonian change neither $n$ nor $\xi$. The Hamiltonian therefore couples only the components with $n+(1+\xi)/2=N$, and with the two values of $\sigma$ these are the four states (\ref{eq:basis}) for every $l$. This is the same structure as for the Landau levels of a massless Dirac fermion, where the spin-up and the spin-down components of a level carry neighboring orbitals.

\textit{Why the LLL has a single component.} For $N=0$ the orbital $\phi_{-1,l}$ does not exist. The states with $n=0$ and $\xi=-1$ are annihilated by the whole transverse kinetic term, since $\hat a\phi_{0,l}=0$ and $\alpha_-$ annihilates the spinors with $\xi=-1$. Therefore only $\psi_2=\phi_{0,l}|+,-\rangle$ and $\psi_4=\phi_{0,l}|-,-\rangle$ remain: the LLL is polarized in the pseudospin, and in each block $\sigma$ it has one component instead of two. In the $4\times4$ formalism these states are selected by the projector $(1-\tau)/2$. The orbital $\phi_{0,l}$ with $\xi=+1$ belongs to the level $N=1$.

\textit{Transverse quadratic term.} We define the level number
\begin{equation}
\hat N\equiv \hat a^\dagger \hat a+\frac{1+\tau}2.
\label{eq:Nhat}
\end{equation}
It is Hermitian, has integer eigenvalues, and commutes with the Hamiltonian (\ref{eq:Hexp}): in the products $\alpha_+\hat a$ and $\alpha_-\hat a^\dagger$ the change of $\tau$ by $\pm2$ compensates the change of $\hat a^\dagger \hat a$ by $\mp1$. The higher-order lattice terms omitted in Eq.~(\ref{eq:Hexp}) do not conserve it (Section~\ref{sec:K}). With $\Pi_x^2+\Pi_y^2=2|B|(\hat a^\dagger \hat a+\frac12)$, the quadratic term is, as an operator identity,
\begin{equation}
\frac{v_\perp a_\perp\gamma_0}{2}\big(\Pi_x^2+\Pi_y^2\big)=v_Fr_\perp|B|\Big(\hat N-\frac\tau2\Big)\gamma_0 ,
\label{eq:quad}
\end{equation}
where $v_\perp a_\perp=v_Fr_\perp$, Eq.~(\ref{eq:rperp}).

The states (\ref{eq:basis}) are the eigenstates of $\hat N$ with the eigenvalue $N$, since the components with $\xi=+1$ and $\xi=-1$ carry $\phi_{N-1,l}$ and $\phi_{N,l}$; on the level $N$, $\hat N$ is replaced by $N$.
On the level $N$ the component $\xi$ carries the orbital $n=N-(1+\xi)/2$, so that
\begin{equation}
\Pi_x^2+\Pi_y^2=2|B|\Big(n+\frac12\Big)=2|B|\Big(N-\frac\xi2\Big).
\end{equation}
The transverse Wilson masses of the two components are therefore $v_Fr_\perp|B|(N\mp\frac12)$; the mean $v_Fr_\perp|B|N$ is the first part of Eq.~(\ref{eq:quad}), and the deviations $\mp\frac12v_Fr_\perp|B|$ form the second one.

The first part is proportional to unity on the two states of a level $N\ge1$ that differ by $\tau$; we include it in the mass function. The second part is traceless on them and lifts their degeneracy. In the LLL $\xi=-1$, $N=0$, and Eq.~(\ref{eq:quad}) is the zero-point shift $v_Fr_\perp|B|\gamma_0/2$ of Ref.~\cite{BZZ_CA}. We define the mass functions
\begin{equation}
\begin{aligned}
C_0(\theta)&=m+1-\cos\theta+r_\perp|B|/2,\\
C_N(\theta)&=m+1-\cos\theta+r_\perp|B|N\qquad(N\ge1),
\end{aligned}
\label{eq:CN}
\end{equation}
and from now on every occurrence of $B$ in $C_N(\theta)$ and in the Landau-level spectrum is understood as $|B|$; the signed field enters only through ${\rm sign}(B)$ and $\mathbf E\cdot\mathbf B$.
The mass function $C_N(\theta)$ is the total mass, in units of $v_F$, of the one-dimensional motion along the field at the longitudinal momentum $\theta$. It is the sum of the Dirac mass $m$, the longitudinal Wilson term $1-\cos\theta$, and the transverse Wilson term of the level. Both lines of Eq.~(\ref{eq:CN}) can be written as $C_N=m+1-\cos\theta+r_\perp|B|\nu_N$, with $\nu_0=\frac12$ and $\nu_N=N$ for $N\ge1$. The last term is the transverse Wilson mass $r_\perp k_\perp^2/2$ of Eq.~(\ref{eq:pII-Hcont}) with $k_\perp^2\to2|B|\nu_N$.

\textit{Hamiltonian of the level.} Restricted to the level $N$, the Hamiltonian (\ref{eq:Hexp}) is $H_N+\delta H_N$ without further approximation: $H_N$ contains $H_\parallel$, the linear transverse term, and the first part of Eq.~(\ref{eq:quad}), while the second part of Eq.~(\ref{eq:quad}), $\delta H_N$, is considered in Eq.~(\ref{eq:dHN}). In the basis (\ref{eq:basis}) (Appendix~\ref{app:eig}),
\begin{equation}
\begin{aligned}
H_N(\theta)&=v_F\Big[\sin\theta\,\alpha_3+C_N(\theta)\,\gamma_0+\kappa_N\,\alpha_1\Big],\\
\kappa_N&\equiv\frac{v_\perp}{v_F}\sqrt{2|B|N},
\end{aligned}
\label{eq:HN}
\end{equation}
where the oscillator factors of the transverse term are absorbed into $\kappa_N$, and the Dirac matrices act on the spinor parts $|\sigma,\xi\rangle$; in particular $\alpha_3={\rm diag}(-1,1,1,-1)$ and $\tau={\rm diag}(1,-1,1,-1)$. In the order $(\psi_1,\psi_2,\psi_3,\psi_4)$ all matrices are, for $B>0$, in $2\times2$ blocks,
\begin{equation}
\begin{aligned}
\gamma_0&=\begin{pmatrix}0&I_2\\I_2&0\end{pmatrix},\quad
\alpha_i=\begin{pmatrix}-\varrho_i&0\\0&\varrho_i\end{pmatrix},\quad
\gamma_i=\begin{pmatrix}0&\varrho_i\\-\varrho_i&0\end{pmatrix},\\
\gamma_5&=\begin{pmatrix}-I_2&0\\0&I_2\end{pmatrix},\quad
\tau=\begin{pmatrix}\varrho_3&0\\0&\varrho_3\end{pmatrix},
\end{aligned}
\label{eq:pII-matrices}
\end{equation}
where $\varrho_{1,2,3}$ are the usual $2\times2$ Pauli matrices. All relations used below can be checked by multiplying these matrices.

Thus the level $N$ is a one-dimensional lattice Dirac fermion along the field, with the transverse kinetic term $v_F\kappa_N=v_\perp\sqrt{2|B|N}$. The matrices $\alpha_3$, $\gamma_0$, $\alpha_1$ square to unity and anticommute pairwise. Therefore
\begin{equation}
\begin{aligned}
H_N^2(\theta)&=E_N^2(\theta)\,I_4,\\
E_N(\theta)&=v_F\sqrt{\kappa_N^2+\sin^2\theta+C_N^2(\theta)},
\end{aligned}
\label{eq:EN}
\end{equation}
and each band $\pm E_N(\theta)$ is doubly degenerate. The form (\ref{eq:HN}) holds for both signs of $B$; for $B<0$ the explicit matrices are different, but their algebra, which is all that is used below, is the same. (For $B<0$ one may also keep the matrices (\ref{eq:pII-matrices}) of $\gamma_0$, $\gamma_i$, $\alpha_i$, $\gamma_5$ and order the components by the eigenvalue of $i\gamma_1\gamma_2$; then only $\tau$ changes its sign, and the components with $\tau=+1$ and $\tau=-1$ carry, as before, $\phi_{N-1,l}$ and $\phi_{N,l}$.)

\textit{Structure of $H_N$.} In the basis $(\psi_1,\psi_2,\psi_3,\psi_4)$, i.e., with the left-handed states first (Appendix~\ref{app:eig}),
\begin{equation}
\begin{aligned}
H_N&=v_F\begin{pmatrix}A_N&C_N\,I_2\\ C_N\,I_2&-A_N\end{pmatrix},\\
A_N&=-\begin{pmatrix}\sin\theta&\kappa_N\\ \kappa_N&-\sin\theta\end{pmatrix}.
\end{aligned}
\end{equation}
The diagonal blocks describe the two chiralities separately, each with the energies $\pm v_F(\sin^2\theta+\kappa_N^2)^{1/2}$; the off-diagonal blocks $C_N(\theta)$ couple them. The transverse kinetic energy $v_F\kappa_N$ acts in each block as a mass for the motion along the field: for a single Weyl node the levels $N\ge1$ are gapped, and a state of a given chirality can move in both directions along the field. At $C_N=0$ the level $N$ consists of two decoupled copies, one for the right-handed and one for the left-handed Weyl node, with the same spectrum; this is the origin of the double degeneracy. The mass function changes the energies of the two copies equally and does not lift the degeneracy: since $H_N^2=E_N^2I_4$ and $\tr H_N=0$, the eigenvalues are $\pm E_N$, each of them twice. The basis of a degenerate pair is arbitrary until a perturbation that is not proportional to unity on the pair, such as $\delta H_N$ below or the matrix width of Section~\ref{sec:SE}, selects it.

We have
\begin{equation}
[\alpha_3,\tau]=[\gamma_0,\tau]=0,\qquad\{\alpha_1,\tau\}=0:
\label{eq:taucomm}
\end{equation}
the transverse term $\propto\alpha_1$ is the only term of $H_N$ odd with respect to $\tau$. The chirality operator is
\begin{equation}
\gamma_5=i\gamma_0\gamma_1\gamma_2\gamma_3={\rm sign}(B)\,\tau\alpha_3 .
\label{eq:g5}
\end{equation}
It commutes with $\alpha_3$ and $\alpha_1$ and anticommutes with $\gamma_0$, so that the term $C_N(\theta)\gamma_0$ is the only source of chirality mixing in $H_N$ (in the complete Hamiltonian $H_N+\delta H_N$ of the level the splitting term (\ref{eq:dHN}) is a second source, since $\tau\gamma_0$ also anticommutes with $\gamma_5$). In the LLL the states $\psi_1,\psi_3$ do not exist ($\phi_{-1,l}\equiv0$), and $H_N$ reduces to the LLL Hamiltonian $H_0(\theta)=v_F\alpha_3\sin\theta+v_F\gamma_0C_0(\theta)$ of Ref.~\cite{BZZ_CA}, restricted by the projector $(1-\tau)/2$. Accordingly, every contribution of the LLL below contains this projector.

{\textit{Chirality mixing.} In the LLL, $\tau=-1$ and Eq.~(\ref{eq:g5}) gives $\gamma_5=-{\rm sign}(B)\,\alpha_3$: the chirality is locked to the direction of motion. The backscattering $\theta_0\to-\theta_0$ reverses the direction of motion and therefore must flip the chirality; it is possible only through the term $C_0\gamma_0$. In a level $N\ge1$ states of each chirality move in both directions; backscattering without a chirality flip is possible through $\kappa_N\alpha_1$, which commutes with $\gamma_5$, and the chirality flips are caused only by $C_N\gamma_0$ (and by $\delta H_N$). This difference between the LLL and the levels $N\ge1$ underlies the whole calculation: the electric field pumps the axial charge only into the LLL, while the axial charge relaxes through the chirality flips in all levels (Section~\ref{sec:ladder}).}

\textit{Fermi-level quantities.} The equation $E_N(\theta)=\omega$ has two roots $\theta=\pm\theta_N$ in the Brillouin zone, the Fermi points of the level $N$ at the energy $\omega$ (in the results $\omega=\mu$). With $D_N\equiv1+m+r_\perp|B|\nu_N$, $\nu_0=\tfrac12$, $\nu_{N\ge1}=N$,
\begin{equation}
\cos\theta_N=\frac{1+D_N^2+\kappa_N^2-\omega^2/v_F^2}{2D_N},
\label{eq:thetaN}
\end{equation}
provided the right-hand side lies between $-1$ and $1$. This follows from $C_N(\theta)=D_N-\cos\theta$, which makes the squared energy linear in $\cos\theta$,
\begin{equation}
\frac{E_N^2(\theta)}{v_F^2}=\kappa_N^2+1+D_N^2-2D_N\cos\theta .
\end{equation}
If the right-hand side of Eq.~(\ref{eq:thetaN}) exceeds unity, the level lies above the energy $\omega$ and is empty.

The factor $D_N$ appears below also in the group velocity, $E_N'(\theta)=D_Nv_F^2\sin\theta/E_N(\theta)$; in the hierarchy $m+|B|\ll\mu/v_F\ll1$ adopted in this paper~\cite{BZZ_CA} we set it equal to unity in all prefactors. Since $D_N-1=m+r_\perp|B|\nu_N$, this changes the prefactors by relative amounts of the first order in $m$ and $|B|$; in $\theta_N$ and in the quantities defined next $D_N$ is kept exactly.

The states of the level $N$ at the Fermi points are characterized by
\begin{equation}
\begin{aligned}
&\sigma_N\equiv\frac{v_F\sin\theta_N}{\omega},\qquad M_N\equiv\frac{v_FC_N(\theta_N)}{\omega},\\
&\bar\kappa_N^2\equiv\frac{2|B|Nv_\perp^2}{\omega^2}:
\end{aligned}
\label{eq:sigmaM}
\end{equation}
$\sigma_N$ is the longitudinal Fermi velocity of the level $N$ in units of $v_F$, and $M_N$ is the amplitude of the chirality mixing induced by the mass function. Here $\theta_N>0$ and $\sigma_N>0$; at the Fermi point $-\theta_N$ the velocity is $-v_F\sigma_N$, and where both Fermi points are treated together, $\sigma_N$ is replaced by $\sigma_\pm\equiv\pm\sigma_N$ (as in Eq.~(\ref{eq:pairproj}) below). At a Fermi point
\begin{equation}
\frac{H_N(\pm\theta_N)}\omega=\pm\sigma_N\alpha_3+M_N\gamma_0+\bar\kappa_N\alpha_1 ,
\label{eq:pII-Hbar}
\end{equation}
with three anticommuting matrices, $\bar\kappa_N=v_F\kappa_N/\omega\ge0$; by Eq.~(\ref{eq:PXP}) below each coefficient is the expectation value of its matrix in any state of the conduction band at this point. The first coefficient is the longitudinal velocity, the second one the weight of the mass term that mixes the chiralities, and the third one, $\bar\kappa_N$, the transverse kinetic energy of the level in units of $\omega$.

The dispersion relation reads, exactly,
\begin{equation}
\sigma_N^2+M_N^2+\bar\kappa_N^2=1,\qquad \bar\kappa_N^2=\frac N{\nu_B},\qquad \nu_B\equiv\frac{\mu^2}{2|B|v_\perp^2}
\label{eq:disp}
\end{equation}
(for a general energy $\omega$, $N/\nu_B$ is replaced by $\bar\kappa_N^2$). It is the statement $(H_N/\omega)^2=1$ at a Fermi point, written with Eq.~(\ref{eq:pII-Hbar}): the kinetic energy is divided between the longitudinal and the transverse motion, and the more transverse energy a level has, the smaller is its longitudinal velocity. The filling parameter $\nu_B$ is approximately the number of the occupied levels $N\ge1$. At the leading order in $M_N$, $\sigma_N\simeq(1-N/\nu_B)^{1/2}$, and the levels $N<\nu_B$ are occupied; near its depopulation, $N\to\nu_B$, a level has a large one-dimensional density of states $\propto1/\sigma_N$.

At $N=0$, $M_0$ coincides with the backscattering amplitude $|M|$ of Ref.~\cite{BZZ_CA}. For $N\ge1$ the corresponding overlap of the degenerate pairs is $2(M_N^2+N/\nu_B)$. Here ``overlap'' means $\tr[P_N(\theta_N)P_N(-\theta_N)]$, the sum of the squared moduli of the overlaps between the states at the two Fermi points; for the LLL the same trace (with the projector $(1-\tau)/2$) equals $M_0^2$, the square of the backscattering amplitude. The second term, $N/\nu_B$, is not related to the chirality: the states of an excited level can also be backscattered without the change of chirality, and $M_N$ is the amplitude of the chirality mixing, but not the backscattering amplitude.

In the hierarchy $m+|B|\ll\mu/v_F$ the occupied levels are $0\le N\le\nu_B$; only the LLL is occupied for $\nu_B<1$. Since the bottom of the level $N$ grows with $N$, a level $N\ge1$ is never on shell alone: whenever it has Fermi points, the LLL and all levels below it have them too.

The projector onto the conduction band is $P_N(\theta)=(E_N+H_N)/2E_N$; it has rank two for $N\ge1$ and rank one (on the range of $(1-\tau)/2$) for $N=0$. The anticommutation relations give, for the states at the Fermi points, $P\equiv P_N(\pm\theta_N)$,
\begin{equation}
P\alpha_3P=\pm\sigma_NP,\quad P\gamma_0P=M_NP,\quad PH_N'P=E_N'P,
\label{eq:PXP}
\end{equation}
where $H_N'=\partial_\theta H_N=v_F(\cos\theta\,\alpha_3+\sin\theta\,\gamma_0)$; the last relation follows from $\{H_N,H_N'\}=2E_NE_N'I_4$. The operator $H_N'$ is the velocity along the field, i.e., the vertex of the current. By Eq.~(\ref{eq:PXP}) the velocity and the mass term are proportional to unity on the two degenerate states at a Fermi point: they do not distinguish these states. With $\bar H\equiv H_N/E_N$ one has $P\bar H=\bar HP=P$, and for any matrix $X$
\begin{equation}
PXP=\tfrac12P\{X,\bar H\}P .
\end{equation}
For $X=\alpha_3$, $\gamma_0$, $\alpha_1$ the anticommutator is proportional to unity, $\{X,\bar H\}=2v_F\sin\theta/E_N$, $2v_FC_N/E_N$, $2v_F\kappa_N/E_N$, and at the Fermi points these numbers are $\pm2\sigma_N$, $2M_N$, $2\bar\kappa_N$; for $X=H_N'$, $\{H_N',H_N\}=\partial_\theta(H_N^2)=2E_NE_N'$.  The matrices $\gamma_5$, $\tau$, and $\tau\gamma_0$ are not proportional to unity on the pair; their projections are given in Eq.~(\ref{eq:pairproj}).

At the leading order in $m$, $|B|$ and $\mu/v_F$ (more precisely, to the first order in the lattice spacing at fixed Dirac mass $v_Fm$, $\mu$, and $B$; in the lattice units $m,\mu\propto a$ and $|B|\propto a^2$), $1-\cos\theta_N\simeq\mu^2/(2v_F^2)-(v_\perp^2/v_F^2)|B|N-m^2/2$, and
\begin{equation}
\begin{aligned}
M_0&\simeq\frac{v_Fm}\mu+\frac\mu{2v_F}\Big(1-\frac{v_F^2m^2}{\mu^2}\Big)\\
&\quad+r_\perp\frac{v_F|B|}{2\mu},\\
M_N&\simeq\frac{v_Fm}\mu+\frac\mu{2v_F}\Big(1-\frac{v_F^2m^2}{\mu^2}\Big)\\
&\quad-\Big(\frac{v_\perp^2}{v_F^2}-r_\perp\Big)\frac{v_F|B|N}{\mu}\qquad(N\ge1).
\end{aligned}
\label{eq:MN}
\end{equation}
Here $v_Fm=\Delta$ is the Dirac mass (half of the gap), $\mu/(2v_F)(1-v_F^2m^2/\mu^2)$ is the contribution of the longitudinal Wilson term, and the last terms come from the transverse kinetic and Wilson terms. The term $-v_Fm^2/(2\mu)$ is of the same (first) order in the lattice spacing as $\mu/(2v_F)$, and it may be dropped only under the additional condition $v_Fm\ll\mu$ (in the SI units it is the term $-\Delta^2a/(2\hbar v_F\mu)$ of the corrected expression for $|M|$ of Ref.~\cite{BZZ_CA}). Since $v_Fm/\mu<M_N\ll1${ for $r_\perp\ge v_\perp^2/v_F^2$ (in particular for \ZrTe{})}, it changes the lattice term only by the relative amount $(v_Fm/\mu)^2$.

For $r_\perp=v_\perp^2/v_F^2$, i.e., $a_\perp=v_\perp/v_F$, the decrease of the longitudinal Wilson term with $N$, caused by the transverse kinetic energy, is exactly compensated, and all amplitudes $M_N$ with $N\ge1$ are equal to $M_1=v_Fm/\mu+\mu/(2v_F)(1-v_F^2m^2/\mu^2)$, as for the isotropic Wilson term at $B=0$. Below, the \emph{isotropic model} denotes the case $r_\perp=v_\perp^2/v_F^2$; the isotropic lattice, $v_\perp=v_F$ and $a_\perp=1$, is a special case of it.

\textit{Origin of the terms of Eq.~(\ref{eq:MN}).} Equation~(\ref{eq:thetaN}) gives the exact value of the mass function at the Fermi point,
\begin{equation}
C_N(\theta_N)=\frac{D_N^2-1-\kappa_N^2+\omega^2/v_F^2}{2D_N},
\end{equation}
and with $D_N-1=m+r_\perp|B|\nu_N$ and $\kappa_N^2=2(v_\perp^2/v_F^2)|B|N$ its expansion to the second order in the lattice spacing is
\begin{equation}
\begin{aligned}
C_N(\theta_N)\simeq\;&m+\frac12\Big(\frac{\omega^2}{v_F^2}-m^2\Big)\\
&+r_\perp|B|\nu_N-\frac{v_\perp^2}{v_F^2}|B|N .
\end{aligned}
\end{equation}
Multiplied by $v_F/\mu$ at $\omega=\mu$, this is Eq.~(\ref{eq:MN}). The terms are the Dirac mass, the longitudinal Wilson term $\theta_N^2/2$ without the transverse motion, the transverse Wilson mass, and the reduction of $\theta_N^2/2$ by the transverse motion. For $r_\perp=v_\perp^2/v_F^2$ the last two terms cancel for $N\ge1$, and all $M_{N\ge1}$ are equal, while $M_0-M_1=r_\perp v_F|B|/(2\mu)$. This value of $r_\perp$ has a simple meaning at zero field. There the Wilson mass is $\frac{v_F}2(k_3^2+r_\perp k_\perp^2)$, Eq.~(\ref{eq:pII-Hcont}), and the Fermi surface is $v_F^2k_3^2+v_\perp^2k_\perp^2=\mu^2-v_F^2m^2$. For $r_\perp=v_\perp^2/v_F^2$ the two combinations of the momenta are proportional to each other, and the Wilson mass is the same, $(\mu^2-v_F^2m^2)/(2v_F)$, at all points of the Fermi surface.

\textit{Splitting of the degenerate states.} The second part of Eq.~(\ref{eq:quad}),
\begin{equation}
\delta H_N=-v_F\,b_W\,\tau\gamma_0,\qquad b_W\equiv\frac{r_\perp|B|}{2},
\label{eq:dHN}
\end{equation}
commutes with $\gamma_0$ and $\alpha_1$ and anticommutes with $\alpha_3$. For the LLL ($\xi=-1$) the second part of Eq.~(\ref{eq:quad}) equals $v_Fb_W\gamma_0$, the zero-point shift, which is already included in $C_0$, Eq.~(\ref{eq:CN}); therefore $\delta H_0\equiv0$. Since $\tau\gamma_0$ commutes with $\tau$ and with $\hat N$, all transverse rules of Section~\ref{sec:K} hold with $H_N+\delta H_N$. It lifts the double degeneracy,
\begin{equation}
\frac{E_{N,\pm}^2}{v_F^2}=\sin^2\theta+\Big(\sqrt{C_N^2+\kappa_N^2}\pm\frac{r_\perp|B|}2\Big)^2 ,
\label{eq:Esplit}
\end{equation}
and splits the two states at the Fermi level by $\delta E_N\simeq v_Fr_\perp|B|(M_N^2+N/\nu_B)^{1/2}$ (this is the difference of the energies of the two states at the same momentum $\theta=\pm\theta_N$; at a fixed energy the two split bands have slightly different Fermi points). This value is the first order in $b_W$: by Eq.~(\ref{eq:Esplit}) the exact difference at a common momentum is $E_{N,+}-E_{N,-}=4v_F^2b_W(C_N^2+\kappa_N^2)^{1/2}/(E_{N,+}+E_{N,-})$, and the relative correction is of the order of $(v_Fb_W/\mu)^2$.

Unlike $C_N\gamma_0$, which is proportional to unity on the degenerate pair, Eq.~(\ref{eq:PXP}), the projection of $\delta H_N$ on the pair is traceless, and it mixes the two chiralities at the same Fermi point directly. It is not specific to the lattice regularization: for any momentum-dependent mass $m_0+bk^2$ the substitution $k_\perp^2\to\Pi_\perp^2=|B|(2\hat N-\tau)$ produces the term $-b|B|\tau\gamma_0$. The splitting is small compared with the level spacing, but it is not small compared with the width of the states in the regime of resolved Landau levels; it is treated exactly below (Section~\ref{sec:split}).

\textit{Meaning of the splitting.} The spectrum (\ref{eq:Esplit}) is derived in Appendix~\ref{app:eig}. The term $\delta H_N$ comes from the difference between the squared kinetic momentum and the squared transverse Dirac operator. From Eqs.~(\ref{eq:pII-PiPi}), (\ref{eq:Nhat}), and $\alpha_1\alpha_2=-\gamma_1\gamma_2$,
\begin{equation}
\big(\alpha_1\Pi_x+\alpha_2\Pi_y\big)^2=\Pi_x^2+\Pi_y^2+|B|\tau=2|B|\hat N .
\end{equation}
The Wilson mass is built from $\Pi_x^2+\Pi_y^2=|B|(2\hat N-\tau)$, which contains in addition the Pauli-type term $-|B|\tau$; multiplied by $v_Fr_\perp\gamma_0/2$, this term is $\delta H_N$.

The splitting is small compared with the distance between the levels at the Fermi energy, $v_\perp^2|B|/\mu$: their ratio is $\delta E_N\mu/(v_\perp^2|B|)\simeq(\mu a_\perp/v_\perp)(M_N^2+N/\nu_B)^{1/2}$, by Eq.~(\ref{eq:rperp}), i.e., it contains the small parameter of the transverse expansion.

Since $\tau\gamma_0$ anticommutes with $\gamma_5$, the split states are not the chirality states: a particle of a definite chirality is a superposition of the two split states, and its chirality oscillates in time with the frequency of the splitting. If this frequency is small compared with the width, the particle is scattered before its chirality has changed appreciably. If it is large, the chirality is lost between two scattering events (Section~\ref{sec:split}).

\subsection{Spin splitting of the levels}
\label{sec:zeeman}

The degeneracy of the two states of a level $N\ge1$ can be lifted by two mechanisms: by the transverse Wilson term, i.e., by $\delta H_N$ of Eq.~(\ref{eq:dHN}), which is contained in the model, and by the Zeeman coupling of the electrons, which is not. We first discuss the Zeeman coupling and explain why it is not included in the main calculation. Then we calculate the splitting produced by $\delta H_N$ at two places: at the bottom of a level, where it is measured in the Shubnikov--de Haas (SdH) oscillations, and at the Fermi level, where it flips the chirality.

The Zeeman coupling is not contained in the lattice model. In the four-band model the spinor index is a pseudospin, and the coupling of the electron spin to the field depends on the spin--orbit structure of the atomic orbitals, which the lattice model does not contain.

The electron spin, and the orbital moments of the remote bands, enter the effective model only through the projection of the microscopic Zeeman coupling onto its four states. For the field along a twofold axis of the crystal, inversion and time-reversal symmetry allow at the linear order in $B$ and at zero momentum only two such terms, $\Sigma_3=i\gamma_1\gamma_2$ and $\gamma_0\Sigma_3$; on the states (\ref{eq:basis}) the projected coupling is $H_Z=\mu_B|B|(c_1\tau+c_2\tau\gamma_0)$, with the coefficients $c_{1,2}$ determined by the spin--orbit structure of the orbitals (the spin alone gives $|c_1|+|c_2|\le1${: the spin coupling is $\mu_B|B|\sigma_z$ with $g_s=2$, and its projection onto the four states, $P\sigma_zP$, has the norm at most 1; since $\tau$ and $\tau\gamma_0$ commute and square to 1, the eigenvalues of $c_1\tau+c_2\tau\gamma_0$ are $\pm c_1\pm c_2$, so that $|c_1|+|c_2|\le1$. The orbital moments of the remote bands are not bounded in this way}). The momentum-dependent terms of the higher orders and the terms of the order $B^2$ make the parameters of the model weakly field dependent; they are not considered.

The term $c_2$ has the matrix structure of $\delta H_N$, Eq.~(\ref{eq:dHN}), and is a field-linear correction of the parameters of the model: it would only change the coefficient $b_W$ of the splitting of the levels $N\ge1$ and the mass of the LLL, but not the term $r_\perp|B|N$ of $C_N$. With $c_2$ the coefficient of $\tau\gamma_0$ becomes $-(g_W/2-c_2)\mu_B|B|$, so that the measured splitting fixes only $g_{\rm obs}=|g_W-2c_2|$. At a fixed measured splitting and on the chosen sign branch $g_W>2c_2$, $c_2$ therefore leaves unchanged the explicit field coefficient $g_{\rm obs}\mu_B|B|/2$ of the splitting and the field term of $M_0$, and it changes the orbital term $r_\perp|B|N$ of $C_N$ by the factor $1+2c_2/g_{\rm obs}$, i.e., the growth of $M_N$ with $N$, Eq.~(\ref{eq:MN}). Through $M_N$ it also changes the splitting at the Fermi points, $\propto(M_N^2+\bar\kappa_N^2)^{1/2}$, and the mixing factor $1/\sqrt{1-M_N^2}$ of its chirality-mixing part $\delta\tilde E_N$, Eq.~(\ref{eq:dEgsdh}). In the comparison with the experiment $c_2=0$; the values of $a_\perp$ and of the amplitudes $M_{N\ge1}$ obtained from the measured $g$ factor (Section~\ref{sec:params}) are conditional on this assumption.

The term $c_1$ is a constant shift of the energy in the LLL. On the levels $N\ge1$ it commutes with $\gamma_5$, but it is not a correction of the parameters: it is a new matrix structure, absent at $B=0$. On the degenerate pair at a Fermi point it adds $c_1\mu_B|B|(\sigma_\pm s_z+M_N\bar\kappa_Ns_x)/\sqrt{1-M_N^2}$ to the pair Hamiltonian (\ref{eq:hpair}), see Eq.~(\ref{eq:pairproj}). The first part changes the detuning $h_N$ of the chirality flips, Eq.~(\ref{eq:retainZ}). The second part appears because the mass mixes the chiralities in the on-shell states. It changes the term $\delta\tilde E_N=g_W\mu_B|B|\bar\kappa_N/\sqrt{1-M_N^2}$, Eq.~(\ref{eq:dEgsdh}) below, which flips the chirality, by the fraction $2|c_1M_N|/g_W$ in absolute value. 

At the bottom of a level the term $c_1$ changes the measured $g$ factor only by $2|c_1|C_N/(C_N^2+\kappa_N^2)^{1/2}$ in absolute value, about $2|c_1|/3$ for $N=1$ near its threshold in \ZrTe{} (Section~\ref{sec:zrte5}), so that $c_1$ is not fixed by the measured spin splitting. This follows from the energies at $\theta=0$: the states $E_{N,\pm}$ of Eq.~(\ref{eq:Ebottom}) below have $\tau=\mp\gamma_0$, so that the term $c_1\mu_B|B|\tau$ replaces $C_N$ by $C_N\mp c_1\mu_B|B|/v_F$. The two energies are shifted in opposite directions, each by $|c_1|\mu_B|B|C_N/(C_N^2+\kappa_N^2)^{1/2}$ at the first order in $c_1$, and their difference, which is $g\mu_B|B|$, changes by twice this value. In the main calculation $c_1=c_2=0$: the splitting of the degenerate states is due to the transverse Wilson term only, Eq.~(\ref{eq:dHN}), and the measured $g$ factor is attributed to it in Section~\ref{sec:params}. The effect of $c_1$ on the comparison with the experiment is estimated in Section~\ref{sec:fit}, Table~\ref{tab:zeeman}.

At the bottom of a level ($\theta=0$) the matrix $\tau\gamma_0$ commutes with the rest of $H_N+\delta H_N$, and the exact conduction-band energies are (Appendix~\ref{app:eig})
\begin{equation}
E_{N,\pm}(0)=v_F\Big[\sqrt{C_N^2+\kappa_N^2}\pm b_W\Big],\qquad\tau\gamma_0=\mp1 .
\label{eq:Ebottom}
\end{equation}
Their difference is proportional to $|B|$, i.e., it has the form of a spin splitting with a constant $g$ factor. It is the spin splitting of the Landau levels observed in SdH oscillations,
\begin{equation}
\begin{aligned}
g_W\mu_B|B|&=E_{N,+}(0)-E_{N,-}(0)=2v_Fb_W,\\
g_W&=\frac{2m_ev_\perp a_\perp}{\hbar},
\end{aligned}
\label{eq:gsdh}
\end{equation}
where the last form is in the SI units, with $v_Fr_\perp a=v_\perp a_\perp$ by Eq.~(\ref{eq:rperp}) and the lattice spacings restored: the $g$ factor of the spin splitting is fixed by the transverse velocity and lattice spacing. At $\theta=0$ the term $\sin\theta\,\alpha_3$, the only one that anticommutes with $\tau\gamma_0$, vanishes, and the bottoms of the split bands are exact. Their distance $2v_Fb_W=v_Fr_\perp|B|$ does not depend on $N$, $m$, or $\mu$; in the SdH oscillations a maximum appears whenever the bottom of a band crosses the Fermi level, so that every level gives a pair of maxima separated by $g_W\mu_B|B|$ in energy. In Section~\ref{sec:params} the measured $g$ factor fixes the effective $a_\perp$.

On the degenerate pair at a Fermi point the projections follow from Eq.~(\ref{eq:PXP}) and the algebra of Eq.~(\ref{eq:HN}). In the basis of the eigenstates of $P\gamma_5P$ (Pauli matrices $s_{x,y,z}$ on the pair; the derivation is given in Appendix~\ref{app:eig}),
\begin{equation}
\begin{aligned}
P\gamma_5P&=\sqrt{1-M_N^2}\,s_z,\\
P\tau P&=\frac{\sigma_\pm s_z+M_N\bar\kappa_Ns_x}{\sqrt{1-M_N^2}},\\
P\tau\gamma_0P&=\frac{\sigma_\pm M_Ns_z+\bar\kappa_Ns_x}{\sqrt{1-M_N^2}},
\end{aligned}
\label{eq:pairproj}
\end{equation}
where $\sigma_\pm\equiv\pm\sigma_N$ refers to the Fermi point $\pm\theta_N$ (Appendix~\ref{app:eig}), so that the pair Hamiltonian of $-v_Fb_W\tau\gamma_0$ is
\begin{equation}
\begin{aligned}
h&=h_N\,s_z-\tfrac12\,\delta\tilde E_N\,s_x,\\
\delta\tilde E_N&=\frac{2v_F\bar\kappa_Nb_W}{\sqrt{1-M_N^2}},\quad
h_N=-\frac{v_F\sigma_\pm b_W M_N}{\sqrt{1-M_N^2}} .
\end{aligned}
\label{eq:hpair}
\end{equation}
Here $h$ is a $2\times2$ matrix, while $h_N$ and $\delta\tilde E_N$ are numbers; $h_N$ has opposite signs at the two Fermi points. The term $\delta\tilde E_N$ flips the chirality, while $h_N$ is chirality-diagonal and makes the flips off-resonant. {Equations~(\ref{eq:pairproj}), (\ref{eq:hpair}) refer to ${\rm sign}(B)=+1$ (Appendix~\ref{app:eig}); for $B<0$, by Eq.~(\ref{eq:g5}), the $s_z$ components of $P\tau P$ and $P\tau\gamma_0P$, and hence $h_N$, change sign, which does not affect the results, since they depend on $h_N^2$, Eq.~(\ref{eq:retainZ}). The pair Hamiltonian $h$ is the projection of $\delta H_N$ onto the unsplit pair, i.e., it is exact to the first order in $b_W$; the admixture of the valence band is of the relative order $b_W v_F/\mu$.}

\textit{Meaning of the pair projections.} The basis states $s_z=\pm1$ have the chiralities $\langle\gamma_5\rangle=\pm(1-M_N^2)^{1/2}$. The eigenvalues of $h$ are $\pm\frac12[\delta\tilde E_N^2+4h_N^2]^{1/2}$, and with $\sigma_N^2M_N^2+\bar\kappa_N^2=(M_N^2+\bar\kappa_N^2)(1-M_N^2)$, which follows from Eq.~(\ref{eq:disp}),
\begin{equation}
\big[\delta\tilde E_N^2+4h_N^2\big]^{1/2}=v_Fr_\perp|B|\big(M_N^2+\bar\kappa_N^2\big)^{1/2},
\end{equation}
which is the splitting $\delta E_N$ given after Eq.~(\ref{eq:Esplit}), to the first order in $b_W$. The part $\delta\tilde E_N$ rotates the chirality, and the part $2h_N$ detunes the two chirality states, as for a spin $\frac12$ in a magnetic field tilted from the $x$ axis: the chirality precesses about the tilted axis, and the larger $h_N$ is, the smaller is the amplitude of its oscillation. By Eq.~(\ref{eq:gsdh}),
\begin{equation}
\delta\tilde E_N=g_W\mu_B|B|\,\frac{\bar\kappa_N}{\sqrt{1-M_N^2}} :
\label{eq:dEgsdh}
\end{equation}
the chirality-mixing splitting at the Fermi points is the spin splitting of the level at its bottom multiplied by $\bar\kappa_N/\sqrt{1-M_N^2}$. This factor is at most unity, since $\bar\kappa_N^2=1-M_N^2-\sigma_N^2$. It tends to unity at the threshold, $\sigma_N\to0$, where the whole spin splitting flips the chirality. For a level whose bottom lies deep below the Fermi level, $N\ll\nu_B$, it is small, $\simeq(N/\nu_B)^{1/2}$: the longitudinal motion dominates, and the splitting almost conserves the chirality. At the leading order in $M_N$,
\begin{equation}
\delta\tilde E_N\simeq v_Fr_\perp|B|\,\frac{\sqrt{2|B|v_\perp^2N}}{\mu}=g_W\mu_B|B|\,\sqrt{\frac{2|B|v_\perp^2N}{\mu^2}} .
\label{eq:dEexpl}
\end{equation}

{\subsection{Approximations and notation}}
\textit{Approximations.} As in Ref.~\cite{BZZ_CA}, we assume the hierarchy $m+|B|\ll\mu/v_F\ll1$, in which $\sigma_0\simeq1$ (exactly, $\sigma_0^2=1-M_0^2$, since the LLL has no transverse kinetic term). The impurities are point-like with the white-noise correlator and are taken into account in the self-consistent Born approximation for the self-energy and in the ladder (non-crossing) approximation for the vertex, which requires weak disorder: the physical widths of the states must be small compared with $\mu$. These widths are of the order of $\epsilon(1+S)$ (Section~\ref{sec:widths}), not of $\epsilon$. {Here $\epsilon=u_0^2n_{\rm imp}|B|/(4\pi v_F)$, Eq.~(\ref{eq:eps}), is the width produced by the LLL alone, and $S$, Eq.~(\ref{eq:S}), is the number of the occupied levels $N\ge1$ weighted with their inverse longitudinal velocities.} The width of the LLL state is $\epsilon(1+S)$, and the two states of a level $N\ge1$ have the widths $\simeq\epsilon(\frac12+S\pm\frac12\sigma_N)$, Eqs.~(\ref{eq:widthLLL}), (\ref{eq:widthsN}). For many occupied levels $\epsilon(1+S)$ tends to the zero-field width $u_0^2n_{\rm imp}\mu^2/(4\pi v_Fv_\perp^2)$, which remains finite as $B\to0$, while $\epsilon\propto|B|$ vanishes. The condition is therefore $\epsilon(1+S)\ll\mu$; for \ZrTe{} the zero-field width is about 3\% of $\mu$.

We consider the linear response to $E_3$ at zero temperature{; the thermal smearing is added in Section~\ref{sec:zrte5}}. The closed-form results of Sections~\ref{sec:single} and \ref{sec:ladder} are obtained at the leading order in the amplitudes $M_N$, for a small axial loss (the fraction of the axial charge lost per scattering event), $1-q_5\ll1$, and in the pinch approximation. The contributions neglected in the pinch approximation are at most of the relative order of the width divided by $\mu$ away from the thresholds of the levels. The conductivity used in Section~\ref{sec:zrte5} is computed without the expansion in $M_N$ and without the pinch approximation, but in the finite-width retarded--advanced ladder approximation (Section~\ref{sec:full}).

The Fermi level must not be too close to the bottom of a level, where $\sigma_N\to0$ and the leading-order Born approximation fails; the self-consistent width regularizes these thresholds. Near the thresholds, where the distance $\mu-E_{N,\min}$ to the bottom of a level is comparable with the width, the neglected field-dependent real part of the self-energy is not parametrically small (Section~\ref{sec:SCBA}), and the results in these regions are provisional; the neglected products $G^RG^R$, $G^AG^A$ remain negligible there (Section~\ref{sec:full}).

The parameters of the model, the observables, and the notations used in more than one section are collected in Table~\ref{tab:notation}.

Within the expansion (\ref{eq:Hexp}) to the second order in the transverse kinetic momenta the reduction to the levels, the Hamiltonian $H_N+\delta H_N$ of a level, its spectrum (\ref{eq:Esplit}), the band bottoms (\ref{eq:Ebottom}), the dispersion relation (\ref{eq:disp}), and the projections (\ref{eq:PXP}), (\ref{eq:pairproj}) are exact. The pair Hamiltonian (\ref{eq:hpair}) is exact to the first order in $b_W$. The explicit forms (\ref{eq:MN}) of the amplitudes and the replacement $D_N\to1$ in the prefactors are the leading order in the lattice spacing, and $\sigma_0\simeq1$ is the leading order in $M_0$.

\textit{Matrices and numbers.} The matrices and the numbers that appear below are listed in Table~\ref{tab:types}. We use the following conventions. (a) A number added to a matrix is multiplied by the unit matrix of the same size, e.g., $\omega-H_N$ means $\omega I_4-H_N$. (b) For the LLL only the components with $\tau=-1$ exist; its $4\times4$ matrices are multiplied by $(1-\tau)/2$, which leaves $2\times2$ matrices. (c) For a matrix $X$ and the projector $P$ onto the on-shell states at one Fermi point, $PXP$ is nonzero only on the range of $P$. We identify it with the matrix of the elements of $X$ between the on-shell states: a $2\times2$ matrix for $N\ge1$ (the degenerate pair) and one number for the LLL. The unit matrix on this space is $P$, an inverse such as $(PXP)^{-1}$ is taken on this space, and the $4\times4$ trace of $PXP$ equals its trace on this space. (d) $\Gamma$ without a hat, also with an index, is a number; $\G$ is the $4\times4$ matrix of the widths, common to all levels; and $P\G P$ is its projection, a $2\times2$ matrix that depends on the level and on the Fermi point.

\begin{table*}[t]
\caption{Matrices and numbers in the calculation. The sizes refer to a level $N\ge1$; for the LLL see the text.}
\label{tab:types}
\centering\small
\renewcommand{\arraystretch}{1.12}
\begin{tabular}{@{}p{4.1cm}p{13.3cm}@{}}
\toprule
\leavevmode Type & \leavevmode Quantities\\
\midrule
\leavevmode Numbers & \leavevmode$E_N$, $E_N'$, $C_N$, $\kappa_N$, $D_N$, $\theta_N$, $\sigma_N$, $M_N$, $\bar\kappa_N$, $\nu_B$, $b_W$, $\delta\tilde E_N$, $h_N$; $\epsilon$, $S$, the width $\Gamma$ of an isolated level, the eigenvalues $\Gamma_j$ of $P\G P$; the eigenvalues $q_N$, $q_5$ of the ladder kernel; the retarded and advanced denominators $\omega_\pm^2-E_N^2$\\
\leavevmode$4\times4$ matrices on the components $(\psi_1,\psi_2,\psi_3,\psi_4)$ & \leavevmode$\alpha_i$, $\gamma_0$, $\gamma_5$, $\tau$; $H_N$, $H_N'=\partial_\theta H_N$, $\delta H_N$; the projector $P$ (rank two); $\Gt_N$; the self-energies $\Sh$, $\Sh^<_d$, $\Sh^{(1)<}$; the matrix of the widths $\G$; the axial mode $\hat A_5$\\
\leavevmode$2\times2$ matrices on the degenerate pair at one Fermi point & \leavevmode$s_x$, $s_y$, $s_z$; the pair Hamiltonian $h$, Eq.~(\ref{eq:hpair}); $P\G P$; every $PXP$; the solution $Z$ of the pinch equations (\ref{eq:Lyap}), (\ref{eq:Lyapsplit})\\
\leavevmode Linear maps, which turn a matrix into a matrix & \leavevmode the projection $\PP(X)$, Eq.~(\ref{eq:PP}); the ladder kernel $\Fh[X]$, Eq.~(\ref{eq:Fhat}); $\mathcal L_{P\G P}(Z)$ and its inverse, Eq.~(\ref{eq:Lyap}); $Z[X]$, Eq.~(\ref{eq:kernel})\\
\leavevmode Operators on the Landau orbitals & \leavevmode$\Pi_{x,y}$, $\hat a$, $\hat a^\dagger$, and the level number $\hat N$ (which contains also the matrix $\tau$)\\
\bottomrule
\end{tabular}
\end{table*}

\begin{table*}[t]
\caption{Parameters of the model, observables, and notations (lattice units $\hbar=a=|e|=1$; SI units are restored in Section~\ref{sec:zrte5}). The Fermi-level quantities refer to $\omega=\mu$; their explicit forms are given at the leading order in $m$, $|B|$, and $\mu/v_F$.}
\label{tab:notation}
\centering\small
\renewcommand{\arraystretch}{1.12}
\begin{tabular}{@{}p{2.6cm}p{13.2cm}p{1.4cm}@{}}
\toprule
Symbol & Meaning & Eq.\\
\midrule
\multicolumn{3}{@{}l}{\emph{Parameters of the model}}\\
$v_F$, $v_\perp$, $a_\perp$, $m$, $r_\perp$ & Fermi velocities along and across the field, transverse lattice spacing, and mass parameter of the lattice Hamiltonian; $v_Fm=\Delta$ is the Dirac mass (half-gap); $r_\perp$ is the ratio of the transverse and longitudinal Wilson terms, $r_\perp=v_\perp a_\perp/v_F$ & (\ref{eq:Hlat}), (\ref{eq:rperp})\\
$b_W$ & coefficient of the splitting of the degenerate states, $b_W=r_\perp|B|/2$ & (\ref{eq:dHN})\\
$g_W$ & $g$ factor of the spin splitting of the Landau levels, $g_W\mu_B|B|=2v_Fb_W$, $g_W=2m_ev_\perp a_\perp/\hbar$ & (\ref{eq:gsdh})\\
$\mu$, $\mu_0$, $B$, $E_3$ & chemical potential; its value at $B=0$ (fixes the carrier density); magnetic and electric fields along $z$ & \\
$u_0^2n_{\rm imp}$ & strength of the point-like disorder, $\langle U(\mathbf x)U(\mathbf y)\rangle=u_0^2n_{\rm imp}\delta^{(3)}(\mathbf x-\mathbf y)$ & \\
\multicolumn{3}{@{}l}{\emph{Observables}}\\
$\rho_5$, $J_3$, $\sigma_{\rm CME}$ & axial charge density; current density along the field; anomalous (chiral magnetic) conductivity & (\ref{eq:obs})\\
$\chi$, $\mu_5$, $\tau_5$ & axial susceptibility; chiral chemical potential $\mu_5=\rho_5/\chi$; chirality relaxation time & (\ref{eq:chi})--(\ref{eq:heur})\\
$\sigma_{zz}$, $\sD$ & longitudinal conductivity (finite-width retarded--advanced ladder approximation); its zero-field value & (\ref{eq:sigzz}), (\ref{eq:sigD})\\
\multicolumn{3}{@{}l}{\emph{Notations}}\\
$\theta$, $C_N(\theta)$ & longitudinal kinetic momentum $\theta=p_z-E_3t$; mass function of the level $N$, $C_0=m+1-\cos\theta+r_\perp|B|/2$, $C_N=m+1-\cos\theta+r_\perp|B|N$ for $N\ge1$ & (\ref{eq:CN})\\
$H_N$, $E_N$, $P_N$ & Hamiltonian $v_F[\sin\theta\,\alpha_3+C_N\gamma_0+\kappa_N\alpha_1]$ of the level $N$ ($\kappa_N=v_\perp\sqrt{2|B|N}/v_F$) (the LLL is $N=0$); its doubly degenerate energy; projector $P_N=(E_N+H_N)/2E_N$, $P\equiv P_N(\pm\theta_N)$, the projector on the on-shell states at one Fermi point (the degenerate pair for $N\ge1$) & (\ref{eq:HN}), (\ref{eq:EN})\\
$\tau$, $\PP(X)$ & $\tau=i\gamma_1\gamma_2\,{\rm sign}(B)$; $(1-\tau)/2$ is the LLL projector; $\xi=\pm1$ denotes its eigenvalue. $\PP(X)=\frac12(X+\tau X\tau)$ is the part of $X$ that commutes with $\tau$ & (\ref{eq:tau}), (\ref{eq:PP})\\
$\nu_B$ & filling parameter $\nu_B=\mu^2/(2|B|v_\perp^2)$; the levels $0\le N\le\nu_B$ are occupied & (\ref{eq:disp})\\
$\pm\theta_N$, $\sigma_N$, $M_N$ & Fermi points of the level $N$; longitudinal Fermi velocity in units of $v_F$, $\sigma_N\simeq(1-N/\nu_B)^{1/2}$ ($\sigma_N>0$; the velocity is $\pm v_F\sigma_N$ at $\pm\theta_N$); chirality-mixing amplitude $M_N=v_FC_N(\theta_N)/\mu=\langle\gamma_0\rangle\ll1$ & (\ref{eq:sigmaM}), (\ref{eq:MN})\\
\leavevmode$\kappa_N$, $\bar\kappa_N$, $D_N$ & \leavevmode transverse kinetic energy of the level in units of $v_F$, $\kappa_N=v_\perp\sqrt{2|B|N}/v_F$; the same in units of the energy, $\bar\kappa_N=v_F\kappa_N/\mu=(N/\nu_B)^{1/2}$ at the Fermi level; $D_N=1+m+r_\perp|B|\nu_N\simeq1$ ($\nu_0=\frac12$, $\nu_{N\ge1}=N$), $C_N(\theta)=D_N-\cos\theta$ & \leavevmode(\ref{eq:thetaN}), (\ref{eq:sigmaM})\\
$\delta\tilde E_N$, $h_N$ & chirality-mixing and chirality-diagonal parts of the splitting of the pair at the Fermi level & (\ref{eq:hpair})\\
$\epsilon$, $S$ & $\epsilon=u_0^2n_{\rm imp}|B|/(4\pi v_F)$, the impurity width of the LLL in the massless quantum limit (with several occupied levels the LLL state has the width $\epsilon(1+S)$); $S=\sum_{N\ge1}\sigma_0/\sigma_N$; $1+2S$ is the density of states at the Fermi level in units of that of the LLL & (\ref{eq:eps}), (\ref{eq:S})\\
$\G$, $\Fh$ & matrix of the widths, $\G=-\Imm\Sh^R$; impurity-ladder kernel (one rung of the ladder); $P\G P$ is the $2\times2$ matrix of the widths of the pair at one Fermi point & (\ref{eq:Gammahat}), (\ref{eq:Fhat})\\
\leavevmode$\Sh^<_d$, $\Sh^{(1)<}$, $\hat A_5$ & \leavevmode drive (self-energy of the particles displaced by the field, at their first scattering event); complete field-induced self-energy (sum of the ladder); axial mode of the ladder kernel & \leavevmode(\ref{eq:kernel}), (\ref{eq:A5})\\
$1-q_5$, $1-q_N$ & axial loss: fraction of the axial charge lost per scattering event (twice the probability of a chirality flip); $1-q_N$ is the loss of the longitudinal-current mode of a level considered alone & (\ref{eq:q5}), (\ref{eq:qN})\\
\leavevmode{$\tau_q$, $\tau_{\rm tr}$} & \leavevmode quasiparticle lifetime (mean free time) and transport time & \leavevmode(\ref{eq:sigD})\\
\bottomrule
\end{tabular}
\end{table*}

\section{Keldysh formalism and transverse reduction at level $N$}
\label{sec:K}

In this section the Green functions of the level $N$ are written in the Keldysh formalism, and every local quantity (the impurity self-energy, the density, the current) is reduced to a sum over the Landau levels of integrals over $\theta$ of $4\times4$ matrices. The rules are exact within the expansion (\ref{eq:Hexp}) and do not depend on the form of the width of the states. We recall the notations of Section~\ref{sec:H}: $H_N$ and $E_N$ are the Hamiltonian (\ref{eq:HN}) of the level $N$ and its energy; $\theta$ is the longitudinal kinetic momentum; $C_N(\theta)$ is the mass function (\ref{eq:CN}); $v_F\kappa_N=v_\perp\sqrt{2|B|N}$ is the transverse kinetic energy; and $\xi=\pm1$ is the eigenvalue of the matrix $\tau$, Eq.~(\ref{eq:tau}), which distinguishes the components of a state with the orbitals $\phi_{N-1,l}$ ($\xi=+1$) and $\phi_{N,l}$ ($\xi=-1$), $l$ being the guiding center. The main symbols are collected in Table~\ref{tab:notation}.

\subsection{Reduced Green functions}

We use the Keldysh formalism in the upper-triangle representation in the same form as in Ref.~\cite{BZZ_CA} (see also Refs.~\cite{Banerjee2022,kamenev2005manybodytheorynonequilibriumsystems,Arseev2015}):
\begin{equation}
\hat G=\begin{pmatrix}G^R&G^<\\0&G^A\end{pmatrix}=\hat Q^{-1},\qquad G^<=-G^RQ^<G^A,
\label{eq:Keldysh}
\end{equation}
with $Q^{R,A}=\omega\pm i\Gamma-H$, $Q^<=-2i\Gamma n(\omega)$, so that $G^<=(G^A-G^R)n(\omega)$, where $\Gamma$ is the width of the states (here a positive number, the same for all states considered; it represents the impurity self-energy $\Sh$ in $Q=\omega-H-\Sh$, with $\Sh^{R,A}=\mp i\Gamma$ and $\Sh^<=2i\Gamma n(\omega)$).

In this Section and in Section~\ref{sec:single} (before Section~\ref{sec:RTA}), where every Landau level is considered separately, $\Gamma$ is a number; the physical matrix widths are introduced in Sections~\ref{sec:widths}, \ref{sec:SCBA}, \ref{sec:RTA}, and \ref{sec:ladder}. The transverse rules of Sections~\ref{sec:K}\,B and \ref{sec:K}\,C do not depend on the width; they hold also with the matrix width $\G$ of Section~\ref{sec:widths}, which commutes with $\tau$.

The lesser component of a product of Keldysh matrices is given by the Langreth rule $(\hat K_1\cdots\hat K_n)^<=\sum_lK_1^R\cdots K_{l-1}^RK_l^<K_{l+1}^A\cdots K_n^A$. At zero temperature $n(\omega)=\Theta(\mu-\omega)$, and we consider $\mu>0$.

The three components have different physical meanings. The retarded and advanced functions $G^{R,A}$ describe the spectrum: their poles are the energies of the states, shifted into the complex plane by the widths, and they do not depend on how the states are occupied. The lesser function $G^<$ contains the occupation of the states: $\langle\psi^\dagger_b\psi_a\rangle=-i\int\frac{d\omega}{2\pi}G^<_{ab}(\omega)$, and every observable of Eq.~(\ref{eq:obs}) is the trace of $G^<$ with the corresponding vertex. In equilibrium, with $G^A-G^R=G^R\big[(G^R)^{-1}-(G^A)^{-1}\big]G^A$ and $(G^R)^{-1}-(G^A)^{-1}=Q^R-Q^A=2i\Gamma$, Eq.~(\ref{eq:Keldysh}) gives
\begin{equation}
G^A-G^R=2i\Gamma\,G^RG^A,\qquad G^<=2i\Gamma n(\omega)\,G^RG^A,
\label{eq:pIII-KB}
\end{equation}
i.e., the Kadanoff--Baym (fluctuation--dissipation) relation quoted above: in equilibrium the occupation is given by the Fermi function, and $G^<$ is not independent of $G^{R,A}$. For $\Gamma\to0$, $\Gamma\,G^RG^A\to\pi\delta(\omega-H)$, and $G^<\to2\pi i\,n(\omega)\,\delta(\omega-H)$. 

The electric field changes the occupation of the states near the Fermi points, and this change is not described by the equilibrium relation: out of equilibrium $G^<$ has to be calculated independently of $G^{R,A}$. The large contributions to the response come from the products $G^R\cdots G^A$ taken at the same energy. Near a Fermi point the pole of $G^R$ lies at the distance $\Gamma$ on one side of the real axis, and the pole of $G^A$ at the same distance on the other side. The integration path is pinched between them, and the integral over $\theta$ is of the order of $1/\Gamma$. This is called the pinch below. In a product of retarded functions only (or of advanced ones only) all poles lie on one side, and there is no such enhancement (Section~\ref{sec:single}). The dissipative part of the response is therefore contained in the term of $G^<$ proportional to $n'(\omega)$. 

The ordinary product of two matrices (\ref{eq:Keldysh}) gives the Langreth rule,
\begin{equation}
\begin{aligned}
&\begin{pmatrix}A^R&A^<\\0&A^A\end{pmatrix}\begin{pmatrix}B^R&B^<\\0&B^A\end{pmatrix}\\
&\qquad=\begin{pmatrix}A^RB^R&A^RB^<+A^<B^A\\0&A^AB^A\end{pmatrix},
\end{aligned}
\end{equation}
and the inverse of the triangular matrix $\hat Q$ gives $G^<=-G^RQ^<G^A$ in the same way.

For the Landau level $N$ the reduced $(1+1)$-dimensional Green functions are $4\times4$ matrices. Due to Eq.~(\ref{eq:EN}) they have the closed form
\begin{equation}
\Gt^{R,A}_N(\theta,\omega)=\big(\omega_\pm-H_N(\theta)\big)^{-1}=\frac{\omega_\pm+H_N(\theta)}{\omega_\pm^2-E_N^2(\theta)},
\label{eq:GRA}
\end{equation}
$\omega_\pm=\omega\pm i\Gamma$. The matrices $(E_N\pm H_N)/2E_N$ are the projectors onto the doubly degenerate conduction and valence bands; at $N=0$ the expressions reduce to the LLL functions of Ref.~\cite{BZZ_CA}. Equation~(\ref{eq:GRA}) is exact for the unsplit Hamiltonian (\ref{eq:HN}) with a scalar width.

Once the physical matrix self-energy and the splitting are retained, the propagator is $(\omega-H_N\mathbin{-}\delta H_N+i\G)^{-1}$ with the matrix $\G$ of Section~\ref{sec:SCBA}; near the Fermi points it is treated with the projected resolvents of Sections~\ref{sec:RTA} and \ref{sec:ladder}, and in Section~\ref{sec:full} it is used without the pinch approximation.

For the LLL the $4\times4$ expressions are restricted to the subspace $\xi=-1$, $\Gt^{R,A,<}_{\rm LLL}=\frac{1-\tau}2\Gt^{R,A,<}_{N=0}\frac{1-\tau}2$; without this projector the substitution $N=0$ would retain the unphysical sector $\xi=+1$.

The closed form (\ref{eq:GRA}) follows from $H_N^2=E_N^2$: $(\omega_\pm-H_N)(\omega_\pm+H_N)=\omega_\pm^2-E_N^2$. Equivalently, with the band projectors $P_N^\pm=(E_N\pm H_N)/2E_N$,
\begin{equation}
\Gt^{R,A}_N=\frac{P_N^+}{\omega_\pm-E_N}+\frac{P_N^-}{\omega_\pm+E_N},
\end{equation}
so that near a Fermi point of the conduction band only the first term is large, $\Gt^{R,A}_N\simeq {P_N^+}/(\omega-E_N(\theta)\pm i\Gamma)$. This is the on-shell form used in the pinch integrals of Sections~\ref{sec:single} and \ref{sec:ladder}. With the physical matrix width the two degenerate states of a level $N\ge1$ acquire different widths and are coupled (Section~\ref{sec:widths}).

\subsection{Transverse kernel}

In the LLL the transverse dependence of the propagator is the Gaussian factor $2e^{-k_\perp^2/|B|}$~\cite{BZZ_CA,Miransky2015,Gusynin1995}. For $N\ge1$ the states (\ref{eq:basis}) carry two different oscillator orbitals, $n_+=N-1$ (for $\xi=+1$) and $n_-=N$ (for $\xi=-1$), and the propagator of the level $N$ is
\begin{equation}
\hat G_N(x,y)=\sum_{\xi,\xi'=\pm1}\mathcal K_{n_\xi n_{\xi'}}(x,y)\,\frac{1+\xi\tau}2\,\Gt_N\,\frac{1+\xi'\tau}2,
\label{eq:Gxy}
\end{equation}
where $\mathcal K_{n,n'}(x,y)=\sum_l\phi_{n,l}(x)\phi^*_{n',l}(y)$. The sum over the guiding centers is calculated in Appendix~\ref{app:kernel}. It contains the gauge link of the symmetric gauge and a gauge-invariant part whose Fourier transform is
\begin{equation}
\begin{aligned}
\tilde{\mathcal S}_{n,n'}(\mathbf k_\perp)=\;&(-1)^{n'}2\sqrt{\frac{n'!}{n!}}\Big(\frac{\sqrt2\,g_k}{\sqrt{|B|}}\Big)^{n-n'}\\
&L_{n'}^{(n-n')}\Big(\frac{2k_\perp^2}{|B|}\Big)e^{-k_\perp^2/|B|},
\end{aligned}
\label{eq:Stilde}
\end{equation}
$g_k=k_x+ik_y$, $n\ge n'$ (for $B>0$). At $n=n'=0$ this is the Gaussian factor of the LLL. Since the gauge link has been separated, $\tilde{\mathcal S}_{n,n'}$ is the gauge-covariant (Weyl) symbol of the kernel, and $\mathbf k_\perp$ is the kinetic momentum (Appendix~\ref{app:star}).

The propagator (\ref{eq:Gxy}) factorizes into the orbital kernel $\mathcal K$, which sums over the guiding centers and does not depend on $\theta$, $\omega$, or the impurities, and the $4\times4$ matrix $\Gt_N(\theta,\omega)$. Since the Hamiltonian of the level does not depend on the guiding center $l$, one and the same $\Gt_N$ multiplies all guiding centers, and the sum over $l$ is done once and for all. The projectors $(1+\xi\tau)/2$ select the elements of $\Gt_N$ that connect the orbitals $n_\xi$ and $n_{\xi'}$. The kernel $\mathcal K_{n,n}$ is the projector onto the orbital $n$, and its value at coinciding points, $\mathcal K_{n,n}(x,x)=|B|/2\pi$, is the number of states of one orbital per unit area, i.e., one state per flux quantum (per area $2\pi/|B|$); the off-diagonal kernels vanish at coinciding points.

\subsection{Transverse integrals}

The diagonal transverse integrals do not depend on $n$, $\int\frac{d^2k_\perp}{(2\pi)^2}\tilde{\mathcal S}_{n,n}=\frac{|B|}{2\pi}$ (use $\int_0^\infty e^{-x/2}L_n(x)dx=2(-1)^n$), while the off-diagonal ones vanish because of the angular factor $g_k^{n-n'}$. Therefore
\begin{equation}
\int\frac{d^2k_\perp}{(2\pi)^2}\hat G_N(\mathbf k_\perp,\theta,\omega)=\frac{|B|}{2\pi}\,\PP\big(\Gt_N(\theta,\omega)\big),
\label{eq:Gint}
\end{equation}
where
\begin{equation}
\PP(X)\equiv\tfrac12\big(X+\tau X\tau\big).
\label{eq:PP}
\end{equation}
$\PP$ keeps the part of the matrix that commutes with $\tau$ and removes the part that anticommutes with it. By Eq.~(\ref{eq:taucomm}) it removes the transverse term $v_F\kappa_N\alpha_1$ from the numerator of Eq.~(\ref{eq:GRA}), while the spectrum $E_N(\theta)$ in the denominator keeps its complete dependence on $\kappa_N^2$.

The integral of the diagonal symbol is elementary: with $x=2k_\perp^2/|B|$, $d^2k_\perp=\pi\,dk_\perp^2=\frac\pi2|B|\,dx$, and
\begin{equation}
\begin{aligned}
\int\frac{d^2k_\perp}{(2\pi)^2}\tilde{\mathcal S}_{n,n}&=\frac{|B|}{8\pi}\,2(-1)^n\!\int_0^\infty\!e^{-x/2}L_n(x)\,dx\\
&=\frac{|B|}{2\pi}.
\end{aligned}
\end{equation}
The projection $\PP$ comes from the sum over $\xi$: only the terms $\xi=\xi'$ survive, and
\begin{equation}
\sum_{\xi=\pm1}\frac{1+\xi\tau}2\,X\,\frac{1+\xi\tau}2=\frac{X+\tau X\tau}2=\PP(X).
\end{equation}
The $\tau$-odd part of a matrix connects the component $\xi=+1$, with the orbital $\phi_{N-1}$, to the component $\xi=-1$, with the orbital $\phi_N$. These two orbitals are orthogonal, and this part does not contribute to a local quantity. Summing over the levels and integrating over $\theta$,
\begin{equation}
\langle x|\hat G(\omega)|x\rangle=\frac{|B|}{2\pi}\sum_N\int_{-\pi}^{\pi}\frac{d\theta}{2\pi}\,\PP\big(\Gt_N(\theta,\omega)\big),
\label{eq:pIII-local}
\end{equation}
where the LLL term carries the projector $(1-\tau)/2$. Thus every local quantity of the three-dimensional problem is the Landau degeneracy $|B|/2\pi$ times a sum over the levels of one-dimensional integrals of projected $4\times4$ matrices. This is the Landau-level form of the momentum integral $\int d^3k/(2\pi)^3$: for $B\to0$, $\frac{|B|}{2\pi}\sum_N\to\int\frac{d^2k_\perp}{(2\pi)^2}$ with $k_\perp^2=2|B|N$, which is used in the zero-field limits of Section~\ref{sec:SE} and Appendix~\ref{app:calib}.

The products of Green functions that appear below require a more general rule. A level-$N$ operator has the form $\hat A=\sum_{\xi\xi'}\mathcal K_{n_\xi n_{\xi'}}\otimes\frac{1+\xi\tau}2A\frac{1+\xi'\tau}2$ with a $4\times4$ matrix $A$. Using the orthonormality of $\phi_{n,l}$ and $n_+\ne n_-$, the product of two such operators (including the integration over the intermediate transverse coordinates) is the level-$N$ operator of the matrix product, and a spatially constant matrix $X$ acting only on the spinor indices, inserted between them, enters through its projection:
\begin{equation}
\widehat{A}\widehat{B}=\widehat{AB},\qquad \widehat{A}X\widehat{B}=\widehat{A\,\PP(X)\,B}.
\label{eq:prodrule}
\end{equation}
At coincident points one kernel remains, $\mathcal K_{n_\xi n_{\xi'}}(x,x)=\delta_{\xi\xi'}|B|/2\pi$, so that
\begin{equation}
\begin{aligned}
&\langle x|\hat A_1X_1\hat A_2X_2\cdots\hat A_n|x\rangle\\
&\quad=\frac{|B|}{2\pi}\,\PP\big(A_1\PP(X_1)A_2\PP(X_2)\cdots A_n\big).
\end{aligned}
\label{eq:coinc}
\end{equation}
In terms of the transverse momenta this is the integral of the magnetic star product of the Weyl symbols, not of their ordinary product (Appendix~\ref{app:star}).

A constant matrix that commutes with $\tau$ does not change the orbital. Its $\tau$-odd part maps $\phi_{N-1,l}|\sigma,+\rangle$ onto $\phi_{N-1,l}|\sigma',-\rangle$, a component of the level $N-1$, and gives zero between two operators of the level $N$. The $\tau$-odd parts of the level operators themselves, such as $v_F\kappa_N\alpha_1$ in $\Gt_N$, connect the two components of one state, and their products are $\tau$-even, e.g., $\PP(\alpha_1X\alpha_1)=\alpha_1X\alpha_1$ for a $\tau$-even $X$. The projection is therefore taken once, of the complete product, Eq.~(\ref{eq:coinc}).

Equation~(\ref{eq:coinc}) has two consequences used throughout the paper. \textit{First, there are no coherences between different levels.} For the homogeneous disorder-averaged problem the self-energies, the impurity vertex of the ladder, $H_N'$, and the vertices of the observables are spatially constant spinor matrices that commute with $\tau$. Their matrix elements between different Landau-level subspaces vanish, so that the averaged propagator and the uniform response contain no coherences between different Landau levels. This does not require that the levels are resolved. An individual impurity $u_0\delta(\mathbf r-\mathbf r_0)$ does scatter the particles between different levels; these processes are summed in the self-energy and in the ladder, and only after the average over the positions of the impurities the inter-level coherences disappear.

\textit{Second, the projection acts on the complete product.} Writing $A=A_e+A_o$ for the parts of $A$ that commute and anticommute with $\tau$, the projection of $AXB$ with $\tau$-even $X$ is $A_eXB_e+A_oXB_o$: the products of two $\tau$-odd parts survive and have to be kept.

\textit{Selection rule in the Landau-level index.} The absence of coherences between different Landau levels is exact and does not rely on the Born approximation. The states (\ref{eq:basis}) are the eigenstates of the level number $\hat N$, Eq.~(\ref{eq:Nhat}), with the eigenvalue $N$. The guiding-center momenta $K_i=p_i-A_i$ commute with $\Pi_{x,y}$ and generate the magnetic translations; $\hat b=(K_x+i\,{\rm sign}(B)K_y)/\sqrt{2|B|}$ obeys $[\hat b,\hat b^\dagger]=1$. In the symmetric gauge the generator of the rotations about the field axis is $J_z=L_z+\frac i2\gamma_1\gamma_2={\rm sign}(B)(\hat a^\dagger \hat a-\hat b^\dagger \hat b+\tau/2)$, so that $\hat N={\rm sign}(B)J_z+\hat b^\dagger \hat b+\frac12$.

The Hamiltonian (\ref{eq:Hexp}), including the terms (\ref{eq:quad}), i.e., also $H_N+\delta H_N$, commutes with $\hat N$. The ensemble of point-like impurities is statistically invariant under the translations and the rotations in the plane orthogonal to the field. Therefore the disorder-averaged self-energy and propagator, the impurity ladder, and the response to the uniform fields $\mathbf E\parallel\mathbf B$ commute with $\hat b$, $\hat b^\dagger$, and $J_z$, and hence with $\hat N$: they are block-diagonal in the level index, to all orders in the disorder and also when the levels overlap in energy.

The additive structure does not mean that the levels are independent. Individual impurities transfer the particles between all levels, and these processes are kept: every width contains the contributions of all occupied levels (Section~\ref{sec:SE}), and the ladder kernel transfers the response from any level to any other (Section~\ref{sec:ladder}). Only the coherences between different levels vanish; the coherences between the two degenerate states of one level, which have the same $\hat N$, are kept and are essential for the chirality relaxation.

The only approximation behind the selection rule is the expansion (\ref{eq:Hexp}) to the second order in $\Pi_{x,y}$; the omitted terms have the fourfold symmetry of the lattice, couple the level $N$ to the levels $N\pm4$, and are of the relative order $(\mu a_\perp/\hbar v_\perp)^2$.

In summary, the transverse reduction replaces the three-dimensional problem in the magnetic field by a family of one-dimensional lattice problems, one for each Landau level, with $4\times4$ matrices ($2\times2$ for the LLL), weighted with the Landau degeneracy $|B|/2\pi$. The levels are coupled only through local spinor matrices that commute with $\tau$: the impurity self-energy and the impurity ladder, which are calculated in the next sections.

\section{Impurity self-energy with all Landau levels}
\label{sec:SE}

In this section we calculate the impurity self-energy in the Born approximation with all Landau levels. It is local, so that every level contributes to the widths of the states of every other level, and it is a matrix in the spinor space: besides the unit matrix it contains $\gamma_0$, which comes from the mass function, and $\tau$ and $\gamma_0\tau$, which come from the LLL.

The self-energy determines the widths of the states at the Fermi level, and the widths enter every transport coefficient. Their physical meaning is given by the golden rule. The width of a state is half of the total rate at which the impurities scatter a particle out of this state. This rate is a sum over all final states at the same energy; each final state enters with its density of states and with the squared overlap of its spinor with that of the initial state. Since a point-like impurity can scatter a particle into any level, all occupied levels contribute to the width of every state.

We recall the Fermi-level quantities of Section~\ref{sec:H}, Eq.~(\ref{eq:sigmaM}): $\pm\theta_N$ are the Fermi points of the level $N$, $\sigma_N$ is its longitudinal Fermi velocity in units of $v_F$, $M_N$ is the chirality-mixing amplitude, i.e., the mass function at the Fermi point divided by the energy, and $\bar\kappa_N$ is the transverse kinetic energy divided by the energy; $D_N=1+m+r_\perp|B|\nu_N\simeq1$ enters Eq.~(\ref{eq:thetaN}), and $\nu_B=\mu^2/(2|B|v_\perp^2)$, Eq.~(\ref{eq:disp}), is the filling parameter.

\subsection{Born self-energy}

The scalar disorder has zero mean and the white-noise correlator $\langle U(\mathbf x)U(\mathbf y)\rangle=u_0^2n_{\rm imp}\delta^{(3)}(\mathbf x-\mathbf y)$. The Born self-energy is local and is proportional to the coincident-point Green function~\cite{BZZ_CA}.{ In the Born approximation the particle is scattered twice by the same impurity, and the average over the configurations of the impurities is taken for this pair of scatterings. The zero mean of $U$ removes the term of the first order, and the white-noise correlator sets $\mathbf x=\mathbf y$ in $\langle U(\mathbf x)U(\mathbf y)\rangle\,\hat G(\mathbf x,\mathbf y)$:
\begin{equation}
\Sh_{\rm imp}(\mathbf x,\mathbf y)=u_0^2n_{\rm imp}\,\delta^{(3)}(\mathbf x-\mathbf y)\,\langle\mathbf x|\hat G|\mathbf x\rangle .
\end{equation}
 The gauge link equals unity at coinciding points, so that $\Sh_{\rm imp}$ is a gauge-invariant constant $4\times4$ matrix, given by Eq.~(\ref{eq:pIII-local}).} Keeping all Landau levels and using Eq.~(\ref{eq:Gint}) we obtain
\begin{equation}
\Sh_{\rm imp}(\omega)=u_0^2n_{\rm imp}\frac{|B|}{2\pi}\sum_{N=0}^\infty\int_{-\pi}^{\pi}\frac{d\theta}{2\pi}\,\PP\big(\Gt_N(\theta,\omega)\big),
\label{eq:Sigma}
\end{equation}
where the term $N=0$ is multiplied by the LLL projector $(1-\tau)/2$.{ We denote the term $N$ of this sum, with its prefactor but without the projector, by $\Sh_N(\omega)=u_0^2n_{\rm imp}\frac{|B|}{2\pi}\int\frac{d\theta}{2\pi}\PP\big(\Gt_N(\theta,\omega)\big)$, so that $\Sh_{\rm imp}\equiv\Sh_{\rm tot}=\Sh_0(1-\tau)/2+\sum_{N\ge1}\Sh_N$.}

Since $\PP(\Gt_N)$ commutes with $\tau$, this projector commutes with the projected Green functions and with the self-energies of all levels, and simply multiplies the contribution of the LLL. It does not commute with $H_N$ itself, $[(1-\tau)/2,H_N]=-v_F\kappa_N\,\tau\alpha_1$ for $N\ge1$; therefore the LLL term, projected onto the states of a level $N\ge1$, gives their two different widths, Eq.~(\ref{eq:widthsN}) below.

We stress that $\Sh_N$ is the contribution of the level $N$ to the self-energy, and not the self-energy of the states of the level $N$: one and the same matrix $\Sh_{\rm tot}=\Sh_0(1-\tau)/2+\sum_{N\ge1}\Sh_N$ acts on the states of all levels.

{A constant matrix $X$ that commutes with $\tau$, such as $\Sh_{\rm tot}$, connects only the components with the same $\xi$, which carry the orbitals $\phi_{N-(1+\xi)/2,l}$ and $\phi_{N'-(1+\xi)/2,l'}$,
\begin{equation}
\langle\psi^{(N,l)}_i|X|\psi^{(N',l')}_j\rangle=\delta_{NN'}\delta_{ll'}\,\langle\sigma_i,\xi_i|X|\sigma_j,\xi_j\rangle ,
\end{equation}
where $|\sigma_i,\xi_i\rangle$ is the unit spinor of the state $\psi_i$, $i=1,\dots,4$ (for the LLL only $i=2,4$). Thus the self-energy does not mix the Landau levels, and its block in every level $N\ge1$ is one and the same $4\times4$ matrix in the spinor basis; in the LLL it is the $\xi=-1$ block of the same matrix.

It is, however, not proportional to the unit matrix. Each term $\Sh_N$ is a combination of $1$ and $\gamma_0$: of the four terms of the numerator $\omega_\pm+H_N$ of Eq.~(\ref{eq:GRA}), $\kappa_N\alpha_1$ is removed by $\PP$, the odd term $\sin\theta\,\alpha_3$ vanishes in the integral over $\theta$, and the even mass function $C_N(\theta)$ leaves $\gamma_0$. The LLL contribution, $\Sh_0=a+b\gamma_0$ with complex coefficients $a$, $b$, multiplied by the projector, generates two further matrices,
\begin{equation}
\Sh_0\frac{1-\tau}2=\frac a2+\frac b2\gamma_0-\frac a2\tau-\frac b2\gamma_0\tau ,
\label{eq:pIV-LLLterm}
\end{equation}
so that $\Sh_{\rm tot}\in{\rm span}\{1,\gamma_0,\tau,\gamma_0\tau\}$. The terms with $\tau$ reflect the polarization of the LLL: all its states have $\xi=-1$. In terms of the golden rule, $\Sh_N$ collects the final states in the level $N$, and the initial state enters only through its spinor, i.e., through the projection of $\Sh_{\rm tot}$ onto it (Section~\ref{sec:widths}).}

\subsection{Lesser component}

We first evaluate the equilibrium self-energy at the leading order in the strength of disorder, with the zero-width spectral functions; the self-consistent solution is discussed in Section~\ref{sec:SCBA}. For $\omega>0$ only the conduction band contributes. Using $\delta(\omega-E_N(\theta))=\sum_\pm\delta(\theta\mp\theta_N)/|E_N'|$ and $|E_N'(\theta_N)|\simeq v_F^2\sin\theta_N/\omega$, the odd term $\sin\theta\,\alpha_3$ cancels between the two Fermi points, while $C_N(\theta)$ is even:
\begin{equation}
\Sh^<_N(\omega)=in(\omega)\,\frac{u_0^2n_{\rm imp}|B|}{2\pi v_F^2}\,\frac{\omega+v_FC_N(\theta_N)\gamma_0}{\sin\theta_N}
\label{eq:SigmaLessN}
\end{equation}
for the levels that have Fermi points at the energy $\omega$.{ In more detail, at zero width Eq.~(\ref{eq:pIII-KB}) gives $\Gt^<_N=2\pi i\,n(\omega)\,\delta(\omega-E_N(\theta))P_N^+(\theta)$ for $\omega>0$, and $\PP(P_N^+)=(E_N+v_F\sin\theta\,\alpha_3+v_FC_N\gamma_0)/2E_N$. The integral over $\theta$ picks up the two Fermi points, each with the weight $1/|E_N'|\simeq\omega/(v_F^2\sin\theta_N)$, which is the one-dimensional density of states of the level:
\begin{equation}
\begin{aligned}
\int\frac{d\theta}{2\pi}\PP\big(\Gt^<_N\big)&=\frac{in(\omega)\,\omega}{v_F^2\sin\theta_N}\sum_\pm\PP\big(P_N(\pm\theta_N)\big)\\
&=in(\omega)\,\frac{\omega+v_FC_N(\theta_N)\gamma_0}{v_F^2\sin\theta_N}.
\end{aligned}
\end{equation}
Multiplied by $u_0^2n_{\rm imp}|B|/2\pi$ this is Eq.~(\ref{eq:SigmaLessN}).} With the notations (\ref{eq:sigmaM}) the total lesser self-energy takes the compact form
\begin{equation}
\Sh^<_{\rm imp}(\omega)=2in(\omega)\,\epsilon\Big[\frac{1+M_0\gamma_0}{\sigma_0}\,\frac{1-\tau}2+\sum_{N\ge1}\frac{1+M_N\gamma_0}{\sigma_N}\Big],
\label{eq:SigmaLess}
\end{equation}
where
\begin{equation}
\epsilon\equiv\frac{u_0^2n_{\rm imp}|B|}{4\pi v_F}
\label{eq:eps}
\end{equation}
is the low-energy dissipation rate of Ref.~\cite{BZZ_CA}, the scale of the disorder broadening. It equals the width of the LLL states in the massless quantum limit. The level $N$ contributes $\epsilon/\sigma_N$: its contribution grows near its threshold, where $\sigma_N\to0$, following the one-dimensional density of states. Note also the relation $u_0^2n_{\rm imp}|B|/(2\pi)=2v_F\epsilon$. In Eqs.~(\ref{eq:SigmaLessN}) and (\ref{eq:SigmaLess}) $\sigma_N$ and $M_N$ are the quantities (\ref{eq:sigmaM}) at the energy $\omega$, $D_N=1$ is set in the prefactors, and the sum runs over the levels whose band bottom lies below $\omega$; at $\omega=\mu$ these are the occupied levels and the Fermi-level quantities of Table~\ref{tab:notation}.

{Comparing with $\Sh^<=2i\Gamma n(\omega)$ of a scalar width (Section~\ref{sec:K}\,A), we have $\Sh^<_{\rm imp}=2in(\omega)\G$ with the matrix $\G$ of Eq.~(\ref{eq:Gammahat}) below. In equilibrium the rate at which the particles are scattered into a state is twice its width times its occupation, and $\Sh^<_{\rm imp}=2in(\omega)\G$ is the matrix form of this statement. Each level contributes with its one-dimensional density of states, $\propto1/\sigma_N$, and with the spinor structure $1+M_N\gamma_0=\PP\big(P_N(\theta_N)+P_N(-\theta_N)\big)$ of its two Fermi points. The LLL has one state at each Fermi point, while a level $N\ge1$ has two; this is the origin of the additional factor $(1-\tau)/2$, a projector of rank two, in the LLL term.}

\subsection{Retarded component}

Since $E_N^2$ is linear in $\cos\theta$, $\omega_+^2-E_N^2=v_F^2(2D_N\cos\theta-B_N^+)$ with $B_N^+=\kappa_N^2+1+D_N^2-\omega_+^2/v_F^2$ (a complex number, not the magnetic field), and the integrals $J[\varphi](\omega_+)=\int_{-\pi}^\pi\frac{d\theta}{2\pi}\frac{\varphi(\theta)}{\omega_+^2-E_N^2(\theta)}$, $\varphi\in\{1,\cos\theta\}$, are calculated by residues (Appendix~\ref{app:long}); $J[\sin\theta]=0$ by parity. For the levels that have Fermi points at the energy $\omega$, $J[1]=-i/(2D_Nv_F^2\sin\theta_N)$ and $J[\cos\theta]=(1-i\cot\theta_N)/(2D_Nv_F^2)$, and with $D_N-\cos\theta=C_N(\theta)$ we obtain, setting $D_N=1$ in the prefactors,
\begin{equation}
\Sh^R_N(\omega)=-i\frac\epsilon{\sigma_N}\big(1+M_N\gamma_0\big)-\epsilon\gamma_0,
\label{eq:SigmaR}
\end{equation}
and $\Sh^A_N=(\Sh^R_N)^\dagger$. The Kadanoff--Baym relation $\Sh^<_N=n(\omega)(\Sh^A_N-\Sh^R_N)$ is satisfied identically.

The real part is a shift of the mass term. For the LLL it is multiplied by $(1-\tau)/2$, $\Rm\Sh^R_0\,(1-\tau)/2=-\frac\epsilon2\gamma_0+\frac\epsilon2\gamma_0\tau$, and the second term has the structure of the splitting (\ref{eq:dHN}) and cannot be absorbed into $m$: it renormalizes the coefficient $b_W=r_\perp|B|/2$ of this splitting. This renormalization by the LLL term, $v_Fb_W\to v_Fb_W-\epsilon/2$, is not included {in the main calculation (the net effect of all levels is calculated in Section~\ref{sec:resig})}; its relative size, $\epsilon/(2v_Fb_W)=u_0^2n_{\rm imp}/(4\pi v_F^2r_\perp)$, does not depend on $B$, and the levels $N\ge1${, once the splitting (\ref{eq:dHN}) is included in their propagators,} contribute terms of the same structure {(Section~\ref{sec:resig})}.

The intermediate step is
\begin{equation}
\begin{aligned}
\Sh^R_N&=2v_F\epsilon\int\frac{d\theta}{2\pi}\,\frac{\omega_++v_F\sin\theta\,\alpha_3+v_FC_N\gamma_0}{\omega_+^2-E_N^2}\\
&=2v_F\epsilon\Big[\omega J[1]+v_F\gamma_0\big(D_NJ[1]-J[\cos\theta]\big)\Big],
\end{aligned}
\end{equation}
with $\omega J[1]=-i/(2D_Nv_F\sigma_N)$ and $D_NJ[1]-J[\cos\theta]=-\big[1+iC_N(\theta_N)/\sin\theta_N\big]/(2D_Nv_F^2)$; since $C_N(\theta_N)/\sin\theta_N=M_N/\sigma_N$, this gives Eq.~(\ref{eq:SigmaR}). The imaginary part comes from the poles at the Fermi points, i.e., from the real transitions into the states of the level at the energy $\omega$. The real part $-\epsilon\gamma_0$ comes from the virtual transitions into all states of the level. Added to the Hamiltonian, $H_N\to H_N+\Rm\Sh^R$, the contribution of a level $N\ge1$ reduces the Dirac mass $v_Fm$ by $\epsilon$, while the LLL contribution also contains the term $\gamma_0\tau$ discussed above.

For the levels without Fermi points at the energy $\omega$ the integrals are real (Appendix~\ref{app:long}). The sum of the real parts over the levels far above the Fermi level is cut off at the lattice scale, $N\lesssim N_{\max}\sim1/(a_\perp^2|B|)$, where the transverse expansion breaks down; its leading part is independent of $B$ and is the lattice-scale real part of the Born self-energy of the three-dimensional model, which is absorbed into the renormalization of the quasiparticle weight and of the mass $m$, as in Ref.~\cite{BZZ_CA}. The remaining field-dependent real parts are at most of the order of the widths $\epsilon(1+S)$; they shift the Fermi points and the amplitudes $M_N$ by relative amounts of the order of $\epsilon(1+S)/\mu$ and $\epsilon(1+S)/(\mu M_N)$, and we neglect them.

The comparison with $\mu$ is, however, not the relevant one everywhere. A shift of the order of the width is not small compared with the chirality-mixing splitting $\delta\tilde E_N$ of the degenerate states, Eq.~(\ref{eq:hpair}), which is comparable with the width in the regime of resolved levels (Section~\ref{sec:split}), and compared with the distance $\mu-E_{N,\min}\simeq\mu\sigma_N^2/2$ to the bottom of the nearest level near its threshold. {The effect of the field-dependent real parts on the splitting and on the positions of the thresholds is calculated in Section~\ref{sec:resig}.}

\subsection{Physical widths of the states}
\label{sec:widths}

The self-energy at the Fermi level is one matrix $\G$ for all levels. In this subsection we find from it the width of every state at the Fermi level. The result is simple in the massless limit: the LLL state has the width $\epsilon(1+S)$, and the two states of a level $N\ge1$ have the widths $\epsilon(\frac12+S\pm\frac12\sigma_N)$, where $S$, Eq.~(\ref{eq:S}) below, counts the occupied levels $N\ge1$ with the weight {$\sigma_0/\sigma_N$}.

The imaginary part of the self-energy at the Fermi level,
\begin{equation}
\G\equiv-\Imm\Sh^R_{\rm tot}\simeq\epsilon\Big[\frac{1+M_0\gamma_0}{\sigma_0}\,\frac{1-\tau}2+\sum_{N\ge1}\frac{1+M_N\gamma_0}{\sigma_N}\Big],
\label{eq:Gammahat}
\end{equation}
determines the widths of the states at the Fermi level. Here $\simeq$ refers to the leading order in the disorder, with the zero-width spectral functions and $D_N=1$. Only the levels with Fermi points (the occupied levels) contribute, since the empty levels and the valence bands give real contributions only. $\G$ is one matrix for all levels; it is not the width of a particular state, but the operator whose projections onto the on-shell states give their widths. The sums over the occupied levels are weighted with the ratios $\sigma_0/\sigma_N$ of the densities of states of the level $N$ and of the LLL; in particular,
\begin{equation}
S\equiv\sum_{N\ge1}\frac{\sigma_0}{\sigma_N}\simeq\sum_{1\le N\le\nu_B}\Big(1-\frac N{\nu_B}\Big)^{-1/2},
\label{eq:S}
\end{equation}
with $\nu_B$ of Eq.~(\ref{eq:disp}), so that $1+2S$ is the density of states of all occupied levels at the Fermi level in units of that of the LLL (each level $N\ge1$ has two degenerate states). In the quantum limit $S=0$, and for $\nu_B\gg1$, $S\simeq2\nu_B$.

\textit{Widths as projections.} The widths are obtained by projection for the following reason. Near a Fermi point of the level $N$ the retarded function with the matrix width is $(\omega-H_N+i\G)^{-1}$, and only the conduction-band states at this point are close to the energy shell. At the leading order in $\G/\mu$ the interband elements of $\G$ can be dropped, as in degenerate perturbation theory, and on the range of the projector $P=P_N(\pm\theta_N)$ onto the conduction-band states at this point the propagator is $P(x+iP\G P)^{-1}P$ with $x=\omega-E_N(\theta)$. The widths of the on-shell states are therefore the eigenvalues of the matrix $P\G P$ on the range of $P$, and the corresponding eigenvectors are the states with a definite lifetime. For the LLL this is one number, for $N\ge1$ a $2\times2$ matrix.

Using Eq.~(\ref{eq:PXP}) we project $\G$ onto the states of the conduction band at the Fermi points. The LLL state has the width
\begin{equation}
\frac\epsilon{\sigma_0}\Big[1+M_0^2+\sum_{N\ge1}\frac{\sigma_0}{\sigma_N}\big(1+M_NM_0\big)\Big]\simeq\epsilon(1+S).
\label{eq:widthLLL}
\end{equation}
For $N\ge1$ the LLL term contains $(1-\tau)/2$, and on the two-dimensional space of the degenerate states the matrices $P\tau P$ and $P\gamma_0\tau P$ are traceless, with the eigenvalues $\pm\sqrt{1-N/\nu_B}$ and $\pm\sqrt{N/\nu_B+M_N^2}$ and the anticommutator $2M_NP$ (Eqs.~(\ref{eq:pairproj}), (\ref{eq:gram}); for traceless $2\times2$ matrices, $\{\vec a\cdot\vec s,\vec b\cdot\vec s\}=2\vec a\cdot\vec b$). The degenerate states therefore acquire two different widths,
\begin{equation}
\begin{aligned}
&\frac\epsilon{\sigma_0}\Big[\frac{1+M_0M_N}2+\sum_{N'\ge1}\frac{\sigma_0}{\sigma_{N'}}\big(1+M_{N'}M_N\big)\\
&\quad\pm\frac12\sqrt{1-\frac N{\nu_B}+2M_0M_N+M_0^2\Big(\frac N{\nu_B}+M_N^2\Big)}\,\Big]\\
&\simeq\epsilon\Big(\frac12+S\pm\frac{\sigma_N}2\Big),
\end{aligned}
\label{eq:widthsN}
\end{equation}
where the last forms of Eqs.~(\ref{eq:widthLLL}), (\ref{eq:widthsN}) refer to the massless limit, $M_N=0$, in which $\sigma_0=1$ and $\sigma_N=\sqrt{1-N/\nu_B}$.

The two values in Eq.~(\ref{eq:widthsN}) are the eigenvalues of the $2\times2$ matrix $P\G P$ on the degenerate pair of the level $N$ at one Fermi point. They belong to two orthogonal superpositions of the degenerate states, which at the leading order in $M_N$ are the states of definite chirality (see below). The same two values are obtained at both Fermi points $\pm\theta_N$.

\textit{Derivation of Eq.~(\ref{eq:widthsN}).} We write the LLL term as in Eq.~(\ref{eq:pIV-LLLterm}). The parts of $\G$ proportional to $1$ and $\gamma_0$ are proportional to $P$ on the pair, since $P\gamma_0P=M_NP$; they give the common part, the first line of Eq.~(\ref{eq:widthsN}). The remaining LLL part, $-\frac\epsilon{2\sigma_0}P(\tau+M_0\gamma_0\tau)P$, is traceless on the pair, and its eigenvalues follow from its square,
\begin{equation}
\begin{aligned}
\big[P(\tau+M_0\gamma_0\tau)P\big]^2=\Big[&1-\frac N{\nu_B}+2M_0M_N\\
&+M_0^2\Big(\frac N{\nu_B}+M_N^2\Big)\Big]P,
\end{aligned}
\end{equation}
which is obtained with the eigenvalues and the anticommutator quoted above.

In terms of the parameters of the model the width of the LLL state is, at the leading order in $M_N$,
\begin{equation}
\begin{aligned}
\epsilon(1+S){\simeq}{}&\frac{u_0^2n_{\rm imp}|B|}{4\pi v_F}\\
&\times\Big[1+\!\!\sum_{1\le N\le\mu^2/(2|B|v_\perp^2)}\Big(1-\frac{2|B|v_\perp^2N}{\mu^2}\Big)^{-1/2}\Big],
\end{aligned}
\label{eq:Gamma0expl}
\end{equation}
and the widths of the two states of a level $N\ge1$ differ from it by $-\frac12\epsilon(1\mp\sigma_N)$. The mean width of the pair is $\epsilon(\frac12+S)$.

\textit{Which state has the larger width.} On the state with $\gamma_5=\varsigma\,{\rm sign}(B)$, $\varsigma=\pm1$, at the Fermi point $\pm\theta_N$ one has $\langle\tau\rangle=\pm\varsigma\sigma_N$, and the width is $\epsilon(\frac12+S)\mp\frac12\epsilon\varsigma\sigma_N$: the chiral LLL broadens the two chiralities of the level $N$ differently, depending on the direction of motion. Every on-shell state acquires a width that contains the contributions of all occupied levels. The width $\epsilon(1+M_N^2)/\sigma_N$ that a state of the level $N$ would have if this level were on shell alone is realized only for the LLL in the quantum limit, $\nu_B<1$.

{\textit{Meaning of the widths.} In terms of the golden rule, in the massless limit a level $N'\ge1$ contributes $\epsilon/\sigma_{N'}$ to the width of every state, since its final states carry both values of $\tau$ and both chiralities. The final states in the LLL have $\tau=-1$, and their contribution is $\epsilon\langle(1-\tau)/2\rangle$:
\begin{equation}
\epsilon\Big\langle\frac{1-\tau}2\Big\rangle=\begin{cases}\epsilon,&N=0,\\ \frac12\epsilon(1\mp\varsigma\sigma_N),&N\ge1,\ \theta=\pm\theta_N,\end{cases}
\end{equation}
where $\langle\tau\rangle=\pm\varsigma\sigma_N$ follows from $\tau={\rm sign}(B)\gamma_5\alpha_3$. The value $\langle\tau\rangle=\pm\varsigma\sigma_N$ expresses the locking of the pseudospin to the momentum of a Weyl fermion. The larger width belongs to the state that has the same chirality as the LLL state moving in the same direction, since its spinor has the larger overlap with the spinor of the LLL. The state of the opposite chirality that moves in the same direction has the smaller width. At the threshold of the level, $\sigma_N\to0$, the states move slowly along the field, and the two widths coincide.

The difference of the widths changes sign with the direction of motion, so that in equilibrium no chirality is preferred. When the electric field drives a current, the two Fermi points are populated differently, and the chirality-dependent widths alone would convert the current into an axial response of the levels $N\ge1$, Eq.~(\ref{eq:rhoRTA}). This response disappears when the scattering into the states is also taken into account (Section~\ref{sec:ladder}).}

\subsection{Continuum limit}

Two limits test the self-energy independently of the LLL calculation of Ref.~\cite{BZZ_CA}: the continuum limit at fixed physical parameters, and the limit of many occupied levels, in which the sum over the Landau levels must give the Born self-energy without field.

With the lattice spacing restored, the Dirac mass is $\Delta=\hbar v_Fm/a$. In the limit $a\to0$ at fixed $\omega$, $B$, and $\Delta$, $1-\cos\theta_N\to a^2\Omega_N^2/(2\hbar^2v_F^2)$ with $\Omega_N=\sqrt{\omega^2-\Delta^2-2\hbar|e||B|v_\perp^2N}$, and $(\hbar v_F/a)C_N(\theta_N)\to\Delta$. In natural units,
\begin{equation}
\Sh^<_N(\omega)\to in(\omega)\frac{u_0^2n_{\rm imp}|B|}{2\pi v_F}\,\frac{\omega+\Delta\gamma_0}{\Omega_N}.
\end{equation}
Here $\Omega_N=\lim\omega\sigma_N=\lim v_F\sin\theta_N$ and $\omega M_N\to\Delta$: the chirality mixing is due to the Dirac mass only.

The width of the LLL state in the quantum limit follows from the projection of $1+M_0\gamma_0$ onto this state, $\Gamma_{\rm LLL}=\frac{u_0^2n_{\rm imp}|B|}{4\pi v_F}\frac{1+\Delta^2/\omega^2}{\sqrt{1-\Delta^2/\omega^2}}$. For $\nu(\omega)=(\omega^2-\Delta^2)/(2|B|v_\perp^2)\gg1$ the sum over the levels is replaced by the integral, $\int_0^\nu dN/\Omega_N=\sqrt{\omega^2-\Delta^2}/(|B|v_\perp^2)$, and
\begin{equation}
\Sh^<_{\rm imp}(\omega)\to2in(\omega)\,\frac{u_0^2n_{\rm imp}\sqrt{\omega^2-\Delta^2}}{4\pi v_Fv_\perp^2}\,\big(\omega+\Delta\gamma_0\big).
\label{eq:SigmaB0}
\end{equation}
This coincides with the Born self-energy of the three-dimensional massive Dirac fermion at zero magnetic field, with the velocities $v_F$ along $z$ and $v_\perp$ across, in both its unit-matrix and $\gamma_0$ components.

{Indeed, without field the Born self-energy is $u_0^2n_{\rm imp}\int\frac{d^3k}{(2\pi)^3}G^<(\mathbf k,\omega)$. At zero width $G^<=2\pi in(\omega)\delta(\omega-E_{\mathbf k})P_{\mathbf k}$, where the projector $P_{\mathbf k}=(E_{\mathbf k}+H_{\mathbf k})/2E_{\mathbf k}$ onto the conduction band averages over the directions of $\mathbf k$ to $\frac12(1+\Delta\gamma_0/\omega)$ on the energy shell. With the rescaled momenta $(v_Fk_z,v_\perp\mathbf k_\perp)$ the number of momenta per unit volume on the shell is
\begin{equation}
\int\frac{d^3k}{(2\pi)^3}\,\delta(\omega-E_{\mathbf k})=\frac{\omega\sqrt{\omega^2-\Delta^2}}{2\pi^2v_Fv_\perp^2},
\end{equation}
and the product of these factors reproduces Eq.~(\ref{eq:SigmaB0}). The LLL term is smaller than the sum over the levels $N\ge1$ by the factor $1/\nu$, so that the matrices $\tau$ and $\gamma_0\tau$ disappear in the zero-field limit. The replacement of the sum by the integral neglects oscillating corrections of the relative order $\nu^{-1/2}$.} In particular, for $\Delta=0$ the zero-field width at the Fermi level is
\begin{equation}
\frac{u_0^2n_{\rm imp}\mu^2}{4\pi v_Fv_\perp^2}=2\nu_B\epsilon .
\label{eq:width0}
\end{equation}
This is the golden-rule width $\frac12\pi u_0^2n_{\rm imp}g(\mu)$, with the density of states $g(\mu)=\mu^2/(2\pi^2v_Fv_\perp^2)$ of one chirality and the mean overlap $\frac12$ of the spinors, in agreement with the Born width of a Weyl node with white-noise disorder in Ref.~\cite{BiswasRyu2014}. The sum of the level contributions thus fixes the normalization of the widths independently of the LLL calculation.

In the golden-rule width one factor $\frac12$ is the average of the overlap $\frac12(1+\cos\vartheta)$ of two Weyl spinors with the angle $\vartheta$ between the momenta (the scalar impurity does not change the chirality, so that only the final states of the same chirality are available). The other factor $\frac12$ relates the width to the rate: a state with the width $\Gamma$ decays as $|G^R(t)|^2\propto e^{-2\Gamma t}$. Since $S\simeq2\nu_B$ for $\nu_B\gg1$, the width $\epsilon(1+S)$ of the LLL and the mean width $\epsilon(\frac12+S)$ of the levels $N\ge1$ both tend to $2\nu_B\epsilon$.

\subsection{Self-consistent matrix broadening}
\label{sec:SCBA}

The widths (\ref{eq:Gammahat}) are the first step of the self-consistent Born approximation (SCBA). We solve self-consistently only for the matrix broadening $\G=-\Imm\Sh^R$, i.e., for the anti-Hermitian part of the self-energy; the complex self-energy as a whole is not solved self-consistently, and the field-dependent Hermitian part is dropped (Section~\ref{sec:SE}) {in the main calculation; it is included in Section~\ref{sec:resig}}.

Below, ``SCBA'' refers to this self-consistent matrix broadening. The self-consistency is needed for the following reason. The Born widths (\ref{eq:Gammahat}) are computed with the spectral functions of zero width, i.e., the energy of every final state is sharp. In reality the final states are broadened by the same impurities. The SCBA takes this into account: the width of a state depends on the broadened density of the final states, which in turn depends on the widths. The widths (\ref{eq:Gammahat}) diverge at the thresholds of the levels, $\sigma_N\to0$, where the Fermi level approaches the bottom of a level and the leading-order expansion fails. Moreover, the matrix structure of the self-energy is richer than Eq.~(\ref{eq:Gammahat}) once the splitting (\ref{eq:dHN}) is included. We therefore solve the SCBA equation for the matrix width with the dressed propagator and the complete matrix structure,
\begin{equation}
\begin{aligned}
\G&=-\,\Imm\Big[\,u_0^2n_{\rm imp}\frac{|B|}{2\pi}\sum_N\int_{-\pi}^\pi\frac{d\theta}{2\pi}\,\PP\big(G^R_N(\theta)\big)\Big],\\
G^R_N(\theta)&=\big(\mu-H_N(\theta)\mathbin{-}\delta H_N+i\G\big)^{-1},
\end{aligned}
\label{eq:SCBA}
\end{equation}
where $\Imm X\equiv(X-X^\dagger)/2i$, $\delta H_N$ is the splitting term (\ref{eq:dHN}), $\PP(X)$ is the part of $X$ that commutes with $\tau$, Eq.~(\ref{eq:PP}), and for $N=0$ only the block $\xi=-1$ is used.

The lattice-scale, field-independent real part is absorbed into $\mu$ and $m$ as above; the residual field-dependent real part is dropped{ here. It has to be compared with the small splitting $\delta\tilde E_N$ and the distance to the nearest band edge, not only with $\mu$; its effect is calculated in Section~\ref{sec:resig}}.

The solution $\G$ is a $4\times4$ matrix in the span of $\{1,\gamma_0,\tau,\tau\gamma_0\}$: $\PP$ removes the $\tau$-odd terms, and the reflection $\theta\to-\theta$, $X\to(\gamma_0\tau)X(\gamma_0\tau)$, which maps $H_N(-\theta)+\delta H_N$ onto $H_N(\theta)+\delta H_N$ also with the splitting, removes the $\tau$-even matrices $\alpha_3$, $\tau\alpha_3$, $i\gamma_0\alpha_3$, $i\tau\gamma_0\alpha_3$, which are odd under it. The four coefficients are the widths of the bands and the coherences between them. Equation~(\ref{eq:SCBA}) is solved by iteration starting from the scalar width $\G=\epsilon$ or from the solution at a neighboring field.

Equation~(\ref{eq:SCBA}) is a fixed-point equation for the Hermitian, positive $4\times4$ matrix $\G$ with four real coefficients: the final states of the Born widths (\ref{eq:Gammahat}) are now broadened by the same impurities. Its solution differs from Eq.~(\ref{eq:Gammahat}) appreciably only where the Fermi level is close to the bottom of a level on the scale of the width; there the density of states $\propto1/\sigma_N$ is replaced by its broadened form, which is finite. 

The SCBA has two properties that are used below. First, it regularizes the thresholds: at $\sigma_N\to0$ the contribution of the level $N$ is bounded by the self-consistent width, and the conductivity varies continuously through the depopulation of a level.

Second, the Ward identity holds exactly. Since $G^R_N-G^A_N=-2i\,G^R_N\G G^A_N$ for any Hermitian part of the Hamiltonian, Eq.~(\ref{eq:SCBA}) can be written as
\begin{equation}
\begin{aligned}
&\G=\Fh[\G],\\
&\Fh[X]\equiv u_0^2n_{\rm imp}\frac{|B|}{2\pi}\sum_N\int\frac{d\theta}{2\pi}\,\PP\big(G^R_NXG^A_N\big),
\end{aligned}
\label{eq:WardSCBA}
\end{equation}
with the same kernel $\Fh$ that sums the impurity ladder (Section~\ref{sec:single}). The Ward identity $\Fh[\G]=\G$, i.e., particle conservation, therefore holds with the complete kernel and the splitting, and not only at the leading pinch order. It requires that the self-energy and the kernel are evaluated with the same set of levels and the same propagators; {both are evaluated with the same weights $w_N$ of the levels, given by the smooth regulator (\ref{eq:Nlev}) of Section~\ref{sec:full}.}

The identity follows from the definition of the propagators,
\begin{equation}
\begin{aligned}
G^R_N-G^A_N&=G^R_N\big[(G^A_N)^{-1}-(G^R_N)^{-1}\big]G^A_N\\
&=-2i\,G^R_N\G G^A_N ,
\end{aligned}
\end{equation}
since the Hermitian parts $H_N+\delta H_N$ cancel in the difference of the inverse propagators; hence $-\Imm G^R_N=G^R_N\G G^A_N$. 

\textit{Meaning of the Ward identity.} The width $\G$ determines the rate at which the particles leave the states at the Fermi level by scattering, and $\Fh[X]$ determines the rate at which they are scattered into these states when the occupation is changed according to the pattern $X$. For $X=\G$, i.e., for a uniform change of the occupation of all states, the two rates must be equal, since elastic scattering does not change the number of particles. The kernel must therefore have the eigenvalue 1 on $\G$. This matters for the transport, since the response contains $(1-\Fh)^{-1}$, and its anomalous part $(1-q_5)^{-1}$, where $q_5$ is the eigenvalue on the axial mode and $1-q_5\sim M_N^2$ (Section~\ref{sec:ladder}). If the widths and the kernel were computed inconsistently, the unit eigenvalue would be violated at the same order (for the isolated level with the bare width $\epsilon/\sigma_N$ it is $1+M_N^2$, Section~\ref{sec:single}). The SCBA with the kernel built from the same propagators satisfies the identity exactly, including the splitting and the finite widths.

\section{Field-induced self-energy and response of a single Landau level}
\label{sec:single}

{In Sections~\ref{sec:lin}--\ref{sec:singleobs} the level $N$ is treated as if it were the only occupied level, with the scalar width (\ref{eq:GammaN}) and the ladder that contains only the scattering within this level. This is exact for the LLL in the quantum limit. When several levels are occupied, the results of these sections are not the contributions of the individual levels to the current and the axial density, and they are not summed over the levels: the self-energy is then one matrix $\Sh_{\rm tot}$ for all levels (Section~\ref{sec:SE}). The physical widths are inserted in the gradient term in Section~\ref{sec:RTA}, and in the ladder, summed over all levels, in Section~\ref{sec:ladder}.}

The electric field accelerates the particles, and the impurities scatter them. The calculation has three ingredients. (i) The gradient term $\hat G_d$ is the change of the Green function caused by $\theta=p_z-E_3t$ at the equilibrium self-energy, i.e., the displacement of the occupied states by the field during the lifetime of a state. (ii) The field-induced self-energy $\Sh^{(1)}$ is the sum of the impurity ladder; it describes the scattering of the displaced particles back into the states at the Fermi level. (iii) The third ingredient is the observables, the axial charge density $\rho_5$ and the current density $J_3$ along the field.

For an isolated level all three are expressed through two numbers. The first one is the width $\Gamma$ of the on-shell states, which is fixed by the particle conservation. The second one is the eigenvalue $q_N$ of one rung of the ladder, i.e., the fraction of the current-carrying nonequilibrium distribution that survives one scattering event. The anomalous enhancement of the LLL response is the statement that $q_0\to1$ in the massless limit; for a level $N\ge1$ considered alone $q_N$ stays below unity.

As above, $\sigma_N$ and $M_N$ are the longitudinal Fermi velocity (in units of $v_F$) and the chirality-mixing amplitude, Eq.~(\ref{eq:sigmaM}), $\epsilon$ is the disorder width (\ref{eq:eps}), $\nu_B$ is the filling parameter (\ref{eq:disp}), and $\PP$ is the projection (\ref{eq:PP}).

\subsection{Linearized self-consistency equation}
\label{sec:lin}

As in Ref.~\cite{BZZ_CA}, the response to the electric field is obtained from the Wigner--Keldysh expansion of the Green function to the first order in $F_{\mu\nu}$~\cite{Onoda2006ev,zubkov2023discrete,Zhang2020}; for the Wigner--Weyl formalism in lattice models, including Wilson fermions in external electromagnetic fields, see Refs.~\cite{Khaidukov2017,Suleymanov2019}. It is supplemented by the variation of the impurity self-energy:
\begin{equation}
\hat G^{(1)}=\hat G_d+\hat G\,\Sh^{(1)}\hat G,\qquad\Sh^{(1)}=\Sh_d+\Fh\big[\Sh^{(1)}\big],
\label{eq:lin}
\end{equation}
where $\hat G_d$ is the gradient term, $\Sh_d$ is its momentum integral times $u_0^2n_{\rm imp}$, and, for the lesser component, which dominates the solution,
\begin{equation}
\Fh[X]=u_0^2n_{\rm imp}\int\frac{d^2k_\perp}{(2\pi)^2}\int\frac{d\theta}{2\pi}\,\hat G^RX\hat G^A .
\label{eq:Fhat}
\end{equation}
{Equation~(\ref{eq:lin}) has a simple origin. The Born self-energy is proportional to the Green function at coinciding points, so that a change of the Green function changes the self-energy, and a change of the self-energy changes the Green function. To the first order in the field $\hat G^{(1)}=\hat G_d+\hat G\Sh^{(1)}\hat G$ and $\Sh^{(1)}=u_0^2n_{\rm imp}\langle x|\hat G^{(1)}|x\rangle$; the two terms give $\Sh_d$ and $\Fh[\Sh^{(1)}]$.

By the Langreth rule the lesser component of $\hat G\Sh^{(1)}\hat G$ consists of the three terms $\hat G^R\Sh^{(1)<}\hat G^A+\hat G^R\Sh^{(1)R}\hat G^<+\hat G^<\Sh^{(1)A}\hat G^A$. In the first one the poles of $\hat G^R$ and $\hat G^A$ lie {on opposite sides of the real axis, at the distance $2\Gamma$ from each other}, and the momentum integral of the product is of the order of $1/\Gamma$ (the pinch, Section~\ref{eq:pV-drive}). {The two other terms also contain a retarded and an advanced function, since $\hat G^<=2i\Gamma n(\omega)\hat G^R\hat G^A$, but the components $\Sh^{(1)R}$ and $\Sh^{(1)A}$ in them have no factor $1/\Gamma$: they are of the first order in $u_0^2n_{\rm imp}$, while $\Sh^{(1)<}$ is of the zeroth order (Section~\ref{eq:pV-drive}).} They are considered in Section~\ref{sec:singleobs}.}
For two propagators with a transversely uniform insertion the integrated ordinary and magnetic star products coincide (Appendix~\ref{app:star}). The Neumann series of $\Sh^{(1)}=(1-\Fh)^{-1}\Sh_d$ reproduces the impurity ladder rung by rung. Particle conservation gives $\Fh$ the unit eigenvalue, Eq.~(\ref{eq:WardSCBA}), so that the inverse is understood on the symmetry sector excited by the electric-field drive; the conserved density mode is not sourced (Section~\ref{sec:ladder}). For the level $N$ the transverse integral is given by Eq.~(\ref{eq:coinc}), and $\Fh_N[X]=2v_F\epsilon\int\frac{d\theta}{2\pi}\PP\big(\Gt^R_N\PP(X)\Gt^A_N\big)$.

\textit{Ladder as a Neumann series.} Iterating Eq.~(\ref{eq:lin}) we obtain
\begin{equation}
\Sh^{(1)}=\Sh_d+\Fh[\Sh_d]+\Fh\big[\Fh[\Sh_d]\big]+\dots ,
\end{equation}
where every power of $\Fh$ is one rung of the ladder, i.e., one scattering event. In the language of the kinetic theory, the width $\Gamma$ in the propagators describes the scattering out of a state, and a rung describes the scattering into the states at the Fermi level: the particles that have left a state reappear in other states, and the rung determines how much of the original nonequilibrium distribution they still carry. The relaxation-time approximation keeps the scattering out and drops the scattering in (Section~\ref{sec:RTA}). The eigenvalues of $\Fh$, a linear map of the $4\times4$ matrices, are the fractions of the corresponding nonequilibrium modes that survive one scattering event.

{\textit{Kernel of one level.} In $\Fh_N$ the factor is $2v_F\epsilon=u_0^2n_{\rm imp}|B|/(2\pi)$, and the projections $\PP$ express Eq.~(\ref{eq:coinc}). For an isolated level $\Fh_N$ is the whole kernel; in the multi-level problem the kernel is $\sum_N\Fh_N$ with the physical widths (Section~\ref{sec:ladder}).}

The lesser component of the gradient term has the same form as in Ref.~\cite{BZZ_CA}, with the $4\times4$ matrices of the level $N$:
\begin{equation}
\begin{aligned}
[G_{d,N}]^<=&-\frac{iE_3}2\Big\{2i\Gamma\big(\Gt^R\Gt^AH_N'\Gt^A\\
&\qquad-\Gt^RH_N'\Gt^R\Gt^A\big)n'(\omega)\\
&+\Big((\Gt^R)^2[H_N,H_N'](\Gt^R)^2\\
&\qquad-(\Gt^A)^2[H_N,H_N'](\Gt^A)^2\Big)n(\omega)\Big\},
\end{aligned}
\label{eq:Gd}
\end{equation}
$\Gt\equiv\Gt_N$. It follows from the operator identities $\partial_\omega\Gt=-\Gt^2$, $\partial_\theta\Gt=\Gt H_N'\Gt$, and $\Gt^<=2i\Gamma\Gt^R\Gt^An(\omega)$, which hold for a scalar width independent of $\omega$; we freeze the width at its on-shell value when taking the derivatives, which does not affect the leading $n'(\omega)$ pinch contribution used below. The identities are checked directly: $\Gt^{R,A}=(\omega\pm i\Gamma-H_N)^{-1}$ depends on $\omega$ and $\theta$ only through $\omega-H_N(\theta)$, and $\Gt^<=-\Gt^RQ^<\Gt^A$ with $Q^<=-2i\Gamma n(\omega)$, Eq.~(\ref{eq:Keldysh}). The two terms of Eq.~(\ref{eq:Gd}) have different physical meanings. The term with $n'(\omega)$ is concentrated at the Fermi level and contains the mixed products $\Gt^R\cdots\Gt^A$. It describes the displacement of the occupied states along the Brillouin zone by the acceleration $\dot\theta=-E_3$, limited by the scattering. The term with $n(\omega)$ contains only products of functions of the same type and is not enhanced by $1/\Gamma$ (see below).

\textit{Derivation of Eq.~(\ref{eq:Gd}).} The Green function is the inverse of the operator $\hat Q$, in which $\omega$ stands for $i\partial_t$ and $\theta=p_z-E_3t$. These two variables do not commute, $[\omega,\theta]=[i\partial_t,-E_3t]=-iE_3$. To the first order in $E_3$ the product of two operators is therefore represented by
\begin{equation}
A\star B=AB-\frac{iE_3}2\big(\partial_\omega A\,\partial_\theta B-\partial_\theta A\,\partial_\omega B\big);
\end{equation}
for $A=\omega$, $B=\theta$ it gives $\omega\star\theta-\theta\star\omega=-iE_3$, as it must. We insert $\hat G+\hat G_d$ into $\hat Q\star(\hat G+\hat G_d)=1$ at the equilibrium $\hat Q$, keep the first order in $E_3$, and use $\partial\hat G=-\hat G(\partial\hat Q)\hat G$, which follows from $\hat Q\hat G=1$:
\begin{equation}
\begin{aligned}
\hat G_d=-\frac{iE_3}2\Big[&\hat G(\partial_\omega\hat Q)\hat G(\partial_\theta\hat Q)\hat G\\
&-\hat G(\partial_\theta\hat Q)\hat G(\partial_\omega\hat Q)\hat G\Big].
\end{aligned}
\label{eq:pV-Gdgen}
\end{equation}
All factors are $2\times2$ matrices in the Keldysh space whose elements are $4\times4$ matrices; by Eq.~(\ref{eq:Keldysh}),
\begin{equation}
\partial_\omega\hat Q=\begin{pmatrix}1&-2i\Gamma n'(\omega)\\0&1\end{pmatrix},\quad
\partial_\theta\hat Q=-H_N'\begin{pmatrix}1&0\\0&1\end{pmatrix},
\end{equation}
where $n'=dn/d\omega$. The upper right (lesser) element of Eq.~(\ref{eq:pV-Gdgen}) has two parts. The terms with $n'$ contain the upper right element of $\partial_\omega\hat Q$, with $\Gt^R$ to the left of it and $\Gt^A$ to the right; this is the first part of Eq.~(\ref{eq:Gd}). In the other terms one of the three factors $\hat G$ is $\Gt^<=n(\Gt^A-\Gt^R)$, and their sum is $n(\omega)(G^A_d-G^R_d)$, where the retarded element of Eq.~(\ref{eq:pV-Gdgen}) is
\begin{equation}
\begin{aligned}
G^R_d&=\frac{iE_3}2\big(\Gt^R\Gt^RH_N'\Gt^R-\Gt^RH_N'\Gt^R\Gt^R\big)\\
&=\frac{iE_3}2(\Gt^R)^2[H_N,H_N'](\Gt^R)^2 ,
\end{aligned}
\end{equation}
since $\Gt^R\Gt^RH_N'\Gt^R-\Gt^RH_N'\Gt^R\Gt^R=(\Gt^R)^2\big[H_N'(\Gt^R)^{-1}-(\Gt^R)^{-1}H_N'\big](\Gt^R)^2$ and $(\Gt^R)^{-1}=\omega_+-H_N$; $G^A_d$ is obtained by the replacement $R\to A$. This is the second part of Eq.~(\ref{eq:Gd}).

\textit{Matrix width.} The physical width is a matrix $\G$, which does not depend on $\theta$. The derivation is the same with $\Gamma\to\G$ kept at its place between the Green functions, and with $2i\,\Gt^R\G\Gt^A=\Gt^A-\Gt^R$ the terms with $n'$ take the form
\begin{equation}
\begin{aligned}
[G_{d,N}]^<\Big|_{n'}=iE_3n'(\omega)\Big[&\Gt^RH_N'\Gt^A\\
&-\tfrac12\big(\Gt^RH_N'\Gt^R+\Gt^AH_N'\Gt^A\big)\Big],
\end{aligned}
\label{eq:pV-GdM}
\end{equation}
which holds for a number $\Gamma$, for a matrix $\G$, and also when $\delta H_N$ is included in the propagators. The sum in the parentheses is $\partial_\theta(\Gt^R+\Gt^A)$, since $\partial_\theta\Gt=\Gt H_N'\Gt$; it is not pinched. The leading term is therefore $iE_3n'(\omega)\,\Gt^RH_N'\Gt^A$. In this section every level is treated with its own width, i.e., as if it were on shell alone. This is exact for the LLL in the quantum limit; for $N\ge1$ the results are the building blocks of the multi-level problem of Section~\ref{sec:ladder}.

\subsection{Drive}
\label{eq:pV-drive}

The $n(\omega)$ term of Eq.~(\ref{eq:Gd}) contains only products of Green functions of the same type. Its contribution to $\Sh^<_d$, and the retarded and advanced components of $\Sh_d$, which are produced by the same products, are of the order of $\epsilon E_3/\mu$; at the leading order,
\begin{equation}
\Sh^R_{d,N}=-\Sh^A_{d,N}=\frac{\epsilon E_3v_FM_N}{2\mu^2\sigma_N^3}\,\gamma_3 ,
\label{eq:SdR}
\end{equation}
which at $N=0$ reproduces Ref.~\cite{BZZ_CA}. {These parts contain no factor $1/\Gamma$: they are of the first order in $u_0^2n_{\rm imp}$, while the drive obtained below is of the zeroth order, and they are dropped in the pinch calculation (see also Section~\ref{sec:singleobs}).}

The $n'(\omega)$ term contains the mixed products $\Gt^R\cdots\Gt^A$, which are singular as $\Gamma\to0$. Near the Fermi points $\Gt^{R,A}\simeq P/(x\pm i\Gamma)$ with $x=\omega-E_N(\theta)$, and for the doubly degenerate band one needs $PH_N'P=E_N'P$, Eq.~(\ref{eq:PXP}). Then $\big(\Gt^R\Gt^AH_N'\Gt^A-\Gt^RH_N'\Gt^R\Gt^A\big)_{\rm intra}=2i\Gamma E_N'P/(x^2+\Gamma^2)^2$, and with $\int dx\,\Gamma^2/(x^2+\Gamma^2)^2=\pi/(2\Gamma)$,
\begin{equation}
\begin{aligned}
\int\frac{d\theta}{2\pi}\,[G_{d,N}]^<&=\frac{iE_3n'(\omega)}{2\Gamma}\big[P_N(\theta_N)-P_N(-\theta_N)\big]\\
&=\frac{iE_3n'(\omega)}{2\Gamma}\,\sigma_N\alpha_3 .
\end{aligned}
\label{eq:Gdint}
\end{equation}
Only the odd term $\sin\theta\,\alpha_3$ of $H_N$ survives in the difference. {Explicitly, with $P_N(\pm\theta_N)=\frac12(1+H_N/E_N)$ at $E_N=\omega$,
\begin{equation}
P_N(\pm\theta_N)=\tfrac12\big(1\pm\sigma_N\alpha_3+M_N\gamma_0+\bar\kappa_N\alpha_1\big),
\label{eq:pV-Ppm}
\end{equation}
with the transverse part $\bar\kappa_N$ of Eq.~(\ref{eq:sigmaM}), so that the difference is $\sigma_N\alpha_3$ and the sum is $1+M_N\gamma_0+\bar\kappa_N\alpha_1$. The relative sign comes from ${\rm sgn}E_N'=\pm1$ at $\pm\theta_N$.}

\textit{Pinch.} The integral over $x$ is dominated by $|x|\lesssim\Gamma$ and gives $1/\Gamma$. Equation~(\ref{eq:Gdint}) states that the field displaces the Fermi points by the momentum $E_3$ times the lifetime $1/(2\Gamma)$. The particles are added at one Fermi point and removed at the other one, and therefore the result is the difference of the projectors at the two Fermi points. The factor $n'(\omega)=-\delta(\omega-\mu)$ at $T=0$ restricts it to the Fermi level: the states deep in the Fermi sea are occupied before and after the displacement.

The interband contributions are of the relative order $\Gamma/\mu$, where $\Gamma$ is the physical width of the states; the pinch approximation also requires $\Gamma\ll\mu-E_{N,\min}\simeq\mu\sigma_N^2/2$, which becomes restrictive near the thresholds. The pinch keeps only the poles near the Fermi points: the other poles, e.g., those of the valence band at the distance $\simeq2\mu$, must be far compared with $\Gamma$, and the dispersion must be linear within $|x|\lesssim\Gamma$. Therefore
\begin{equation}
\Sh^<_{d,N}=iE_3n'(\omega)\,v_F\,\frac{\epsilon\sigma_N}\Gamma\,\alpha_3 .
\label{eq:Sd}
\end{equation}
The drive is concentrated at the Fermi surface and is of the zeroth order in $u_0^2n_{\rm imp}$, as for the LLL~\cite{BZZ_CA}. In Eqs.~(\ref{eq:Gdint}), (\ref{eq:Sd}) $\Gamma$ is the scalar width of the isolated level, which is fixed in Section~\ref{eq:pV-kernel} by particle conservation, Eq.~(\ref{eq:GammaN}); in the conditions of validity of the pinch approximation stated above $\Gamma$ {stands for} the physical width of the states, of the order of $\epsilon(1+S)$ with $S$ of Eq.~(\ref{eq:S}) (Section~\ref{sec:widths}).

{The zeroth order follows from $\Gamma\propto u_0^2n_{\rm imp}$. At the Fermi points $P\alpha_3P=\pm\sigma_NP$ and $PH_N'P=\pm v_F\sigma_NP$, Eq.~(\ref{eq:PXP}): the drive is the current-carrying deformation of the distribution, odd in the exchange of the two Fermi points. The factor $u_0^2n_{\rm imp}$ of the Born self-energy is compensated by the lifetime of the displaced states, so that the field-induced self-energy is not small at weak disorder and cannot be neglected.}

\subsection{Kernel and the resummed self-energy}
\label{eq:pV-kernel}

In this subsection one rung of the ladder is applied to the drive. The result is again proportional to the drive, with a coefficient $q_N$. The whole ladder is then a geometric series.

For $X=\alpha_3$, with $\Gt^{R,A}_N=(\omega_\pm+H_N)d_\pm$, $d_\pm=(\omega_\pm^2-E_N^2)^{-1}$, and $H_N\alpha_3H_N=2v_F\sin\theta H_N-E_N^2\alpha_3$,
\begin{equation}
\begin{aligned}
\PP\big(\Gt^R_N\alpha_3\Gt^A_N\big)=&\big[\omega_+\omega_--E_N^2+2v_F^2\sin^2\theta\big]d_+d_-\alpha_3\\
&+v_FC_N(\omega_--\omega_+)d_+d_-\gamma_3+(\text{odd in }\theta),
\end{aligned}
\end{equation}
where the terms with $\alpha_1$ are removed by $\PP$. The coefficient of $\alpha_3$ contains, besides the product of the even parts of the Green functions, the product of their $\tau$-odd parts, $-v_F^2\kappa_N^2d_+d_-\alpha_3$, where $v_F\kappa_N$ is the transverse kinetic energy of the level; only together they produce the complete $E_N^2$. $\PP$ removes the $\tau$-odd part of the product, not of each Green function, Eq.~(\ref{eq:coinc}). Only with the product of the two $\tau$-odd terms does the factor $\omega_+\omega_--E_N^2$ appear, which does not contribute at the leading pinch order, so that the coefficient of $\alpha_3$ reduces to $2v_F^2\sin^2\theta_N$, and only with it {does} the Ward identity below {hold}.

The integral of $d_+d_-$ is pinched, $\int\frac{d\theta}{2\pi}d_+d_-=[4D_Nv_F^2\omega\Gamma\sin\theta_N]^{-1}+O(\Gamma^0)$, i.e., $[4v_F^2\omega\Gamma\sin\theta_N]^{-1}$ with $D_N\simeq1$, while $\omega_--\omega_+=-2i\Gamma$ removes the singularity of the $\gamma_3$ term. At the leading order
\begin{equation}
\Fh_N[\alpha_3]=\frac{\epsilon\sigma_N}\Gamma\,\alpha_3 .
\label{eq:Falpha3}
\end{equation}
The same follows from the pinch formula (\ref{eq:pinch}) below: $\PP(P\alpha_3P)=\pm\sigma_N\PP\big(P_N(\pm\theta_N)\big)$, the difference of the projectors is $\sigma_N\alpha_3$, Eq.~(\ref{eq:pV-Ppm}), and the density of states gives $1/\sigma_N$, so that $\Fh_N[\alpha_3]\propto\sigma_N^2/\sigma_N$. One factor $\sigma_N$ is the projection of $\alpha_3$ onto the on-shell states, i.e., how strongly the states at the Fermi points feel the deformation $\alpha_3$. The second one is the projection back, i.e., how much of the distribution of the scattered particles has again the form $\alpha_3$.

The width $\Gamma$ is fixed by the Ward identity, i.e., by the balance of the scattering out of the states and into them. At the leading pinch order
\begin{equation}
\int\frac{d\theta}{2\pi}\,\Gt^R_NY\Gt^A_N\Big|_{\rm pinch}=\frac1{2v_F\sigma_N\Gamma}\sum_\pm PYP\Big|_{\theta=\pm\theta_N}.
\label{eq:pinch}
\end{equation}
For the equilibrium structure $X=1+M_N\gamma_0$ of Eq.~(\ref{eq:SigmaLess}), Eq.~(\ref{eq:PXP}) gives $PXP=(1+M_N^2)P$, and $P_N(\theta_N)+P_N(-\theta_N)=1+M_N\gamma_0+\sqrt{N/\nu_B}\alpha_1$ (here $\bar\kappa_N=\sqrt{N/\nu_B}$), whose last term is removed by $\PP$. Hence $\Fh_N[1+M_N\gamma_0]=\frac{\epsilon(1+M_N^2)}{\sigma_N\Gamma}(1+M_N\gamma_0)$. Particle conservation requires the unit eigenvalue, i.e.,
\begin{equation}
\begin{aligned}
\Gamma&=\frac\epsilon{\sigma_N}\big(1+M_N^2\big)\\
&=\frac{u_0^2n_{\rm imp}|B|}{4\pi v_F}\,\frac{1+M_N^2}{\sqrt{1-M_N^2-2|B|v_\perp^2N/\mu^2}},
\end{aligned}
\label{eq:GammaN}
\end{equation}
the projection of the contribution $(\epsilon/\sigma_N)(1+M_N\gamma_0)$ of the level $N$ to the width matrix (\ref{eq:Gammahat}) onto the on-shell states.

With the bare $\epsilon/\sigma_N$ the eigenvalue would be $1+M_N^2$, which would violate the conservation at the same order at which the chirality relaxation is calculated. The same statement holds exactly in the SCBA, Eq.~(\ref{eq:WardSCBA}); this identity requires the products of the $\tau$-odd parts in Eq.~(\ref{eq:coinc}), without which it is violated.

The width (\ref{eq:GammaN}) is that of a state of an isolated level; the physical widths of the states, Eqs.~(\ref{eq:widthLLL}), (\ref{eq:widthsN}), coincide with it only for the LLL in the quantum limit.

With Eq.~(\ref{eq:GammaN}) and the dispersion relation (\ref{eq:disp}) the eigenvalue (\ref{eq:Falpha3}) is
\begin{equation}
q_N=\frac{\sigma_N^2}{1+M_N^2}=\frac{1-M_N^2-2|B|v_\perp^2N/\mu^2}{1+M_N^2},
\label{eq:qN}
\end{equation}
which at $N=0$ is $q=(1-|M|^2)/(1+|M|^2)$ of Ref.~\cite{BZZ_CA}: $q_N$ is the fraction of the drive that survives one scattering event. The drive (\ref{eq:Sd}) is an eigenvector of the leading kernel.

\textit{Meaning of $q_N$.} The distribution of the form $\alpha_3$ has more particles at one Fermi point than at the other. After a scattering event the scattered particles carry the fraction $q_N$ of this asymmetry; the fraction $1-q_N$ is redistributed symmetrically between the two Fermi points and is lost for the current. Thus $1-q_N$ is the ratio of the lifetime of the states to the transport time. For the LLL $1-q=2M_0^2/(1+M_0^2)$ is twice the backscattering probability of Ref.~\cite{BZZ_CA}, since a particle scattered from one Fermi point to the other changes the asymmetry by two units. In the LLL every backscattering event flips the chirality; in the massless limit such events are forbidden, and $1-q\to0$.

The eigenvalue $q_N$ of the kernel of an isolated level should not be confused with the eigenvalue $q_5$ of the axial mode of the complete kernel, Section~\ref{sec:ladder}; they coincide (at the leading order in $M_0$) only for the LLL in the quantum limit.

The reflection $\theta\to-\theta$, $X\to(\gamma_0\tau)X(\gamma_0\tau)$, under which $(\gamma_0\tau)H_N(-\theta)(\gamma_0\tau)=H_N(\theta)$, leaves the kernel invariant; the drive is odd, while the zero mode $1+M_N\gamma_0$ is even and is not sourced. Since $\gamma_0\tau$ squares to unity, anticommutes with $\alpha_3$, and commutes with $\gamma_0$ and $\alpha_1$, the reflection exchanges $P_N(\theta_N)\leftrightarrow P_N(-\theta_N)$, Eq.~(\ref{eq:pV-Ppm}).

The Neumann series is geometric:
\begin{equation}
\begin{aligned}
\Sh^{(1)<}_N&=\frac{\Sh^<_{d,N}}{1-q_N}\\
&=iE_3v_Fn'(\omega)\,\frac{1-M_N^2-2|B|v_\perp^2N/\mu^2}{2M_N^2+2|B|v_\perp^2N/\mu^2}\,\alpha_3 .
\end{aligned}
\label{eq:Sres}
\end{equation}
At $N=0$ this is the resummed self-energy of Ref.~\cite{BZZ_CA}.  By Eqs.~(\ref{eq:Sd}), (\ref{eq:GammaN}), and (\ref{eq:qN}) the drive itself is $\Sh^<_{d,N}=iE_3n'(\omega)v_Fq_N\alpha_3$, and every rung multiplies it by $q_N$:
\begin{equation}
\begin{aligned}
\Sh^{(1)<}_N&=iE_3n'(\omega)v_F\alpha_3\big(q_N+q_N^2+\dots\big)\\
&=iE_3n'(\omega)v_F\,\frac{q_N}{1-q_N}\,\alpha_3 .
\end{aligned}
\label{eq:pV-geom}
\end{equation}
With $q_N=\sigma_N^2/(1+M_N^2)$ and $\sigma_N^2=1-M_N^2-N/\nu_B$ it gives Eq.~(\ref{eq:Sres}). For $N\ge1$ the loss $1-q_N=(2M_N^2+N/\nu_B)/(1+M_N^2)$ does not vanish in the massless limit: the transverse motion contributes $N/\nu_B$, and the level $N$ considered alone does not have the anomalous enhancement of the LLL.

This loss is due to the transverse term $v_F\kappa_N\alpha_1$: it anticommutes with $\alpha_3$ and mixes the states that move in the opposite directions, but it commutes with $\gamma_5$. For $N\ge1$ the current therefore relaxes also without a chirality flip, while for the isolated LLL the chirality flip is the only channel. This is the ordinary relaxation of the momentum, controlled by $N/\nu_B$, the part of $\mu^2$ that is the transverse kinetic energy, and not by the chirality mixing.

\subsection{Axial density and current of a single level}
\label{sec:singleobs}

The observables are~\cite{BZZ_CA}
\begin{equation}
\begin{aligned}
\rho_{5,N}&=-i\frac{|B|}{2\pi}\int\frac{d\omega\,dp_3}{(2\pi)^2}\tr\big[\gamma_5\Gt^{(1)<}_N\big],\\
J_{3,N}&=+i\frac{|B|}{2\pi}\int\frac{d\omega\,dp_3}{(2\pi)^2}\tr\big[H_N'\Gt^{(1)<}_N\big],
\end{aligned}
\label{eq:obs}
\end{equation}
with $\Gt^{(1)<}_N\simeq[G_{d,N}]^<+\Gt^R_N\Sh^{(1)<}_N\Gt^A_N$ (for $N=0$ the LLL projector is inserted in the traces). Here $-i\int\frac{d\omega}{2\pi}\tr[V\Gt^<]$ is the expectation value of $V$ at a given momentum, and $|B|/(2\pi)$ is the number of states of a Landau level per unit area. The vertices are the chirality $\gamma_5$ and the longitudinal velocity $H_N'=\partial_\theta H_N$; the current has the additional factor $-1$, the charge of the electron, which gives the opposite signs of the two lines; at a fixed time $dp_3=d\theta$; $\rho_{5,N}$ and $J_{3,N}$ are densities per unit volume.

The complete first-order lesser component contains, in addition, $\Gt^R_N\Sh^{(1)R}_N\Gt^<_N+\Gt^<_N\Sh^{(1)A}_N\Gt^A_N$. The retarded field-induced self-energy is built from the commutator $[H_N,H_N']$ of two real symmetric matrices (in the basis (\ref{eq:basis})), i.e., it is antisymmetric, as $\gamma_3$ in Eq.~(\ref{eq:SdR}); its pinch, the solution of $P\G P\,Z+Z\,P\G P=PYP$ (Eq.~(\ref{eq:Lyap}) below) with a real symmetric $P\G P$, is antisymmetric as well, and its traces with the real symmetric vertices $\gamma_5$ and $H_N'$ vanish. The remaining parts of these terms are not enhanced by $1/\Gamma$ and are of the relative order of the width divided by $\mu$.

\textit{The axial density of a level $N\ge1$ vanishes.} Let $U\equiv\alpha_3\gamma_0\alpha_1$. Since $\alpha_3$, $\gamma_0$, $\alpha_1$ anticommute pairwise and square to unity, $U$ commutes with each of them, while it anticommutes with $\tau$ and hence with $\gamma_5$. Every matrix $Y$ that multiplies the vertex $\gamma_5$ in Eq.~(\ref{eq:obs}) is built of $H_N$, $H_N'$, and the self-energies $\Sh^{(0)}_N\in{\rm span}\{1,\gamma_0\}$, $\Sh^{(1)}_N\propto\alpha_3$; therefore it commutes with $U$, and $\tr[\gamma_5Y]=\tr[U\gamma_5U^{-1}UYU^{-1}]=-\tr[\gamma_5Y]=0$. Thus
\begin{equation}
\rho_{5,N}=0\qquad(N\ge1)
\label{eq:rho5N}
\end{equation}
exactly, for the gradient term and for the ladder alike, within the isolated level with the unsplit Hamiltonian $H_N$. The splitting $\delta H_N=-v_Fb_W\tau\gamma_0$, Eq.~(\ref{eq:dHN}), anticommutes with $U$ and is not included here; it is considered in Section~\ref{sec:split}.

A level $N\ge1$ contains both chiralities with equal weight, and as long as nothing distinguishes them it carries no axial charge. Only the LLL, where $\gamma_5(1-\tau)/2=-{\rm sign}(B)\alpha_3(1-\tau)/2$~\cite{BZZ_CA}, contributes to the axial density of a level considered separately, i.e., with the self-energies of this level only. When several levels are occupied, the width $\G$ and the field-induced self-energy contain $\tau$ (Eqs.~(\ref{eq:Gammatau}) and (\ref{eq:A5}) below), $U$ is not a symmetry, and the scattering between the levels transfers the axial charge injected into the LLL to the levels $N\ge1$. In the steady state all occupied levels contribute to $\rho_5$ with the same sign, while the anomalous current is carried by the LLL alone, Eq.~(\ref{eq:main}).

{$U$ commutes with $H_N(\theta)$, $H_N'$, $P_N(\pm\theta_N)$, and $\PP$, and reverses $\gamma_5$ and $\tau$: it maps every state of the level $N$ onto a state with the same momentum, energy, and velocity and the opposite chirality, so that the two chiralities acquire the same population. In the LLL the partner state does not exist, since $U$ does not commute with the projector $(1-\tau)/2$; there $\gamma_5=-{\rm sign}(B)\alpha_3$, and the field changes the axial charge.}

\textit{Gradient and ladder contributions.} With Eqs.~(\ref{eq:Gdint}), (\ref{eq:PXP}), (\ref{eq:GammaN}), and with the number of on-shell states at a Fermi point (1 for the LLL and 2 for $N\ge1$), the gradient term gives $J_{3,N}^{\rm grad}=(2-\delta_{N0})\frac{E_3|B|v_F}{4\pi^2\epsilon}\frac{\sigma_N^2}{1+M_N^2}$: the conductance of each state is proportional to its group velocity $v_F\sigma_N$ and inversely proportional to its width.

As for the LLL~\cite{BZZ_CA}, in the ladder the drive loop contributes one factor $q_N$, the readout loop $\int\Gt^R\alpha_3\Gt^A=[q_N/(2v_F\epsilon)]\alpha_3$ another one, and each further rung one more. 

{For the current, by Eq.~(\ref{eq:Gdint}) with $\tr(H_N'P)=E_N'\,{\rm rank}P$ and $\int d\omega\,n'(\omega)=-1$, the gradient term gives
\begin{equation}
J_{3,N}^{\rm grad}=\frac{E_3|B|}{4\pi^2}\sum_j\frac{v_F\sigma_N}{\Gamma}=(2-\delta_{N0})\frac{E_3|B|v_F}{4\pi^2\epsilon}\,q_N ,
\end{equation}
where the sum runs over the on-shell states at one Fermi point. This is the relaxation-time result with the lifetime $1/(2\Gamma)$. For the ladder term, at the pinch order $\int\frac{d\theta}{2\pi}\tr\big(H_N'\Gt^R_N\alpha_3\Gt^A_N\big)=(2-\delta_{N0})\sigma_N/\Gamma$, and Eq.~(\ref{eq:pV-geom}) gives the gradient current times $q_N/(1-q_N)$. The sum is $J_{3,N}=J_{3,N}^{\rm grad}\,[1+q_N/(1-q_N)]=J_{3,N}^{\rm grad}/(1-q_N)$: the vertex corrections replace the lifetime by the transport time, as in the usual theory of the impurity scattering.

The axial density of the LLL is obtained in the same way with the vertex $\gamma_5$.} Summing the geometric series we obtain the resummed leading on-shell response
\begin{equation}
\begin{aligned}
\rho_5^{(N=0)}&=\frac{E_3B}{4\pi^2\epsilon}\,\frac{1-M_0^2}{2M_0^2},\qquad\rho_{5,N\ge1}=0,\\
J_{3,N}&=(2-\delta_{N0})\frac{E_3|B|v_F}{4\pi^2\epsilon}\,\frac{1-M_N^2-N/\nu_B}{2M_N^2+N/\nu_B},
\end{aligned}
\label{eq:singleres}
\end{equation}
and $J_{3,0}={\rm sign}(B)v_F\rho_5^{(N=0)}$. With $\epsilon=u_0^2n_{\rm imp}|B|/(4\pi v_F)$ the common prefactor is \[E_3|B|v_F/(4\pi^2\epsilon)=v_F^2E_3/(\pi u_0^2n_{\rm imp}),\]and in terms of the parameters of the model
\begin{equation}
\begin{aligned}
\rho_5^{(N=0)}&=\frac{{\rm sign}(B)\,v_FE_3}{\pi u_0^2n_{\rm imp}}\,\frac{1-M_0^2}{2M_0^2},\\
J_{3,N}&=(2-\delta_{N0})\,\frac{v_F^2E_3}{\pi u_0^2n_{\rm imp}}\,\frac{1-M_N^2-2|B|v_\perp^2N/\mu^2}{2M_N^2+2|B|v_\perp^2N/\mu^2},
\end{aligned}
\label{eq:singleexpl}
\end{equation}
with $M_N$ of Eq.~(\ref{eq:MN}). The LLL expressions are the resummed results of Ref.~\cite{BZZ_CA}, $\rho_5=\frac{\mathbf E\cdot\mathbf B}{4\pi^2\epsilon}\frac{1-|M|^2}{2|M|^2}$ and $\sigma_{zz}=\frac{|B|v_F}{4\pi^2\epsilon}\frac{1-|M|^2}{2|M|^2}$. A level $N\ge1$, considered separately, conducts as an ordinary non-chiral one-dimensional band: it carries the current but no axial charge, and its conductivity is finite at $M_N\to0$. Equations~(\ref{eq:singleres}), (\ref{eq:singleexpl}) are the response of isolated levels. With several occupied levels the widths of the states are larger and depend on the chirality (Section~\ref{sec:widths}), and the scattering between the levels couples their ladders; the total current and axial density are therefore not the sums of Eqs.~(\ref{eq:singleres}), (\ref{eq:singleexpl}) over $N$. They are given by Eq.~(\ref{eq:main}).

{The relation $J_{3,0}={\rm sign}(B)v_F\rho_5^{(N=0)}$ follows from $PH_0'P=\pm v_F\sigma_0P$ and $P\gamma_5P=\mp{\rm sign}(B)\sigma_0P$. Both are the leading order in the lattice spacing: on the lattice the velocity contains the factor $D_0$ replaced by unity in Eq.~(\ref{eq:singleres}), and the relation reads $J_{3,0}={\rm sign}(B)v_FD_0\rho_5^{(N=0)}$; the chirality of the on-shell states is $\sigma_0=(1-M_0^2)^{1/2}$ and not unity. The relation ties the current of the LLL to its axial charge state by state; it does not imply that every term of the conductivity is enhanced by the anomaly (Section~\ref{sec:full}). For the LLL the response diverges as $1/M_0^2$ in the massless limit, since only the chirality flips, with the probability of the order of $M_0^2$ per scattering event, relax the pumped axial charge. For $N\ge1$ the denominator $2M_N^2+N/\nu_B$ remains finite. Near the threshold of a level the numerator $\sigma_N^2=1-M_N^2-N/\nu_B$ vanishes: the states at the Fermi level are slow, and the level does not conduct.}

\subsection{Physical widths in the relaxation-time approximation}
\label{sec:RTA}

In this subsection the physical widths of the multi-level problem are inserted in the gradient term, while the ladder is omitted. This is the relaxation-time approximation (RTA). We calculate it for two reasons: it is the first term of the complete result of Section~\ref{sec:ladder}, and it shows why the ladder is necessary. Without the ladder the axial density of the levels $N\ge1$ has the wrong sign.

The results of the previous subsection cannot be summed over the levels when more than one level is occupied, since the width of every state contains the contributions of all levels (Section~\ref{sec:widths}). The matrix $\G$, Eq.~(\ref{eq:Gammahat}), is the same for all levels; the physical widths (\ref{eq:widthLLL}), (\ref{eq:widthsN}) are the eigenvalues of its projection $P\G P$. Unlike the widths (\ref{eq:GammaN}) of isolated levels, they contain the contributions of all occupied levels and, for $N\ge1$, depend on the chirality of the state relative to its direction of motion. 

At the level of the gradient term (the relaxation-time approximation, RTA) the physical widths can be used directly. The RTA retains the gradient term (\ref{eq:Gd}) and drops $\Sh^{(1)}$, i.e., all rungs of the ladder: it keeps the scattering out of the states and drops the scattering into them. The widths enter only through the propagators. Since $\G$ is a spatially constant spinor matrix that commutes with $\tau$, the rules of Section~\ref{sec:K} remain valid. Let $|j\rangle$ be the on-shell eigenvectors of $P\G P$ at a Fermi point, with the eigenvalues $\Gamma_j$, the widths (\ref{eq:widthLLL}), (\ref{eq:widthsN}).

{{In the massless limit $\G=\epsilon\big[\frac{1-\tau}2+S\big]$, with $\epsilon$ of Eq.~(\ref{eq:eps}) and $S$ of Eq.~(\ref{eq:S}). The two states of a level $N\ge1$ at the Fermi point $\pm\theta_N$ are labeled by the chirality, $\gamma_5=\varsigma\,{\rm sign}(B)$, $\varsigma=\pm1$; on them $\langle\tau\rangle=\pm\varsigma\sigma_N$, and their widths are $\epsilon(\frac12+S)\mp\frac12\epsilon\varsigma\sigma_N$ (Section~\ref{sec:widths}). Since $P\tau P\propto P\gamma_5P$, Eq.~(\ref{eq:pairproj}) at $M_N=0$, they are the eigenvectors $|j\rangle$ of $P\G P$.}}

Since $PH_N'P$ is proportional to unity on the degenerate states, the pinch works state by state, $\int\frac{d\theta}{2\pi}\tr\big(V[G_{d,N}]^<\big)=\frac{iE_3n'(\omega)}2\sum_\pm{\rm sgn}E_N'\sum_j\langle j|V|j\rangle/\Gamma_j$. {{This is derived from Eq.~(\ref{eq:pV-GdM}). Near a Fermi point the propagators are the $2\times2$ matrices $(x\pm iP\G P)^{-1}$ on the on-shell states, $x=\omega-E_N(\theta)$. The vertex between them is $PH_N'P=E_N'P$, i.e., a number times the unit matrix on these states; it commutes with $P\G P$, and
\begin{equation}
\begin{aligned}
\int\frac{d\theta}{2\pi}\,\Gt^RH_N'\Gt^A&=\sum_\pm\frac{E_N'}{|E_N'|}\int\frac{dx}{2\pi}\,\big(x^2+(P\G P)^2\big)^{-1}\\
&=\sum_\pm\frac{{\rm sgn}E_N'}2\,(P\G P)^{-1}.
\end{aligned}
\label{eq:pV-RAint}
\end{equation}
In the eigenbasis $|j\rangle$ of $P\G P$ this is $1/(2\Gamma_j)$ for each state.}  With Eq.~(\ref{eq:obs}) and $\int d\omega\,n'(\omega)=-1$,
\begin{equation}
\begin{aligned}
\rho_5^{\rm RTA}&=-\frac{E_3|B|}{8\pi^2}\sum_{N,\pm}{\rm sgn}E_N'\sum_j\frac{\langle j|\gamma_5|j\rangle}{\Gamma_j},\\
J_3^{\rm RTA}&=\frac{E_3|B|}{8\pi^2}\sum_{N,\pm}{\rm sgn}E_N'\sum_j\frac{\langle j|H_N'|j\rangle}{\Gamma_j},
\end{aligned}
\label{eq:pV-RTAsum}
\end{equation}
where the sums run over the occupied levels, their two Fermi points, and the on-shell states $j$ at each point.}

For the current we obtain the sum over the states at the Fermi point $\theta_N>0$ of all occupied levels of their velocities divided by their widths, which in the massless limit is
\begin{equation}
J_3^{\rm RTA}=\frac{E_3|B|v_F}{4\pi^2\epsilon}\Big[\frac1{1+S}+\sum_{N\ge1}\frac{4(1+2S)\sigma_N}{(1+2S)^2-\sigma_N^2}\Big].
\label{eq:JRTA}
\end{equation}
{To obtain Eq.~(\ref{eq:JRTA}) we use $\langle j|H_N'|j\rangle=E_N'=\pm v_F\sigma_N$ in Eq.~(\ref{eq:pV-RTAsum}); both Fermi points contribute equally, and $J_3^{\rm RTA}=\frac{E_3|B|}{4\pi^2}\sum_jv_F\sigma_N/\Gamma_j$, with the sum over the states at $\theta_N>0$. The LLL state contributes $v_F/[\epsilon(1+S)]$, and the two states of a level $N\ge1$, with the widths $\epsilon(\frac12+S\pm\frac12\sigma_N)$,
\begin{equation}
\begin{aligned}
&\frac{v_F\sigma_N}\epsilon\Big[\frac2{1+2S+\sigma_N}+\frac2{1+2S-\sigma_N}\Big]\\
&\qquad=\frac{v_F}\epsilon\,\frac{4(1+2S)\sigma_N}{(1+2S)^2-\sigma_N^2} .
\end{aligned}
\end{equation}}
For the axial density the conclusion (\ref{eq:rho5N}) no longer holds: $\G$ contains the LLL projector $(1-\tau)/2$, and $U$ is not a symmetry. In the massless limit
\begin{equation}
\rho^{\rm RTA}_{5,N}=-\frac{E_3B}{\pi^2\epsilon}\,\frac{\sigma_N}{(1+2S)^2-\sigma_N^2}\qquad(N\ge1),
\label{eq:rhoRTA}
\end{equation}
while the LLL gives $\rho^{\rm RTA}_{5,0}=E_3B/[4\pi^2\epsilon(1+S)]$. The rate at which a state of the level $N$ scatters into the chiral LLL depends on its chirality relative to its direction of motion, and the resulting asymmetry of the lifetimes gives each level $N\ge1$ an axial response of the sign opposite to that of the LLL. Each term is smaller than the LLL contribution by a factor of the order of $1/S$, but there are $\nu_B$ of them: for $\nu_B\gg1$ their sum is $-\frac13$ of the LLL term.

{\textit{Derivation of Eq.~(\ref{eq:rhoRTA}).} In Eq.~(\ref{eq:pV-RTAsum}) the vertex is $\langle j|\gamma_5|j\rangle=\varsigma\,{\rm sign}(B)$, and the two Fermi points enter with the sign of the velocity, ${\rm sgn}E_N'=\pm1$. For a level $N\ge1$, with the widths $\epsilon(\frac12+S)\mp\frac12\epsilon\varsigma\sigma_N$,
\begin{equation}
\begin{aligned}
&\sum_\pm(\pm1)\sum_{\varsigma=\pm1}\frac{2\varsigma}{1+2S\mp\varsigma\sigma_N}\\
&\qquad=\frac{8\sigma_N}{(1+2S)^2-\sigma_N^2},
\end{aligned}
\end{equation}
since each Fermi point gives $4\sigma_N/[(1+2S)^2-\sigma_N^2]$. The LLL state, with $\langle\gamma_5\rangle=\mp{\rm sign}(B)$ at $\pm\theta_0$ and the width $\epsilon(1+S)$, gives $-2/(1+S)$ instead. Multiplying by $-E_3B/(8\pi^2\epsilon)$ we obtain $\rho_{5,0}^{\rm RTA}=E_3B/[4\pi^2\epsilon(1+S)]$ and Eq.~(\ref{eq:rhoRTA}); the ratio of the contribution of a level $N\ge1$ to that of the LLL is $-4(1+S)\sigma_N/[(1+2S)^2-\sigma_N^2]\simeq-\sigma_N/S$ for $S\gg1$. For $\nu_B\gg1$, $S\simeq2\nu_B$ and $\sum_{N\ge1}\sigma_N\simeq\frac23\nu_B$, so that the sum over the levels is $-\frac{E_3B}{\pi^2\epsilon}\cdot\frac{1}{24\nu_B}$, while the LLL term is $\frac{E_3B}{\pi^2\epsilon}\cdot\frac1{8\nu_B}$; this is the ratio $-\frac13$.}

\textit{Origin of the sign.} The field increases the occupation at one Fermi point and decreases it at the other one. In the RTA the change of the occupation of a state is proportional to its lifetime $1/(2\Gamma_j)$. At each Fermi point the state of a level $N\ge1$ with the chirality of the LLL state moving in the same direction has the larger width and the smaller change of occupation; the opposite chirality dominates, and the axial charge of the level has the sign opposite to that of the LLL.

\textit{Why the sign is wrong.} This result is an artifact of the RTA. In the massless limit $\gamma_5$ commutes with the Hamiltonian and with the impurity vertex, so that the exact kernel conserves the axial charge, $\Fh[\gamma_5\G]=\gamma_5\G$ (Section~\ref{sec:ladder}). The relaxation-time approximation violates this conservation law: it takes into account the scattering out of a state, whose rate depends on the chirality, but omits the scattering into it (the vertex corrections), which restores the conservation of each chirality{. The kernel with the physical widths replaced by their average over the two degenerate states violates it as well}. The ladder with the physical widths has to be summed over all levels, which is done in the next section.

In other words, in the massless limit a particle scattered out of a state of a given chirality lands in a state of the same chirality, since the scalar impurity does not act on the spinor and $\gamma_5$ commutes with $H_N$. The axial charge removed by the scattering out is returned by the scattering in. The RTA drops the transitions into the states altogether, i.e., it treats every scattering event as a complete return to equilibrium. A kernel with the averaged widths balances the transitions out and in only on average over the two states of a pair, and not for each of them. The correct balance requires the same matrix $\G$ in the widths and in the kernel.

The RTA fails also in another respect. In the massless limit the exact equations have no stationary solution, since the axial charge pumped into the LLL grows without bound (Section~\ref{sec:ladder}), while the RTA gives finite axial densities. It also misses the anomalous part of the current: it keeps only the first term of the ladder, whose sum is $1/(1-q_5)$.

\section{Impurity ladder with the physical widths: all Landau levels}
\label{sec:ladder}

The matrix $\G$ and the field-induced self-energy $\Sh^{(1)<}$ are common to all levels, and the ladder is a single linear equation for the $4\times4$ matrix $\Sh^{(1)<}$, whose kernel contains the scattering between all levels and Fermi points. We construct this kernel and its conserved modes, calculate the axial loss $1-q_5$ at finite $M_N$, and obtain the axial density and the anomalous current.

The derivation has four steps, which give the microscopic form of Eqs.~(\ref{eq:pI-field})--(\ref{eq:pI-cur}) of the Introduction. First, the ladder with matrix widths is written as a linear equation (Section~\ref{sec:ladder}\,A). Second, in the massless limit the axial charge is conserved by the scattering and is pumped by the field into the LLL only, so that no steady state exists (Section~\ref{sec:ladder}\,B). Third, the chirality mixing $M_N\ne0$ makes the axial charge decay, and the fraction $1-q_5$ lost per scattering event is calculated (Section~\ref{sec:ladder}\,C). Fourth, the balance of the pumping and the loss gives the axial density and the current (Section~\ref{sec:ladder}\,D), and the result is written as the heuristic chain (Section~\ref{sec:ladder}\,E).

We recall: $\Fh$ is one rung of the ladder, Eq.~(\ref{eq:Fhat}); $\PP(X)$ is the part of the matrix $X$ that commutes with $\tau$, Eq.~(\ref{eq:PP}); $\Sh^<_d$ is the drive, i.e., the self-energy produced by the particles displaced by the field; $P=P_N(\pm\theta_N)$ is the projector onto the on-shell states at one Fermi point; $\sigma_N$ and $M_N$ are the longitudinal velocity and the chirality-mixing amplitude of the level $N$, Eq.~(\ref{eq:sigmaM}); $\epsilon$ is the disorder width (\ref{eq:eps}); and $S\simeq\sum_{N\ge1}1/\sigma_N$, Eq.~(\ref{eq:S}).

In {Subsections A--E} of this Section {(except the numerical paragraph at the end of E)} the kernel is taken in the pinch approximation, the closed-form results are obtained at the leading order in the amplitudes $M_N$, and all of them are obtained without the splitting (\ref{eq:dHN}) of the degenerate states, which is included in Section~\ref{sec:split}.

In this section the ladder is summed over all occupied Landau levels with the physical width $\G$ of Eq.~(\ref{eq:Gammahat}). All quantities are taken at the Fermi level $\omega=\mu$. Written through the matrices that commute with $\tau$, the width matrix is
\begin{equation}
\G=\frac\epsilon{\sigma_0}\Big[\frac12+S+\Big(\frac{M_0}2+\sum_{N\ge1}\frac{\sigma_0}{\sigma_N}M_N\Big)\gamma_0-\frac12\tau-\frac{M_0}2\gamma_0\tau\Big].
\label{eq:Gammatau}
\end{equation}
This is Eq.~(\ref{eq:Gammahat}) with the LLL projector $(1-\tau)/2$ multiplied out. The coefficient of the unit matrix, $\epsilon(\frac12+S)/\sigma_0$, is the mean width of the two states of a level $N\ge1$ in the massless limit; at finite mass the mean projected width of the pair is $g_0=p_0+p_1M_N$, with the coefficients $p_0$, $p_1$ of the unit matrix and of $\gamma_0$, since $P\gamma_0P=M_NP$ (Appendix~\ref{app:axloss}). The coefficient of $\gamma_0$ is the sum of the chirality-mixing amplitudes of all occupied levels, weighted with their densities of states. The terms with $\tau$ come from the LLL alone and make the widths of the two degenerate states different. The terms with $\gamma_0$ and $\gamma_0\tau$ anticommute with $\gamma_5$, Eq.~(\ref{eq:g5}), and vanish at $M_N=0$, where $\sigma_0=1$ and $\G=\epsilon[\frac12(1-\tau)+S]$.
We denote by $P$ the projector onto the on-shell states at one of the Fermi points $\pm\theta_N$ of the level $N$ (rank two for $N\ge1$; for the LLL it is multiplied by $(1-\tau)/2$ and has rank one), and by $P\G P$ the width matrix on these states.

All traces are evaluated with one rule: every product of $\alpha_3$, $\gamma_0$, $\alpha_1$, $\tau$ other than the unit matrix is traceless. Indeed, these four matrices square to unity, and every such product other than the unit matrix anticommutes with at least one of them, say $Y$, so that $\tr X=\tr(YXY)=-\tr X$.

\subsection{Kernel with a matrix width}

For $N\ge1$ the two degenerate states at a root have different widths and are coupled coherently by $\G$. On the two degenerate states at one Fermi point, $P=P_N(\pm\theta_N)$, the matrix (\ref{eq:Gammatau}) is a $2\times2$ matrix $P\G P$ with the eigenvalues (\ref{eq:widthsN}), denoted below by $\Gamma_j$, $j=1,2$. Near a Fermi point $\Gt^{R,A}\simeq(x\pm iP\G P)^{-1}$ on the range of $P$, with $x=\omega-E_N(\theta)$. If the insertion $Y$ between the two propagators commuted with $P\G P$, the pinch would give $Y(2P\G P)^{-1}$; in general it does not, and the order of the matrices has to be kept. The pinch integral with a matrix width is the solution of a linear matrix equation, the Lyapunov equation,
\begin{equation}
\begin{aligned}
&\int\frac{dx}{2\pi}(x+iP\G P)^{-1}Y(x-iP\G P)^{-1}=\mathcal L_{P\G P}^{-1}(Y),\\
&\mathcal L_{P\G P}(Z)\equiv P\G P\,Z+Z\,P\G P,
\end{aligned}
\label{eq:Lyap}
\end{equation}
where $Y$ and $Z$ are $2\times2$ matrices on the pair, i.e., $Y_{jk}/(\Gamma_j+\Gamma_k)$ in the eigenbasis of $P\G P$, since $\int\frac{dx}{2\pi}[(x+i\Gamma_j)(x-i\Gamma_k)]^{-1}=(\Gamma_j+\Gamma_k)^{-1}$. In the massless limit the eigenstates are the two chirality states, with the widths $\epsilon(\frac12+S)\mp\frac12\epsilon\varsigma\sigma_N$ (Section~\ref{sec:widths}). The off-diagonal elements $j\ne k$ are the coherences between the two degenerate states; they cannot be dropped. The diagonal elements $Z_{jj}$ are the changes of the occupations of the two eigenstates of the width, while the off-diagonal ones describe a field-induced superposition of the two states with the same $N$, $\theta$, and energy.

Since $(x+iP\G P)^{-1}$ is the Fourier transform of $-i\Theta(t)e^{-P\G P t}$,
\begin{equation}
\begin{aligned}
&\int\frac{dx}{2\pi}(x+iP\G P)^{-1}Y(x-iP\G P)^{-1}\\
&\qquad=\int_0^\infty dt\,e^{-P\G P t}\,Y\,e^{-P\G P t},
\end{aligned}
\end{equation}
and the integral of $-\frac{d}{dt}\big(e^{-P\G P t}Ye^{-P\G P t}\big)$ gives Eq.~(\ref{eq:Lyap}) directly. The right-hand side is the stationary density matrix of the two degenerate states fed at the constant rate $Y$: the element $Z_{jk}$ decays at the rate $\Gamma_j+\Gamma_k$. The coherences $Z_{j\ne k}$ are produced whenever the source is not diagonal in the eigenbasis of $P\G P$. This is the case for the chirality at $M_N\ne0$: the eigenstates of $P\G P$ are then tilted with respect to the chirality states by an angle of the order of $M_N$, and $P\gamma_5P$ has off-diagonal elements of the order of $M_N$ in their basis. With the splitting (\ref{eq:dHN}) the degeneracy is lifted and the coherences precess (Section~\ref{sec:split}).

With $d\theta=dx/|E_N'|$ and $2v_F\epsilon/|E_N'|\simeq2\epsilon/\sigma_N$, at the leading pinch order the kernel summed over the levels, the drive, and the self-consistency equation become
\begin{equation}
\begin{aligned}
\Fh[X]&=\sum_{N,\pm}\frac{2\epsilon}{\sigma_N}\PP\big(P\,Z[X]\big),\quad Z[X]\equiv\mathcal L^{-1}_{P\G P}\big(PXP\big),\\
\Sh^<_d&=iE_3n'v_F\epsilon\sum_{N,\pm}(\pm1)\,\PP\big(P(P\G P)^{-1}\big),\\
\Sh^{(1)<}&=\Sh^<_d+\Fh\big[\Sh^{(1)<}\big],
\end{aligned}
\label{eq:kernel}
\end{equation}
where the sums run over the occupied levels and over their two Fermi points, $P=P_N(\pm\theta_N)$, and $(P\G P)^{-1}$ is the inverse on the range of $P$. The ladder contribution to an observable with the vertex $V$ is $\sum_{N,\pm}(v_F\sigma_N)^{-1}\tr\big(V\,Z[\Sh^{(1)<}]\big)$. Here $Z[X]$ is defined separately at every Fermi point $(N,\pm)$, with the projector $P$ and the width matrix $P\G P$ of this point, and it lies in the range of $P$; for the LLL, $\sigma_N$ stands for $\sigma_0$. The readout formula omits the common prefactor of Eq.~(\ref{eq:obs}), $-i|B|/(4\pi^2)\int d\omega$ for $\rho_5$ and $+i|B|/(4\pi^2)\int d\omega$ for $J_3$, which is restored in Eq.~(\ref{eq:pVIa-readout}) below. For a scalar width these expressions reduce to those of Section~\ref{sec:single}.

The three lines are obtained as follows. In $\Fh[X]=2v_F\epsilon\sum_N\int\frac{d\theta}{2\pi}\PP(\Gt^R_NX\Gt^A_N)$ the propagators near a Fermi point are $(x\pm iP\G P)^{-1}$, they act on $PXP$, and the integral over $x$ is Eq.~(\ref{eq:Lyap}) with $Y=PXP$; this gives the first line. The drive is $2v_F\epsilon\sum_N\int\frac{d\theta}{2\pi}\PP$ of $iE_3n'\Gt^RH_N'\Gt^A$, Eq.~(\ref{eq:pV-GdM}), and Eq.~(\ref{eq:pV-RAint}) gives the second line. The third line is Eq.~(\ref{eq:lin}). 

\textit{Meaning of the kernel.} One rung consists of three steps. (1) The matrix $X$ is projected onto the on-shell states of a Fermi point, $PXP$; this is the rate at which the impurities scatter the particles into these states. (2) These states decay with their own matrix width, which gives the change $Z[X]$ of their density matrix. (3) The Born self-energy of this change is summed over all levels and Fermi points with the densities of states $\propto1/\sigma_N$. One rung therefore transfers the response from any Fermi point of any level to any other one, and there is no separate ladder for each level. The drive has the same structure: the field transfers the particles from one Fermi point of a level to the other one, hence the sign $\pm1$, and the change of the occupation of a state is proportional to its lifetime, hence the inverse width.

 For a scalar width $\Gamma$ the drive is $iE_3n'v_F(\epsilon\sigma_N/\Gamma)\alpha_3$, Eq.~(\ref{eq:Sd}).

Because of the reflection symmetry of Section~\ref{sec:SCBA} and of the transposition symmetry, the drive and the solution lie in the two-dimensional subspace spanned by $\alpha_3$ and $\tau\alpha_3$ (Appendix~\ref{app:semi}). Thus the ladder with all levels reduces to a $2\times2$ linear problem; in the massless limit it is written out in Appendix~\ref{app:semi}, Eq.~(\ref{eq:pF-kernel2}).

\textit{Condition for a steady state.} The kernel is symmetric, $\tr(A\Fh[B])=\tr(\Fh[A]B)$, since $\tr(B\mathcal L^{-1}(C))=\tr(\mathcal L^{-1}(B)C)$. The latter follows from the eigenbasis form $Y_{jk}/(\Gamma_j+\Gamma_k)$, which is symmetric in the exchange of the two matrices, while $\PP$ may be dropped under the trace with a matrix that commutes with $\tau$. Consequently, if $X$ is a conserved mode, $\Fh[X]=X$, the projection of Eq.~(\ref{eq:kernel}) onto $X$ eliminates $\Sh^{(1)<}$,
\begin{equation}
\tr\big(X\Sh^{(1)<}\big)-\tr\big(X\Fh[\Sh^{(1)<}]\big)=0=\tr\big(X\Sh^<_d\big):
\label{eq:solvability}
\end{equation}
a stationary solution exists only if the electric field does not pump the conserved quantity. In detail, $\tr(X\Fh[\Sh^{(1)<}])=\tr(\Fh[X]\Sh^{(1)<})=\tr(X\Sh^{(1)<})$, so that the left-hand side of Eq.~(\ref{eq:solvability}) vanishes for any $\Sh^{(1)<}$, and Eq.~(\ref{eq:kernel}) requires $\tr(X\Sh^<_d)=0$. In words: the scattering does not relax a conserved quantity, and in a steady state the field must not inject it. If $\tr(X\Sh^<_d)\ne0$, the conserved quantity grows linearly in time, and no stationary state exists.

\textit{Conservation of the particle number.} One conserved mode is the width itself. Since $P_N(\theta_N)+P_N(-\theta_N)=1+M_N\gamma_0+(\tau\text{-odd})$, the width is $\G=\sum_{N,\pm}(\epsilon/\sigma_N)\PP(P)$, and with $Z[\G]=\frac12P$ this gives the Ward identity $\Fh[\G]=\G$. Indeed, $P\G P\cdot\frac12P+\frac12P\cdot P\G P=P\G P$, and $\Fh[\G]=\sum_{N,\pm}(\epsilon/\sigma_N)\PP(P)=\G$. This is the Ward mode: a shift of the chemical potential, which elastic scattering does not relax. This mode satisfies Eq.~(\ref{eq:solvability}), since $\tr(\G\Sh^<_d)\propto\sum_{N,\pm}(\pm1){\rm rank}P=0$: the field injects no net particles, and the component of $\Sh^{(1)<}$ along $\G$ (a shift of the chemical potential) does not enter the observables.{ Here $\tr\big(\G\,\PP(P(P\G P)^{-1})\big)=\tr\big(P\G P(P\G P)^{-1}\big)={\rm rank}P$ is the number of on-shell states at the Fermi point, and the two Fermi points of a level enter with opposite signs. The amplitude of the Ward mode in $\Sh^{(1)<}$ is fixed by the conservation of the total number of particles.}

\subsection{Massless limit: the axial charge is conserved and is pumped into the LLL}

At $M_N=0$ the chirality $\gamma_5$ commutes with $H_N$ and with $\G$. {In $\G=\epsilon[\frac12(1-\tau)+S]$ only $\tau$ remains, which commutes with $\gamma_5={\rm sign}(B)\tau\alpha_3$. The impurity potential is the unit matrix in the spinor space and does not change the chirality: an impurity scatters a right-handed particle only into right-handed states (of any level) and a left-handed one only into left-handed states.} Then $\gamma_5\G$ restricted to the on-shell states is $\frac12\{P\G P,\gamma_5P\}$, $Z[\gamma_5\G]=\frac12\gamma_5P$, and
\begin{equation}
\Fh[\gamma_5\G]=\gamma_5\G\qquad(M_N\equiv0).
\label{eq:axcons}
\end{equation}
Indeed, since $\gamma_5$ commutes with $P$ and $\G$, $P\gamma_5\G P=\gamma_5P\G P=\frac12\{P\G P,\gamma_5P\}=\mathcal L_{P\G P}(\frac12\gamma_5P)$, and $\Fh[\gamma_5\G]=\sum_{N,\pm}(\epsilon/\sigma_N)\PP(\gamma_5P)=\gamma_5\G$, since $\gamma_5$ commutes with $\tau$. This is the second unit eigenvalue of the kernel: each chirality is conserved separately by the scattering on impurities. The mode $\gamma_5\G$ is a shift of the chemical potentials of the two chiralities in opposite directions, the same in all levels. 

\textit{Pumping.} The projection of the drive onto this mode gives the rate at which the field injects the axial charge,
\begin{equation}
\begin{aligned}
\tr\big(\gamma_5\G\,\Sh^<_d\big)&=iE_3n'v_F\epsilon\sum_{N,\pm}(\pm1)\tr(\gamma_5P)\\
&=-2\,{\rm sign}(B)\,iE_3n'v_F\epsilon .
\end{aligned}
\label{eq:pump}
\end{equation}
Here $\tr\big(\gamma_5\G\,\PP(P(P\G P)^{-1})\big)=\tr\big(\gamma_5P\G P(P\G P)^{-1}\big)=\tr(\gamma_5P)$, the total chirality of the on-shell states at the Fermi point.

It comes from the LLL alone. For $N\ge1$ both chiralities are on shell at each Fermi point and $\tr(\gamma_5P)=0$, while on the LLL $\gamma_5=-{\rm sign}(B)\alpha_3$ gives $\tr(\gamma_5P)=\mp{\rm sign}(B)$ at $\theta=\pm\theta_0$. At a Fermi point of a level $N\ge1$ the field transfers both chiralities equally, and the axial charge does not change. In the LLL the chirality is locked to the direction of motion, and the transfer of particles between the two Fermi points produces the axial charge at the rate $\mathbf E\cdot\mathbf B/(2\pi^2)$ (Appendix~\ref{app:semi}).

The electric field pumps the axial charge into the LLL---this is the chiral anomaly---and nothing relaxes it: the mode $X=\gamma_5\G$ violates Eq.~(\ref{eq:solvability}), and in the massless limit Eq.~(\ref{eq:kernel}) has no stationary solution. The axial density then grows linearly with time; a steady state requires the chirality mixing in the states themselves. The axial density is finite only due to $M_N\ne0$ (and, in the presence of the splitting, due to the chirality-flipping part of the splitting, $\delta\tilde E_N\ne0$, Section~\ref{sec:split}). The scattering between the levels distributes the axial charge injected into the LLL over all occupied levels (the mode $\gamma_5\G$), and in the steady state all of them contribute to $\rho_5$, Eq.~(\ref{eq:main}).

\subsection{Loss of the axial charge per scattering event}

At finite $M_N$ the mass term $C_N(\theta)\gamma_0$ of $H_N$, Eq.~(\ref{eq:HN}), mixes the two chiralities in every on-shell state, so that every scattering event flips the chirality with a small probability. By $P\gamma_0P=M_NP$ the chirality of an on-shell state is $\pm(1-M_N^2)^{1/2}$ instead of $\pm1$ (Appendix~\ref{app:eig}), and the parts of $\G$ with $\gamma_0$ and $\gamma_0\tau$ anticommute with $\gamma_5$; the unit eigenvalue (\ref{eq:axcons}) is shifted to $q_5<1$.

The calculation is a perturbation theory in the amplitudes $M_N$. First we write the axial mode $\hat A_5$ at finite $M_N$. Then its eigenvalue $q_5$ is obtained from the matrix element of the kernel in this mode.

\textit{Axial mode.} Up to $O(M^2)$ the axial mode is
\begin{equation}
\begin{aligned}
\hat A_5&\equiv\sum_{N,\pm}\frac\epsilon{\sigma_N}\PP\big(P\gamma_5P\big)\\
&={\rm sign}(B)\,\tau\alpha_3\,\epsilon\Big[\sigma_0\frac{1-\tau}2+\sum_{N\ge1}\frac{1-M_N^2}{\sigma_N}\Big],
\end{aligned}
\label{eq:A5}
\end{equation}
which reduces to $\gamma_5\G$ at $M_N=0$. The second line of Eq.~(\ref{eq:A5}) is an identity for the matrix defined in the first line. The approximation is in the statement that $\hat A_5$ is the eigenmode of $\Fh$, which holds up to corrections of the order of $M^2$. Like $\gamma_5\G$, it is the Born self-energy of the distribution in which the occupation of every on-shell state is shifted in proportion to its chirality $P\gamma_5P$, by the same amount in all levels (Appendix~\ref{app:semi}). It differs from $\gamma_5\G$ only in that the chiralities of the states are reduced by the mixing.

To derive it for $N\ge1$ we write $H_N=H_5+v_FC_N\gamma_0$ with $[H_5,\gamma_5]=0$ and $\{\gamma_0,\gamma_5\}=0$, which gives $P\gamma_5P=\frac12\gamma_5\big[(1-M_N^2)+H_5/\mu+M_NH_5\gamma_0/\mu\big]$; the $\tau$-even parts of the $H_5$ terms are odd in $\theta$ and cancel between the Fermi points. For the LLL $P\gamma_5P=\mp{\rm sign}(B)\sigma_0P$ at $\theta=\pm\theta_0$, with $\sigma_0^2=1-M_0^2$. The mode (\ref{eq:A5}) is exactly orthogonal to $\G$, $\tr(\hat A_5\G)=0$, and $\Fh[\hat A_5]-\hat A_5=O(M^2)$. The orthogonality follows also from the reflection $X\to(\gamma_0\tau)X(\gamma_0\tau)$ of Section~\ref{sec:SCBA}: $\hat A_5$ is odd and $\G$ is even under it. 

\textit{Eigenvalue.} Since $\Fh$ is symmetric and the orthogonal complement of the Ward mode is invariant, the eigenvalue $q_5$ of the axial mode is given by the Rayleigh quotient up to $O(M^4)$:
\begin{equation}
1-q_5=\frac{\tr(\hat A_5^2)-\tr\big(\hat A_5\Fh[\hat A_5]\big)}{\tr(\hat A_5^2)}+O(M^4).
\label{eq:Rayleigh}
\end{equation}
The numerator is the part of the axial mode that is lost in one rung of the ladder, and the denominator is its norm; thus $1-q_5$ is the fraction of the axial charge lost per scattering event. The Rayleigh quotient $\tr(X\Fh[X])/\tr(X^2)$ is stationary at the eigenvectors of the symmetric operator $\Fh$; a trial vector with an error $\delta=O(M^2)$ gives the eigenvalue with an error $O(\delta^2)=O(M^4)$, which is small compared with $1-q_5=O(M^2)$.
The evaluation (Appendix~\ref{app:axloss}) requires the exact solution of the $2\times2$ Lyapunov problem on each degenerate pair. The off-diagonal elements of $P\hat A_5P$ in the eigenbasis of $P\G P$, of the order of $M_N$, contribute to the loss at the order $M_N^2$, i.e., at the order of the result. The terms of the order $M^0$ cancel (this is the axial conservation), there are no terms linear in $M$, and we obtain
\begin{equation}
\begin{aligned}
1-q_5=\;&\frac{1}{2[(1+S)^2+S^2]}\Big[\,2(1+2S)\sum_{N\ge1}\frac{M_N^2}{\sigma_N}\\
&+(3+2S)M_0^2+\Big(M_0+2\sum_{N\ge1}\frac{M_N}{\sigma_N}\Big)^2\,\Big],
\end{aligned}
\label{eq:q5}
\end{equation}
where $\sigma_0=1$ is set at this order, so that $S=\sum_{N\ge1}1/\sigma_N$. The linear terms are absent, since the conjugation $X\to\gamma_5X\gamma_5$ reverses the signs of all $M_N$ and leaves $\hat A_5$ invariant. 

\textit{Meaning of Eq.~(\ref{eq:q5}).} The quantity $1-q_5$ (the axial loss) is the fraction of the axial charge lost per scattering event. Since every chirality flip changes the axial charge by two units, it is twice the mean probability of the chirality flip. For the LLL alone the backscattering probability is $M_0^2/(1+M_0^2)$, and $1-q=2M_0^2/(1+M_0^2)$. Here $q=q_0$ of Eq.~(\ref{eq:qN}); in the LLL the chirality is locked to the direction of motion, so that a chirality flip is a backscattering. At $S=0$ Eq.~(\ref{eq:q5}) gives $1-q_5=2M_0^2$, which coincides with $1-q_0$ at this order.

The first term in the brackets collects the flips in the levels $N\ge1$, weighted by their density of states $1/\sigma_N$, the second one the flips in the LLL, and the last one is the coherent part, in which the chirality admixtures of different levels add in the scattering amplitude. 

\textit{Origin of the three terms.} In Appendix~\ref{app:axloss} the numerator of Eq.~(\ref{eq:Rayleigh}) is reduced to $4p_0p_2+4p_1^2+2\epsilon^2M_0^2$, where the coefficients $p_i$ are not momenta, $p_0=\epsilon(\frac12+S)$ is the scalar part of $\G$, and $p_2=\epsilon(\frac12M_0^2+\sum_{N\ge1}M_N^2/\sigma_N)$ is the sum of the squared admixtures. The product $4p_0p_2$ gives the first term of Eq.~(\ref{eq:q5}) and the part $(1+2S)M_0^2$ of the second one, and $2\epsilon^2M_0^2$ gives the rest of the second term. The coefficient of $\gamma_0$ in $\G$, $p_1=\epsilon(\frac12M_0+\sum_{N\ge1}M_N/\sigma_N)$, is the chirality-odd part of the width; in it the amplitudes of all levels add with their signs before being squared, which gives the coherent term $4p_1^2$. The denominator, $2\epsilon^2[(1+S)^2+S^2]=\tr(\hat A_5^2)$, is proportional to the axial susceptibility $1+2S$ times the mean width of the states, Eq.~(\ref{eq:meanwidth}).

\textit{Isotropic model.} In the isotropic model all amplitudes of the levels $N\ge1$ are equal to $M_1$, and Eq.~(\ref{eq:q5}) takes the form
\begin{equation}
\big[(1+S)^2+S^2\big](1-q_5)=2M_0^2+S(M_0+M_1)^2+4S^2M_1^2 .
\label{eq:q5iso}
\end{equation}
In the quantum limit the right-hand side is $2M_0^2$, and for many occupied levels, $S\simeq2\nu_B\gg1$, it is dominated by the last term, $16\nu_B^2M_1^2$. One half of this term comes from the coherent part and the other half from the flips in the levels $N\ge1$, i.e., from the last and the first terms in the brackets of Eq.~(\ref{eq:q5}): the chirality-odd part of the width, $p_1\simeq\epsilon SM_1$, and the sum $\sum_{N\ge1}M_N^2/\sigma_N=SM_1^2$ both grow with the number of the occupied levels. The normalization $(1+S)^2+S^2\simeq2S^2$ grows in the same way, and $1-q_5\to2M_1^2$ remains finite.

For equal $M_N=M$ the brackets equal $4M^2[(1+S)^2+S^2]$, and
\begin{equation}
1-q_5=2M^2,
\end{equation}
independent of the structure of the levels: when all on-shell states have the same admixture of the opposite chirality, the distribution of the axial charge over the levels does not affect its loss. The same value holds in the quantum limit and for many levels, Eq.~(\ref{eq:tau5weak}). A kinetic description with the populations of the eigenstates only, i.e., without the coherences of Eq.~(\ref{eq:Lyap}), would not reproduce Eq.~(\ref{eq:q5}).

\subsection{Axial density and electric current}

We now solve the ladder equation (\ref{eq:kernel}) at small $1-q_5$ and insert the solution into the observables. The solution is dominated by one mode, the axial mode $\hat A_5$, since its loss per scattering event is small. The amplitude of this mode follows from the balance of the pumping, Eq.~(\ref{eq:pump}), and the loss, Eq.~(\ref{eq:q5}).

\textit{Enhanced component.} The component of $\Sh^{(1)<}$ along the axial mode is enhanced by the factor $1/(1-q_5)$; all other components and the gradient term give the non-anomalous contribution. In the eigenmodes of the kernel, $\Fh[X_k]=q_kX_k$, the component of $\Sh^{(1)<}$ along $X_k$ is that of the drive divided by $1-q_k$, i.e., multiplied by the sum $1+q_k+q_k^2+\dots$ of the rungs of the ladder. The Ward mode is not excited, $1-q_5=O(M^2)$, and the other $q_k$ are not close to unity.

The gradient term is the RTA current (\ref{eq:JRTA}), of the order of $E_3|B|v_F/(4\pi^2\epsilon)$, i.e., of $\sD E_3$ with the zero-field Drude conductivity $\sD$ of Eq.~(\ref{eq:sigD}) below. The components orthogonal to the axial and Ward modes are not enhanced, since the drive excites, besides the axial mode, only one more eigenmode of $\Fh$, whose eigenvalue does not exceed $0.562$ in the range of parameters checked in Appendix~\ref{app:semi}, Eq.~(\ref{eq:pF-q2}).

\textit{Solution.} At the leading order, with $\tr(\hat A_5\Sh^<_d)=-2\,{\rm sign}(B)iE_3n'v_F\epsilon$ (only the LLL injects) and $\tr(\hat A_5^2)=2\epsilon^2[(1+S)^2+S^2]$,
\begin{equation}
\Sh^{(1)<}=-{\rm sign}(B)\,\frac{iE_3n'v_F}{\epsilon[(1+S)^2+S^2](1-q_5)}\,\hat A_5 .
\label{eq:Sax}
\end{equation}
Indeed, the projection of Eq.~(\ref{eq:kernel}) onto $\hat A_5$, with the symmetry of the kernel and $\Fh[\hat A_5]\simeq q_5\hat A_5$, gives
\begin{equation}
(1-q_5)\tr\big(\hat A_5\Sh^{(1)<}\big)=\tr\big(\hat A_5\Sh^<_d\big),
\end{equation}
and the axial part of the solution is $\hat A_5\tr(\hat A_5\Sh^{(1)<})/\tr(\hat A_5^2)$. At the leading order $\hat A_5=\gamma_5\G$, the projection of the drive is Eq.~(\ref{eq:pump}), and $\tr(\hat A_5^2)=\epsilon^2\tr\{[\frac12(1-\tau)+S]^2\}$ follows from the trace rule. The solution (\ref{eq:Sax}) is the self-energy of a distribution with one chiral chemical potential, common to all levels (Appendix~\ref{app:semi}). 

\textit{Axial density and current.} The observables are obtained from $Z[\hat A_5]=\frac12P\gamma_5P$ and $|E_N'|\simeq v_F\sigma_N$. The axial density counts all on-shell states, $\sum_{N,\pm}\tr(\gamma_5\frac12P\gamma_5P)/(v_F\sigma_N)=(1+2S)/v_F$, while the current is carried by the LLL only, $\sum_\pm\tr(H_0'\frac12P\gamma_5P)/(v_F\sigma_0)=-{\rm sign}(B)$; for $N\ge1$, $\tr(H_N'Z)=E_N'\tr Z=O(M^2)$. 

In words: the change of the density matrix of the on-shell states is proportional to $P\gamma_5P$, i.e., the occupations change in proportion to the chirality. The axial density counts every on-shell state with the square of its chirality and with its density of states. The LLL state at each of the two Fermi points contributes $\frac12$, and the two states of a level $N\ge1$ at each Fermi point contribute $\frac12\cdot2/\sigma_N$, together $1+2S$. In $J_3$ the two states of a level $N\ge1$ have opposite chiralities and the same velocity: the axial mode increases the occupation of one of them and decreases that of the other one by the same amount, and their currents cancel. These levels hold axial charge but carry no anomalous current.

With $\int\frac{d\theta}{2\pi}\Gt^RX\Gt^A\simeq\sum_\pm Z[X]/(v_F\sigma_N)$ the ladder parts of the observables (\ref{eq:obs}) are
\begin{equation}
\begin{aligned}
\rho_5&=-\frac{i|B|}{4\pi^2}\int d\omega\sum_{N,\pm}\frac{\tr\big(\gamma_5Z[\Sh^{(1)<}]\big)}{v_F\sigma_N},\\
J_3&=+\frac{i|B|}{4\pi^2}\int d\omega\sum_{N,\pm}\frac{\tr\big(H_N'Z[\Sh^{(1)<}]\big)}{v_F\sigma_N},
\end{aligned}
\label{eq:pVIa-readout}
\end{equation}
where $\Sh^{(1)<}$ depends on $\omega$ only through $n'(\omega)$. With Eq.~(\ref{eq:obs}) and $\int d\omega\,n'(\omega)=-1$ we arrive at
\begin{equation}
\begin{aligned}
\rho_5&=\frac{E_3B\,(1+2S)}{4\pi^2\epsilon[(1+S)^2+S^2](1-q_5)},\\
J_3&=\frac{E_3|B|v_F}{4\pi^2\epsilon[(1+S)^2+S^2](1-q_5)}=\frac{{\rm sign}(B)v_F}{1+2S}\,\rho_5 .
\end{aligned}
\label{eq:main}
\end{equation}
This is the main closed-form result of the paper. Here $J_3=\sigma_{\rm CME}E_3$ is the anomalous part of the current, i.e., the part enhanced by $1/(1-q_5)$. Equations~(\ref{eq:main})--(\ref{eq:weakexpl}) are obtained at the leading order in $M_N$, in the pinch approximation, and without the splitting of the degenerate states. The non-anomalous (Drude-type) contribution, which dominates at weak field, is obtained in Section~\ref{sec:full}. 

\textit{Meaning of Eq.~(\ref{eq:main}).} The axial density $\rho_5$ is the rate of the anomaly, $\mathbf E\cdot\mathbf B/(2\pi^2)$, times the lifetime of the axial charge. This lifetime is the mean free time divided by the fraction $1-q_5$ lost per scattering event ($\tau_5$ of Eq.~(\ref{eq:heur}) below). Only the part $1/(1+2S)$ of the axial charge, which resides in the LLL, carries the current.

 In the isotropic model, with Eq.~(\ref{eq:q5iso}) and $\epsilon=u_0^2n_{\rm imp}|B|/(4\pi v_F)$,
\begin{equation}
\begin{aligned}
\rho_5&=\frac{{\rm sign}(B)v_FE_3}{\pi u_0^2n_{\rm imp}}\,\frac{1+2S}{2M_0^2+S(M_0+M_1)^2+4S^2M_1^2},\\
J_3&=\frac{v_F^2E_3}{\pi u_0^2n_{\rm imp}}\,\frac1{2M_0^2+S(M_0+M_1)^2+4S^2M_1^2},
\end{aligned}
\label{eq:mainiso}
\end{equation}
where, in terms of the parameters of the model,
\begin{equation}
\begin{aligned}
S&\simeq\sum_{1\le N\le\mu^2/(2|B|v_\perp^2)}\Big(1-\frac{2|B|v_\perp^2N}{\mu^2}\Big)^{-1/2},\\
M_0&\simeq\frac{v_Fm}{\mu}+\frac{\mu}{2v_F}\Big(1-\frac{v_F^2m^2}{\mu^2}\Big)+\frac{v_\perp^2|B|}{2v_F\mu},\\
M_1&\simeq\frac{v_Fm}{\mu}+\frac{\mu}{2v_F}\Big(1-\frac{v_F^2m^2}{\mu^2}\Big).
\end{aligned}
\label{eq:mainisoexpl}
\end{equation}
If the ratio $r_\perp$ of the transverse and longitudinal Wilson terms differs from its isotropic value, $r_\perp\ne v_\perp^2/v_F^2$, the amplitudes are given by Eq.~(\ref{eq:MN}), and $1-q_5$ by Eq.~(\ref{eq:q5}).

In Eq.~(\ref{eq:mainiso}), at given $\mu$, the strength of disorder enters only through the overall factor $1/(u_0^2n_{\rm imp})$, and the magnetic field only through the number $S$ of the occupied levels weighted with their inverse longitudinal velocities and through $M_0$. The axial charge is injected only into the LLL, but it is shared by all occupied levels and relaxes through the chirality flips in all of them. Every level contributes to $\rho_5$ with the same sign; the opposite sign of Eq.~(\ref{eq:rhoRTA}) is an artifact of the relaxation-time approximation. The sharing is a result of the ladder, in which every rung transfers the axial charge between all levels.

\textit{Limits.} For the LLL alone ($S=0$) $1-q_5=2M_0^2$, and Eq.~(\ref{eq:main}) reproduces the leading terms of Eq.~(\ref{eq:singleres}), i.e., the result of Ref.~\cite{BZZ_CA}. The factors $1-M_0^2$ of Eq.~(\ref{eq:singleres}) are of the next order in $M_0$, which is not kept here.

In the quantum limit Eq.~(\ref{eq:mainiso}) with $S=0$ gives $J_3/E_3=v_F^2/(2\pi u_0^2n_{\rm imp}M_0^2)$: the Landau degeneracy $|B|$ of the LLL in Eq.~(\ref{eq:main}) cancels against its width $\epsilon\propto|B|$, Eq.~(\ref{eq:eps}), and the field enters only through $M_0$ and $\mu(B)$. This agrees with Ref.~\cite{Lu2015}, where for short-range impurities the conductivity in the quantum limit is set by the Fermi velocity and not by the Landau degeneracy.

In the continuum limit with many occupied levels, $\nu_B\gg1$, and equal $M_N=M$ we have $S\simeq2\nu_B$, $1-q_5=2M^2$, and
\begin{equation}
\frac{J_3}{E_3}\simeq\frac{|B|v_F}{64\pi^2\epsilon M^2\nu_B^2}\propto B^2,\qquad\rho_5\simeq\frac{E_3B}{16\pi^2\epsilon M^2\nu_B}\propto B,
\label{eq:weak}
\end{equation}
since $\epsilon\propto|B|$ and $\nu_B\propto|B|^{-1}$. For many levels $(1+S)^2+S^2\simeq8\nu_B^2$, and the mean width $\epsilon[(1+S)^2+S^2]/(1+2S)\simeq2\nu_B\epsilon$, Eq.~(\ref{eq:meanwidth}), tends to the zero-field width (\ref{eq:width0}), which does not depend on $B$, and neither does the lifetime of the axial charge. Then $\rho_5$, the anomaly rate $\propto B$ times this lifetime, is $\propto B$. The share of the LLL in the axial charge is $1/(1+2S)\simeq1/(4\nu_B)\propto|B|$, and therefore $J_3\propto B^2$. In the isotropic model $M=M_1$, and in terms of the parameters of the model
\begin{equation}
\begin{aligned}
\frac{J_3}{E_3}&\simeq\frac{v_F^2v_\perp^4B^2}{4\pi u_0^2n_{\rm imp}\,\mu^2\big(v_Fm+(\mu^2-v_F^2m^2)/2v_F\big)^2},\\
\rho_5&\simeq\frac{v_Fv_\perp^2E_3B}{2\pi u_0^2n_{\rm imp}\big(v_Fm+(\mu^2-v_F^2m^2)/2v_F\big)^2}.
\end{aligned}
\label{eq:weakexpl}
\end{equation}
This is the positive magnetoconductivity (negative magnetoresistance) of the semiclassical regime{ in the model without the splitting term. The condition (\ref{eq:splitcond}) ensures only that the splitting does not add to the axial loss; even where it holds, the splitting reduces the coupling of the axial mode to the electric field and to the current, for \ZrTe{} by a factor of about two {at the fields at which the axial mode is isolated} (Table~\ref{tab:weak})}. Between the quantum limit and the semiclassical regime, where the Landau levels are resolved, the splitting of the degenerate states may violate this condition, and the levels $N\ge1$ lose their axial charge faster (Section~\ref{sec:split}).

\subsection{Chiral chemical potential and the relaxation time}

In this subsection the result (\ref{eq:main}) is compared with the heuristic chain (\ref{eq:chain1}), (\ref{eq:chain2}). The two coincide if the axial susceptibility $\chi$ and the relaxation time $\tau_5$ are given by Eqs.~(\ref{eq:chi}) and (\ref{eq:heur}) below. We first define $\chi$, the chiral chemical potential $\mu_5$, and $\tau_5$, then explain their meaning, and then consider the limits of strong and weak field.

Equation~(\ref{eq:main}) can be rewritten identically in the form of the heuristic chain (\ref{eq:chain1}), (\ref{eq:chain2}).{ Since $B/(2\pi^2\chi)={\rm sign}(B)v_F/(1+2S)$ with the $\chi$ of Eq.~(\ref{eq:chi}) below, the relation between $J_3$ and $\rho_5$ in Eq.~(\ref{eq:main}) coincides with $\rho_5=\chi\mu_5$, $J_3=\mu_5B/(2\pi^2)$, where $\mu_5$ is the chiral chemical potential, and the relation between $\rho_5$ and the fields defines $\tau_5$ by Eq.~(\ref{eq:chain1}). This rewriting alone is only a change of notation. The physical content is that the quantities defined in this way have an independent meaning: $\chi$ is the axial susceptibility of the quasiparticles at the Fermi level, and $\tau_5$ is the mean free time divided by the fraction of the axial charge lost per scattering event.}

We define the relaxation time $\tau_5$ by Eq.~(\ref{eq:chain1}) and the chiral chemical potential by $\mu_5=\rho_5/\chi(B)$, with
\begin{equation}
\begin{aligned}
\chi(B)&=\frac{|B|}{2\pi^2v_F}(1+2S)\\
&\simeq\frac{|B|}{2\pi^2v_F}\Big[1+2\!\!\sum_{1\le N\le\nu_B}\Big(1-\frac{2|B|v_\perp^2N}{\mu^2}\Big)^{-1/2}\Big].
\end{aligned}
\label{eq:chi}
\end{equation}
This is the axial susceptibility of the quasiparticles at the Fermi level in all occupied Landau levels (Appendix~\ref{app:semi}) at the leading order in $M_N$; the complete expression of Appendix~\ref{app:semi} contains $\sigma_0$ instead of 1 and the factors $1-M_N^2$. The LLL contributes $|B|/(2\pi^2v_F)$, and in the massless limit each level $N\ge1$, with two chiral states at each Fermi point, contributes $|B|/(\pi^2v_F\sigma_N)$.

\textit{Meaning of $\chi$.} If the right-handed states are filled up to $\mu+\mu_5$ and the left-handed ones up to $\mu-\mu_5$, the density of the former grows by $\frac12g\mu_5$ and that of the latter decreases by $\frac12g\mu_5$, where $g$ is the density of states of both chiralities; hence $\rho_5=g\mu_5$. At the leading order in $M_N$ every on-shell state has the chirality $\pm1$, and $\chi$ is the total density of states at the Fermi level: a state at a Fermi point of the level $N$ contributes the one-dimensional density of states $1/(2\pi v_F\sigma_N)$ times the Landau degeneracy $|B|/(2\pi)$; the LLL has one state at each of its two Fermi points, and a level $N\ge1$ has two,
\begin{equation}
\chi=\frac{|B|}{2\pi}\Big[\frac{2}{2\pi v_F}+\sum_{N\ge1}\frac{2\cdot2}{2\pi v_F\sigma_N}\Big],
\end{equation}
which is Eq.~(\ref{eq:chi}).

For many levels it tends to $\mu^2/(\pi^2v_Fv_\perp^2)$, the density of states of the two anisotropic Weyl cones. The peaks at the thresholds, $\sigma_N\to0$, are cut off by the self-consistent widths in the numerical solution. Then Eq.~(\ref{eq:main}) takes the form
\begin{equation}
\begin{aligned}
&\rho_5=\frac{\mathbf E\cdot\mathbf B}{2\pi^2}\tau_5,\qquad\mathbf J=\frac{\mu_5}{2\pi^2}\mathbf B,\\
&\tau_5=\frac{1+2S}{2\epsilon[(1+S)^2+S^2](1-q_5)}\\
&{=}\frac{4\pi v_F\mu^2}{u_0^2n_{\rm imp}|B|}\Big[1+2\sum_N\Big(1-\frac{2|B|v_\perp^2N}{\mu^2}\Big)^{-1/2}\Big]\\
&\ \times\bigg\{2\Big[1+2\sum_N\Big(1-\frac{2|B|v_\perp^2N}{\mu^2}\Big)^{-1/2}\Big]\\
&\quad\times\sum_N\frac{\big(v_Fm+\frac{\mu^2-v_F^2m^2}{2v_F}-(v_\perp^2/v_F^2-r_\perp)v_F|B|N\big)^2}{\big(1-2|B|v_\perp^2N/\mu^2\big)^{1/2}}\\
&\ +\Big[3+2\sum_N\Big(1-\frac{2|B|v_\perp^2N}{\mu^2}\Big)^{-1/2}\Big]\\
&\quad\times\Big(v_Fm+\frac{\mu^2-v_F^2m^2}{2v_F}+\frac{r_\perp v_F|B|}2\Big)^2\\
&\ +\Big[v_Fm+\frac{\mu^2-v_F^2m^2}{2v_F}+\frac{r_\perp v_F|B|}2\\
&\ {+}2\sum_N\frac{v_Fm+\frac{\mu^2-v_F^2m^2}{2v_F}{-}(v_\perp^2/v_F^2-r_\perp)v_F|B|N}{\big(1-2|B|v_\perp^2N/\mu^2\big)^{1/2}}\Big]^2\bigg\}^{-1}.
\end{aligned}
\label{eq:heur}
\end{equation}
Here and in Eq.~(\ref{eq:heurexpl}) all sums run over the occupied levels $1\le N\le\mu^2/(2|B|v_\perp^2)$. The last form is written through the parameters of the model only: the strength of disorder $u_0^2n_{\rm imp}$, the Fermi velocities $v_F$ and $v_\perp$, the mass parameter $m$ ($v_Fm$ is the Dirac mass), the ratio $r_\perp$ of the Wilson terms, Eq.~(\ref{eq:rperp}), the chemical potential $\mu$, and the field $B$. It follows from Eqs.~(\ref{eq:eps}), (\ref{eq:S}), (\ref{eq:q5}), and (\ref{eq:MN}) at the leading order in $M_N$, where $\sigma_0=1$ and $\sigma_N=(1-2|B|v_\perp^2N/\mu^2)^{1/2}$. The curly bracket is $2\mu^2[(1+S)^2+S^2](1-q_5)$, with $\mu M_N$ written through the parameters by Eq.~(\ref{eq:MN}).

\textit{Meaning of the chain.} The first relation in the first line of Eq.~(\ref{eq:heur}) is the balance (\ref{eq:pI-balance}) of the axial charge in the steady state, $d\rho_5/dt=0$. The rate $\mathbf E\cdot\mathbf B/(2\pi^2)$ is the pumping of the LLL: $\theta=p_z-E_3t$ transfers $|E_3|/(2\pi)$ states per unit length and time at each of the two Fermi points, which carry opposite chiralities, so that
\begin{equation}
\Big|\frac{d\rho_5}{dt}\Big|=2\cdot\frac{|E_3|}{2\pi}\cdot\frac{|B|}{2\pi}=\frac{|E_3B|}{2\pi^2},
\end{equation}
with the sign of $\mathbf E\cdot\mathbf B$, Eq.~(\ref{eq:pump}). The current is also carried by the LLL alone: its two Fermi points are filled up to $\mu\pm\mu_5$, which gives the current $2\mu_5/(2\pi)$ per one-dimensional channel, times $|B|/(2\pi)$ channels per unit area, together $\frac{2\mu_5}{2\pi}\cdot\frac{B}{2\pi}$ (Appendix~\ref{app:semi}). In the levels $N\ge1$ both chiralities move in both directions, and their $\mu_5$ produces no current.

In the isotropic model, $r_\perp=v_\perp^2/v_F^2$, the amplitudes of all levels $N\ge1$ coincide, {Eq.~(\ref{eq:mainisoexpl})}, and the relaxation time and the chiral chemical potential are
\begin{equation}
\begin{aligned}
\tau_5&=\frac{2\pi v_F\mu^2}{u_0^2n_{\rm imp}|B|}\Big[1+2\sum_N\Big(1-\frac{2|B|v_\perp^2N}{\mu^2}\Big)^{-1/2}\Big]\\
&\ \times\bigg\{2\Big(v_Fm+\frac{\mu^2-v_F^2m^2}{2v_F}+\frac{v_\perp^2|B|}{2v_F}\Big)^2\\
&\quad+\Big(2v_Fm+\frac{\mu^2-v_F^2m^2}{v_F}+\frac{v_\perp^2|B|}{2v_F}\Big)^2\\
&\qquad\times\sum_N\Big(1-\frac{2|B|v_\perp^2N}{\mu^2}\Big)^{-1/2}\\
&\quad+4\Big(v_Fm+\frac{\mu^2-v_F^2m^2}{2v_F}\Big)^2\\
&\qquad\times\Big[\sum_N\Big(1-\frac{2|B|v_\perp^2N}{\mu^2}\Big)^{-1/2}\Big]^2\bigg\}^{-1},\\
\mu_5&=\frac{{\rm sign}(B)\,v_FE_3\,\tau_5}{1+2\sum_N\big(1-2|B|v_\perp^2N/\mu^2\big)^{-1/2}} .
\end{aligned}
\label{eq:heurexpl}
\end{equation}
The last relation, $\mu_5=\rho_5/\chi$, holds also for $r_\perp\ne v_\perp^2/v_F^2$ with $\tau_5$ of Eq.~(\ref{eq:heur}). In these expressions $v_Fm+(\mu^2-v_F^2m^2)/(2v_F)$ is the sum of the Dirac mass and of the lattice contribution to the chirality mixing, the terms with $|B|$ come from the transverse Wilson term, and $1+2\sum_N(1-2|B|v_\perp^2N/\mu^2)^{-1/2}$ is the density of states at the Fermi level in units of that of the LLL.

{With the susceptibility (\ref{eq:chi}) the anomalous conductivity $\sigma_{\rm CME}=B^2\tau_5/(4\pi^4\chi)$ has the form that was obtained for massless fermions in Ref.~\cite{Kaushik2017} and, from the Boltzmann equation with Landau levels, in Ref.~\cite{Deng2019}. In these works the chirality relaxation time is a phenomenological parameter, while here $\tau_5$ is given by Eq.~(\ref{eq:heur}). At weak field the same form, with $\tau_5$ calculated from the impurity ladder, was obtained in Refs.~\cite{Burkov2014,Burkov2015}.}

\textit{Meaning of $\tau_5$.} In Eq.~(\ref{eq:heur}) the combination
\begin{equation}
\epsilon\,\frac{(1+S)^2+S^2}{1+2S}=\frac{\epsilon(1+S)\cdot1+\epsilon(\frac12+S)\cdot2S}{1+2S}
\label{eq:meanwidth}
\end{equation}
is the mean width of the states at the Fermi level weighted with their contributions to $\chi(B)$: in the massless limit the LLL state has the width $\epsilon(1+S)$, and the mean width of the two states of a level $N\ge1$ is $\epsilon(\frac12+S)$. Thus the chirality relaxation time is the mean free time (the inverse of twice the mean width) divided by the axial loss $1-q_5$ per scattering event. In formulas, with the mean free time $\tau_q=(1+2S)/\{2\epsilon[(1+S)^2+S^2]\}$, which at zero field becomes the quasiparticle lifetime $\tau_q$ of Eq.~(\ref{eq:sigD}) below,
\begin{equation}
\tau_5=\frac{\tau_q}{1-q_5}:
\label{eq:pVIb-tau5tauq}
\end{equation}
a quasiparticle is scattered, on average, $1/(1-q_5)$ times before its chirality is lost. The time $\tau_5$ is long compared with the mean free time only when the loss per event is small, i.e., when the amplitudes $M_N$ (and the splitting of Section~\ref{sec:split}) are small. In the massless limit $\tau_5\to\infty$, and there is no steady state; for $1-q_5\sim1$, $\tau_5\sim\tau_q$, and the anomalous current is not enhanced.

We stress that $\tau_5$ is defined here by the balance relation (\ref{eq:chain1}) of the steady state. As in Ref.~\cite{BZZ_CA}, it may be identified with a physical decay time of the axial charge only at the stated leading order, in $1-q_5\ll1$ and in $M_N$, where the axial mode is the only slow mode of the kernel and the remaining modes relax within a few scattering events. Beyond this order (and in the presence of the splitting, Section~\ref{sec:split}) $\tau_5$ is the anomaly-balance time and not a decay rate.

The mean width grows from $u_0^2n_{\rm imp}|B|/(4\pi v_F)$ in the quantum limit to $u_0^2n_{\rm imp}\mu^2/(4\pi v_Fv_\perp^2)$ for many levels (these are the two limiting values; in between the dependence on $B$ is not monotonic, since $\epsilon\propto|B|$, while every occupied level adds its contribution, which is large near its threshold).

\textit{Meaning of $\mu_5$.} We stress that the chiral chemical potential is not introduced as an equilibrium quantity: the three relations (\ref{eq:heur}) follow from the Keldysh calculation, and $\chi(B)$ and $\tau_5$ are obtained in terms of the microscopic parameters. Nevertheless, $\mu_5$ is not merely a bookkeeping parameter. In Appendix~\ref{app:semi} we show that at the leading order in $1/(1-q_5)$ the steady state is a semi-equilibrium state: the field-induced part of the lesser Green function is that of the generalized Gibbs state with the partition function $\Xi={\rm Tr}\exp[-\beta(\hat H-\mu\hat{\mathcal N}-\mu_5\hat N_5)]$ ($\beta=1/T$ is the inverse temperature and $\hat{\mathcal N}$ the number of particles), with one and the same $\mu_5$ for all levels and both Fermi points. Here $\hat N_5$ is the axial charge of the quasiparticles, i.e., the band-diagonal part of the chirality, which commutes with the Hamiltonian and is violated by the impurities only through the chirality flips.

The right-handed and left-handed quasiparticles at the Fermi level are filled up to the energies $\mu+\mu_5$ and $\mu-\mu_5$, while the Fermi sea remains in equilibrium. This is exact at $M_N\to0$; at finite $M_N$ the chiralities of the quasiparticles are $\pm\sigma_0$ in the LLL and $\pm(1-M_N^2)^{1/2}$ in the levels $N\ge1$ (Appendix~\ref{app:semi}). In this state $\rho_5=-\partial\Omega/\partial\mu_5=\chi\mu_5$ ($\Omega$ is the grand potential) with exactly the $\chi$ of Eq.~(\ref{eq:chi}), and $\mathbf J=\mu_5\mathbf B/(2\pi^2)$ holds identically. The chiral chemical potential is thus a parameter of the nonequilibrium distribution of the quasiparticles at the Fermi level rather than a thermodynamic variable; in the equilibrium state of $H_N-\mu_5\gamma_5$ the current vanishes~\cite{Valgushev2015,Zubkov2016,Banerjee2021}. The state is maintained by the electric field, and $\mu_5$ is fixed by the balance (\ref{eq:pI-balance}).

\textit{Limits of strong and weak field.} In the quantum limit, $\chi=|B|/(2\pi^2v_F)$ and $\tau_5=1/(4M_0^2\epsilon)=\pi v_F/(u_0^2n_{\rm imp}|B|M_0^2)$, the response time of Ref.~\cite{BZZ_CA} at the leading order in $M_0$.

For many levels, $\nu_B\gg1$, the susceptibility approaches its zero-field value, $\chi\to\mu^2/(\pi^2v_Fv_\perp^2)$, the mean width (\ref{eq:meanwidth}) approaches the zero-field width $2\nu_B\epsilon$ of Eq.~(\ref{eq:width0}), and for equal $M_N=M$
\begin{equation}
\begin{aligned}
\sigma_{\rm CME}&\simeq\frac{v_Fv_\perp^2B^2}{4\pi^2\mu^2}\tau_5,\\
\tau_5&\simeq\frac1{4M^2\cdot2\nu_B\epsilon}\\
&=\frac{\pi v_Fv_\perp^2}{u_0^2n_{\rm imp}\big(v_Fm+(\mu^2-v_F^2m^2)/2v_F\big)^2},
\end{aligned}
\label{eq:tau5weak}
\end{equation}
where the last form refers to the isotropic model, $M=M_1$. This is the semiclassical formula (\ref{eq:B2})~\cite{Son2013,Burkov2014}, with $v_F^3\to v_Fv_\perp^2$ for the uniaxial cone, with the chirality relaxation time determined by the axial loss $2M^2$ per elastic scattering event.{ In Eq.~(\ref{eq:pVIb-tau5tauq}) the two limits are $\tau_q=1/(2\epsilon)$, $1-q_5=2M_0^2$ in the quantum limit and $\tau_q=1/(4\nu_B\epsilon)$, $1-q_5=2M^2$ for many levels. In the first case $\tau_5\propto1/|B|$, since the number of the final states of the scattering, the Landau degeneracy, grows with the field; $\chi\propto|B|$ for the same reason, and $\sigma_{\rm CME}=v_F|B|\tau_5/(2\pi^2)$ depends on the field only through $M_0$ and $\mu(B)$. In the second case $\tau_5$ and $\chi$ do not depend on the field, and $\sigma_{\rm CME}\propto B^2$: one factor $B$ comes from the pumping rate and the other one from the current (\ref{eq:chain2}).} Equation~(\ref{eq:main}) therefore interpolates between the semiclassical regime and the quantum limit, and confirms that the two regimes describe one and the same transport coefficient. Between these two regimes the splitting of the degenerate states has to be taken into account{, and for the coefficient of the $B^2$ law also in the semiclassical regime (Table~\ref{tab:weak})}.

{\textit{Comparison with earlier ladder calculations.} At weak field the impurity ladder was summed in Refs.~\cite{Burkov2014,Burkov2015,FuWangShen2020}. In Refs.~\cite{Burkov2014,Burkov2015} only the two slow modes are kept in the ladder, the total and the axial charge densities. The coefficient of the $B^2$ law obtained there is the same as in Eq.~(\ref{eq:tau5weak}); the relaxation time is calculated for other models. In Ref.~\cite{FuWangShen2020} the electric current is included in the ladder as well. Without the Wilson terms, $M=v_Fm/\mu$, the axial loss $1-q_5=2M^2$ agrees at the leading order with the axial relaxation rate obtained there for scalar impurities, but the coefficient of the $B^2$ law, expressed through the decay rate of the axial charge, is larger than in Eq.~(\ref{eq:tau5weak}) by the factor $9/4$. The difference comes from the self-energy: in Ref.~\cite{FuWangShen2020} its dependence on the magnetic field is neglected. The width (\ref{eq:Gammahat}) contains the LLL term $\frac12\epsilon(1-\tau)$, whose spin-dependent part $-\frac12\epsilon\tau$ is linear in $B$, since $\epsilon\propto|B|$. This part is small compared with the total width, but when the current is included in the ladder, it is required by the Ward identity $\Fh[\G]=\G$, Eq.~(\ref{eq:WardSCBA}), and at zero mass by the conservation of the axial charge, Eq.~(\ref{eq:axcons}): in a calculation with Landau levels, scalar point impurities, and no Wilson terms, the width taken at $B=0$ gives an axial loss $1-q_5\neq0$ at zero mass and a coefficient of the $B^2$ law larger by the factor 2.26--2.29, while the self-consistent width gives $1-q_5=0$ at zero mass and the coefficient of Eq.~(\ref{eq:B2}). With it, the complete ladder reproduces the semiclassical formula (\ref{eq:B2}){ in the model without the splitting term of the next subsection}{ (at the leading order in $M_N$ and $\Gamma/\mu$; numerically within 25\%, Table~\ref{tab:weak})}.}

{\textit{Numerical weak-field coefficient.} We extracted the coefficient of the $B^2$ law from the finite-width ladder of Section~\ref{sec:full} for the parameters of \ZrTe{} (Table~\ref{tab:input}) at $T=0$ {and eleven fields between 0.05 and 0.6~T (0.05, 0.075, 0.1, 0.15, \dots, 0.4, 0.5, 0.6~T), where {5--114 levels are occupied (the levels $N=0$--51, 0--79, 0--113 at 0.05~T and $N=0$--4, 0--6, 0--9 at 0.6~T for $\mu_0=9$, 11, 13~meV)}}. The conductivity was decomposed into the contribution of the slow axial mode of the kernel, the anomalous part, and the rest (Section~\ref{sec:pinchacc}){, with the spectral test used there: the axial group is the real eigenvalue or the complex pair with the largest overlap with the trial vector $\gamma_5\G$, a pair is summed, and the pole term is attributed to the axial mode only where the group is isolated, $d_{\rm iso}>1$, Eq.~(\ref{eq:diso}). The coefficients are the averages of the pole term divided by $B^2$ over the fields at which the group is isolated both with and without the splitting term}. The rest, $\sigma_{zz}/\sigma(0)-1$ minus the anomalous part, oscillates, and {the median of} its ratio to $B^2$ {is given}. The results are collected in Table~\ref{tab:weak}. (i) Without the splitting term $-v_Fb_W\tau\gamma_0$ of Eq.~(\ref{eq:dHN}), with all other terms kept, the axial mode is isolated at all fields, its coefficient is {approximately constant over the fields at which the mode is isolated also with the splitting (within 1\% for $\mu_0=9$ and 13~meV and 2\% for 11~meV; for 9~meV it falls by 11\% between 0.3 and 0.6~T)}, and it agrees with Eq.~(\ref{eq:tau5weak}) within 25\% for $\mu_0=9$--13~meV; the deviation is of the order of the corrections in $\Gamma/\mu$ and in $M^2$ neglected in the closed form. (ii) {With the splitting term, for $\mu_0=11$ and 13~meV the axial mode remains isolated at all eleven fields, and its coefficient is reduced to 0.50--0.53 and 0.47--0.50 of the value without the splitting, independently of $B$ down to 0.05~T. For $\mu_0=9$~meV the mode is isolated only up to 0.3~T (ratio 0.50--0.56); at 0.35--0.6~T it is not, and at 0.6~T it is a complex pair, so that no anomalous coefficient is defined there. The distance $1-q_5$ of the axial eigenvalue from the pole is the same with and without the splitting at the weakest fields (within 1\% up to 0.1~T) and grows with the field roughly as $B^2$: for $\mu_0=11$ and 13~meV by 5\% and 3\% at 0.3~T and by 19\% and 12\% at 0.6~T. {The relation of $1-q_5$ to the relaxation rate requires the assumptions of Eq.~(\ref{eq:tau5weak}).} The reduction of the coefficient at the weakest fields therefore does not come from a {larger distance from the pole}, but} from the coupling of the mode to the source and to the current, which changes at first order in the splitting term (a reversal of its sign raises the coefficient by the factor 1.66 instead). Since the splitting and the level spacing are both proportional to $B$, this effect does not vanish as $B$ decreases {down to 0.05~T, where {52--114} levels are occupied; below this field it} was not computed. (iii) The non-anomalous part has a negative $B^2$ coefficient of a comparable size, a weak-field positive magnetoresistance of the kind found for point-like impurities in Ref.~\cite{Knoll2020}; it is less accurate because of the oscillations. For \ZrTe{} the closed form (\ref{eq:tau5weak}) therefore gives the relaxation time of the axial charge {at the weakest fields}, but overestimates the anomalous coefficient by about a factor of two at the fields of the measurement, and the net weak-field magnetoconductance is the small difference of two terms. In the comparison with the experiment the full ladder is used, and these results enter it directly.}

{\begin{table*}[t]
\caption{Coefficient of $B^2$ of the longitudinal conductivity of a homogeneous region at $T=0$, from the finite-width ladder at {0.05--0.6~T (eleven fields)}, in units of $\sigma(0)$~T$^{-2}$, $2\Delta=6$~meV. ``Closed form'': Eq.~(\ref{eq:tau5weak}) with $M=M_1$. ``Anomalous'': {pole term of the isolated axial group, averaged over the fields at which it is isolated with and without the splitting term (their number is given; range in brackets)}; ``rest'': the remainder {(median over the fields)}. ``No splitting'': the splitting term $-v_Fb_W\tau\gamma_0$ omitted; ``full'': the model of the paper. {$1-q_5$: distance of the axial eigenvalue from the dc pole, at 0.05, 0.3, and 0.6~T ($^*$not isolated).}}
\label{tab:weak}
\centering\small
{\begin{tabular}{@{}lccc@{}}
\toprule
$\mu_0$ (meV) & 9 & 11 & 13\\
\midrule
isolated fields (of 11) & 7 (0.05--0.3~T) & 11 & 11\\
closed form & 0.061 & 0.040 & 0.029\\
anomalous, no splitting & 0.076 & 0.043 & 0.027\\
anomalous, full & 0.041 (0.038--0.043) & {0.022} (0.022--0.023) & 0.013 (0.013--0.014)\\
ratio full / no splitting & 0.50--0.56 & 0.50--0.53 & 0.47--0.50\\
rest, no splitting & $-0.06$ & $-0.024$ & $-0.011$\\
rest, full & $-0.03$ & $-0.014$ & $-0.005$\\
$1-q_5$, no splitting & 0.23 & 0.18 & 0.15\\
$1-q_5$, full, 0.05 / 0.3 / 0.6~T & 0.23 / 0.26 / 0.40$^*$ & 0.18 / 0.19 / 0.21 & 0.15 / 0.15 / 0.16\\
\bottomrule
\end{tabular}}
\end{table*}}

\subsection{Splitting of the degenerate states}
\label{sec:split}

The transverse Wilson term splits the degenerate states of the levels $N\ge1$ and flips their chirality (Section~\ref{sec:zeeman}). When the Landau levels are resolved, the splitting can make the loss of the axial charge in these levels of the order of unity even at small $M_N$. In this subsection the splitting is included in the kernel, the loss that it causes is calculated for one pair of states, Eqs.~(\ref{eq:retain}), (\ref{eq:retainZ}), and {a sufficient condition is found under which its contribution to the axial loss can be neglected}, Eq.~(\ref{eq:splitcond}).

The results (\ref{eq:q5})--(\ref{eq:heur}) neglect the splitting term $-v_Fb_W\tau\gamma_0$ of Eq.~(\ref{eq:dHN}), $b_W=r_\perp|B|/2$. On the degenerate pair at a Fermi point this term is the $2\times2$ Hamiltonian $h$ of Eq.~(\ref{eq:hpair}). In the chirality basis of the pair ($P\gamma_5P=\sqrt{1-M_N^2}\,s_z$, Eq.~(\ref{eq:pairproj}); $s_x$, $s_y$, $s_z$ are the Pauli matrices of the pair, and $s_z=\pm1$ are its two chirality states) its part $-\frac12\delta\tilde E_Ns_x$ flips the chirality, while $h_Ns_z$ shifts the energies of the two chirality states in opposite directions. Between two scattering events the chirality of the pair rotates under the action of $h$. The angle of the rotation, of the order of the splitting times the mean free time, need not be small, and $h$ has to be included in the on-shell propagator exactly.

\textit{Pinch integral with the splitting.} With this term, the on-shell propagator of the pair at a Fermi point is $(x-K)^{-1}$, $K=h-iP\G P$ (a $2\times2$ matrix), where $h$ is the pair Hamiltonian (\ref{eq:hpair}) and $x=\omega-E_N(\theta)$, as in Section~\ref{sec:single}; $(x-K^\dagger)^{-1}$ is the advanced propagator. Let $Z$ solve $i(KZ-ZK^\dagger)=Y$, i.e.,
\begin{equation}
\mathcal L_{P\G P}(Z)+i[h,Z]=Y .
\label{eq:Lyapsplit}
\end{equation}
Here $\mathcal L_{P\G P}(Z)=P\G P\,Z+Z\,P\G P$, Eq.~(\ref{eq:Lyap}), and $h$, $P\G P$, $Y$, $Z$ are $2\times2$ matrices on the pair. Writing $Y=i[(K-x)Z-Z(K^\dagger-x)]$ gives $(x-K)^{-1}Y(x-K^\dagger)^{-1}=i[(x-K)^{-1}Z-Z(x-K^\dagger)^{-1}]$, and since the eigenvalues of $K$ lie in the lower half-plane,
\begin{equation}
\int\frac{dx}{2\pi}(x-K)^{-1}Y(x-K^\dagger)^{-1}=Z,
\label{eq:pinchsplit}
\end{equation}
which replaces Eq.~(\ref{eq:Lyap}) in the kernel (\ref{eq:kernel}) for $N\ge1$; the LLL is not affected. For $h=0$ Eq.~(\ref{eq:Lyapsplit}) reduces to the Lyapunov equation (\ref{eq:Lyap}). Its solution has the time representation
\begin{equation}
Z=\int_0^\infty dt\,e^{-iKt}\,Y\,e^{iK^\dagger t},
\label{eq:pVIb-Zt}
\end{equation}
which is checked by integrating $\frac d{dt}(e^{-iKt}Ye^{iK^\dagger t})$: the matrix $Y$ created on the pair by a scattering event evolves under $h$ and decays with the widths $P\G P$ until the next event.

\textit{Drive and kernel with the splitting.} The splitting changes also the drive: on the shell $\Gt^R-\Gt^A=-2i\Gt^R(P\G P)\Gt^A$, since the Hermitian term $h$ cancels in $K-K^\dagger$, and with $PH_N'P=E_N'P$ the drive of Eq.~(\ref{eq:kernel}) becomes $\Sh^<_d=2iE_3n'v_F\epsilon\sum_{N,\pm}(\pm1)\PP\big(P\,\mathcal Z(P)\big)$, where $\mathcal Z(Y)$ is the solution of Eq.~(\ref{eq:Lyapsplit}). Without the splitting $\mathcal Z(P)=\frac12(P\G P)^{-1}$, and Eq.~(\ref{eq:kernel}) is recovered. Since $[h,P]=0$ on the pair, $Z=\frac12P$ still solves Eq.~(\ref{eq:Lyapsplit}) with $Y=P\G P$, and the Ward identity $\Fh[\G]=\G$ is preserved.

The kernel is no longer symmetric, since the commutator term is antisymmetric under the trace, and the Rayleigh quotient (\ref{eq:Rayleigh}) no longer gives the axial eigenvalue. Indeed, $\tr\big(A\,\mathcal L_{P\G P}(B)\big)$ is symmetric in $A$ and $B$, while $\tr\big(A\,i[h,B]\big)=-\tr\big(i[h,A]\,B\big)$ is antisymmetric. The right and left eigenvectors of the kernel are then different, and its eigenvalues may be complex; since the kernel maps Hermitian matrices onto Hermitian ones, complex eigenvalues come in complex-conjugate pairs. The Ward identity survives, as shown above, while the conservation of the axial charge in the massless limit, Eq.~(\ref{eq:axcons}), does not: at $M_N=0$ the term $\delta\tilde E_N$ still flips the chirality.

\textit{Loss of the chirality caused by the splitting.} For equal widths $w$ of the two states and without the chirality-diagonal term $h_N$, Eq.~(\ref{eq:Lyapsplit}) is solved in the eigenbasis of the splitting, $Z_{jk}=Y_{jk}/[2w+i(h_j-h_k)]$. At $M_N=0$ the chirality $Y=P\gamma_5P$ is off-diagonal in this basis, and
\begin{equation}
\frac{\tr(YZ)}{\tr(Y^2)/2w}=\frac{4w^2}{4w^2+\delta\tilde E_N^2}:
\label{eq:retain}
\end{equation}
in every scattering event the level $N$ loses the fraction $\delta\tilde E_N^2/(4w^2+\delta\tilde E_N^2)$ of its axial charge. In the chirality basis $h=-\frac12\delta\tilde E_Ns_x$ rotates the chirality, $s_z(t)=\cos(\delta\tilde E_Nt)$ (the Rabi oscillation at resonance). By Eq.~(\ref{eq:pVIb-Zt}) with equal widths the chirality retained at the next event is
\begin{equation}
\int_0^\infty dt\,2we^{-2wt}\cos(\delta\tilde E_Nt)=\frac{4w^2}{4w^2+\delta\tilde E_N^2},
\label{eq:pVIb-rabi}
\end{equation}
which is Eq.~(\ref{eq:retain}). For $|\delta\tilde E_N|\ll2w$ the chirality rotates by a small angle, of the order of $\delta\tilde E_N/2w$, during the mean free time, and it is retained; the loss is quadratic in this angle. For $|\delta\tilde E_N|\gg2w$ the chirality makes many rotations between two events, and it is lost at almost every event.

With the term $h_N$ and different widths $w\pm g_N$ of the pair, the solution of Eq.~(\ref{eq:Lyapsplit}) in the chirality basis ($Z=z_0+\vec z\cdot\vec s$, $Y=s_z$) gives the retained fraction (Appendix~\ref{app:pair})
\begin{equation}
\frac{z_z(\delta\tilde E_N)}{z_z(0)}=\Big[1+\frac{\delta\tilde E_N^2}{4(w^2-g_N^2)}\,\frac{w^2}{w^2+h_N^2}\Big]^{-1}.
\label{eq:retainZ}
\end{equation}
The chirality-diagonal term $h_N$ reduces the loss by the factor $w^2/(w^2+h_N^2)$ at the leading order in the mixing energy $\delta\tilde E_N$ at fixed detuning $h_N$ (at larger $\delta\tilde E_N$ the loss $ab/(1+ab)$, with $a=\delta\tilde E_N^2/[4(w^2-g_N^2)]$ and $b=w^2/(w^2+h_N^2)$, is not proportional to $b$): when $|h_N|\gg w$ the chirality precesses fast about $s_z$, and the small tilt $\delta\tilde E_N/2h_N$ averages out. The two chirality states then differ in energy by $2h_N$, and the flips caused by $\delta\tilde E_N$ are off-resonant. For $g_N=0$ Eq.~(\ref{eq:retainZ}) gives the loss
\begin{equation}
1-\frac{z_z(\delta\tilde E_N)}{z_z(0)}=\frac{\delta\tilde E_N^2}{4w^2+4h_N^2+\delta\tilde E_N^2},
\end{equation}
which also follows from Eq.~(\ref{eq:pVIb-rabi}) with the detuned oscillation, $s_z(t)=[4h_N^2+\delta\tilde E_N^2\cos(\sqrt{4h_N^2+\delta\tilde E_N^2}\,t)]/(4h_N^2+\delta\tilde E_N^2)$. The detuning suppresses the flips only when it exceeds the width. Since $\delta\tilde E_N$ and $h_N$ come from the same term $-v_Fb_W\tau\gamma_0$, their ratio does not depend on $b_W$: $\delta\tilde E_N/2|h_N|=\bar\kappa_N/(\sigma_N|M_N|)$ by Eq.~(\ref{eq:hpair}), where $\bar\kappa_N=(N/\nu_B)^{1/2}$ is the transverse kinetic energy divided by $\mu$. For $|M_N|\ll\bar\kappa_N/\sigma_N$ the flips are therefore close to resonance. The different widths $w\pm g_N$ of the two chirality states, finally, increase the loss at small $\delta\tilde E_N$ by the factor $w^2/(w^2-g_N^2)$. 

\textit{When the splitting can be neglected.} The amplitude $M_N$ causes a loss of the order of $M_N^2$ per event, Eq.~(\ref{eq:q5}). The {loss caused by the} splitting is therefore {small compared with $M_N^2$} under the sufficient condition
\begin{equation}
\delta\tilde E_N\ll|M_N|\,\epsilon(1+S),
\label{eq:splitcond}
\end{equation}
where $\epsilon(1+S)$ is the width of the LLL state; for $\delta\tilde E_N\gg\epsilon(1+S)$ and $M_N^2\ll N/\nu_B$ the level $N$ loses its axial charge at almost every scattering event. Both statements follow from Eq.~(\ref{eq:retainZ}). By Eq.~(\ref{eq:widthsN}), in the massless limit $w=\epsilon(\frac12+S)$ and $|g_N|=\frac12\epsilon\sigma_N\le\frac12\epsilon$, so that $4(w^2-g_N^2)\ge4\epsilon^2S(1+S)\ge\epsilon^2(1+S)^2$, since $S\ge1$ when a level $N\ge1$ is occupied. Under the condition (\ref{eq:splitcond}) the loss caused by the splitting, at most $\delta\tilde E_N^2/[4(w^2-g_N^2)]$, is therefore small compared with $M_N^2$, also without the reduction by $h_N$. Conversely, for $\delta\tilde E_N\gg\epsilon(1+S)>w$ and $M_N^2\ll N/\nu_B$, i.e., $2|h_N|\ll\delta\tilde E_N$, the retained fraction (\ref{eq:retainZ}) is small. 

In this regime the axial loss $1-q_5$ is not small even at small $M_N$: the scattering transfers the axial charge from the LLL to the levels $N\ge1$, and these levels lose it at almost every event. The anomalous enhancement $1/(1-q_5)$ is then of the order of unity. It reappears in the quantum limit, where only the LLL remains, which is not split. Moreover, the coherences between the two degenerate states decay: in the eigenbasis of the splitting the chirality of the pair is such a coherence, and it precesses and averages out, Eq.~(\ref{eq:retain}). The levels $N\ge1$ then no longer share the common chiral chemical potential of Appendix~\ref{app:semi}. In this regime the description by the chain (\ref{eq:chain1}), (\ref{eq:chain2}) with one $\mu_5$ is lost, while the ladder (\ref{eq:kernel}) with the pinch integral (\ref{eq:pinchsplit}) remains applicable. In terms of the parameters of the model, with Eqs.~(\ref{eq:dEexpl}) and (\ref{eq:Gamma0expl}), the condition reads
\begin{equation}
\begin{aligned}
&4\pi v_F^2r_\perp\Big(\frac{2|B|v_\perp^2N}{\mu^2}\Big)^{1/2}\\
&\quad\ll|M_N|\,u_0^2n_{\rm imp}\Big[1+\!\!\sum_{1\le N'\le\nu_B}\Big(1-\frac{2|B|v_\perp^2N'}{\mu^2}\Big)^{-1/2}\Big].
\end{aligned}
\end{equation}

\textit{Regimes of the magnetic field.} The ratio that controls the splitting can be written through the level spacing at the Fermi level, $\hbar\omega_c=\hbar v_\perp^2|e|B/\mu$: by Eq.~(\ref{eq:dEgsdh}), $\delta\tilde E_N/W\simeq(g_W\mu_B|B|/W)\sqrt{N/\nu_B}=(\mu a_\perp/\hbar v_\perp)(\hbar\omega_c/W)\sqrt{N/\nu_B}$ for any width $W$ of the states; here $g_W$ is the $g$ factor of the spin splitting of the levels, $a_\perp$ the transverse lattice spacing, and $\nu_B$ the filling parameter. The condition (\ref{eq:splitcond}) is satisfied at weak field, where the Landau levels are not resolved, and in the quantum limit, where only the LLL is occupied. When the levels are resolved, the chirality relaxation in the levels $N\ge1$ is controlled by the chirality-mixing splitting, which at the band bottom is the spin splitting (\ref{eq:gsdh}) of the levels; the rate itself depends also on the widths and on the chirality-diagonal term $h_N$, Eq.~(\ref{eq:retainZ}). Since $\mu a_\perp/\hbar v_\perp\ll1$ and $N\le\nu_B$, the splitting is small compared with the level spacing. {The condition (\ref{eq:splitcond}) is sufficient, not necessary. For \ZrTe{} ($\mu_0=11$~meV, $g_W=3.19$, the width $W\approx0.35$~meV of the states at the Fermi level, and $|M_N|\approx0.3$) the ratio $\delta\tilde E_N/W$ for a level in the middle of the occupied range, $N\approx\nu_B/2$, is about $0.37\,B$[T]: it is one third of $|M_N|$ at about 0.3~T and equals $|M_N|$ at about 0.8~T. The condition therefore holds only below a few tenths of a tesla and fails in the whole range between 2~T and $B_{\rm QL}$ of Table~\ref{tab:pinch}, where the axial group is not isolated.}

Three regimes follow. (1) At weak field the level spacing, and with it the splitting, is small compared with the width: the levels are not resolved, and the splitting {does not change the relaxation of the axial charge. For \ZrTe{} this regime lies below about {0.1}~T{{.} At 0.05--0.6~T the splitting reduces the coupling of the axial mode to the current, and with it the coefficient of the $B^2$ law, by a factor of about two, at all fields at which the axial mode is isolated; {the distance $1-q_5$ of the axial eigenvalue from the pole} is unchanged at the weakest of these fields and grows with the field, by 12--19\% at 0.6~T for $\mu_0=11$--13~meV (Table~\ref{tab:weak})}; this effect is not contained in the pair analysis above.} (2) When the levels are resolved, the ratio $\delta\tilde E_N/W$ grows in proportion to $\hbar\omega_c/W$ and may become comparable with $|M_N|$ or with unity; the levels $N\ge1$ then relax the chirality efficiently. (3) In the quantum limit only the LLL remains, and the splitting plays no role. These are the regimes of the homogeneous crystal discussed in Section~\ref{sec:zrte5}\,C.

\subsection{Longitudinal conductivity beyond the pinch approximation: finite-width retarded--advanced ladder}
\label{sec:full}

The closed forms (\ref{eq:main})--(\ref{eq:heur}) give the anomalous part of the current at the leading order in $M_N$ and in the pinch approximation. For the comparison with experiment we need the longitudinal conductivity, including its non-anomalous part, with the splitting, and near the thresholds. We obtain it from the same equations without the expansion in $M_N$ and without replacing the products $G^R\cdots G^A$ by their on-shell limit, but with the retarded--advanced products only (see below).

\textit{What the pinch approximation neglects.} The response to the electric field is built of the products $G^R(\theta)\,X\,G^A(\theta)$ of a retarded and an advanced function at the same momentum, integrated over $\theta$. Near a Fermi point the poles of $G^R$ and $G^A$ lie on the two sides of the real axis, at a distance of the order of the width, so that the integral is proportional to the inverse width. The pinch approximation (\ref{eq:pinch}) keeps only this contribution: it replaces $G^{R,A}$ by their on-shell parts $P/(x\pm iP\G P)$, with the projector $P$ and the velocity $E_N'$ taken at the Fermi point, and extends the integral over $x=\mu-E_N(\theta)$ to the whole real axis. It neglects (i) the interband products, in which one of the two functions is taken in the valence band, and the products of the functions of the levels without Fermi points; (ii) the off-shell parts, i.e., the variation of $P$, of $E_N'$, and of the matrix elements over the width of the Lorentzian; and (iii) the deformation of the Lorentzian by the band bottom. The terms (i) and (ii) are of the relative order of the width divided by $\mu$; the condition for (iii), $\Gamma\ll\mu-E_{N,\min}\simeq\mu\sigma_N^2/2$ (Section~\ref{sec:single}\,B), fails near every threshold. For the parameters of \ZrTe{} the accuracy of the pinch approximation is evaluated in Section~\ref{sec:pinchacc}: {in the quantum limit, from about 1~T above its entrance up to 9~T, it agrees with the finite-width ladder within 9\% for $9\le\mu_0\le13$~meV, but it fails} over a large part of the field range below the quantum limit (Table~\ref{tab:pinch}, Fig.~\ref{fig:pinch}).

The closed forms are, in addition, expanded in $M_N$, which is not small in \ZrTe{} (Section~\ref{sec:zrte5}), do not include the splitting, and give only the anomalous part of the conductivity. Below the products $G^R\cdots G^A$ are integrated over the whole Brillouin zone with the full matrix propagators.

\textit{Ladder equation.} At $T=0$ the $n'(\omega)$ part of the gradient term (\ref{eq:Gd}) pinches to $iE_3n'(\omega)\Gt^RH_N'\Gt^A$, and the lesser field-induced self-energy is $\Sh^{(1)<}=iE_3n'(\omega)\Sh_1$, where $\Sh_1$ is the solution of the Bethe--Salpeter equation
\begin{equation}
\begin{aligned}
\Sh_1&=\hat D+\Fh[\Sh_1],\\
\hat D&=u_0^2n_{\rm imp}\frac{|B|}{2\pi}\sum_N\int\frac{d\theta}{2\pi}\,\PP\big(G^R_NH_N'G^A_N\big),
\end{aligned}
\label{eq:BS}
\end{equation}
with the kernel $\Fh$ of Eq.~(\ref{eq:WardSCBA}) and the SCBA propagators $G^{R,A}_N=(\mu-H_N\mathbin{-}\delta H_N\pm i\G)^{-1}$, where $\delta H_N$ is the splitting term (\ref{eq:dHN}) and $\G$ the self-consistent matrix of the widths, Eq.~(\ref{eq:SCBA}). The first statement is Eq.~(\ref{eq:pV-GdM}), which holds also for the matrix width and with the splitting. Its first part is the retarded--advanced product. The second part equals $-\frac12iE_3n'(\omega)\partial_\theta(G^R+G^A)$, since $\partial_\theta G=GH_N'G$; it integrates to zero over $\theta$ in the drive and gives in the current the small term with two retarded functions (the $RR$ term) discussed below. Equation~(\ref{eq:BS}) is Eq.~(\ref{eq:lin}) for the lesser component, written for the coefficient of $iE_3n'(\omega)$: $\hat D$ is the drive, $\Fh$ adds one rung of the ladder, the solution $\Sh_1=(1-\Fh)^{-1}\hat D$ is the sum of all ladder diagrams, and $H_N'+\Sh_1$ is the current vertex dressed by the impurity ladder.{ Equation~(\ref{eq:BS}) is called the Bethe--Salpeter equation because it is the integral equation for the particle--hole vertex $H_N'+\Sh_1${: in the kernel $\Fh$ the product $G^R\cdots G^A$ is multiplied by the two-particle-irreducible interaction, which in the ladder approximation is a single impurity line, $u_0^2n_{\rm imp}\delta(\mathbf x-\mathbf y)$}; the crossed impurity lines, which are omitted, are smaller by the factor $1/(k_Fl)$. {This interaction} is the functional derivative of the SCBA self-energy with respect to the Green function, which is why the Ward identity (\ref{eq:WardSCBA}) holds with the same kernel and the same propagators. The homogeneous equation $\Sh_1=\Fh[\Sh_1]$, the analogue of the Bethe--Salpeter equation for a bound state, has solutions only for the conserved modes, the density (Ward) mode and, at $M_N=0$ without the splitting, the axial mode; near such a mode $1-\Fh$ is almost singular, and the solution of the inhomogeneous equation is enhanced by $1/(1-q_5)$.}

\textit{Conductivity.} Inserting $\hat G^{(1)<}$ into the current (\ref{eq:obs}) and integrating over $\omega$ with $n'(\omega)=-\delta(\omega-\mu)$ gives the retarded--advanced part of the Kubo--St\v{r}eda form with the ladder-dressed vertex $H_N'+\Sh_1$:
\begin{equation}
\begin{aligned}
\sigma_{zz}(B)&=\frac{e^2}{\hbar a}\,\frac{|B|}{4\pi^2}\,R_J,\\
R_J&=\sum_N\int\frac{d\theta}{2\pi}\,\tr\Big[H_N'\,G^R_N\big(H_N'+\Sh_1\big)G^A_N\Big]_{\omega=\mu},
\end{aligned}
\label{eq:sigzz}
\end{equation}
where $|B|/(2\pi)\sum_N$ counts the states per unit area and the remaining factor $1/(2\pi)$ is that of the Kubo--St\v{r}eda formula. Explicitly, the current (\ref{eq:obs}) with $\hat G^{(1)<}\simeq iE_3n'(\omega)\,G^R(H_N'+\Sh_1)G^A$ is
\begin{equation}
J_3=i\cdot iE_3\frac{|B|}{2\pi}\int\frac{d\omega}{2\pi}\,n'(\omega)\,R_J=\frac{E_3|B|}{4\pi^2}\,R_J,
\end{equation}
where $R_J$ is taken at the energy $\omega$ under the integral, and $n'(\omega)=-\delta(\omega-\mu)$ was used. The term with the bare vertex $H_N'$ is the relaxation-time approximation with the full matrix widths, and the term with $\Sh_1$ is the vertex correction.

Equations~(\ref{eq:kernel}), (\ref{eq:main}) are the pinch limits of Eqs.~(\ref{eq:BS}), (\ref{eq:sigzz}): with $G^{R,A}\simeq P/(x\pm iP\G P)$ near the Fermi points, $\hat D$ reduces to $\Sh^<_d/(iE_3n')$ and $\Fh$ to the kernel (\ref{eq:kernel}). Equations~(\ref{eq:BS}), (\ref{eq:sigzz}) contain, in addition, the interband and off-shell parts of the products $G^R\cdots G^A$ and the exact dependence on the splitting and the matrix width. 

\textit{Omitted terms.} The products of two retarded or two advanced functions and the retarded component of $\Sh^{(1)}$ are omitted. These terms have no pinch enhancement. In the Kubo--St\v{r}eda formula the longitudinal conductivity contains, besides $\tr[vG^RvG^A]$ ($v=\partial_\theta H$ is the velocity), the term $-\Rm\tr[vG^RvG^R]$ [see, e.g., Eq.~(A13) of Ref.~\cite{Crepieux2001}], while the Fermi-sea term vanishes for $i=j$ by the cyclicity of the trace. Since $\Sh^R$ does not depend on $\theta$, $G^R(\partial_\theta H)G^R=\partial_\theta G^R$ exactly. Therefore the first rung of the $RR$ ladder, $u_0^2n_{\rm imp}\frac{|B|}{2\pi}\sum_N\int\frac{d\theta}{2\pi}\PP[G^R(\partial_\theta H)G^R]$, vanishes by periodicity in $\theta$; the $RR$ vertex is not renormalized, and the bubble becomes $\int\frac{d\theta}{2\pi}\tr[(\partial_\theta H)\,\partial_\theta G^R]=-\int\frac{d\theta}{2\pi}\tr[(\partial_\theta^2H)\,G^R]$, which contains a single Green function and no factor $1/\Gamma$, also at a threshold. {For $\mu_0=9$, 11 and 13~meV and $\lambda=0.4$, 1 and 2.5 (the range of the disorder of the domains, Section~\ref{sec:zrte5}) the sum over the levels is below $2\times10^{-3}$ of the $RA$ term between 0.2 and 9~T, including the thresholds (Appendix~\ref{app:num}). The term is not small level by level: for a branch with $\mu$ at the bottom of its band the real $RR$ integral is half of its $RA$ integral, and for a branch just below its edge it is larger than its $RA$ integral. Such a branch carries a small part of the conductivity, and in the sum the term stays small.}

The retarded component of $\Sh^{(1)}$, Eq.~(\ref{eq:SdR}), is not zero; it is antisymmetric, its pinched traces with the vertices vanish, and the rest is not enhanced by $1/\Gamma$ (Section~\ref{sec:single}). We call Eq.~(\ref{eq:sigzz}) the finite-width retarded--advanced ladder approximation. In $G^RXG^R$ both poles lie on the same side of the real axis, the contour is not pinched, and the result is not enhanced by the inverse width. 

\textit{Anomalous and non-anomalous parts.} The conductivity (\ref{eq:sigzz}) contains both the anomalous and the non-anomalous parts. In the spectral decomposition of the kernel on the odd sector excited by the drive,
\begin{equation}
\Sh_1=(1-\Fh)^{-1}\hat D=\sum_k\frac{v_k\,(w_k\cdot\hat D)}{1-q_k}=P_5\Sh_1+(1-P_5)\Sh_1,
\label{eq:spectral}
\end{equation}
with the right and left eigenvectors $v_k$, $w_k$ of $\Fh$ normalized as $w_k\cdot v_l=\delta_{kl}$, and the spectral projector $P_5$ of the axial group defined below (for a real axial eigenvalue $P_5\Sh_1=v_5(w_5\cdot\hat D)/(1-q_5)$; for a complex pair $P_5$ projects on both members). Where the axial group is an isolated slow mode, $P_5\Sh_1$ is the anomalous term $\propto1/(1-q_5)$, Eq.~(\ref{eq:main}), and the other modes, together with the bare vertex $H_N'$, give the Drude-type term; elsewhere the split has no physical interpretation. Equation~(\ref{eq:spectral}) follows from $(1-\Fh)\Sh_1=\hat D$ by the expansion of the drive in the right eigenvectors, $\hat D=\sum_kv_k(w_k\cdot\hat D)$, $\Fh v_k=q_kv_k$: the Ward mode $\G$, with $q=1$, belongs to the even sector and is not excited. In the pinch approximation and without the splitting the kernel is symmetric, the left and right eigenvectors coincide up to normalization, and the drive excites, besides the axial mode, only one more mode, with the eigenvalue below $0.562$ (Appendix~\ref{app:semi}). With the splitting the left and right eigenvectors differ, $q_5$ may be complex (Section~\ref{sec:split}), and the left eigenvector $w_5$ determines how strongly the drive excites the axial mode.

\textit{Complex modes and the identification of the axial mode.} The kernel is real on the odd sector, so that its complex eigenvalues come in conjugate pairs $q,\bar q$ with conjugate eigenvectors. The drive and the current vertex are real, and the two terms of a pair in Eq.~(\ref{eq:spectral}) are complex conjugate: the pair contributes $2\Rm[\,j\cdot v\,(w\cdot\hat D)/(1-q)]$ to the conductivity, and not the real part of one of its terms. When $q_5$ is complex, the axial mode is therefore the real two-dimensional invariant subspace of the pair. At weak field the axial eigenvalue is real and close to unity; its eigenvector agrees with the analytical trial mode $\hat A_5$ of Eq.~(\ref{eq:A5}) at the leading order, under the assumptions of the pinch theory. At every field we take as the axial group the real eigenvalue or the conjugate pair whose invariant subspace has the largest overlap with the trial mode, and we check the continuity by the overlap of this subspace with the axial subspace at the previous field. The axial-pole term is the projection of Eq.~(\ref{eq:spectral}) onto this subspace, $P_5(1-\Fh)^{-1}\hat D$ with the Riesz projector $P_5$ of the group, i.e., the sum of the terms of Eq.~(\ref{eq:spectral}) over both members of a pair. In the numerical calculation the trial vector is the projection of $\frac12\{\gamma_5,\G\}$, with the self-consistent finite-mass width $\G$, onto the odd sector (the real part of $\gamma_5\G$ in the Hermitian basis of the sector). It agrees with the analytical trial mode $\hat A_5$ of Eq.~(\ref{eq:A5}) at the leading order under the stated pinch assumptions, and differs from it beyond. The overlap of the selected subspace with the trial vector, the near ties with the second-best group, and the switches of the continuity are listed in Table~\ref{tab:qlacc}. The norm of $P_5$ equals unity for an orthogonal decomposition and grows when two groups approach each other with nonorthogonal eigenvectors; we use it to locate the crossings. It is unambiguous only when the group is isolated, i.e., when its eigenvalues are farther from the other eigenvalues of $\Fh$ than from the pole $q=1$; we use the operational criterion
\begin{equation}
d_{\rm iso}\equiv\min_{k\notin5}|q_k-q_5|\,/\,|1-q_5|>1 .
\label{eq:diso}
\end{equation}
Otherwise a small change of the kernel transfers weight between the modes, and only the total conductivity and the bare bubble have a definite meaning. {The threshold 1 is a choice. With the thresholds 0.8 and 1.25 instead of 1 the statements of Table~\ref{tab:pinch} do not change: between 2~T and $B_{\rm QL}$ the axial group of the finite-width kernel remains nowhere isolated (except 12\% of the fields for $\mu_0=13$~meV with the threshold 0.8, where its pole gives 5\% of $\sigma_{zz}$); in the quantum limit it remains isolated at all fields for 11 and 13~meV, and for 9~meV at 52, 41, and 32\% of the fields for the thresholds 0.8, 1, and 1.25; the median fraction $f_5$ changes by at most 0.03.}

For complex $q_5$ the modulus $|1-q_5|$ is the distance from the dc pole, and not the fraction of the axial charge lost per scattering event. One iteration of the ladder multiplies the amplitude of the axial mode by $|q_5|$ and rotates it by the angle $\arg q_5$ within the subspace of the pair, i.e., it turns the chirality into the coherence of the split states (Section~\ref{sec:split}). We call $1-|q_5|$ the modal attenuation per ladder iteration. It is a property of the mode and is in general different from the chirality retained along the initial axis, which depends on the input and on the readout. For one split pair with $g_N=h_N=0$ (Appendix~\ref{app:pair}), with $x=\delta\tilde E_N/2w$, the map in the plane of the chirality and the coherence, normalized to its value at zero splitting, has the eigenvalues $q_\pm=1/(1\pm ix)$, $|q_\pm|=(1+x^2)^{-1/2}$, while the chirality retained along the initial axis is $z_z(x)/z_z(0)=1/(1+x^2)=\Rm q_\pm=|q_\pm|^2$. A physical loss requires a specified axial input and readout, including their projections on the modes; the interpretation of $1-q_5$ as the fraction of the axial charge lost per scattering event holds for the real slow mode, Eqs.~(\ref{eq:q5}) and (\ref{eq:heur}). The enhancement of the response, $1/|1-q_5|$, is reduced by the rotation as well. We use one criterion throughout: the division of $\sigma_{zz}$ into the anomalous and the non-anomalous parts is used only where the axial group is isolated, Eq.~(\ref{eq:diso}), and there it is ambiguous at the relative order $|1-q_5|$ (see below). Where the group is not isolated, we report only the total conductivity and the bare bubble.

The separation into the anomalous and the non-anomalous parts is unambiguous only at the leading order in $1-q_5$, i.e., for $1-q_5\ll1$. At finite $1-q_5$ the pole term itself contains contributions of the order of the non-anomalous ones. For example, the identity $1/(1-q_5)=1+q_5/(1-q_5)$ moves a term of the order of the zero-field conductivity $\sD$ from one part to the other. Moreover, the axial mode and its readout differ from the closed-form axial mode $\hat A_5$, Eq.~(\ref{eq:A5}), and from the LLL current by corrections of the order of $M_N^2$. In the quantum limit, e.g., the pinch result for the LLL, $\sigma_{zz}/\sD=q/(1-q)$ with $q=(1-M_0^2)/(1+M_0^2)$, Eq.~(\ref{eq:qN}), is divided by Eq.~(\ref{eq:spectral}) into the pole term $q^2/(1-q)$ and the bare bubble $q$, while Eq.~(\ref{eq:main}) gives the anomalous part $1/(2M_0^2)$ and leaves the remainder $-\frac12$; the two divisions differ by terms of the order of $\sD$, i.e., of the relative order $1-q$. 

In \ZrTe{} the axial group is far from the dc pole: for $\mu_0=11$~meV, between 2~T and the depopulation of the level $N=1$, $1/|1-q_5|\le2.5$ (Section~\ref{sec:zrte5}\,C), and the axial group is not isolated there, $d_{\rm iso}<1$ (Section~\ref{sec:pinchacc}), and in the quantum limit $1-q=2M_0^2/(1+M_0^2)$ is not small either (Section~\ref{sec:zrte5}\,G); there the division of $\sigma_{zz}$ into the two parts is only a qualitative interpretation. The conductivity used in the comparison with the experiment is the complete $\sigma_{zz}$ of Eq.~(\ref{eq:sigzz}) and does not depend on this division.

{\textit{Pinch approximation and the anomalous part.} The pinch approximation and the division into the anomalous and the non-anomalous parts are independent of each other. The pinch approximation concerns the propagators, which are replaced by their on-shell parts; the division concerns the kernel, whose axial mode is separated from the other modes by Eq.~(\ref{eq:spectral}). Both parts exist in the pinch approximation and in the finite-width ladder. The closed form (\ref{eq:main}) keeps the axial pole only, because it is the leading order in $M_N$ of the pinch-approximation conductivity, at which $1/(1-q_5)$ is large. The complete pinch-approximation conductivity, i.e., Eqs.~(\ref{eq:BS}) and (\ref{eq:sigzz}) with the on-shell propagators, contains, in addition, the bare bubble and the other modes of the kernel, and in the semiclassical regime it equals $\sD+\sigma_{\rm CME}$. Therefore the statement that the whole conductivity is anomalous is not correct in the pinch approximation in general.

The two situations differ. (a) Below the quantum limit, at weak field, the anomalous part is a small correction, $\sigma_{\rm CME}/\sD\propto B^2$ for many levels. When the levels are resolved, between 2~T and the entrance into the quantum limit, the axial group of the kernel with the splitting is not isolated, $d_{\rm iso}<1$, and its pole term changes sign and magnitude from one field to the next (Table~\ref{tab:pinch}, Fig.~\ref{fig:pinch}). There the conductivity cannot be divided into an anomalous and a non-anomalous part; we state only that the bare bubble gives about two thirds {to three quarters} of it{ (the medians $f_0^{\rm fw}=0.67$--0.77 of Table~\ref{tab:pinch})}, and that no isolated, strongly enhanced axial pole is found. {Here and below the bare bubble is the term of Eq.~(\ref{eq:sigzz}) without the ladder, i.e., the conductivity in the relaxation-time approximation with the full matrix widths and with the finite-width propagators, not their pinch limit; in the pinch limit it becomes Eq.~(\ref{eq:pV-RTAsum}), and in the massless limit Eq.~(\ref{eq:JRTA}).} The size of the bare bubble alone does not identify the microscopic origin of the rest of the response, and it does not give a unique anomalous fraction. Moreover, the cancellation of the axial current of a degenerate pair (Appendix~\ref{app:semi}) does not extend to a resolved pair with one occupied split branch, whose states have a definite {velocity and a mean chirality of the order of $M_N$ that is odd in the momentum}, Eq.~(\ref{eq:g5branch}). (b) In the quantum limit only the LLL conducts, and every state that carries current is chiral: $J_{3,0}={\rm sign}(B)v_FD_0\rho_5^{(N=0)}$, Eq.~(\ref{eq:singleres}), so that any current of the LLL is accompanied by a chirality imbalance. This does not mean that every part of $\sigma_{zz}$ is enhanced by the anomaly: the relation describes the current carried by an imbalance, not its pole enhancement. Where the axial group is isolated in the quantum limit (at all sampled fields with $B\ge B_{\rm QL}+0.25$~T for $\mu_0=11$ and 13~meV, at 41\% of them for 9~meV, Table~\ref{tab:pinch}; the first sampled field above each crossing fails the isolation test), the enhanced part is the axial pole{; in the single-level pinch limit it is} $q_5^2/(1-q_5)$ in units of $\sD$, i.e., the fraction $q_5$ of $\sigma_{zz}${, and at finite width its fraction $f_5$ is close to $q_5$ [Section~\ref{sec:pinchacc}, item (i), and} Table~\ref{tab:pinch}{]}, while the bare bubble $q_5$ is not enhanced. The anomalous character of the quantum-limit conductivity is the enhancement $1/(1-q_5)$: the axial charge pumped by the anomaly, $\dot\rho_5\propto E_3B$, relaxes only by the backscattering, with the probability of the order of $M_0^2$ per event.

Outside the pinch approximation the non-anomalous contributions remain, and new ones appear: the off-shell and interband parts of the products $G^R\cdots G^A$ and the contributions of the levels near their thresholds, where the Fermi level is within the width of the band bottom. For \ZrTe{} these parts are large below the quantum limit, near the thresholds, where the pinch approximation fails, and they decrease in the quantum limit with the distance from its entrance, at a rate that depends on the density (Section~\ref{sec:pinchacc}, Table~\ref{tab:qlacc}).}

\textit{Resistivity.} The non-anomalous, Drude-type part also depends on the field: it is reduced near the thresholds of the levels, where $\sigma_N\to0$ and the widths grow, and it oscillates with the filling of the levels. Therefore the resistivity is
\begin{equation}
\rho_{zz}(B)=1/\sigma_{zz}(B)
\label{eq:rho}
\end{equation}
with the full field dependence of $\sigma_{zz}$, and not $\rho(0)/(1+\sigma_{\rm CME}/\sigma(0))$ {with the anomalous conductivity $\sigma_{\rm CME}$ of Eq.~(\ref{eq:main})}, which replaces the non-anomalous conductivity in the field by its zero-field value.{ The relation (\ref{eq:rho}) is exact for a homogeneous crystal: for $\mathbf B\parallel\hat z$ the rotational symmetry of the model about the field axis forbids the components $\sigma_{xz}$, $\sigma_{yz}$, $\sigma_{zx}$, $\sigma_{zy}$, and $\rho_{zz}=1/\sigma_{zz}$. The formula $\rho(0)/(1+\sigma_{\rm CME}/\sigma(0))$ assumes, in addition, that $\sigma_{zz}(B)=\sigma(0)+\sigma_{\rm CME}(B)$, i.e., that the field changes only the anomalous part. This holds only at weak field; when the levels are resolved, the non-anomalous part is strongly suppressed near the thresholds (Section~\ref{sec:zrte5}\,C). In an inhomogeneous sample the local conductivities (\ref{eq:sigzz}) are combined with the transverse ones, Section~\ref{sec:inhom}.} 

\textit{Zero-field limit.} In zero field Eq.~(\ref{eq:sigzz}) becomes the Born-ladder conductivity of the three-dimensional model (Appendix~\ref{app:calib}); in the massless limit the ladder multiplies the bare bubble by $\tau_{\rm tr}/\tau_q=3/2$, the ratio of the transport time to the quasiparticle lifetime, and
\begin{equation}
\sD=\frac{e^2v_F^2}3\,\frac{\mu^2}{\pi^2\hbar^3v_Fv_\perp^2}\,\tau_{\rm tr}=\frac{e^2\hbar v_F^2}{\pi u_0^2n_{\rm imp}} ,
\label{eq:sigD}
\end{equation}
the standard Boltzmann result with the transport time $\tau_{\rm tr}=3/(4\cdot2\nu_B\epsilon)$ of scalar impurities, i.e., $\tau_{\rm tr}=\frac32\tau_q$ with the quasiparticle lifetime $\tau_q=1/(2\cdot2\nu_B\epsilon)$; the ratio $\frac32$ agrees with that obtained for white-noise disorder at a Weyl node in Ref.~\cite{BiswasRyu2014}.{ The quasiparticle lifetime counts all scattering events, while the transport time counts each event with the weight $1-\cos\vartheta$, the relative change of the velocity component along the current. The probability of the scattering by the angle $\vartheta$ is proportional to the overlap $(1+\cos\vartheta)/2$ of the spinors, so that $\langle\cos\vartheta\rangle=\frac13$ and $\tau_{\rm tr}/\tau_q=1/(1-\langle\cos\vartheta\rangle)=\frac32$ (Appendix~\ref{app:calib}). The conductivity $\sD$ does not depend on $\mu$, since the density of states is $\propto\mu^2$ and $\tau_{\rm tr}\propto1/\mu^2$.}

In the semiclassical regime $\sigma_{zz}=\sD+\sigma_{\rm CME}$ with $\sigma_{\rm CME}/\sD=1/\{[(1+S)^2+S^2](1-q_5)\}$ by Eqs.~(\ref{eq:main}) and (\ref{eq:sigD}). This ratio does not depend on the strength of disorder. In the isotropic model $\sigma_{\rm CME}/\sD=1/[2M_0^2+S(M_0+M_1)^2+4S^2M_1^2]$ with $S$, $M_0$, $M_1$ of Eq.~(\ref{eq:mainisoexpl}), evaluated at the field-dependent chemical potential $\mu(B)$.{ The ratio $\sigma_{\rm CME}/\sD=1/\{[(1+S)^2+S^2](1-q_5)\}$ holds at any field at the leading order in $M_N$ and without the splitting; only the additive form $\sigma_{zz}=\sD+\sigma_{\rm CME}$ is restricted to the semiclassical regime, where the non-anomalous part is close to $\sD$.} It equals $1/(2M_0^2)$ in the quantum limit and $1/(16\nu_B^2M^2)\propto B^2$ for many levels with equal $M_N=M$. {The non-anomalous part has field corrections of the same order $\nu_B^{-2}\propto B^2$ from the Landau quantization, e.g., {the relative correction $-\frac3{20}\nu_B^{-2}$ of} the ratio (\ref{eq:pVII-r2}) of the two relaxation-time conductivities. The anomalous term dominates them only for {$1/(16M^2)\gg\frac3{20}$, i.e., for $M^2\ll\frac5{12}$}: the semiclassical $B^2$ law of the chiral anomaly requires small chirality-mixing amplitudes, $M^2\ll1$, in addition to $\nu_B\gg1$.}

\textit{Numerical solution.} Equations~(\ref{eq:SCBA}), (\ref{eq:BS}), and (\ref{eq:sigzz}) are solved with the full $4\times4$ matrices (two-dimensional for the LLL) and with $H_N+\delta H_N$ of Section~\ref{sec:H}. The $\theta$ integrals run over the whole Brillouin zone and are performed with composite Gauss--Legendre rules graded around the band bottoms and the Fermi points of all bands (Appendix~\ref{app:num}), which resolves the Lorentzian peaks of width $\G$.

The kernel is represented as a linear map on the eight-dimensional space of $\tau$-even matrices, spanned by $\{1,\gamma_0,\tau,\tau\gamma_0\}$ (even sector) and $\{\alpha_3,\tau\alpha_3,i\gamma_0\alpha_3,i\tau\gamma_0\alpha_3\}$ (odd sector) under the reflection $\theta\to-\theta$, $X\to(\gamma_0\tau)X(\gamma_0\tau)$, which is preserved by the splitting. The drive lies in the odd sector, and Eq.~(\ref{eq:BS}) is solved there by direct inversion of $1-\Fh$. In the odd sector $1-\Fh$ is singular only at $M_N=0$ without the splitting, Eq.~(\ref{eq:axcons}).

The empty levels enter the self-energy through the Lorentzian tails of their states, and their number has to be cut off. A sharp cutoff in the number of levels makes the conductivity jump whenever a level crosses it: for $\mu_0=11$~meV, a cutoff at the transverse momentum $1.2\,k_F$ produces jumps of $+8\%$ at 2.67~T and $+10\%$ at 5.49~T. We therefore use a smooth regulator, common to the self-energy and to the ladder. The level $N$ enters with the weight
\begin{equation}
\begin{aligned}
&w_N=W\big(k_N/k_F\big),\qquad k_N=(2N|B|)^{1/2},\\
&W(x)=\cos^2\Big[\frac\pi2\,{\rm min}\Big(1,{\rm max}\Big(0,\frac{x-1.2}{0.4}\Big)\Big)\Big],
\end{aligned}
\label{eq:Nlev}
\end{equation}
where $k_F$ is the transverse Fermi momentum of the zero-field band at the energy $\mu(B)$. Thus $W=1$ for $k_N<1.2\,k_F$, and $W$ falls smoothly to zero at $1.6\,k_F$. The occupied levels always have $W=1$. The same weight multiplies the contribution of the level to the self-energy (\ref{eq:SCBA}), to the drive and the kernel of Eq.~(\ref{eq:BS}), and to the current (\ref{eq:sigzz}). Since the weight multiplies each level as a whole, and the Ward identity holds level by level, $\Fh[\G]=\G$ holds with any weights. The zero-field calibration uses the same weight $W(k_\perp/k_F)$ in the integral over the transverse momentum, so that the Landau-level calculation tends at $B\to0$ to the calculation used for the calibration (Appendix~\ref{app:calib}). With this regulator $\sigma_{zz}(B)$ is continuous, and its dependence on the regulator is examined in Appendix~\ref{app:num}, check (vii).

The chemical potential $\mu(B)$ is determined at fixed carrier density by counting the Fermi points of all exact bands of $H_N+\delta H_N$; the density itself is fixed by the zero-field Fermi volume of the Hamiltonian (\ref{eq:Hexp}) at $\mu_0$.

The numerical solution satisfies the Ward identity $\Fh[\G]=\G$ to $10^{-10}$, reproduces the quantum-limit value $(1-M_0^2)/(2M_0^2)$ of $\sigma_{zz}/\sD$ for weak disorder and the axial-pole part of Eq.~(\ref{eq:main}) for small $M_N$, and reproduces the massless zero-field limit (\ref{eq:sigD}) with $\tau_{\rm tr}/\tau_q=3/2$ (Appendix~\ref{app:num}). Further checks are listed in Appendix~\ref{app:num}.

\section{Comparison with the continuum Landau-level calculation}
\label{sec:cont}

The magnetoconductivity of the continuum Dirac model ($v_\perp=v_F$) with several occupied Landau levels was calculated in Ref.~\cite{ABRAMCHUK2026113374} with the Keldysh technique in the Landau-level basis, in the relaxation-time approximation with a single relaxation rate that pools all levels. We compare the two calculations in the same limit ($m=0$, continuum), first for the widths of the states and then for the vertex correction.

Both calculations describe the scattering on point-like impurities in the Born approximation, and in the quantum limit both reduce to the LLL. They differ in two respects: in the conversion of the impurity self-energy into the widths of the states, and in the vertex correction (the impurity ladder). To separate the two effects, we first compare two relaxation-time results: our current (\ref{eq:JRTA}), which contains the physical widths but no vertex correction, and Eq.~(\ref{eq:sigpar}) below. The difference between them comes only from the widths; the vertex correction is discussed afterwards. In this limit $M_N=0$, $\sigma_0=1$, $\sigma_N=\sqrt{1-N/\nu_B}$, and $\nu_B=\mu^2/(2|B|v_F^2)$. As before, $\epsilon$ is the disorder width (\ref{eq:eps}) and $S=\sum_{N\ge1}1/\sigma_N$, Eq.~(\ref{eq:S}).

\textit{Widths.} In Ref.~\cite{ABRAMCHUK2026113374} the level $n$ (the Landau-level index $n$ of Ref.~\cite{ABRAMCHUK2026113374} is our $N$) contributes to the relaxation rate
\begin{equation}
\epsilon_n=\frac{(2-\delta_{n0})\,\epsilon}{\sqrt{1-n/\nu_B}},
\label{eq:epsn}
\end{equation}
with the LLL width identified with our $\epsilon$, and the conductivity is
\begin{equation}
\sigma_\parallel=\frac{|B|v_F}{4\pi^2}\,\frac{\sum_{0\le n\le\nu_B}(2-\delta_{n0})\sqrt{1-n/\nu_B}}{\sum_n\epsilon_n}.
\label{eq:sigpar}
\end{equation}
The numerator is the sum of the velocities $v_F\sigma_n$ of the states at the Fermi level, and the denominator is one relaxation rate, the same for all states: Eq.~(\ref{eq:sigpar}) is a Drude formula with a common lifetime $1/(2\sum_n\epsilon_n)$.
In the massless limit the self-energy at the Fermi level, Eq.~(\ref{eq:Gammahat}), is $\G=\epsilon\,(1-\tau)/2+\sum_{N\ge1}(\epsilon/\sigma_N)I_4$, $\sigma_N=\sqrt{1-N/\nu_B}$. The LLL term is a projector onto the LLL states, which carry $\tau=-1$, while each level $N\ge1$, whose two degenerate states carry both values of $\tau$, contributes a term proportional to $I_4$. The spinor averages of these terms are $\frac14\tr[\epsilon(1-\tau)/2]=\frac12\epsilon$ and $\frac14\tr[(\epsilon/\sigma_N)I_4]=\epsilon/\sigma_N$, in the ratio $2/\sigma_N$, which is also the ratio of $\epsilon_n$ and $\epsilon_0$ in Eq.~(\ref{eq:epsn}): the two calculations obtain the same self-energy (the same relative contributions of the levels; the overall factor is fixed in both by the LLL width $\epsilon$).

They differ in its conversion to the width of a state. The width is $\langle i|\G|i\rangle$ (Section~\ref{sec:widths}). For the terms $N\ge1$, proportional to $I_4$, it equals $\frac14\tr$ on every state; for the projector $\epsilon(1-\tau)/2$ it equals $\epsilon$ on an LLL state, i.e., $2\cdot\frac14\tr$.
{Explicitly, by Eqs.~(\ref{eq:widthLLL}), (\ref{eq:widthsN}), and (\ref{eq:epsn}),
\begin{equation}
\begin{aligned}
\langle i|\G|i\rangle_{\rm LLL}&=\epsilon(1+S),\\
\langle i|\G|i\rangle_{N\ge1}&=\epsilon\Big(\frac12+S\pm\frac{\sigma_N}2\Big),\\
\sum_n\epsilon_n&=\epsilon(1+2S).
\end{aligned}
\label{eq:pVII-widths}
\end{equation}}
Reference~\cite{ABRAMCHUK2026113374} defines the widths of all levels by the spinor average $\frac14\tr$ and fixes the overall factor by the LLL width. This factor 2 is correct for the LLL, but for the levels $N\ge1$ it gives $2\epsilon/\sigma_n$ in Eq.~(\ref{eq:epsn}) instead of $\epsilon/\sigma_N$. The LLL term is a projector of rank two in the four-dimensional spinor space, and its spinor average is one half of its value on the states in its range; the terms of the levels $N\ge1$ are proportional to the unit matrix, and for them no additional factor is needed. {This is a correction of the published result of Ref.~\cite{ABRAMCHUK2026113374}: the widths of the levels $N\ge1$ there, and with them the relaxation-time conductivity with many occupied levels, are too large, respectively too small, by the factor 2.}

The zero-field limit tests the conversion independently of the LLL: for $\nu_B\gg1$ the widths $\langle i|\G|i\rangle$ give $2\nu_B\epsilon$, the golden-rule width (\ref{eq:width0}), while $\sum_n\epsilon_n\to4\nu_B\epsilon$. Indeed, for $\nu_B\gg1$ the sum $S\simeq2\nu_B$ is dominated by the many levels $N\ge1$, and the terms of the order of $\epsilon$ in the first two lines of Eq.~(\ref{eq:pVII-widths}) are negligible: the widths of all states tend to $\epsilon S\simeq2\nu_B\epsilon$, while the pooled rate tends to $2\epsilon S\simeq4\nu_B\epsilon$.

\textit{Ratio of the conductivities.} With these widths our relaxation-time current (\ref{eq:JRTA}) and Eq.~(\ref{eq:sigpar}) are in the ratio, with $S_\sigma\equiv\sum_{N\ge1}\sigma_N$,
\begin{equation}
r\equiv\frac{\sigma^{\rm RTA}}{\sigma_\parallel}=\frac{1+2S}{1+2S_\sigma}\Big[\frac1{1+S}+\sum_{N\ge1}\frac{4(1+2S)\sigma_N}{(1+2S)^2-\sigma_N^2}\Big].
\label{eq:ratio}
\end{equation}
{Here $\sigma^{\rm RTA}=J_3^{\rm RTA}/E_3$, and the bracket is the sum, over the states at $\theta_N>0$ of all occupied levels, of their velocities divided by their widths (\ref{eq:pVII-widths}), in units of $v_F/\epsilon$.}
In the quantum limit $S=S_\sigma=0$, both conductivities equal $|B|v_F/(4\pi^2\epsilon)$, and $r=1$. For $\nu_B\gg1$, $S\simeq2\nu_B$ and $S_\sigma\simeq\frac23\nu_B$; Eq.~(\ref{eq:JRTA}) gives $|B|v_F/(6\pi^2\epsilon)$, the Drude conductivity with the quasiparticle lifetime $\tau_q=1/(2\cdot2\nu_B\epsilon)$, as expected without the vertex correction, while Eq.~(\ref{eq:sigpar}) gives half of it.
With the sums replaced by integrals, $S\simeq\nu_B\int_0^1(1-x)^{-1/2}dx=2\nu_B$ and $S_\sigma\simeq\nu_B\int_0^1(1-x)^{1/2}dx=\frac23\nu_B$. Each term of the bracket of Eq.~(\ref{eq:ratio}) is then $\simeq4\sigma_N/(1+2S)\simeq2\sigma_N/S$, the bracket is $\simeq2S_\sigma/S\simeq\frac23$, and the prefactor is $\simeq S/S_\sigma\simeq3$, so that $r\simeq2$: the widths of the states are $\epsilon S$ in the present calculation and $2\epsilon S$ in Eq.~(\ref{eq:sigpar}).
{Numerically, Eq.~(\ref{eq:ratio}) gives $r=1.946$, 1.989, 1.997, 1.9993, and 1.9999 for $\nu_B=2.5$, 5.5, 10.5, 20.5, and 50.5, approaching the zero-field value 2.} More precisely, $r=2-c\,\nu_B^{-2}$, where $c\to\frac3{10}$ as $\nu_B\to\infty$, except just above an integer $\nu_B$, in a window $\delta\nu_B\sim0.1/\nu_B$, where $c$ drops to $0$. The small deviation from 2 comes from the difference between the width $\epsilon(1+S)$ of the LLL state and the mean width $\epsilon(\frac12+S)$ of the levels $N\ge1$, and from the splitting $\pm\frac12\epsilon\sigma_N$ of the widths of the degenerate states. Indeed, the expansion of Eq.~(\ref{eq:ratio}) in $1/S$ gives
\begin{equation}
\begin{aligned}
r-2&\simeq\frac1{1+2S_\sigma}\Big[-\frac2{1+2S}+\frac{4\sum_{N\ge1}\sigma_N^3}{(1+2S)^2}\Big]\\
&\simeq\frac3{4\nu_B}\Big[-\frac1{2\nu_B}+\frac1{10\nu_B}\Big]=-\frac3{10\nu_B^2},
\end{aligned}
\label{eq:pVII-r2}
\end{equation}
where the first term in the brackets comes from the LLL and the second one from the splitting of the widths; in the second line $S\simeq2\nu_B$, $S_\sigma\simeq\frac23\nu_B$, and $\sum_{N\ge1}\sigma_N^3\simeq\frac25\nu_B$. Just above an integer $\nu_B$ the term $1/\sigma_N$ of the newly occupied level makes $S$ much larger than $2\nu_B$, and $r-2$ tends to zero.

Both conductivities are of the relaxation-time type, without the vertex correction, and the difference between them comes only from the conversion of the self-energy to the widths of the states. They coincide in the quantum limit, where the LLL width is common to both, and with several levels the present widths reproduce the golden-rule width at zero field.

\textit{Vertex correction.} Equation~(\ref{eq:sigpar}) is a relaxation-time result: it remains finite in the massless limit and contains no chirality relaxation. With the vertex correction the kernel conserves the axial charge in this limit (Section~\ref{sec:ladder}), the response is controlled by the axial loss $1-q_5$, and the conductivity (\ref{eq:main}) grows as $1/M^2$.
The relaxation-time approximation omits the scattering into a state, which returns the axial charge (Section~\ref{sec:RTA}); the factor $1/(1-q_5)$ cannot be produced by any choice of the widths in a relaxation-time formula.
The vertex correction therefore adds the anomalous contribution, which is $1/\{[(1+S)^2+S^2](1-q_5)\}$ times the Drude conductivity, Eq.~(\ref{eq:sigD}), and dominates at strong field.
{This ratio is $1/(2M_0^2)$ in the quantum limit and $1/(16\nu_B^2M^2)$ for many levels with equal $M_N=M$, the $B^2$ law (\ref{eq:weak}). At weak field the ladder also replaces $\tau_q$ in the relaxation-time result $|B|v_F/(6\pi^2\epsilon)$ by $\tau_{\rm tr}=\frac32\tau_q$, which gives $\sD=|B|v_F/(4\pi^2\epsilon)$, Eq.~(\ref{eq:sigD}).}
For the LLL this is the conclusion of Ref.~\cite{BZZ_CA}, that the response of the self-energy to the electric field gives the anomalous contribution; Eq.~(\ref{eq:main}) extends it to many Landau levels and thereby complements the relaxation-time calculation of Ref.~\cite{ABRAMCHUK2026113374}.

{To summarize the comparison: in the quantum limit the two relaxation-time results coincide, and the vertex correction multiplies the LLL conductivity by $1/(1-q)=(1+M_0^2)/(2M_0^2)$, Eq.~(\ref{eq:qN}) at $N=0$. With many occupied levels the relaxation-time results differ by the factor 2, which comes from the conversion of the self-energy to the widths. The vertex correction then changes the non-anomalous part by the factor $\tau_{\rm tr}/\tau_q=\frac32$ and adds the anomalous part, which is a small, $B^2$-dependent correction at weak field and the dominant contribution in the quantum limit.}

\section{Application: magnetoresistance of \ZrTeH}
\label{sec:zrte5}

In this Section the theory is compared with the longitudinal magnetoresistance of \ZrTe{} measured in Ref.~\cite{CMEZrTe5}. The comparison consists of the following steps. A: the measured curve is digitized, its absolute level is fixed, and its uncertainty is defined. B: the parameters of the model are taken from independent measurements, and the disorder is calibrated to the measured resistivity at $B=0$. C: the conductivity of a homogeneous crystal is calculated; it has quantum oscillations, which are not seen in the data, {and a deeper drop of the resistivity}. D: the inhomogeneity of the sample, which removes these features, is described by four parameters. E: these parameters are fitted to the curve at 5~K {for a representative gap, which is chosen from {the fits with $2\Delta=0.1$--7~meV}}{ (seven gaps with the step 0.5~meV of $\mu_0$, three with 0.25~meV)}. {F: the effect of the net real part of the self-energy and of the broadened carrier count is calculated, with the four parameters refitted at the fixed gap. G: the curve at 20~K is predicted without a new fit. H: the accuracy of the pinch approximation is tested. I and J: predictions and other Dirac semimetals.} The symbols that describe the sample are collected in Table~\ref{tab:sample}.

\begin{table*}[t]
\caption{Symbols used in the description of the sample.}
\label{tab:sample}
\centering\small
\renewcommand{\arraystretch}{1.12}
\begin{tabular}{@{}p{2.6cm}p{13.2cm}p{1.4cm}@{}}
\toprule
\leavevmode Symbol & \leavevmode Meaning & \leavevmode Eq.\\
\midrule
\leavevmode$\zeta$, $u_B$ & \leavevmode{calibration factor and Boltzmann value of the impurity strength, $u_0^2n_{\rm imp}=\zeta u_B$} & \leavevmode(\ref{eq:calib})\\
\leavevmode$\bar\mu_0$, $s_\mu$ & \leavevmode mean and relative width of the distribution of $\mu_0$ over the regions of the sample & \leavevmode(\ref{eq:Pmu})\\
\leavevmode$\lambda$, $\delta$, $a_d$ & \leavevmode{local disorder factor of a domain, $u_0^2n_{\rm imp}\to u_0^2n_{\rm imp}/\lambda$; width of the distribution of $\ln\lambda$; aspect ratio of the domains} & \leavevmode(\ref{eq:lambda}), (\ref{eq:brugg})\\
\leavevmode$s$, $\mathcal L$, $Z_e$ & \leavevmode conductivity $\sigma_{zz}/\sigma(0)$ of a homogeneous region; logarithm of its change with $\lambda$; effective conductivity of a region with its domains, in units of $\sigma(0)$ & \leavevmode(\ref{eq:local}), (\ref{eq:brugg})\\
\bottomrule
\end{tabular}
\end{table*}

\subsection{The measured curve}

\textit{Which curve is used.} Li \emph{et al.}~\cite{CMEZrTe5} measured the longitudinal resistivity of \ZrTe{} with the current and the field along the chain axis $a$. In this geometry the resistivity of a homogeneous conductor does not depend on the field in the Drude description, since the Lorentz force on the carriers that move along the current vanishes. The field dependence is then due to the Landau quantization of the transverse motion, including its anomalous (chiral) part, and, as shown below, to the inhomogeneity of the sample. The raw curve [Fig.~S1(a) of Ref.~\cite{CMEZrTe5}] grows above $\approx6$~T. Reference~\cite{CMEZrTe5} attributes this upturn to the component of the field perpendicular to the current, caused by an imperfect alignment, describes it by a parabolic background scaled from the measurements with the field perpendicular to the current, and subtracts it; the result is the curve of Fig.~2(a) of Ref.~\cite{CMEZrTe5}.

As in Ref.~\cite{BZZ_CA}, we compare the theory with the raw curve at $T=5$~K, for both directions of the field: the subtraction presupposes the origin of the upturn, which the theory has to explain. In the present theory the upturn is the growth of the resistivity in the quantum limit (Section~\ref{sec:zrte5}\,C), so that the subtracted background would remove a part of the signal that is to be described. {For the angle of $0.15$--$0.18^\circ$ given in the Supplementary Information of Ref.~\cite{CMEZrTe5} the field perpendicular to the current at 9~T is below $0.03$~T, and the transverse magnetoresistance of the same crystal at this field [Fig.~1(a) of Ref.~\cite{CMEZrTe5}] is only $\approx0.02$~m$\Omega$\,cm{ (read from the low-field part of that curve; Ref.~\cite{CMEZrTe5} does not state whether the crystal of its Fig.~1(a) is the one of Fig.~S1, so that this value is only indicative)}. This estimate does not bound the effect of the misalignment on the longitudinal resistance: in an inhomogeneous, strongly anisotropic sample a small transverse component can change the current paths, and the transverse magnetoresistance refers to a different geometry. We therefore do not exclude an extrinsic contribution to the upturn. The comparison with the raw curve tests whether the intrinsic mechanism alone can account for the whole curve; the agreement shows that it can, and it is a possible explanation of the upturn, not a proof that the misalignment is negligible. The same applies to the weak-field rise, which we attribute to the domains. Tests of the even background of one shape, $\propto B^2$, and of the fit restricted to 0.2--7~T are given in Section~\ref{sec:fit}; the background-subtracted curve of Fig.~2(a) of Ref.~\cite{CMEZrTe5}, from which the upturn is removed by construction, is not described by the present theory, in which the growth above the minimum is intrinsic. The two interpretations can be distinguished by the dependence of the upturn on a controlled misalignment angle and by measurements above 9~T.}

\textit{Absolute level.} The curve is digitized from Fig.~S1(a) of Ref.~\cite{CMEZrTe5}, which has a scale bar of 0.8~m$\Omega$\,cm but no labeled axis. The 20~K trace, which is not shifted, appears both in Fig.~S1(a) and, with a labeled axis, in Fig.~S1(b) of Ref.~\cite{CMEZrTe5}; the two differ by a constant $0.30\pm0.01$~m$\Omega$\,cm (at $B=0$, at the minimum, and at 9~T), so that the lower edge of the frame of Fig.~S1(a) lies at $0.30$~m$\Omega$\,cm and not at zero. With this level, and with the offset of $-0.2$~m$\Omega$\,cm of the 5~K trace undone, the zero-field resistivity at 20~K is $1.27$~m$\Omega$\,cm, in agreement with the value $\rho(0)\approx1.2$~m$\Omega$\,cm quoted in Ref.~\cite{CMEZrTe5}, and at 5~K it is $1.155$~m$\Omega$\,cm, in agreement with Fig.~2(a) of Ref.~\cite{CMEZrTe5} (1.165~m$\Omega$\,cm). The level is thus fixed in three steps. (1) The 20~K trace is drawn in both panels without an offset: in Fig.~S1(a) without an axis and in Fig.~S1(b) with an axis. (2) The constant difference between the two drawings gives the value of the resistivity at the lower edge of the frame of Fig.~S1(a). (3) The 5~K trace is drawn in Fig.~S1(a) with a known offset, so that it can now be read on the same scale. The value quoted in the text of Ref.~\cite{CMEZrTe5} and its Fig.~2(a) are two independent checks of the result. {The digitized curves at 5 and 20~K, with the absolute level fixed in this way, {are available from the authors upon reasonable request} for both directions of the field, together with the symmetrized curves and the uncertainty (\ref{eq:errband}).} Taking the lower edge of the frame as zero would give $0.855$~m$\Omega$\,cm. This was done in Ref.~\cite{BZZ_CA}, so that the 5~K curve shown there lies 0.30~m$\Omega$\,cm too low. The absolute level matters because the theory predicts $\rho(B)/\rho(0)$, with the impurity strength calibrated to $\rho(0)$ (Section~\ref{sec:params}). A wrong zero of the axis would change $\rho(0)$ and all relative changes of the resistivity, e.g., the depth of the drop and the height of the low-field maximum.

\textit{Symmetrization and uncertainty.} For $\mathbf B\parallel\mathbf I$ the Onsager relation requires $\rho_{zz}(B)=\rho_{zz}(-B)$, so that the difference between the two branches is an experimental artifact (a misalignment of the contacts or a small Hall pickup). We therefore use the symmetrized curve $\rho_{\rm sym}(B)=\frac12[\rho(B)+\rho(-B)]$ with the uncertainty
\begin{equation}
\delta\rho(B)=\Big[\tfrac14\big(\rho(B)-\rho(-B)\big)^2+\delta_{\rm dig}^2\Big]^{1/2},
\label{eq:errband}
\end{equation}
where $\delta_{\rm dig}=0.01$~m$\Omega$\,cm is the accuracy of the digitization. The two branches deviate from the symmetrized curve by $\pm\frac12[\rho(B)-\rho(-B)]$; this half-difference measures the antisymmetric artifact and is taken as the uncertainty of $\rho_{\rm sym}${; it is half of the full difference between the two branches, so that a residual within $\pm\delta\rho$ means that the theory lies between the branches (up to the digitization error)}. The digitization error is added in quadrature, Eq.~(\ref{eq:errband}), so that $\delta\rho$ does not vanish where the two branches coincide. Between 0.2 and 9~T, $\delta\rho$ lies between $0.011$ and $0.046$~m$\Omega$\,cm.

Since $\delta\rho$ is a systematic uncertainty that varies smoothly with the field, not independent noise, $\chi^2/{\rm point}$ measures the deviation in units of $\delta\rho$ and has no statistical meaning. {Here $\chi^2$ is defined in Eq.~(\ref{eq:pVIII-chi2}) below. A value $\chi^2/{\rm point}\approx1$ means that the theory deviates from $\rho_{\rm sym}$ on average by about $\delta\rho$, i.e., by about the difference between the two measured branches; a value well below 1 means that the calculated curve lies within the band set by this difference. We use $\chi^2$ only as a measure of the quality of the description and to compare the variants of the calculation obtained with the same numerical procedure (Section~\ref{sec:fit}).} The zero-field resistivity, $\rho(0)=1.155$~m$\Omega$\,cm, fixes $u_0^2n_{\rm imp}$, Eq.~(\ref{eq:calib}).

The curve has four features: (i) the resistivity first grows, by 8\% to a maximum at $B\approx1.4$~T; (ii) between 1.4 and 6.2~T it falls by a factor of two; (iii) between 6.2 and 9~T it grows again, by a factor of 1.5; (iv) there are no quantum oscillations. 

These features are explained below as follows. The rise (i) is not a quantum effect: it is a classical effect of domains of different disorder strength, which force the current through poorly conducting parts of the sample (Section~\ref{sec:inhom}). The fall (ii) is produced by the anomalous conductivity that appears when a region of the sample enters the quantum limit; it is {broader and shallower than in a homogeneous crystal}, because different regions enter this limit at different fields{, and it is smoothed also by the temperature} (Sections~\ref{sec:zrte5}\,C and \ref{sec:inhom}). The growth (iii) is the decrease of the anomalous conductivity in the quantum limit, where $\mu$ decreases at fixed carrier density and $M_0$ grows (Section~\ref{sec:zrte5}\,C). The oscillations (iv) are removed by the thermal smearing at weak field and by the distribution of the local chemical potential at stronger field (Section~\ref{sec:fit}).

\subsection{Parameters and the calibration of the disorder}
\label{sec:params}

{The input falls into three groups (Table~\ref{tab:input}): (a) the band parameters, taken from independent measurements on other samples; (b) the impurity strength $u_0^2n_{\rm imp}$, calibrated to the measured zero-field resistivity within the same model; (c) four parameters of the inhomogeneity of the sample, fitted to the magnetoresistance {for a representative gap, which is chosen by comparing the fits with {$2\Delta=0.1$--7~meV} (Table~\ref{tab:gap})}. No other parameter is adjusted.}

\textit{Band parameters: velocities.} For $\mathbf B\parallel a$ the velocities are $v_F=6.85\times10^5$~m/s along the field and $v_\perp=(v_bv_c)^{1/2}=1.43\times10^5$~m/s across it, from infrared magneto-spectroscopy~\cite{JiangZrTe5PRL2020}, which measures this geometric mean directly for $\mathbf B\parallel a$; $a=3.99$~\AA, and $v_\perp/v_F=0.209$. {In the magneto-infrared fit the velocities are correlated with the gap obtained there, and they were measured on another sample; we take $\pm10\%$ as their uncertainty. Since the depopulation fields at fixed $\mu_0$ are proportional to $(\mu_0^2-\Delta^2)/v_\perp^2$, the fit to the measured fields keeps $(\mu_0^2-\Delta^2)/v_\perp^2$ nearly fixed, and the density, $\propto(\mu_0^2-\Delta^2)^{3/2}/(v_Fv_\perp^2)$, changes in proportion to $v_\perp$: by $\pm10\%$. Through the Fermi momentum of the LLL at fixed density this changes $\mu$ in the quantum limit and the gap inferred from the quantum-limit level by about $\pm0.6$~meV (Table~\ref{tab:budget}).} For a cone with the velocities $v_b$ and $v_c$ in the $b$--$c$ plane the change of variables $p_b=(v_c/v_b)^{1/2}p_b'$, $p_c=(v_b/v_c)^{1/2}p_c'$ conserves the area in momentum space, and hence the magnetic flux, and makes the cone isotropic with the velocity $(v_bv_c)^{1/2}$. The Landau levels of the linear part of the spectrum therefore depend only on the geometric mean of the two velocities. The quadratic (Wilson) terms are not reduced in this way. After the same change of variables, $\beta_b\Pi_b^2+\beta_c\Pi_c^2$ becomes $A\Pi_x^2+C\Pi_y^2$ with $A=\beta_bv_c/v_b$ and $C=\beta_cv_b/v_c$. The model keeps the isotropic part $\frac12(A+C)(\Pi_x^2+\Pi_y^2)$, which defines $r_\perp$. For $A\ne C$ the remainder $\frac12(A-C)(\Pi_x^2-\Pi_y^2)$ contains $\hat a^2$ and $\hat a^{\dagger2}$ and couples the level $N$ to $N\pm2$. Relative to the level spacing at the Fermi level its matrix element is $\frac12\varepsilon_a(\mu a_\perp/\hbar v_\perp)[(N+1)(N+2)]^{1/2}$, with $\varepsilon_a=(A-C)/(A+C)$, i.e., at most $0.18\,|\varepsilon_a|$ for $N=1$ at $\mu=11$~meV. It mixes the levels $N$ and $N\pm2$ with an amplitude of this order and shifts them at the second order, by about $0.03\,\varepsilon_a^2$ of the spacing. This estimate applies to $N=1$, i.e., to the entrance into the quantum limit, where the selection rule is used. Since the ratio grows as $[(N+1)(N+2)]^{1/2}$, it is not a uniform estimate for many occupied levels: there the coupling can exceed the level spacing, depending on the unknown $\varepsilon_a$, and the anisotropic part acts as an anisotropy of the transverse part of the chirality-mixing amplitude, Eq.~(\ref{eq:MN}), along the Fermi line. In the otherwise isotropic rescaled model the interchange of the two transverse axes changes the sign of $\varepsilon_a$ and leaves $\sigma_{zz}$ invariant, so that a regular expansion of $\sigma_{zz}$ in $\varepsilon_a$ starts at the second order. This correction is not included either. The anisotropy $\varepsilon_a$ of the Wilson terms of \ZrTe{} is not fixed by the measured $g$ factor, which determines only $A+C$; this coupling is a correction of the order of the parameter of the transverse expansion, and it is not included.

\textit{Transverse lattice spacing.} The transverse lattice spacing of the model is an effective quantity, since the $b$--$c$ plane of \ZrTe{} is strongly anisotropic. We fix it by Eq.~(\ref{eq:gsdh}) and the spin splitting $g=3.19$ measured for $\mathbf B\parallel a$~\cite{Liu2016}: $a_\perp=g\hbar/(2m_ev_\perp)=12.9$~\AA, comparable with $(bc)^{1/2}=14.1$~\AA, and $r_\perp=0.676$. The logic is the following. In the model the spin splitting of the Landau levels at their band bottoms is produced by the transverse Wilson term, and its $g$ factor is $g_W=2m_ev_\perp a_\perp/\hbar$, Eq.~(\ref{eq:gsdh}). With $v_\perp$ known, the measured $g$ fixes $a_\perp$, and by Eq.~(\ref{eq:rperp}) $r_\perp=v_\perp a_\perp/(v_Fa)$ in the SI units. {The attribution of the whole measured splitting to the Wilson term is an assumption of the model. With the projected Zeeman terms of Section~\ref{sec:zeeman} the measured splitting fixes a combination of $a_\perp$, $c_1$, and $c_2$, not $a_\perp$ alone; $a_\perp$ is therefore an effective parameter inferred under the assumption $c_1=c_2=0$, and not a measured quantity (the effect of $c_1$ is estimated in Table~\ref{tab:zeeman}).}{ Since $c_2$ has the matrix structure of the splitting term, the fitted $a_\perp$ represents the transverse Wilson term together with $c_2$: the splitting coefficient of the model is that of ``Wilson $+\,c_2$'', and only the orbital term $r_\perp|B|N$ of $C_N$ distinguishes them (Section~\ref{sec:zeeman}). The opposite extreme, in which the measured $g$ comes from $c_1$ and $r_\perp$ takes its isotropic value, is considered in Section~\ref{sec:fit} (Table~\ref{tab:order}).} This number enters the transport in three places. (1) It determines the splitting of the levels $N\ge1$ and its part $\delta\tilde E_N$, Eq.~(\ref{eq:dEgsdh}). (2) It determines the field term of $M_0$ in Eq.~(\ref{eq:MNSI}) below; with $\mu_B=|e|\hbar/(2m_e)$ and Eq.~(\ref{eq:gsdh}),
\begin{equation}
\frac{v_\perp a_\perp|e||B|}{2\mu}=\frac{g_W\mu_B|B|}{2\mu},
\label{eq:pVIII-M0g}
\end{equation}
i.e., this term is half of the measured spin splitting divided by $\mu$. (3) Since $r_\perp\gg v_\perp^2/v_F^2$, it makes the amplitudes $M_N$ of the levels $N\ge1$ grow with $N$, Eq.~(\ref{eq:MNSI}). The contributions of the transverse lattice terms to the chirality relaxation, below and in the quantum limit, are therefore fixed by measured quantities, if the measured $g$ factor is attributed to the transverse Wilson term and the term $c_2$ of the projected Zeeman coupling vanishes (Section~\ref{sec:zeeman}), and are not adjusted to the magnetoresistance; the remaining contribution, that of the gap, is discussed next.

For $\mu_0\approx11$~meV, $\mu_0a_\perp/\hbar v_\perp\approx0.15$, and the magnetic length at 9~T is $6.6\,a_\perp$, so that the transverse expansion of Section~\ref{sec:H} holds. The terms omitted in Eq.~(\ref{eq:Hexp}) are of the relative order $(\mu a_\perp/\hbar v_\perp)^2$ (Section~\ref{sec:K}). 

\textit{Gap.} The gap of \ZrTe{} is sample and temperature dependent; infrared magneto-spectroscopy gives $2\Delta\approx9.4$~meV~\cite{JiangZrTe5Mass2017} and $2\Delta\approx10$~meV~\cite{ChenPNAS2017}, the magneto-infrared fit of Ref.~\cite{JiangZrTe5PRL2020}, from which we take the velocities, gives $2\Delta\approx15$~meV, optical spectroscopy gives $2\Delta\approx6$~meV at low temperature~\cite{MartinoZrTe5PRL2019}, and Landau-level spectroscopy gives $2\Delta=5\pm1$~meV at low temperature~\cite{Mohelsky2023}, measured on samples other than that of Ref.~\cite{CMEZrTe5}. The gap enters the amplitudes $M_N$ through the term $\Delta/\mu$ of Eq.~(\ref{eq:MNSI}), which in the quantum limit is the main part of $M_0$; since the conductivity there is proportional to $(1-M_0^2)/(2M_0^2)$, Eq.~(\ref{eq:singleres}), the gap sets the level and the slope of the resistivity above the drop.

We take $\Delta$ with the same sign as the Wilson terms of Eq.~(\ref{eq:Hlat}), i.e., a non-inverted band ordering at the center of the Brillouin zone, as concluded from the temperature dependence of the gap in Ref.~\cite{Mohelsky2023}; magneto-optical data have also been interpreted with an inverted ordering~\cite{ChenPNAS2017,JiangZrTe5PRL2020,Jiang2023}. If $\Delta$ and the transverse Wilson term had opposite signs, the first and the last terms of $M_0$ in Eq.~(\ref{eq:MNSI}) would partly cancel, $M_0$ would be smaller, and the chirality would relax more slowly; for $\mu_0=11$~meV the homogeneous crystal would then have $\rho/\rho(0)=0.12$ and 0.17 at 7 and 9~T, instead of 0.34 and 0.61.  The comparison below assumes the non-inverted ordering{; the inverted one is tested in Section~\ref{sec:fit} (Table~\ref{tab:order})}.

We treat the gap as a parameter of the comparison {and compare $2\Delta=0.1$--7~meV with one procedure (Section~\ref{sec:fit})}; it enters the transport mainly through $M_0$, Eq.~(\ref{eq:MNSI}). Restoring the lattice spacing and the SI units, the amplitudes and the filling parameter are
\begin{equation}
\begin{aligned}
M_0&\simeq\frac{\Delta}{\mu}+\frac{(\mu^2-\Delta^2)a}{2\hbar v_F\mu}+\frac{v_\perp a_\perp|e||B|}{2\mu},\\
M_N&\simeq\frac{\Delta}{\mu}+\frac{(\mu^2-\Delta^2)a}{2\hbar v_F\mu}\\
&\quad-\Big(\frac{v_\perp^2}{v_F^2}-r_\perp\Big)\frac{v_F|e||B|a\,N}{\mu}\qquad(N\ge1),\\
\nu_B&=\frac{\mu^2}{2\hbar|e|v_\perp^2|B|}.
\end{aligned}
\label{eq:MNSI}
\end{equation}
Here $\mu$ is the chemical potential in the field, $\mu(B)$, determined at the fixed carrier density of the region (Section~\ref{sec:full}), and not its zero-field value $\mu_0$. Equation~(\ref{eq:MNSI}) is Eq.~(\ref{eq:MN}) in the SI units. The terms of $M_0$ are the Dirac mass, the longitudinal Wilson term, and the zero-point transverse Wilson term (\ref{eq:pVIII-M0g}).

In the last term of $M_N$, $r_\perp$ comes from the transverse Wilson term of the mass function $C_N$, Eq.~(\ref{eq:CN}), and $-v_\perp^2/v_F^2$ from the reduction of the longitudinal Wilson term by the transverse motion; for \ZrTe{} the former dominates. The filling parameter $\nu_B$ is approximately the number of occupied levels $N\ge1$ (exactly, the level $N$ is occupied if $N/\nu_B<1-M_N^2$, Eq.~(\ref{eq:disp})); it decreases as $1/|B|$ at fixed $\mu$, and the quantum limit is reached when it falls below $1/(1-M_1^2)$, which is close to 1.

\textit{Calibration of the impurity strength.} {For point-like impurities the concentration and the strength of the impurities appear only in the combination $u_0^2n_{\rm imp}$. It is determined from one measured number, $\rho(0)$, and the field dependence of the resistivity of a homogeneous region is then obtained without any further parameter of the disorder.} The impurity strength enters the theory only through the overall factor $u_0^2n_{\rm imp}$, which is fixed by the measured zero-field conductivity. In Ref.~\cite{BZZ_CA} it is fixed by joining the quantum-limit result to the semiclassical branch at the depopulation field of the first excited level; in Eq.~(\ref{eq:sigD}) it is related to $\sigma(0)$ by the massless Boltzmann formula.

Here we require instead that the zero-field limit of the same model, in the same self-consistent Born and ladder approximations and with the same regulator of the transverse momenta as the Landau-level calculation, Eq.~(\ref{eq:Nlev}), reproduces the measured value exactly:
\begin{equation}
\begin{aligned}
&\sigma_{zz}\big(B=0;\,u_0^2n_{\rm imp}\big)=\sigma(0)\equiv1/\rho(0),\\
&u_0^2n_{\rm imp}=\zeta\,u_B,\qquad u_B\equiv\frac{v_F^2}{\pi\sigma(0)},
\end{aligned}
\label{eq:calib}
\end{equation}
where $u_B$ is the Boltzmann value (\ref{eq:sigD}) and $\zeta$ is the correction factor (Appendix~\ref{app:calib}). Thus $\zeta$ is the ratio of the impurity strength required by the complete zero-field calculation to the massless Boltzmann estimate; the calibration is done separately for every $\mu_0$. For $2\Delta=6$~meV we find $\zeta=0.72, 0.80, 0.85, 0.89$ for $\mu_0=9$, $11$, $13$, $15$~meV: since $\Delta/\mu_0$ is not small, the massless Boltzmann formula overestimates the conductivity.

\textit{Why $\zeta<1$.} A value $\zeta<1$ means that at a given disorder the complete model conducts less than the massless formula predicts, so that a weaker disorder is needed to reproduce the measured $\sigma(0)$. The mass acts in two ways: it reduces the velocity at the Fermi level, and it allows the backscattering, which is suppressed for massless Dirac fermions. In the Boltzmann description of a massive cone the squared velocity is reduced by the factor $1-\Delta^2/\mu_0^2$, and the overlap of the spinors is $\frac12[1+\Delta^2/\mu_0^2+(1-\Delta^2/\mu_0^2)\cos\vartheta]$, where $\vartheta$ is the scattering angle. The average of this overlap with the weight $1-\cos\vartheta$ is $\frac13(1+2\Delta^2/\mu_0^2)$ instead of $\frac13$, so that the conductivity at given disorder is reduced by the factor $(1-\Delta^2/\mu_0^2)/(1+2\Delta^2/\mu_0^2)$. These effects decrease as $\Delta/\mu_0$ decreases, and $\zeta$ approaches 1 for larger $\mu_0$. The lattice terms, the finite width, and the momentum cutoff change $\zeta$ further (Appendix~\ref{app:num}, check (vii)).

\textit{Widths and mean free path.} At $\mu_0=11$~meV the zero-field width of the states at the Fermi level, the projection of $\hat\Gamma$ onto them, is $0.35$~meV, the transport time is $\tau_{\rm tr}=1.3$~ps, and $k_Fl\approx21$, with $k_Fl=(\mu_0^2-\Delta^2)^{1/2}\tau_{\rm tr}/\hbar$. The width is about six times smaller than $\hbar/2\tau_q\approx2$~meV obtained from the quantum lifetime $\tau_q\approx1.6\times10^{-13}$~s measured in \ZrTe{} for the cyclotron orbits in the $b$--$c$ plane~\cite{ZhengZrTe5SdH2016,Liu2016}; a long-range disorder, which shortens $\tau_q$ much more than $\tau_{\rm tr}$, is not contained in the model. The quantum lifetime counts every scattering event with the same weight, and the transport time with the weight $1-\cos\vartheta$, so that a smooth potential shortens mainly $\tau_q$. In the model the widths of the Landau levels are tied to the transport time by the calibration. {This matters for the statement that the split levels suppress the axial pole below the quantum limit (Section~\ref{sec:split}). The suppression requires the chirality-mixing splitting $\delta\tilde E_N$ to be comparable with the width $w$ that destroys the coherence of the two states of a pair, Eq.~(\ref{eq:retainZ}); at 3~T $\delta\tilde E_N$ is a few tenths of meV, comparable with the model width 0.35~meV. If the additional broadening of $\approx2$~meV indicated by $\tau_q$ also destroyed this coherence, $\delta\tilde E_N/w$ would be about six times smaller, the pairs would retain most of their chirality, and the anomalous part below the quantum limit would be larger than calculated. Whether a smooth potential, which transfers small momenta, destroys this coherence depends on its matrix structure and is not contained in the model. The suppression of the axial pole below the quantum limit is therefore a result for short-range disorder with the calibrated widths.}

The disorder is weak, and the self-consistent Born and ladder approximations are well justified. The relevant small parameters are $1/(k_Fl)$ and the ratio of the width to $\mu$ (Section~\ref{sec:zeeman}, paragraph \textit{Approximations}); both are small for the calibrated disorder. As in Ref.~\cite{BZZ_CA}, we assume that the point-like impurities, which determine the widths of the levels, are responsible for the whole zero-field resistivity.

\begin{table}[t]
\caption{Input of the calculation for \ZrTe{}, $\mathbf B\parallel a$. {The gap is a representative value chosen among the compared gaps{ (0.1--7~meV}{, seven gaps on the grid of $\mu_0$ with the step 0.5~meV and three, 5--7~meV, with the step 0.25~meV)}, and the last four numbers are fitted (Section~\ref{sec:fit}); together these are the five parameters adjusted to the data.}}
\label{tab:input}
\centering\small
\renewcommand{\arraystretch}{1.12}
\begin{tabular}{@{}lll@{}}
\toprule
quantity & value & source\\
\midrule
$v_F$, $v_\perp$ & $(6.85,\,1.43)\times10^5$~m/s & \parbox[t]{3.75cm}{\raggedright\leavevmode infrared magneto-spectroscopy~\cite{JiangZrTe5PRL2020}}\\
$a$ & 3.99~\AA & \parbox[t]{3.75cm}{\raggedright\leavevmode lattice constant}\\
$a_\perp$ ($r_\perp$) & 12.9~\AA{} (0.676) & \parbox[t]{3.75cm}{\raggedright\leavevmode {inferred from} $g=3.19$, $\mathbf B\parallel a$~\cite{Liu2016}, Eq.~(\ref{eq:gsdh}){, assuming $c_1=c_2=0$}}\\
$\rho(0)$ & 1.155~m$\Omega$\,cm & \parbox[t]{3.75cm}{\raggedright\leavevmode Fig.~S1(a) of Ref.~\cite{CMEZrTe5}, level from Fig.~S1(b)}\\
$u_0^2n_{\rm imp}$ & Eq.~(\ref{eq:calib}) & \parbox[t]{3.75cm}{\raggedright\leavevmode calibration to $\rho(0)$}\\
\midrule
\multicolumn{3}{@{}l}{\emph{{adjusted to the data}}}\\
$2\Delta$ & 6~meV & \parbox[t]{3.75cm}{\raggedright\leavevmode representative; {0.1--7~meV compared in Table~\ref{tab:gap}, best 5--6~meV}; optics on other samples: 5--15~meV~\cite{JiangZrTe5Mass2017,ChenPNAS2017,JiangZrTe5PRL2020,MartinoZrTe5PRL2019,Mohelsky2023}}\\
$\bar\mu_0$, $s_\mu$ & 10.7~meV, 12\% & \parbox[t]{3.75cm}{\raggedright\leavevmode Eq.~(\ref{eq:Pmu})}\\
$\delta$, $a_d$ & 0.75, 2.3 & \parbox[t]{3.75cm}{\raggedright\leavevmode domains, Eqs.~(\ref{eq:lambda}), (\ref{eq:brugg}); real-space aspect ratio $\approx11$}\\
\bottomrule
\end{tabular}
\end{table}

\subsection{Conductivity of a homogeneous crystal}

We first consider a crystal in which the chemical potential and the disorder are the same everywhere. The carrier density is fixed by the zero-field chemical potential $\mu_0$. The density, and not the chemical potential, is kept constant, since the number of carriers is set by the doping of the crystal; the field only redistributes them among the Landau levels. At each field $\mu(B)$ is determined at this density from the exact spectrum of all levels (Section~\ref{sec:full} and Appendix~\ref{app:num}), the matrix widths from Eq.~(\ref{eq:SCBA}), the ladder from Eq.~(\ref{eq:BS}), and the conductivity from Eq.~(\ref{eq:sigzz}).

\begin{figure}[t]
\centering
\includegraphics[width=\columnwidth]{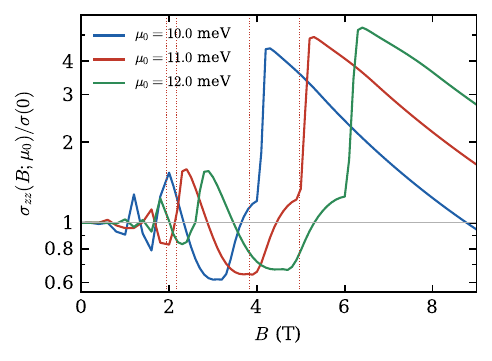}
\caption{Longitudinal conductivity, Eq.~(\ref{eq:sigzz}), in the finite-width retarded--advanced ladder approximation, of a homogeneous crystal at {$T=0$ and} fixed carrier density, in units of its zero-field value, for three values of the zero-field chemical potential $\mu_0$. Self-consistent matrix broadening and impurity ladder with all Landau levels and the splitting of the degenerate states; parameters of Table~\ref{tab:input}. {Dotted lines: threshold fields for $\mu_0=11$~meV, at which a split branch of a level empties at fixed density: the two branches of $N=2$ at {1.95 and 2.17}~T and the two branches of $N=1$ at {3.84 and 4.98}~T{ (crossings of the clean bands with the chemical potential at fixed density)}. The horizontal line marks $\sigma(0)$; the dips below it before the thresholds are those of Fig.~\ref{fig:pinch}(a).}}
\label{fig:micro}
\end{figure}

Figure~\ref{fig:micro} shows the conductivity (\ref{eq:sigzz}), in the finite-width retarded--advanced ladder approximation, of a homogeneous crystal for three values of $\mu_0$ at fixed carrier density. The level spacing at the Fermi level, $\hbar\omega_c=\hbar|e|Bv_\perp^2/\mu\approx1.2$~meV per tesla at $\mu=11$~meV, exceeds the width above a fraction of a tesla, and three regimes are seen in Fig.~\ref{fig:micro} from left to right; the curves for larger $\mu_0$ are shifted to stronger fields, since a larger density requires a stronger field to empty the levels. The level spacing follows from $E_N^2\simeq\Delta^2+\hbar^2v_F^2p_z^2+2\hbar|e||B|v_\perp^2N$: at the Fermi level $\partial E_N/\partial N=\hbar|e||B|v_\perp^2/\mu=\hbar\omega_c$.

(i) At weak field the conductivity oscillates about $\sigma(0)$ with the filling of the levels. These are the Shubnikov--de Haas oscillations, periodic in $1/B$: as the field grows, the levels pass through the Fermi level one by one. At weak field the anomalous part of the conductivity is small, Eq.~(\ref{eq:weak}).

(ii) Before the quantum limit the conductivity decreases {toward} each threshold $B_N$, where the level $N$ is depopulated, and is below $\sigma(0)$ over a large part of this range. Near a threshold the non-anomalous conductivity is suppressed, since the velocity of the emptying level vanishes while its contribution to the widths of all states grows. The anomalous enhancement is weak, $1/|1-q_5|\le2.5$ for $\mu_0=11$~meV between 2~T and the depopulation of the level $N=1$ ($|1-q_5|$ is the distance of the axial eigenvalue from the dc pole; it is the fraction of the axial charge lost per scattering event only for an isolated slow mode, and a real eigenvalue alone does not establish this). The reason is the strong chirality relaxation of the levels $N\ge1$, which is caused by the chirality-mixing splitting, Eq.~(\ref{eq:dEgsdh}), and by the amplitudes $M_N$, which grow with $N$ since $r_\perp\gg v_\perp^2/v_F^2$, Eq.~(\ref{eq:MN}). In this range of fields $q_5$ is complex at 27 of the 29 fields between 2~T and $B_{\rm QL}=4.98$~T, the modal attenuation per ladder iteration is $1-|q_5|\approx0.4$--0.6, and the axial group is not isolated from the other modes, $d_{\rm iso}\le0.8$, Eq.~(\ref{eq:diso}) (Table~\ref{tab:pinch}); at weaker fields the axial eigenvalue is closer to the pole, $1-q_5\approx0.2$ at 0.6~T, where $q_5$ is real. Here $q_5$ is the eigenvalue of the axial mode of the complete kernel of Eq.~(\ref{eq:BS}), found numerically, Eq.~(\ref{eq:spectral}); the closed form (\ref{eq:q5}) is its leading order without the splitting, and the anomalous enhancement $1/|1-q_5|$ is the factor of Eq.~(\ref{eq:spectral}), not the conductivity itself. These features near the thresholds are sensitive to the neglected field-dependent real part of the self-energy (Section~\ref{sec:SCBA}).  

The physical picture of this regime is the following. A level close to its threshold has a small longitudinal velocity $v_F\sigma_N$ and a large one-dimensional density of states, proportional to $1/\sigma_N$. Since the self-energy is one matrix for all levels, Eq.~(\ref{eq:Gammahat}), this level adds $\epsilon/\sigma_N$ ($\epsilon$ is the disorder width (\ref{eq:eps})) to the widths of the states of all levels, including those that carry most of the current, while its own contribution to the current is small. The non-anomalous conductivity therefore decreases {toward} each threshold. The anomalous part does not compensate this decrease: the axial charge injected into the LLL is shared with all occupied levels, and the chirality relaxes fast in the split levels $N\ge1$ (Section~\ref{sec:split}), so that the axial group is far from the dc pole. The large chiral enhancement of the conductivity is thus absent as long as an excited level is occupied.

(iii) At the depopulation of the last excited level the conductivity rises rapidly: for $\mu_0=11$~meV, $\sigma_{zz}/\sigma(0)=1.34$, 2.60, and 4.85 at 5.0, 5.1, and 5.2~T. The emptied level $N=1$ still broadens the states at the Fermi level, and between 6 and 9~T the conductivity agrees with the LLL value $(1-M_0^2)/(2M_0^2\zeta)$, where $\zeta$ is the calibration factor of Eq.~(\ref{eq:calib}), within 3\%; the difference is the contribution of the empty levels inside the window of the regulator (\ref{eq:Nlev}) to the widths. {The rise marks the quantum limit: only the LLL is occupied, and the axial charge relaxes only through the backscattering with the amplitude $M_0$. The current relation of the LLL explains why an imbalance of its two Fermi points carries current; the rise alone does not measure the residue of an isolated pole, which is given in Table~\ref{tab:pinch}{ as the median pole fraction $f_5$ over the fields where the axial group is isolated} (at the first sampled field above the crossing, 5.0~T, the axial group is still complex and not isolated). The LLL value follows from Eq.~(\ref{eq:singleexpl}) at $N=0$ and from the calibration (\ref{eq:calib}), $\sigma(0)=v_F^2/(\pi u_B)$ and $u_0^2n_{\rm imp}=\zeta u_B$ (in the units of Section~\ref{sec:H}):
\begin{equation}
\frac{\sigma_{zz}^{\rm LLL}}{\sigma(0)}=\frac{v_F^2}{\pi u_0^2n_{\rm imp}\sigma(0)}\,\frac{1-M_0^2}{2M_0^2}=\frac{1-M_0^2}{2M_0^2\zeta}.
\label{eq:pVIII-QL}
\end{equation}
The field enters only through $M_0$ and $\mu(B)$.} 

\textit{Fields of the thresholds.} For $\mu_0=11$~meV the two bands of $N=2$ are emptied at {1.95 and 2.17}~T, and the upper and the lower bands of $N=1$ at {3.84 and 4.98}~T; the continuum estimate $B_1=(4/3)^{2/3}(\mu_0^2-\Delta^2)/(2\hbar|e|v_\perp^2)=5.0$~T, which includes the growth of $\mu$ at fixed density, agrees with the depopulation of the lower band of $N=1$ at {4.98}~T. The two bands of a level $N\ge1$ are the two states split by the transverse Wilson term, Eq.~(\ref{eq:Esplit}); the upper band has the higher bottom and is emptied first, so that each level is depopulated in two steps separated by the spin splitting. 

The continuum estimate follows from the conservation of the carrier number. At $B=0$ the density of the two Weyl cones is $n=(\mu_0^2-\Delta^2)^{3/2}/(3\pi^2\hbar^3v_Fv_\perp^2)$. Just above $B_1$ only the LLL is occupied; it has $|e||B|/(2\pi\hbar)$ states per unit area and the occupied interval $2k_F$ of the longitudinal momentum, so that $n=|e||B|k_F/(2\pi^2\hbar)$ with $\hbar v_Fk_F=(\mu^2-\Delta^2)^{1/2}$. The level $N=1$ (with the splitting neglected) is emptied when its bottom reaches the Fermi level, $\mu^2-\Delta^2=2\hbar|e||B_1|v_\perp^2$. Equating the two densities gives
\begin{equation}
\begin{aligned}
\frac{(2\hbar|e|B_1v_\perp^2)^{3/2}}{4\pi^2\hbar^3v_Fv_\perp^2}&=\frac{(\mu_0^2-\Delta^2)^{3/2}}{3\pi^2\hbar^3v_Fv_\perp^2},\\
2\hbar|e|B_1v_\perp^2&=\Big(\frac43\Big)^{2/3}(\mu_0^2-\Delta^2),
\end{aligned}
\label{eq:pVIII-B1}
\end{equation}
i.e., $\mu$ grows at fixed density as the levels are emptied. Since the thresholds scale as $\mu_0^2-\Delta^2$, this relation is used below to compare regions with different $\mu_0$. 

\textit{Growth of the resistivity in the quantum limit.} In the quantum limit the conductivity decreases with the field: at fixed density the Fermi momentum of the LLL is $2\pi^2n/|B|$, so that $\mu$ decreases (from 8.8 to 7.3~meV between 7 and 9~T for $\mu_0=11$~meV), and $M_0\simeq\Delta/\mu+v_\perp a_\perp|e||B|/(2\mu)$, Eq.~(\ref{eq:MNSI}), increases: the resistivity grows from 0.34 to 0.61 times $\rho(0)$ between 7 and 9~T. The Fermi momentum $2\pi^2n/|B|$ is written in the units of Section~\ref{sec:H}; in the SI units it is $k_F=2\pi^2\hbar n/(|e||B|)$, from $n=|e||B|k_F/(2\pi^2\hbar)$, as in Eq.~(\ref{eq:pVIII-B1}). In words: the Landau degeneracy grows as $|B|$, so that at fixed density the occupied interval of the longitudinal momentum shrinks as $1/|B|$, and the chemical potential descends {toward} the bottom of the LLL. Both terms of $M_0$ then grow, the chirality flips become more frequent, and the conductivity (\ref{eq:pVIII-QL}) decreases. This is the growth (iii) of the measured resistivity above the minimum, which Ref.~\cite{CMEZrTe5} attributed to the misalignment.

{At $T=0$ a homogeneous crystal with $\mu_0=11$~meV shows quantum oscillations, a resistivity that exceeds $\rho(0)$ by up to 56\% before the quantum limit, and a drop in two steps at its entrance, the second of which, at $B_1$, is steep. At 5~K, the temperature of the measurement, the thermal smearing (Section~\ref{sec:inhom}) removes the steep drop, and the resistivity does not exceed $\rho(0)$ before the quantum limit. An oscillation with the minimum $0.75\rho(0)$ at 2.4~T remains, and the resistivity then falls to $0.23\rho(0)$ at 5.6~T. The data show no oscillation: the resistivity falls smoothly from 1.4~T on, and only to $0.53\rho(0)$ at 6.2~T. Both observations point to an inhomogeneous chemical potential.} Moreover, the measured resistivity exceeds $\rho(0)$ at weak field, where the conductivity of the homogeneous crystal stays close to $\sigma(0)$. The next subsection introduces the two kinds of inhomogeneity that resolve these discrepancies: regions with different local chemical potentials, which smear the thresholds, and domains of different disorder strength, which produce the positive magnetoresistance at weak field.

\subsection{Distribution of the chemical potential}
\label{sec:inhom}

{The sample is described by two kinds of inhomogeneity: (1) regions with different carrier densities, labeled by their zero-field chemical potential $\mu_0$, which smear the thresholds of the levels; (2) domains of different disorder strength inside a region, at the same $\mu_0$, produced by defects that do not dope, which give the positive magnetoresistance at weak field. The length scales, justified in this subsection, obey
\begin{equation}
\lambda_{\rm TF}\ll v_F\tau_{\rm tr}\ll\text{domains}\ll\text{regions of different }\mu_0 .
\end{equation}
Since the domains and the regions are much larger than the mean free path, each of them has its own local conductivity tensor, calculated in Sections~\ref{sec:full} and \ref{sec:zrte5}\,C, and the conductivity of the sample follows from the classical electrodynamics of an inhomogeneous conductor.}

\textit{Regions with different chemical potentials.} The potential of a single charged defect is screened within the Thomas--Fermi length $\lambda_{\rm TF}=[\varepsilon\varepsilon_0/(e^2g(\mu))]^{1/2}$, with $g(\mu)=\mu(\mu^2-\Delta^2)^{1/2}/(\pi^2\hbar^3v_Fv_\perp^2)$; for $\mu=11$~meV it is 0.04~$\mu$m for $\varepsilon=80$, the high-frequency value~\cite{XuZrTe5PRL2018}, and 0.1~$\mu$m even for $\varepsilon=500$, shorter than the mean free path $v_F\tau_{\rm tr}\approx0.9$~$\mu$m. Such defects act as scatterers; with $k_{F\perp}\lambda_{\rm TF}\approx4$ for $\varepsilon=80$ their scattering is not point-like, and its long-range part is not contained in the model (Section~\ref{sec:params}).

A distribution of the local chemical potential $\mu_0$ requires variations of the density of charged defects (or of the composition) on scales larger than the mean free path, which produce a slowly varying electrostatic potential. A local variation of the density shifts the thresholds by $\delta B_N/B_N\simeq2\mu_0\delta\mu_0/(\mu_0^2-\Delta^2)$, since $B_N\propto\mu_0^2-\Delta^2$ at fixed $N$, and the oscillations of the macroscopic sample are washed out. {The scaling of the thresholds is that of Eq.~(\ref{eq:pVIII-B1}): in the continuum model at fixed density the depopulation fields of all levels are proportional to $\mu_0^2-\Delta^2$, since the density depends on $\mu$ and $B$ only through $\mu^2-\Delta^2$ and $\hbar|e||B|v_\perp^2$ (the spin splitting and the lattice terms violate this scaling; its accuracy for the interpolation between the computed regions is checked in Section~\ref{sec:fit}). An individual charged defect is screened within $\lambda_{\rm TF}$ and is part of the disorder; a region of different $\mu_0$ requires an excess or a deficit of charged defects over a large volume. Different regions have their thresholds at different fields. Their oscillations therefore have different phases and cancel in the sum, and the {deep drop of the resistivity of the homogeneous crystal at the entrance into the quantum limit becomes a shallower drop over a wider range of fields}.}

We describe the regions with different $\mu_0$ as connected in parallel, as appropriate for regions elongated along the chains, i.e., along the current and the field:
\begin{equation}
\rho_{\rm th}(B)=\frac{\rho(0)}{\int d\mu_0\,P(\mu_0)\,Z_e(|B|;\mu_0)},
\label{eq:final}
\end{equation}
\begin{equation}
P(\mu_0)=\frac1{\sqrt{2\pi}\,s_\mu\bar\mu_0}\exp\Big[-\frac{(\mu_0-\bar\mu_0)^2}{2s_\mu^2\bar\mu_0^2}\Big],
\label{eq:Pmu}
\end{equation}
where every region is calibrated to the same zero-field conductivity and $Z_e(B;\mu_0)=\sigma_{zz,e}/\sigma(0)$ is the effective conductivity of a region, defined below. The distribution (\ref{eq:Pmu}) is a Gaussian with the mean $\bar\mu_0$ and the standard deviation $s_\mu\bar\mu_0$, i.e., $s_\mu$ is the relative width; $P(\mu_0)\,d\mu_0$ is the volume fraction of the regions with the zero-field chemical potential between $\mu_0$ and $\mu_0+d\mu_0$, i.e., with the corresponding carrier density.  

Equation~(\ref{eq:final}) expresses the fact that the conductances of channels connected in parallel add: each region carries the current in proportion to its own conductivity, and the resistivity of the sample is the inverse of the volume average of the conductivity. The regions differ only in their field dependence, and the distribution of $\mu_0$ does not change the zero-field resistivity. For a homogeneous region $Z_e=s(B;\mu_0)\equiv\sigma_{zz}(B;\mu_0)/\sigma(0)$. The domains defined below are normalized so that $Z_e(0;\mu_0)=1$; then $\rho_{\rm th}(0)=\rho(0)$ and $\rho_{\rm th}(-B)=\rho_{\rm th}(B)$.

The parallel connection is an assumption: by the mechanism described below for the domains, a region of finite length turns {toward} series connection in strong field, and a depolarization factor below 0.1 requires a real-space aspect ratio of about {200} at 5~T and {300} at 9~T. The regions are therefore assumed to extend from one voltage contact to the other. Otherwise, in a strong field, the current cannot redistribute between the regions within a short distance, and a region of finite length acts as a slab connected in series with its neighbors.

\textit{Domains of different disorder.} The rise of the resistivity at weak field requires a mechanism that does not depend on the Landau quantization. In a homogeneous conductor a field parallel to the current has no classical effect; in an inhomogeneous one it changes the paths of the current. This is the mechanism considered here. A distribution of $\mu_0$ alone cannot raise the resistivity at weak field: below 1.4~T the conductivity of every region oscillates about $\sigma(0)$ (Fig.~\ref{fig:micro}), and the parallel average (\ref{eq:final}) with $Z_e=s$ stays within a few percent of $\rho(0)$. Defects that do not dope, neutral or mutually compensating, vary the local strength of the disorder,
\begin{equation}
u_0^2n_{\rm imp}\to u_0^2n_{\rm imp}/\lambda(\mathbf r),\qquad\ln\lambda\sim\mathcal N\big(-\tfrac{\delta^2}2-\ln Z_0,\delta^2\big),
\label{eq:lambda}
\end{equation}
on a scale smaller than that of the regions with different $\mu_0$ (a variation of the density of charged defects on these scales, much larger than $\lambda_{\rm TF}$, would change $\mu_0$); we take $\lambda$ independent of $\mu_0$. {Here $\mathcal N(a,b^2)$ denotes the normal distribution of $\ln\lambda$ with the mean $a$ and the variance $b^2$, so that $\lambda$ has a log-normal distribution of width $\delta$; this $\delta$ is unrelated to the uncertainty $\delta\rho$ and to the shifts $\delta B_N$, $\delta\mu_0$. The factor $\lambda$ is not the Thomas--Fermi length $\lambda_{\rm TF}$.} {Since the conductivity is approximately inversely proportional to $u_0^2n_{\rm imp}$, a domain with $\lambda>1$ is cleaner and with $\lambda<1$ dirtier than average.} The log-normal law keeps $\lambda$ positive, and it is the usual law for a quantity that is changed by many independent random factors. Its mean is fixed by the normalization explained next, and its width $\delta$ is a parameter of the sample. 

\textit{Normalization at $B=0$.} Here $Z_0(\delta,a_d)$ is the effective conductivity at $B=0$, Eq.~(\ref{eq:brugg}) with $\sigma_{zz}=c=\lambda$, of the same distribution shifted to $\langle\lambda\rangle=1$. With this normalization the effective medium of every region has the measured conductivity at $B=0$, $Z_e(0;\mu_0)=1$ (since $Z_0$ is computed with the exponent 1, this holds within {0.4\%}): the calibration (\ref{eq:calib}) holds for the sample as a whole, and the domains with $\lambda=1$ have the calibrated $u_0^2n_{\rm imp}$. For the fitted parameters $Z_0=0.90$, i.e., $\langle\lambda\rangle=1.11$. The ``exponent 1'' means that $Z_0$ is computed with $\sigma_{zz}\propto\lambda$ exactly, while the calculated exponent $\partial\ln\sigma_{zz}/\partial\ln\lambda$ is slightly below 1 (see below). The mean of the log-normal law (\ref{eq:lambda}) gives
\begin{equation}
\langle\lambda\rangle=\exp\Big(-\frac{\delta^2}2-\ln Z_0+\frac{\delta^2}2\Big)=\frac1{Z_0}.
\end{equation}
The factor $Z_0$ is smaller than 1 for the following reason. The effective conductivity of a mixture lies between the harmonic and the arithmetic means of the local conductivities. For the distribution with $\langle\lambda\rangle=1$ this gives
\begin{equation}
\frac1{\langle\lambda^{-1}\rangle}=e^{-\delta^2}<Z_0<\langle\lambda\rangle=1,
\end{equation}
i.e., $0.57<0.90<1$ for $\delta=0.75$. Without the term $-\ln Z_0$ in Eq.~(\ref{eq:lambda}) the sample would therefore have the zero-field conductivity $Z_0\sigma(0)$, lower than the measured one. This term multiplies all local conductivities by $1/Z_0$, and the mixture has the measured $\sigma(0)$. {The term $-\ln Z_0$ is a normalization device and not a physical coupling of the disorder to the shape of the domains: the calibration (\ref{eq:calib}) fixes the conductivity of the sample, not of a domain, and the disorder strength that corresponds to $\lambda=1$ is therefore defined relative to the effective medium. A change of $a_d$ at fixed $\delta$ changes $Z_0$ and, through it, the mean disorder of the domains; the distribution of the local conductivities relative to $\sigma(0)$ is what the data constrain.}

\textit{Mechanism of the positive magnetoresistance.} Each domain is assumed to be much larger than the transport mean free path, $v_F\tau_{\rm tr}\approx0.9$~$\mu$m for $\lambda=1$ (Section~\ref{sec:params}), so that it can be described by its own local conductivity tensor. At $B=0$ the current flows around the poorly conducting domains, since it can pass through the neighboring ones. A field parallel to the current suppresses the transverse conductivity by the Lorentz force, so that less and less current can flow around these domains. The current is forced through the poorly conducting domains, more and more in series, and the resistivity grows; the growth saturates when $\mu_\perp|B|\gg1$, where $\mu_\perp$ is the transverse mobility. By Eq.~(\ref{eq:local}) below, the transverse conductivity of a domain falls as $\lambda/(1+\lambda^2\mu_\perp^2B^2)$; for $\mu_\perp|B|\gg1$ the current flows through all domains in turn, and the resistivity tends to the series average of the local resistivities. The mobility $\mu_\perp$ follows from the measured $\sigma(0)$, the velocities, and the density of the region, and is not an additional parameter; the fit determines only the amplitude, through $\delta$, and the geometry, through $a_d$.

Classical magnetoresistance caused by inhomogeneity is well known for transverse fields~\cite{Parish2003}; current-path effects in the longitudinal geometry have been discussed in connection with current jetting~\cite{dosReis2016,Liang2018}. We assume that the current enters the sample uniformly; in the model $(\sigma_{zz}/\sigma_\perp)^{1/2}$ is about {65} at 5~T and {95} at 9~T, so that from a point contact the current spreads over the cross section only at a distance of this many widths. {The geometry of the sample and of the contacts of Ref.~\cite{CMEZrTe5} is not given there (only an in-line four-probe method is mentioned). To bracket the effect we solved $\nabla\cdot\hat\sigma\nabla\phi=0$ for a bar of $3\times0.4\times0.15$~mm$^3$ (length along $a$), with the local tensor of the model: $\sigma_{zz}(B)=1/\rho_{\rm th}(B)$ of the main fit, and the Drude transverse tensor with $\mu_\perp=2.70$~m$^2$/Vs and $\sigma_\perp(0)/\sigma_{zz}(0)=v_\perp^2/v_F^2$, with and without its Hall part. The voltage is taken at one and two thirds of the length. The four-probe resistivity $\rho_{\rm 4p}$ is normalized to that for current contacts covering the end faces, which measure $\rho_{zz}$, and compared for three other geometries: in-line stripes across the top face (current stripes at the ends), point current contacts ($80\times80~\mu$m$^2$) at the centers of the end faces with voltage points on the top face, and point current and voltage contacts on the top face (Table~\ref{tab:jet}). With this homogeneous tensor the anisotropy $(\sigma_{zz}/\sigma_\perp)^{1/2}$ grows from 5 at $B=0$ to 85 at 5~T and 130 at 9~T (65 and 95 for the effective medium of the domains). For all three geometries $\rho_{\rm 4p}$ differs from $\rho_{zz}$ by large factors, with either sign{, already at 2--3~T without the Hall part and from about {3}~T with it}: stripes and top point contacts raise it, by up to {factors of 6 and 3.4} with the Hall effect, and point contacts on the end faces lower it, by a factor of {about 50 at 9~T (13 without the Hall part). For contacts on the top face the} Hall part of the tensor reduces the distortion strongly, but does not remove it{; for the end points it makes the distortion larger}. A longer and thicker bar ($6\times0.5\times0.2$~mm$^3$, with the Hall part) gives smaller but still large factors for the stripes and the end points ({2.2 and 2.9, 0.19 and 0.05}, at 5 and 9~T), while for the top point contacts the factors are only {0.86 and 1.19, but 0.62 at 3~T}: the result depends on the details of the geometry. {The current density is taken uniform over the current contacts, and the voltage is averaged over the voltage contacts. At strong field the current injected on the surface forms a layer of only about 8~$\mu$m at 9~T, and the numbers of Table~\ref{tab:jet} were obtained with finite elements in the cross section, refined until they are converged to about 1\%; a uniform finite-volume mesh of 10~$\mu$m, which does not resolve this layer, overestimates the factors of the end points by up to an order of magnitude at 9~T.}}

{With the model's tensor, most of these geometries would turn the measured curve into a strong positive or a much deeper negative magnetoresistance, unlike the measured one; the description of Section~\ref{sec:fit} therefore requires a geometry in which $\rho_{\rm 4p}\simeq\rho_{zz}$: current contacts that cover the end faces (or wrap around the ends of the crystal){. For the longer bar with top contacts the factor varies between 0.62 at 3~T and 1.19 at 9~T}. The whole fitted curve, including its quantum-limit part, where the anisotropy is largest, is conditional on this assumption. {Conversely, for the geometries tested current jetting alone does not produce the measured curve. We solved the same problem with a field-independent $\sigma_{zz}=1/\rho(0)$ and the same transverse tensor, with its Hall part, for the bar of $3\times0.4\times0.15$~mm$^3$. For the stripes $\rho_{\rm 4p}/\rho(0)$ rises monotonically above 1~T, to {2.8} at 5~T and {4.9} at 9~T. For the top point contacts it dips to {0.69 near 1.5~T} and then rises, to {1.3 and 2.2}. For the point contacts on the end faces it {stays within 4\% of $\rho(0)$ up to 1~T} and then decreases monotonically, to {0.22 and 0.03}, without a minimum and without the upturn above 6~T. Other geometries were not tested.}}

{\begin{table}[t]
\caption{Current jetting: four-probe resistivity divided by $\rho_{zz}$ for a bar of $3\times0.4\times0.15$~mm$^3$ with the local tensor of the model (main fit, 5~K), for in-line stripes on the top face, point current contacts at the centers of the end faces, and point contacts on the top face; with (H) and without (no H) the Hall part of the transverse tensor. $A=(\sigma_{zz}/\sigma_\perp)^{1/2}$. {Finite elements in the cross section, converged to about 1\%.}}
\label{tab:jet}
\centering\small
\begin{tabular}{@{}rrcccccc@{}}
\toprule
$B$ (T) & $A$ & \multicolumn{2}{c}{stripes} & \multicolumn{2}{c}{end points} & \multicolumn{2}{c}{top points}\\
 & & H & no H & H & no H & H & no H\\
\midrule
0 & 5 & {1.01} & {1.01} & {1.04} & {1.04} & {1.06} & {1.06}\\
1 & 13 & {0.96} & {1.48} & {1.00} & {1.61} & {0.73} & {2.82}\\
2 & 26 & {1.25} & {2.70} & {0.80} & {1.91} & {0.70} & {8.0}\\
3 & 40 & {1.81} & {4.18} & {0.53} & {1.53} & {0.90} & {15}\\
4 & 60 & {2.89} & {6.31} & {0.28} & {0.87} & {1.47} & {26}\\
5 & 85 & {4.43} & {8.94} & {0.12} & {0.38} & {2.46} & {39}\\
6 & 107 & {5.69} & {11.2} & {0.055} & {0.18} & {3.25} & {50}\\
7 & 120 & {6.26} & {12.6} & {0.033} & {0.11} & {3.44} & {57}\\
8 & 127 & {6.21} & {13.3} & {0.025} & {0.088} & {3.16} & {61}\\
9 & 130 & {5.94} & {13.6} & {0.021} & {0.079} & {2.79} & {62}\\
\bottomrule
\end{tabular}
\end{table}}

\textit{Conductivity of a domain.} In a domain with the disorder factor $\lambda$ the local conductivity tensor is, for $\mathbf B\parallel z$,
\begin{equation}
\begin{aligned}
&\frac{\sigma_\perp+i\sigma_{xy}}{\sigma_\perp(0)}=\frac{\lambda}{1-i\lambda\mu_\perp|B|},\\
&\frac{\sigma_{zz}}{\sigma(0)}=s(B;\mu_0)\,e^{\mathcal L(B,\ln\lambda;\mu_0)},
\end{aligned}
\label{eq:local}
\end{equation}
with the Drude mobility $\mu_\perp=\sigma_\perp(0)/(|e|n)$, $\sigma_\perp(0)=(v_\perp^2/v_F^2)\,\sigma(0)$, and the density $n$ of the region. Here $\mu_\perp$ is the transverse mobility, not a chemical potential, and $s(B;\mu_0)$ is the conductivity of the domain with $\lambda=1$, so that $\mathcal L(B,0;\mu_0)=0$. The first line is the Drude tensor in the plane orthogonal to the field, with $\omega_c\tau=\lambda\mu_\perp|B|$ and $\sigma_\perp(0)/\sigma(0)=v_\perp^2/v_F^2$ at the same transport time.

The transverse tensor is taken in the classical Drude form also in the quantum limit; it is not calculated with the Landau levels. The dependence of the longitudinal conductivity on the local disorder is not assumed but calculated: we solve Eqs.~(\ref{eq:SCBA}), (\ref{eq:BS}), and (\ref{eq:sigzz}) also with $u_0^2n_{\rm imp}$ divided by $\lambda=0.4$ and $2.5$, and $\mathcal L$ is the quadratic interpolation in $\ln\lambda$ through the three calculated points, continued linearly outside them. The effective exponent $\partial\ln\sigma_{zz}/\partial\ln\lambda$ is {0.97--0.98} at $B=0$ for $\mu_0=9$--13~meV, below 1 because the self-consistent widths contain corrections of the order of $\Gamma/\mu$ (Appendix~\ref{app:num}, check (vii)), and it deviates more near the thresholds, where a cleaner domain has sharper levels.

At $B=0$ the linear continuation differs from the direct solution by {3--6\%} at $\lambda=0.2$. For the fitted $\delta=0.75$, Eq.~(\ref{eq:fitpar}), about 23\% of the domains lie outside the calculated range $0.4\le\lambda\le2.5$ and are described by the continuation; the 2.5\% most disordered domains have $\lambda\approx0.20$ and $k_Fl\approx4$, where the Born approximation is only marginally valid. 

\textit{Effective medium.} The effective conductivity of the region follows from the generalized Bruggeman condition~\cite{Bruggeman1935,Stroud1975}: a spheroidal domain embedded in the effective medium produces no excess current on average. In this approximation every domain is considered as an inclusion in a homogeneous medium whose conductivity tensor is the unknown effective one. The field inside the inclusion is found from the electrostatics of a spheroid, and the effective tensor is chosen so that the deviations of the current produced by all inclusions cancel on average. The shape of the domain enters through the depolarization factor $N_z$.  Since the Hall part of the effective tensor drops out of $\nabla\cdot\hat\sigma_e\nabla\phi$, a rescaling of the coordinates reduces the depolarization tensor to the depolarization factor $N_z$ of a spheroid in an isotropic medium, and with $c=\sigma_\perp+i\sigma_{xy}$ the condition splits into
\begin{equation}
\begin{aligned}
&\Big\langle\frac{\sigma_{zz}-\sigma_{zz,e}}{(1-N_z)\sigma_{zz,e}+N_z\sigma_{zz}}\Big\rangle_\lambda=0,\\
&\Big\langle\frac{c-c_e}{\Rm c_e+\frac{1-N_z}2(c-c_e)}\Big\rangle_\lambda=0,\\
&N_z=N_z(a'),\qquad a'=a_d\sqrt{\Rm c_e/\sigma_{zz,e}},
\end{aligned}
\label{eq:brugg}
\end{equation}
{where $\langle\dots\rangle_\lambda$ is the average over the distribution (\ref{eq:lambda}), the index $e$ denotes the effective values, and the depolarization factor of a spheroid with the aspect ratio $a'$ is
\begin{equation}
N_z(a')=\begin{cases}\dfrac1{a'^2-1}\Big[\dfrac{a'\,{\rm arccosh}\,a'}{\sqrt{a'^2-1}}-1\Big],&a'>1,\\[2ex]
\dfrac1{1-a'^2}\Big[1-\dfrac{a'\arccos a'}{\sqrt{1-a'^2}}\Big],&a'<1:\end{cases}
\end{equation}
it is 0 for a needle along the current ($a'\to\infty$), $\frac13$ for a sphere ($a'=1$), and 1 for a plate across the current ($a'\to0$). Here}
$c$ and $\sigma_{zz}$ are in units of $\sigma_\perp(0)$ and $\sigma(0)$, so that the zero-field anisotropy is absorbed into the aspect ratio $a_d$ of the domains (long axis along the current).

In real space the domains are longer by the factor $v_F/v_\perp=4.8$: the fitted $a_d=2.3$ means domains about eleven times longer along the chains than across them. {The factor 4.8 refers to the geometric mean $v_\perp=(v_bv_c)^{1/2}$. The rescaling of the $b$--$c$ plane to an isotropic one (Section~\ref{sec:params}) assumes that the domains have the same anisotropy as the conductivity in this plane; in real space they are then elongated along the in-plane axis $c$ relative to the stacking axis $b$ by $v_c/v_b\approx8$ ($v_b\approx0.5$ and $v_c\approx4.1\times10^5$~m/s~\cite{JiangZrTe5PRL2020}; the lengths scale as the velocities, as along the field). This is an assumption of the model; domains that are isotropic in the $b$--$c$ plane would have different depolarization factors for the two transverse directions.} The data constrain $a_d$ only weakly{: its one-standard-deviation interval is narrow only at a fixed gap and fixed procedure (Table~\ref{tab:unc}), while the gap and the variants of the procedure change it between 0.7 and {7 for $2\Delta=4$--7~meV}} (Tables~\ref{tab:gap}{ and \ref{tab:syst}}).

The field lowers $\Rm c_e$ and raises $\sigma_{zz,e}$, so that $N_z\to1$: the domains act as plates across the current, and the first condition turns from the parallel average $\langle\sigma_{zz}\rangle$ into the series average $\langle\sigma_{zz}^{-1}\rangle^{-1}$. Indeed, the first condition of Eq.~(\ref{eq:brugg}) gives in the two limits
\begin{equation}
\begin{aligned}
N_z\to0:&\quad\Big\langle\frac{\sigma_{zz}-\sigma_{zz,e}}{\sigma_{zz,e}}\Big\rangle=0,\ \ \sigma_{zz,e}=\langle\sigma_{zz}\rangle,\\
N_z\to1:&\quad\Big\langle\frac{\sigma_{zz}-\sigma_{zz,e}}{\sigma_{zz}}\Big\rangle=0,\ \ \sigma_{zz,e}=\langle\sigma_{zz}^{-1}\rangle^{-1}.
\end{aligned}
\label{eq:pVIII-NZ}
\end{equation}
The rescaling that makes the medium isotropic multiplies the lengths along $z$ by $(\Rm c_e/\sigma_{zz,e})^{1/2}$ relative to the transverse ones, so that $a'$ is the aspect ratio in the rescaled coordinates. As the field grows, $a'$ decreases, and the effective conductivity moves from the first to the second limit of Eq.~(\ref{eq:pVIII-NZ}). This is the formal version of the current-path mechanism described above: $\delta$ sets the difference between the two averages, i.e., the amplitude of the effect, and $a_d$ sets how close to the parallel limit the sample is at $B=0$.

A direct finite-element solution of $\nabla\cdot\hat\sigma(\mathbf r)\nabla\phi=0$ for random arrays of boxes {with the parameters of the main fit, $\delta=0.75$ and $a_d=2.3$, and with two sets of smaller aspect ratio, $(\delta,a_d)=(0.69,1.6)$ and $(0.64,0.85)$, which cover the lower part of the range of $a_d$ in the variants of Table~\ref{tab:syst}, gives $\sigma_{zz,e}$ within 1.3\% of the effective-medium value up to 0.4~T, larger by 1--3\% at 1.5~T, by 3--4\% at 3.7~T, and by about 5\% at 9~T, for all three sets of parameters. The variational solution approaches the exact one from above as the mesh is refined: for $a_d=2.3$ the excess decreases from 1.8\% to 1.5\% at 3.7~T and from 7.2\% to 6.3\% at 9~T between 8 and 16 elements per edge of a domain (for $6^3$ domains, which give a somewhat larger value than $10^3$). The effective medium therefore underestimates $\sigma_{zz,e}$ by about 3--4\% at 9~T, nearly independently of $a_d$; this is included in the systematic uncertainties of Table~\ref{tab:syst}.} Two parameters, $\delta$ and $a_d$, describe the domains; with $\delta\to0$, $Z_e=s$.

\textit{Summary of the construction.} For every region (every $\mu_0$) and every field, the local tensors (\ref{eq:local}) of the domains are averaged over the distribution of $\lambda$ with the conditions (\ref{eq:brugg}), which gives $Z_e(B;\mu_0)$; the regions are then averaged in parallel with Eq.~(\ref{eq:final}). The quantum effects of the Landau levels and the chiral anomaly enter only through the calculated longitudinal conductivity $s(B;\mu_0)e^{\mathcal L}$ of the domains.

\textit{Temperature.} The data were taken at $T=5$~K, $k_BT=0.43$~meV, comparable with the widths of the levels. Since the scattering on impurities is elastic, the conductivity of a domain at temperature $T$ is $\int dE\,(-\partial f/\partial E)\,\sigma_{zz}(B,E)$, where $\sigma_{zz}(B,E)$ is the conductivity at the Fermi energy $E$ with the impurity strength of the domain. The electrons at different energies within the thermal window do not exchange energy with the impurities and conduct as parallel channels. With the density $N(E,B)$ defined below, the two conditions read
\begin{equation}
\begin{aligned}
\sigma_{zz}(B;T)&=\int dE\,\Big(-\frac{\partial f}{\partial E}\Big)\,\sigma_{zz}(B,E),\\
n&=\int dE\,\Big(-\frac{\partial f}{\partial E}\Big)\,N(E,B),
\end{aligned}
\end{equation}
with $f$ the Fermi function with the chemical potential $\mu_T$; the second condition is equivalent to $\int dE\,f\,g(E,B)=n$ with the density of states $g=\partial N/\partial E$.

Since at weak disorder $\sigma_{zz}$ is inversely proportional to $u_0^2n_{\rm imp}$ at fixed $E$, we take $\sigma_{zz}(B,E)$ from the region whose chemical potential at $T=0$ and at the same field $B$ equals $E$, rescaled by the ratio of the calibrated impurity strengths, and calibrate the thermally averaged conductivity to $\sigma(0)$.

The thermal window is centered at the chemical potential $\mu_T$ that keeps the density of the region fixed, $\int dE\,(-\partial f/\partial E)\,N(E,B)=n$, where $N(E,B)$ is the density at zero temperature and the chemical potential $E$, known from the calculated regions. Near a threshold the density of states of the emptying level is singular, and at 5~K $\mu_T$ differs from $\mu$ by up to 0.6~meV; at weak field the difference is below 0.1~meV. Near the threshold of a level the density of states, $\propto(E-E_{N,\min})^{-1/2}$ above the bottom and zero below it, is not symmetric about the chemical potential, and $\mu_T$ shifts to keep the density. Without this shift the best fit has $\chi^2/{\rm point}={0.085}$, with nearly the same mean $\bar\mu_0$ and relative width $s_\mu$ of the distribution of $\mu_0$, {but with $\delta=0.68$ and $a_d=1.7$ instead of 0.75 and 2.3 (Table~\ref{tab:fitsum}).} {The thermal average is taken for each homogeneous region and each disorder factor $\lambda$ before the effective-medium average over the domains, so that the local conductivity tensor at the temperature $T$ enters Eq.~(\ref{eq:brugg}); this is the physical order, since each domain conducts with its own thermal distribution. In the thermal convolution the conductivity at energies outside the computed range of $\mu_0$ is taken equal to its value at the nearest end of the range (the density $N(E)$ is continued as $E^3$ below the range and linearly above it). At strong field the lowest computed region lies at the bottom of the LLL band, and for the regions at the lower edge of the distribution of $\mu_0$ a part of the thermal window lies below the computed range (up to a quarter of the weight of $-\partial f/\partial E$ at 9~T and 5~K). The value of the conductivity there is bracketed by the constant continuation and by zero, which is the correct value below the bottom of the band; the two choices give nearly the same curve at 5~K, while at 20~K they differ appreciably (rows ``zero below the computed range'' of Table~\ref{tab:fitsum}). A linear continuation above the range changes nothing.}

Direct solutions of Eqs.~(\ref{eq:SCBA}), (\ref{eq:BS}), and (\ref{eq:sigzz}) at the energy $E$ with the impurity strength of the region agree with this interpolation within 2\%, except within one step of the $\mu_0$ grid (0.25~meV) of a threshold, where the interpolation replaces the jump of the conductivity by a ramp. To estimate the resulting error, we doubled the step of the grid of $\mu_0$, to 0.5~meV, restricting the input tables to this grid before the thermal average. With the fitted parameters this changes the calculated resistivity by at most $0.9\,\delta\rho$ (at 3.6~T); the refit restores nearly the same quality, with $\bar\mu_0$, $s_\mu$, and $\delta$ changed by at most 4\% and $a_d$ by 16\% (Table~\ref{tab:fitsum}).

{\textit{Assumptions on the sample.} The description of the sample rests on four assumptions, which are not derived here. (1) The regions with different $\mu_0$ extend from contact to contact and are connected in parallel; a region of finite length turns {toward} series connection in strong field (see above), which would raise the resistivity in the quantum limit. (2) The current is injected uniformly over the cross section; since $(\sigma_{zz}/\sigma_\perp)^{1/2}$ reaches {65--95} in the quantum limit, a point-like injection would make the current paths depend on the contacts (current jetting){; with the tensor of the model, contacts that do not cover the end faces would change the four-probe resistivity by large factors (Table~\ref{tab:jet})}. (3) The transverse tensor of a domain has the classical Drude form, also in the quantum limit, where the transverse conductivity of the Landau levels differs from it; through the depolarization factor this affects mainly the weak-field rise and the shape of the domains.{ At the fields where the domains act, $\mu_\perp|B|\sim1$, i.e., 0.2--1~T, {5--25} levels are occupied; the oscillatory part of the transverse conductivity is suppressed there by the thermal factor and by the distribution of $\mu_0$, and its smooth part has the Drude form with the transport time. The self-consistent Born transverse conductivity of the model was not computed.} (4) The domains outside the computed range $0.4\le\lambda\le2.5$ (about a quarter of them{ in the main fit}) are described by the linear continuation of $\mathcal L$, which is accurate to a few per cent at zero field (see above){; for the gaps 5--7~meV (step 0.5~meV) a refit with $\mathcal L$ calculated directly at $\lambda=0.1$--5 changes $\chi^2$ by less than 20\% (Table~\ref{tab:gap}), while at 3~meV, where more than half of the domains have $\lambda<0.4$, the continuation is not adequate}. In addition, the distribution of $\mu_0$ is taken Gaussian and every region is calibrated to the same zero-field conductivity. {The real-space picture that these assumptions require is the following: domains much longer than the mean free path along $a$, $v_F\tau_{\rm tr}\approx0.9~\mu$m, and wider than the transverse one, $v_\perp\tau_{\rm tr}\approx0.2~\mu$m, with the real aspect ratio of about 11, i.e., about $10\times1~\mu$m or larger; and regions with different $\mu_0$ that run from one voltage contact to the other with aspect ratios of 200--300, i.e., a few micrometres wide for a distance of 1~mm between the contacts. Both fit into the millimetre-size crystals of Ref.~\cite{CMEZrTe5} (the largest are about $1\times1\times20$~mm$^3$), whose exact dimensions are not given there; the picture is not tested independently.} The tests are the uniform distribution of $\mu_0$ and the common impurity strength (Table~\ref{tab:fitsum}), the finite-element solution for the effective medium (above), and the estimate of the depolarization of the regions; the parameters $\delta$ and $a_d$ of the domains are determined only within these assumptions, and their ranges in the variants of the calculation are given in Table~\ref{tab:syst}.}

\subsection{Comparison with the experiment}
\label{sec:fit}

{The calculation of the theoretical curve has three stages. First, the homogeneous regions are computed once and for all: for each $\mu_0$ on a grid and each field, $s(B;\mu_0)$ and its dependence $\mathcal L$ on the local disorder are computed once (Sections~\ref{sec:zrte5}\,C and \ref{sec:inhom}). Second, for given parameters of the sample the domains are averaged with Eq.~(\ref{eq:brugg}), and the thermal average is taken. Third, the regions are averaged with Eqs.~(\ref{eq:final}), (\ref{eq:Pmu}), which gives $\rho_{\rm th}(B)$. Only the second and the third stages are repeated during the fit. The parameters of the sample are found by minimizing
\begin{equation}
\chi^2=\sum_B\Big[\frac{\rho_{\rm th}(B)-\rho_{\rm sym}(B)}{\delta\rho(B)}\Big]^2 ,
\label{eq:pVIII-chi2}
\end{equation}
with $\delta\rho$ of Eq.~(\ref{eq:errband}).}

The minimization is done over 89 fields between 0.2 and 9~T, with at least 95\% of the distribution (\ref{eq:Pmu}) inside the computed range $6.5\le\mu_0\le16$~meV, computed with the step 0.25~meV, and with the thermal average at 5~K. The last condition ensures that the regions outside the computed range, for which no conductivity is available, carry a negligible weight.

\textit{Interpolation between the regions.} Between the computed regions the integral over $\mu_0$ in Eq.~(\ref{eq:final}) is done on a grid of 0.025~meV, with the effective conductivity of a region $Z_e(B;\mu_0)$ (in units of $\sigma(0)$) interpolated between the two neighboring regions after aligning their thresholds by the scaling $B_N\propto\mu_0^2-\Delta^2$ at fixed density, $Z_e(B;\mu_0)\simeq(1-w)Z_e(Bk_a;\mu_a)+wZ_e(Bk_b;\mu_b)$ with $k_{a,b}=(\mu_{a,b}^2-\Delta^2)/(\mu_0^2-\Delta^2)$; a plain sum over the computed regions leaves steps of up to 0.015~m$\Omega$\,cm where their thresholds pass. The alignment is needed because $Z_e(B;\mu_0)$ has sharp structures at the thresholds, whose positions move with $\mu_0$. A linear interpolation between two neighboring regions would replace one step at an intermediate field by two half-steps at the thresholds of the neighbors. The scaling moves the thresholds of both neighbors to the position expected for $\mu_0$, and the weight $w$ then interpolates only the amplitudes. This interpolation reproduces a computed region from its neighbors 0.5~meV apart within 1.0--1.4\% (root mean square above 1~T), against 4--5\% for a linear interpolation, and using only every other computed region changes $\rho_{\rm th}$ by at most 0.015~m$\Omega$\,cm. The weight $w$ varies from 0 at $\mu_0=\mu_a$ to 1 at $\mu_0=\mu_b$, where $\mu_a<\mu_0<\mu_b$ are the neighboring computed values.  

\textit{Choice of the gap.} The four parameters of the sample are fitted for each gap with one procedure: the interpolation between the regions, the thermal shift of $\mu$, the disorder law $\mathcal L$ calculated at the gap itself, and the same input grid of $\mu_0$ for all gaps, restricted before the thermal average. All fits of Table~\ref{tab:gap}, {the finite-width rows of Table~\ref{tab:pinch},} and the resolution rows of Table~\ref{tab:fitsum} use one common search: a profile over a grid of $5\times7$ values of $(\delta,a_d)$, with the inner fit of $(\bar\mu_0,s_\mu)$, followed by a four-parameter Nelder--Mead search from the three best grid points and from the previous fit. The search is local and does not prove global optimality. {The results for $2\Delta=0.1$, 2, 3, 4, 5, 6, and 7~meV are collected in Table~\ref{tab:gap}, for the step 0.5~meV and, as a resolution check for 5--7~meV, for the step 0.25~meV of the main fit. At both resolutions the two best gaps are 5 and 6~meV, with a slightly lower $\chi^2$ for 5~meV. On the side of larger gaps, 7~meV gives $\chi^2$ larger by a factor of 2--3, mainly through the shape of the drop and the weak-field part, while the quantum-limit part changes little. {On the side of smaller gaps the fits need strong domains, and about half of the domains then lie below the computed range $\lambda\ge0.4$, where $\mathcal L$ is continued linearly; with this continuation 3 and 4~meV give $\chi^2$ about 1.7 times that of 5~meV, and 2~meV about 30 times. The low $\chi^2$ at 3~meV is produced by the continuation: with $\mathcal L$ calculated directly also at $\lambda=0.1$, 0.2, and 5 (last two columns of Table~\ref{tab:gap}), $\chi^2$ is 4--5 times that of 5--6~meV at 3~meV, 2.4 times at 4~meV, and 60 times at 2~meV, while 5--7~meV are nearly unchanged. All searches keep $\delta<2$; the bound is reached only at 2~meV, where without it $\chi^2=0.56$ with $\mathcal L$ calculated directly ($\delta=2.85$), still five times the best value. At 0.1~meV $\chi^2$ is about 400 times that at 5~meV.} A smaller gap gives a smaller $M_0$ and hence a larger conductivity in the quantum limit; the fit compensates it by a lower $\bar\mu_0$ and by stronger domains ({$\delta$ grows, and $a_d$ grows down to {3}~meV}), at the cost of the shape of the drop and of the weak-field part, and at 2~meV the largest residual is {3.7}~$\delta\rho$, at 1.6~T. For the nearly gapless spectrum no description is found: the best fit has no minimum below 9~T, a density 3.6 times {that of the main fit}, and residuals up to 14~$\delta\rho$. On the 0.25~meV grid all residuals of 5--7~meV remain inside the band $\pm\delta\rho$. Since $\delta\rho$ estimates the uncertainty of the digitization and not a statistical error, $\chi^2$ has no statistical meaning, and the scores do not define a confidence interval; {the curvature of $\chi^2$ does not give a statistical uncertainty of the gap, and the uncertainty is estimated from the systematic effects (Table~\ref{tab:budget}).} Within the model with point-like impurities, the data prefer $2\Delta\approx4$--7~meV, with the best values 5--6~meV, and disfavour a gap of 3~meV or less, including a gapless spectrum{ (for 3~meV this requires $\mathcal L$ calculated directly at small $\lambda$)}. Gaps above 7~meV were not computed with this procedure.} The best tested gaps lie at the lower end of the optical values measured on other samples, 5--15~meV (Section~\ref{sec:params}), and close to the low-temperature value $5\pm1$~meV of Ref.~\cite{Mohelsky2023}. We use $2\Delta=6$~meV as a representative value. The parameters of the sample and the density change little with the gap, except $\delta$ and $a_d$.

\begin{table*}[t]
\caption{Dependence of the fit on the gap, with one procedure (own disorder law $\mathcal L$, interpolation between the regions, thermal shift of $\mu$, the same input grid of $\mu_0$ for all gaps, restricted before the thermal average, and the common search of Section~\ref{sec:fit}{, with $\delta<2$}). rms: root-mean-square deviation over 0.2--9~T; $r_{\max}$: largest $|\rho_{\rm th}-\rho_{\rm sym}|/\delta\rho$ over the 89 points; $n$: carrier density that corresponds to $\bar\mu_0$. {Last two columns: refit with $\mathcal L$ calculated directly at $\lambda=0.1$, 0.2, 0.4, 1, 2.5, and 5 (monotone cubic interpolation in $\ln\lambda$), and the share of the domains with $\lambda<0.4$ in this fit. $^\dagger$$\delta$ at the bound 2 of the search.}}
\label{tab:gap}
\centering\small
\begin{tabular}{@{}lccccccccccc@{}}
\toprule
step of $\mu_0$ & $2\Delta$ (meV) & $\chi^2$/pt & rms (m$\Omega$\,cm) & $r_{\max}$ & $\bar\mu_0$ (meV) & $s_\mu$ & $\delta$ & $a_d$ & $n$ ($10^{16}$~cm$^{-3}$) & {$\chi^2$/pt, $\mathcal L$ direct} & {$\lambda<0.4$}\\
\midrule
{0.5~meV} & {0.1} & {37.2} & {0.226} & {13.7} & {15.48} & {1.7\%} & {1.05} & {16.8} & {3.10} & -- & --\\
 & {2} & {2.90} & {0.061} & {3.67} & {9.91} & {15.4\%} & {2.00$^\dagger$} & {4.7} & {0.79} & {6.7$^\dagger$} & {53\%}\\
 & {3} & {0.165} & {0.013} & {1.23} & {10.20} & {13.1\%} & {1.90} & {8.0} & {0.84} & {0.50} & {56\%}\\
 & {4} & {0.173} & {0.013} & {1.63} & {10.26} & {13.4\%} & {1.34} & {7.2} & {0.83} & {0.27} & {44\%}\\
 & 5 & 0.099 & 0.011 & 1.18 & 10.43 & 12.8\% & 0.98 & 5.2 & 0.84 & {0.12} & {30\%}\\
 & 6 & 0.106 & 0.011 & 1.13 & 10.64 & 12.1\% & 0.72 & 2.7 & 0.86 & {0.11} & {16\%}\\
 & 7 & 0.209 & 0.018 & 1.08 & 10.91 & 11.1\% & 0.63 & 0.7 & 0.88 & {0.21} & {8\%}\\
0.25~meV & 5 & 0.060 & 0.009 & 0.81 & 10.49 & 12.6\% & 0.99 & 4.5 & 0.86 & -- & --\\
 & 6 & 0.070 & 0.010 & 0.76 & 10.70 & 12.0\% & 0.75 & 2.3 & 0.87 & -- & --\\
 & 7 & 0.175 & 0.016 & 0.96 & 10.97 & 11.0\% & 0.65 & 0.8 & 0.90 & -- & --\\
\bottomrule
\end{tabular}
\end{table*}

The values of $\chi^2/{\rm point}$ are compared only between calculations with the same procedure. Through $\Delta/\mu$ the gap sets the chirality-mixing amplitude $M_0$ of the LLL and hence the resistivity in the quantum limit, Eq.~(\ref{eq:pVIII-QL}); the parameters of the sample control mainly the weak-field part and the shape of the drop. At fixed position of the drop a larger gap requires a larger $\bar\mu_0$, and the two changes of $M_0$ nearly compensate each other in the quantum limit, so that {different gaps can be compared only by the whole curve and not} by its quantum-limit part alone.

{\textit{Finite-range impurities in the quantum limit.} The calibration fixes the impurity strength by the zero-field transport, where the typical momentum transfer is of the order of $k_F$, with $k_{F\perp}\lambda_{\rm TF}=4.5$--11 for $\varepsilon=80$--500. In the quantum limit the current relaxes only by the backscattering $2k_{F,z}$ within the LLL, with $2k_{F,z}\lambda_{\rm TF}\approx1$--3. For a screened Coulomb potential $V(q)\propto(q^2+\lambda_{\rm TF}^{-2})^{-1}$ the ratio of the two rates therefore differs from that of point-like impurities. We estimated it in the Born approximation for the anisotropic cone of the model, with the form factor $e^{-q_\perp^2l_B^2/2}$ of the LLL. Relative to point-like impurities, the ratio of the quantum-limit backscattering rate to the zero-field transport rate is 0.41 and 0.45 at 7 and 9~T for $\lambda_{\rm TF}=40$~nm, and 0.23 and 0.30 for 100~nm. If half of the zero-field resistivity came from such impurities, the conductivity in the quantum limit would be larger by the factors 1.4 and 1.5--1.6, and if all of it, by 2.2--2.5 and 3.4--4.3. A larger quantum-limit conductivity at fixed data requires a larger $M_0$, i.e., a larger gap: by 1.2--1.7~meV in the first case and by 3--5~meV in the second. {In these examples a finite range of the disorder raises the gap; they are sensitivity estimates and do not establish a general bound.}}

{\textit{Error budget of the gap.} The quantum-limit conductivity, which {together with the position of the drop} fixes the gap, changes {at fixed $\mu_0$ as $d\ln\sigma_{\rm QL}/d(2\Delta)\approx-0.28$ per meV} (from the regions with $2\Delta=5$, 6, and 7~meV at 8--9~T){. In the fit this change is partly compensated by the parameters of the sample: along the fits of Table~\ref{tab:gap} $\bar\mu_0$ grows by about 0.24~meV per meV of $2\Delta$, and $d\ln\sigma_{\rm QL}/d\mu_0\approx0.55$ per meV, so that {with the compensation through $\bar\mu_0$ alone} the quantum-limit conductivity changes only by about $-0.15$ per meV. {This is a partial sensitivity: along the fitted family all four parameters of the sample change, and between the refits at 5 and 7~meV the resistivity of the sample at 9~T changes by only 0.3\% per meV, so that the quantum-limit level is almost fully compensated and the gap is fixed by the shape of the curve, Table~\ref{tab:gap}.} A relative change $\delta\sigma_{\rm QL}/\sigma_{\rm QL}$ is therefore translated into a shift of the gap $\delta(2\Delta)=\ln(1+\delta\sigma_{\rm QL}/\sigma_{\rm QL})/\kappa$ with $\kappa=0.28$ (at fixed $\mu_0$) and $\kappa=0.15$ ({partial compensation through $\bar\mu_0$}) (Table~\ref{tab:budget}); they are sensitivity estimates, not refits{, and do not bound the shift of a full refit}}. The effects of the approximations of the calculation itself are small, {at most 0.7~meV each at fixed $\mu_0$}. The dominant uncertainty is the range of the disorder{ (for the screened potentials tested, a finite range raises the gap)}, followed by the band parameters. {For point-like impurities the gap profile of Table~\ref{tab:gap} prefers $2\Delta\approx4$--7~meV, with the best values 5--6~meV; the approximations of the calculation shift this {by about 1~meV or less each}, and the band parameters by up to about 1~meV. If a large part of the scattering is long-ranged, the gap can be larger, by up to 5--10~meV in the extreme example, consistent with the optical values 5--15~meV of other samples.}}

{\begin{table*}[t]
\caption{Error budget of the fitted gap $2\Delta$. Second column: the change of the conductivity of the homogeneous regions in the quantum limit (8--9~T, $\mu_0=9$--13~meV) or its estimate; third column: the corresponding shift of the gap{, $\ln(1+\delta\sigma_{\rm QL}/\sigma_{\rm QL})/\kappa$ with $\kappa=0.28$ per meV at fixed $\mu_0$ and, after the slash, $\kappa=0.15$ per meV {with the partial compensation through $\bar\mu_0$} (sensitivity estimates, not refits); the rows without $\delta\sigma_{\rm QL}$ are estimated directly}.}
\label{tab:budget}
\centering\small
\begin{tabular}{@{}p{0.48\columnwidth}cc@{}}
\toprule
source & $\delta\sigma_{\rm QL}/\sigma_{\rm QL}$ & $\delta(2\Delta)$ (meV)\\
\midrule
net real part and broadened count (Table~\ref{tab:resig}) & $-5$ to $+2\%$ & $\lesssim0.2${ / 0.35}\\
field-linear part of $b_W$, if not contained in the measured splitting & 7--10\% & 0.25--0.35{ / 0.45--0.65}\\
regulator window (Appendix~\ref{app:num}) & -- & 0.2\\
crossed diagrams, $k_{F,z}l={5}$--{11} & 10--{20}\% & {0.3--0.7 / 0.6--1.2}\\
$g$ factor $\pm30\%$ & $+17$ to $-14\%$ & $\pm0.5${ / $\pm1.0$}\\
velocities $\pm10\%$ & -- & $\pm0.6$\\
screened Coulomb impurities, half or all of $\rho(0)$ & $+40\%$ to {$\times4.3$} & $+1.2$ to $+5${ / $+2.2$ to $+10$}\\
\bottomrule
\end{tabular}
\end{table*}}

\textit{Result of the fit.} For $2\Delta=6$~meV and the step 0.25~meV:
\begin{equation}
\bar\mu_0=10.7~{\rm meV},\quad s_\mu=12\%,\quad \delta=0.75,\quad a_d=2.3,
\label{eq:fitpar}
\end{equation}
with the root-mean-square deviation {0.0096}~m$\Omega$\,cm, i.e., 0.8\% of $\rho(0)$, over the fitted interval 0.2--9~T ($\chi^2/{\rm point}=0.070$; Table~\ref{tab:fitsum}, Fig.~\ref{fig:data}). The parameter $\bar\mu_0$ sets the mean carrier density and hence the field of the drop; $s_\mu$ sets the width of the drop; $\delta$ sets the height of the low-field maximum; and $a_d$ sets how fast the current paths change with the field. In Fig.~\ref{fig:data} the points are the raw data for both directions of the field, and the line is the theory, which is even in $B$. The fit uses the symmetrized data between 0.2 and 9~T.

{\textit{Uncertainties and correlations.} Since $\chi^2$ is built with the band $\delta\rho$ and has no statistical meaning, we rescale it so that $\chi^2/{\rm dof}=1$ at the minimum and take {conditional curvature estimates} from the inverse Hessian of the rescaled $\chi^2$ at the gap $2\Delta=6$~meV (Table~\ref{tab:unc}). They are small, below 1\% for $\bar\mu_0$ and $\delta$ and 4\% for $a_d${, and they measure only the local sensitivity of $\chi^2$ at a fixed gap and a fixed procedure. They are not statistical errors: the residuals are deviations within a systematic band and are strongly correlated (the lag-one correlation of successive residuals is 0.96), so that the number of independent residuals is of the order of a few, and no error model is available that would turn the curvature into a confidence interval}. The largest correlations are those of $\bar\mu_0$ with $\delta$ and $a_d$ and of $\delta$ with $a_d$: a larger mean density moves the drop up in field, which the domains partly compensate. The uncertainties that matter are systematic: those of the gap (Table~\ref{tab:gap}) and those of the procedure and of the model (Table~\ref{tab:syst}). For $a_d$ they are an order of magnitude larger than the {conditional curvature estimate}. A fit with uniform weights, $\delta\rho=0.01$~m$\Omega$\,cm at all fields instead of Eq.~(\ref{eq:errband}), which does not use the half-difference of the two branches, gives nearly the same parameters (Table~\ref{tab:unc}); only $a_d$ changes appreciably, from 2.3 to 2.0.}

{\begin{table}[t]
\caption{{Conditional curvature estimates (from the inverse Hessian of $\chi^2$ rescaled to $\chi^2/{\rm dof}=1$, at the fixed gap and procedure; not statistical errors, since the residuals are strongly correlated)} and correlation coefficients of the parameters of the sample for $2\Delta=6$~meV, and the parameters of the fit with uniform weights $\delta\rho=0.01$~m$\Omega$\,cm. The systematic uncertainties are given in Tables~\ref{tab:gap} and \ref{tab:syst}.}
\label{tab:unc}
\centering\small
\begin{tabular}{@{}lcccc@{}}
\toprule
 & $\bar\mu_0$ (meV) & $s_\mu$ & $\delta$ & $a_d$\\
\midrule
value & 10.703 & 0.120 & 0.749 & 2.30\\
{curvature estimate} & 0.007 & 0.001 & 0.003 & 0.09\\
\midrule
\multicolumn{5}{l}{correlation coefficients}\\
$\bar\mu_0$ & 1 & $-0.39$ & 0.64 & 0.50\\
$s_\mu$ & & 1 & $-0.33$ & $-0.24$\\
$\delta$ & & & 1 & 0.56\\
\midrule
uniform weights & 10.698 & 0.122 & 0.745 & 2.02\\
\bottomrule
\end{tabular}
\end{table}}

{\textit{Decomposition of the fitted curve.} Figure~\ref{fig:decomp} shows how the four elements of the description of the sample build the fitted curve. A single homogeneous region with $\mu_0=\bar\mu_0$ at zero temperature shows the oscillations and the deep drop at the entrance into the quantum limit, with the minimum near 5~T. The distribution $P(\mu_0)$ removes the oscillations, moves the minimum to 6~T, and makes the drop shallower, but leaves the resistivity at weak field below $\rho(0)$. The domains raise the curve at all fields, produce the low-field maximum, and fix the level of the quantum-limit part. The temperature makes the final changes, mainly near the thresholds. Panels (b) and (c) show the fitted distributions of $\mu_0$ and of the disorder factor $\lambda$; the shaded parts of the latter (23\% of the domains) lie outside the computed range $0.4\le\lambda\le2.5$ and are described by the linear continuation of $\mathcal L$.}

{\begin{figure*}[t]
\centering
\includegraphics[width=0.85\textwidth]{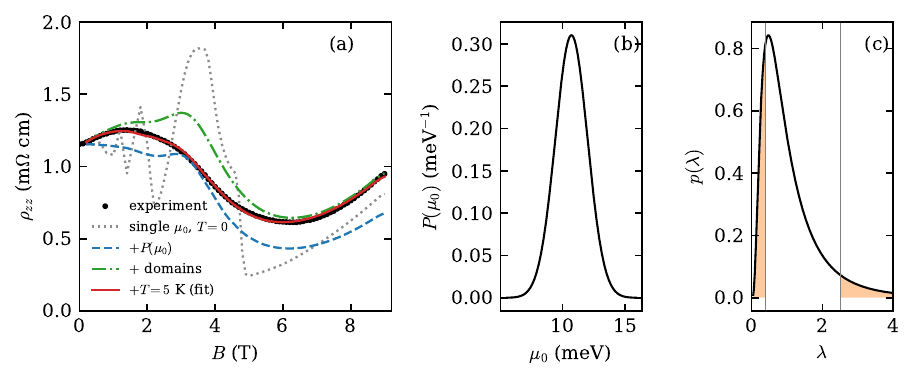}
\caption{(a) Decomposition of the fitted curve at the parameters (\ref{eq:fitpar}): a single region with $\mu_0=\bar\mu_0$ at $T=0$ (dotted), with the distribution $P(\mu_0)$ added (dashed), with the domains added (dash-dotted), and with the thermal average at 5~K, i.e., the fit (solid); points: data. (b) The distribution $P(\mu_0)$, Eq.~(\ref{eq:Pmu}). (c) The distribution of the disorder factor $\lambda$, Eq.~(\ref{eq:lambda}); the vertical lines mark the computed range $0.4\le\lambda\le2.5$, and the shaded parts the domains described by the linear continuation of $\mathcal L$.}
\label{fig:decomp}
\end{figure*}}

\textit{Effect of the regulator.} The smooth regulator of the transverse momenta, Eq.~(\ref{eq:Nlev}), which replaces a sharp cutoff in the number of levels, changes the conductivity of the homogeneous regions by less than {3\%} below 2~T and by less than {6\%} between 2 and 5~T for $9\le\mu_0\le13$~meV; the largest changes, up to 10\%, are at the entrance into the quantum limit, where the sharp cutoff produced the jumps. The fitted parameters and the quality of the fit are practically unchanged, except for $a_d$, and the prediction at 20~K is slightly improved (Table~\ref{tab:fitsum}). The aspect ratio $a_d$ is the parameter that the data constrain least (it also changes in the resolution test of Table~\ref{tab:fitsum} and between the gaps of Table~\ref{tab:gap}); the interpretation of the shape of the domains therefore warrants more caution than the fitted curve.

(i) Between 3 and 9~T the theory follows the data with the same root-mean-square deviation{ as over the whole fitted interval}. The regions with smaller $\mu_0$ enter the quantum limit first, and since they conduct in parallel, the resistivity of the sample falls smoothly. The calculated minimum has the measured height and lies 0.2~T lower in field (Table~\ref{tab:fitsum}). Above it the resistivity grows because $\mu$ decreases at fixed density and $M_0$, Eq.~(\ref{eq:MNSI}), grows. The resistance peaks of the homogeneous regions near their thresholds (Fig.~\ref{fig:micro}) are removed by the thermal smearing and the domains.

(ii) The domains produce the positive magnetoresistance at weak field: the calculated low-field maximum is 0.6\% below the measured one and lies 0.2~T lower; between 0.2 and 3~T the deviation does not exceed $0.5\,\delta\rho$.

Weak antilocalization~\cite{Kawabata1980} does not contribute appreciably: with $|\Delta\sigma_{\rm WAL}|\simeq\frac12\times0.605\,(e^2/2\pi^2\hbar)(e|B|/\hbar)^{1/2}$ and the enhancement $v_F/v_\perp=4.8$ of $\sigma_{zz}$ by the anisotropy of the diffusion{ (for the diffusion constants $D_z\propto v_F^2$ and $D_\perp\propto v_\perp^2$ the rescaling of the coordinates to isotropic diffusion~\cite{WolfleBhatt1984} multiplies the isotropic correction to $\sigma_{zz}$ by $D_z/\bar D=(v_F/v_\perp)^{4/3}$, with $\bar D=(D_zD_\perp^2)^{1/3}$, and replaces the field along $z$ by $B\,D_\perp/\bar D=B\,(v_\perp/v_F)^{2/3}$; with the $|B|^{1/2}$ law this gives the factor $v_F/v_\perp$)}, $|\Delta\sigma_{\rm WAL}|/\sigma(0)\approx8\times10^{-3}$ at 1~T. Weak antilocalization is the usual alternative explanation of a positive magnetoresistance at weak field; the estimate is an order of magnitude smaller than the observed rise.

(iii) Without the domains ($\delta=0$) the best fit is far worse, at 5~K and at zero temperature alike (Table~\ref{tab:fitsum}): the resistivity exceeds $\rho(0)$ by at most 0.3\%, against the measured 8\%, and the drop comes too early. With the domains, zero temperature gives nearly the same quality as 5~K: the thermal smearing changes the calculated curve mainly near the thresholds, and the low-field rise comes from the inhomogeneity of the disorder.

\textit{Residuals.} The residuals of the fit, Fig.~\ref{fig:data}(b), vary smoothly with the field and stay within $\pm\delta\rho$ at all fields of the fitted interval; the largest one, $0.8\,\delta\rho$, is at 9~T. The common vertical level of the data is uncertain by $\pm0.01$~m$\Omega$\,cm (Section~\ref{sec:zrte5}\,A). Since the theory is calibrated to the measured $\rho(0)$, adding $c$ to the data and to $\rho(0)$ changes the residual $\rho_{\rm th}-\rho_{\rm sym}$ at fixed $\rho_{\rm th}/\rho(0)$ by $c\,(\rho_{\rm th}/\rho(0)-1)$, and subtracting it by the opposite amount, i.e., by at most 0.005~m$\Omega$\,cm, at the minimum; this is below $\delta\rho$ at all fields, and the symmetric band of Fig.~\ref{fig:data}(b) is unaffected.

\textit{Controls of the description of the sample.} (1) An even background $c\,(B/9~{\rm T})^2$ added to $\rho_{\rm th}$ and fitted together with the four parameters is not used by the fit: on the grids of $c$ with the spacing 0.01 and 0.02~m$\Omega$\,cm, with the constraint $|c|\le0.02$~m$\Omega$\,cm and without it, the best value is $c=0$, and a continuous optimization at the parameters (\ref{eq:fitpar}) gives $c=-0.0002$~m$\Omega$\,cm with a negligible improvement of $\chi^2$. This shows that a term of this form improves the fit very little; it cannot exclude all smooth even contributions. (2) In the main construction the impurity strength of each region is calibrated to $\sigma(0)$. With one impurity strength for all regions, that of $\mu_0=10.75$~meV, the regions differ also in the effective disorder factor, which enters the local tensor (\ref{eq:local}) as $\lambda$. The curve of the sample is then normalized to that of the main construction at the lowest field, 0.2~T, which plays the role of the calibration of the common impurity strength to $\rho(0)$. With the parameters (\ref{eq:fitpar}) this changes $\rho_{\rm th}$ by at most 3\%, at 9~T; after a refit, which lowers $\bar\mu_0$ by 0.07~meV (and the density by 2\%), the quality of the fit is that of the main one, and the 20~K prediction with these parameters is practically unchanged (Table~\ref{tab:fitsum}). (3) The current paths: the description assumes a uniform injection of the current (Section~\ref{sec:inhom}){; the finite-sample calculation of Table~\ref{tab:jet} shows that the whole fitted curve, and not only the parameters of the domains, is conditional on this assumption}.

\textit{Carrier density.} The carrier density that corresponds to $\bar\mu_0$ is $n\approx0.87\times10^{16}$~cm$^{-3}$. {This value is conditional on the model. Its systematic uncertainty, from the gap, the net real part of the self-energy with the broadened count of the carriers (Section~\ref{sec:resig}), the Zeeman coupling, and the details of the fit, is collected in Table~\ref{tab:syst}; the count with the continuum spectrum instead of the lattice one would give a density higher by about 5\% at the same $\bar\mu_0$.} It is a prediction for a Hall measurement on the same crystal rather than a measured property. It is far below the value $10^{17}$--$10^{18}$~cm$^{-3}$ estimated in Ref.~\cite{CMEZrTe5} from the volume of the Fermi surface seen in photoemission, where the states within 50~meV of the Fermi level are broadened by $\approx100$~meV. The chemical potential $\mu\approx9$~meV obtained there from the fit of the magnetoresistance is, on the other hand, close to $\bar\mu_0$. The density $n$ follows from $\bar\mu_0$ and the band parameters (Appendix~\ref{app:num}). Since the depopulation fields scale as $\mu_0^2-\Delta^2\propto n^{2/3}$, the position of the drop measures the density.

In crystals of still lower density, a pronounced nonlinearity of the current--voltage characteristics was observed for $\mathbf I\parallel\mathbf B\parallel a$ and attributed to field-induced flat bands of a nodal-line band structure together with charge puddles~\cite{WangZrTe5NL2023}. The puddles, regions of different carrier density produced by large-scale variations of the density of charged defects, are the inhomogeneity that we describe by the distribution of $\mu_0$; the nodal-line regime lies outside the gapped Dirac model, and the comparison above assumes linear response.

\begin{figure}[t]
\centering
\includegraphics[width=\columnwidth]{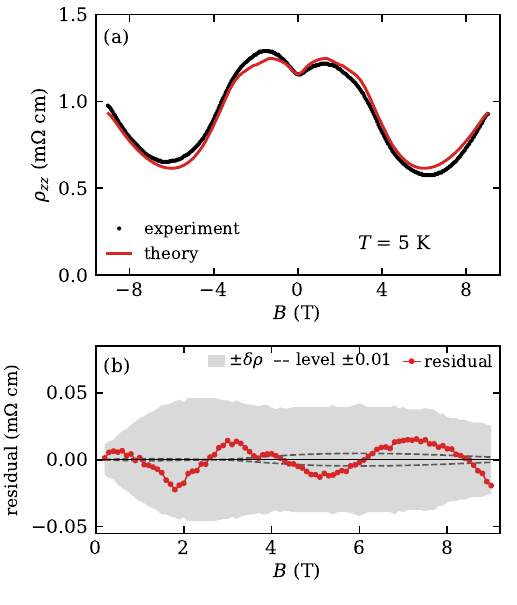}
\caption{(a) Longitudinal resistivity of \ZrTe{} at $T=5$~K, $\mathbf B\parallel\mathbf I\parallel a$. Points: raw data of Ref.~\cite{CMEZrTe5} [Fig.~S1(a) there, without the offset of $-0.2$~m$\Omega$\,cm used there for display, absolute level from Fig.~S1(b), Section~\ref{sec:zrte5}\,A], both field directions. Line: the theory, Eq.~(\ref{eq:final}), with the thermal average at 5~K, the distribution of $\mu_0$ and the domains of different disorder, parameters of Table~\ref{tab:input}. (b) Residual $\rho_{\rm th}-\rho_{\rm sym}$ over the fitted interval, the uncertainty band $\pm\delta\rho$, Eq.~(\ref{eq:errband}), and (dashed) the change of the residual produced by the uncertainty $\pm0.01$~m$\Omega$\,cm of the common vertical level of the data, which also changes the calibration to $\rho(0)$. {In plain words, the dashed lines show the residual that would be obtained if the whole measured curve, and with it $\rho(0)$, were read 0.01~m$\Omega$\,cm higher or lower.}}
\label{fig:data}
\end{figure}

\begin{table*}[t]
\caption{Summary of the comparison with the experiment, $2\Delta=6$~meV. $\chi^2$/point, Eq.~(\ref{eq:pVIII-chi2}), and the root-mean-square deviation (rms) refer to the fitted interval 0.2--9~T; $\rho_{\rm min}$ is the minimum of the resistivity and $\rho_{\rm max}$ the low-field maximum, with their fields in brackets; resistivities in m$\Omega$\,cm, fields in T. ``Sharp cutoff'': {a calculation} with a sharp cutoff in the number of levels instead of the regulator (\ref{eq:Nlev}). Each variant changes one element of the main fit and refits the four parameters of the sample, except the ``main parameters'' rows and the 20~K rows. $^c$Input tables restricted to the 0.5~meV grid before the thermal average. $^a$Parameters fitted below 7~T, $\chi^2$ and rms over 0.2--9~T. $^b$$\rho_{\rm th}+c\,(B/9~{\rm T})^2$, with $|c|\le0.02$~m$\Omega$\,cm or $c$ free, on grids of $c$ with the spacing 0.01 and 0.02~m$\Omega$\,cm: the fit gives $c=0$ in both cases (a continuous optimization gives $c=-0.0002$~m$\Omega$\,cm, with a negligible change of $\chi^2$). {$^d$Fields at which the iteration does not converge replaced by the value at the next {converged} field above{; at the ends of the field sweeps, where there is none, the last iterate is kept (7 points at 5~K, 9 at 20~K)} (Section~\ref{sec:resig}).} {$^e$Fitted with $\delta\rho=0.01$~m$\Omega$\,cm at all fields; $\chi^2$/point evaluated with Eq.~(\ref{eq:errband}). ``Lorentzian $\Gamma_q$'': conductivity of the regions convolved with a Lorentzian of the half-width $\Gamma_q$ in $\mu_0$ (Section~\ref{sec:fit}). ``Bare bubble'': relaxation-time approximation, without the vertex correction (Fig.~\ref{fig:rta}). All rows without the mark $^c$ use the grid of $\mu_0$ with the step 0.25~meV{; the 20~K rows with the net real part and the broadened count use the step 0.5~meV and are marked $^c$ (their reference on the same grid is the row ``grid step 0.5~meV$^c$'' at 20~K, $\chi^2/{\rm point}=7.9$); $^f$contains the regions $\mu_0=4$--6~meV, in which the density equation is not solved in the quantum limit (Section~\ref{sec:20K}), and is therefore not a test}.}}
\label{tab:fitsum}
\centering\small
\resizebox{\textwidth}{!}{%
\begin{tabular}{@{}lccccccccc@{}}
\toprule
variant & $\chi^2$/pt & rms & $\rho_{\rm min}$ ($B$) & $\rho(9\,{\rm T})$ & $\rho_{\rm max}$ ($B$) & $\bar\mu_0$ (meV) & $s_\mu$ & $\delta$ & $a_d$\\
\midrule
\multicolumn{10}{l}{5~K, fit interval 0.2--9~T}\\
data & -- & -- & 0.614 (6.2) & 0.949 & 1.253 (1.4) & -- & -- & -- & --\\
main fit & 0.070 & {0.0096} & 0.614 (6.0) & 0.930 & 1.246 (1.2) & 10.70 & 12.0\% & 0.75 & 2.3\\
sharp cutoff & 0.067 & 0.0095 & 0.613 (6.0) & 0.933 & 1.245 (1.4) & 10.7 & 12\% & 0.75 & 1.8\\
grid step 0.5~meV$^{c}$, main parameters & 0.336 & 0.0216 & 0.624 (6.1) & 0.915 & 1.268 (1.4) & 10.70 & 12.0\% & 0.75 & 2.3\\
grid step 0.5~meV$^{c}$, refit & 0.106 & 0.0111 & 0.614 (6.0) & 0.920 & 1.251 (1.4) & 10.64 & 12.1\% & 0.72 & 2.7\\
fit to 0.2--7~T$^{a}$ & 0.232 & 0.0138 & 0.615 (6.1) & 0.895 & 1.247 (1.2) & 10.75 & 12.5\% & 0.74 & 2.1\\
uniform $P(\mu_0)$ & 0.097 & -- & -- & -- & -- & 10.72 & 10.5\% & 0.77 & 2.7\\
no thermal shift of $\mu$ & 0.085 & -- & -- & -- & -- & 10.57 & 12.4\% & 0.68 & 1.7\\
{uniform weights$^{e}$} & {0.082} & {0.0090} & {0.616 (6.0)} & {0.924} & {1.252 (1.2)} & {10.70} & {12.2\%} & {0.75} & {2.0}\\
{Lorentzian $\Gamma_q=1$~meV, refit} & {0.375} & {0.0231} & {0.606 (6.0)} & {0.909} & {1.257 (1.2)} & {10.65} & {2.8\%} & {0.73} & {1.6}\\
{Lorentzian $\Gamma_q=2$~meV, refit} & {3.07} & {0.0693} & {0.679 (5.9)} & {0.854} & {1.258 (1.2)} & {10.39} & {1.0\%} & {0.68} & {1.1}\\
{bare bubble, main parameters} & {308} & {0.630} & {1.173 (0.2)} & {1.757} & {1.467 (2.9)} & {10.70} & {12.0\%} & {0.75} & {2.3}\\
{bare bubble, refit} & {51} & {0.269} & {0.915 (6.3)} & {1.134} & {1.161 (2.9)} & {11.11} & {4.9\%} & {0.02} & {7.7}\\
{net real part and broadened count, main parameters} & {0.61} & -- & -- & -- & -- & {10.70} & {12.0\%} & {0.75} & {2.3}\\
{net real part and broadened count, refit} & {0.102} & {0.0115} & {0.619 (6.0)} & {0.923} & {1.246 (1.2)} & {10.61} & {12.3\%} & {0.69} & {2.1}\\
{same, non-converged fields {replaced}$^{d}$} & {0.093} & {0.0109} & {0.618 (6.0)} & {0.923} & {1.247 (1.2)} & {10.63} & {12.1\%} & {0.70} & {2.2}\\
{zero below the computed range, main parameters} & {0.068} & {0.0096} & {0.614 (6.0)} & {0.932} & {1.249 (1.4)} & {10.70} & {12.0\%} & {0.75} & {2.3}\\
even background$^{b}$ & 0.070 & 0.0096 & 0.615 (6.0) & 0.930 & 1.247 (1.2) & 10.70 & 12.0\% & 0.75 & 2.3\\
common $u_0^2n_{\rm imp}$, main parameters & 0.215 & 0.0153 & 0.607 (6.1) & 0.904 & 1.247 (1.4) & 10.70 & 12.0\% & 0.75 & 2.3\\
common $u_0^2n_{\rm imp}$, refit & 0.073 & 0.0097 & 0.615 (6.0) & 0.931 & 1.248 (1.2) & 10.63 & 12.3\% & 0.75 & 2.3\\
no domains & 28 & 0.218 & 0.503 (5.3) & 0.858 & 1.158 (0.4) & 9.85 & 17.4\% & -- & --\\
$T=0$ & {0.11} & {0.0122} & {0.621 (6.0)} & {0.924} & {1.246 (1.4)} & {10.28} & {15.4\%} & {0.54} & {1.3}\\
$T=0$, no domains & 10.3 & 0.128 & 0.547 (5.6) & 0.885 & 1.156 (0.4) & 9.88 & 17.5\% & -- & --\\
\hline
\multicolumn{10}{l}{20~K, parameters of the main 5~K fit}\\
data & -- & -- & 0.753 (6.5) & 0.843 & 1.332 (1.1) & -- & -- & -- & --\\
prediction & 13.4 & 0.067 & 0.719 (6.0) & 0.880 & 1.314 (0.8) & -- & -- & -- & --\\
sharp cutoff & 16 & 0.074 & 0.708 (5.9) & 0.878 & 1.306 (0.8) & -- & -- & -- & --\\
no thermal shift of $\mu$ & 6.0 & 0.030 & 0.762 (6.3) & 0.920 & 1.326 (1.0) & -- & -- & -- & --\\
{$\bar\mu_0$ refitted at 20~K} & {13.3} & {0.066} & {0.716 (6.1)} & {0.870} & {1.313 (0.8)} & {10.75} & -- & -- & --\\
common $u_0^2n_{\rm imp}$, 5~K refit & 12.8 & 0.065 & 0.720 (6.0) & 0.881 & -- & -- & -- & -- & --\\
{zero below the computed range} & {16.9} & {0.076} & {0.712 (6.0)} & {0.878} & {1.299 (0.8)} & -- & -- & -- & --\\
20~K calibration, 5~K window & 30.7 & 0.073 & 0.676 (6.0) & 1.013 & 1.354 (1.2) & -- & -- & -- & --\\
{grid step 0.5~meV$^{c}$} & {7.9} & {0.049} & {0.729 (6.1)} & {0.874} & {1.328 (0.6)} & -- & -- & -- & --\\
\multicolumn{10}{l}{{20~K, net real part and broadened count{$^{c}$}, parameters of its 5~K refit (Section~\ref{sec:resig}); ranges include variant$^{d}$}}\\
{regions $\mu_0\ge6.5$~meV, constant below} & {40--42} & {0.078--0.080} & {0.82 (6.0)} & {0.985--0.987} & {1.42 (1.2)} & -- & -- & -- & --\\
{regions $\mu_0\ge6.5$~meV, zero below} & {16.0--16.3} & {0.075--0.077} & {0.733--0.735 (5.9)} & {0.892--0.895} & {1.38 (1.4)} & -- & -- & -- & --\\
{all regions, bounded and monotonized}{$^f$} & {24--25} & {0.058--0.061} & {0.795--0.797 (6.0)} & {0.960--0.962} & {1.32 (1.0--1.2)} & -- & -- & -- & --\\
{same, no thermal shift of $\mu$}{$^f$} & {20--21} & {0.050--0.051} & {0.808--0.809 (6.4)} & {0.944--0.947} & {1.33 (1.2)} & -- & -- & -- & --\\
\bottomrule
\end{tabular}}
\end{table*}

\textit{Tests of the fit.} The fit restricted to 0.2--7~T predicts, for the given gap, the growth of the resistivity in the quantum limit, but gives at 9~T a value 6\% ($2.1\,\delta\rho$) below the measured one (Table~\ref{tab:fitsum}). In this test the four parameters of the sample are fitted to the data below 7~T, with $2\Delta=6$~meV and all other input unchanged, and the curve above 7~T is calculated. The growth of the resistivity in the quantum limit is therefore not put into the fit: it follows from the decrease of $\mu$ at fixed density (Section~\ref{sec:zrte5}\,C).

{\textit{Control without the vertex correction.} To test whether the agreement depends on the anomalous part of the conductivity, we replaced $s(B;\mu_0)$ by the bare bubble, i.e., by the conductivity in the relaxation-time approximation with the same self-consistent widths, normalized to its own value at $B\to0$, and repeated the whole construction. {The domains need the bare bubble at $\lambda\neq1$, which was not computed: we assumed that it scales as $1/(u_0^2n_{\rm imp})$, i.e., that its disorder law is $\mathcal L=\ln\lambda$ at all fields. This holds at zero field and in the Born limit, where the widths are proportional to $u_0^2n_{\rm imp}$, but not near the thresholds, where the self-consistent widths are not; the full ladder uses the computed tables at $\lambda=0.4$, 1, and 2.5. Each of the two conductivities is normalized to its own zero-field value, and both zero-field values are calibrated to the same $\rho(0)$. For a homogeneous region with $\mu_0=9$--13~meV the two normalized conductivities differ below the quantum limit by $-7$ to $+44$\%, near the thresholds, and in the quantum limit the full ladder is larger by a factor that is largest just above the entrance, 2.9--4.4 (3.9 at 5.2~T for $\mu_0=11$~meV), and decreases with the field, to 1.0, 1.7, and 3.4 at 9~T for $\mu_0=9$, 11, and 13~meV. At the parameters (\ref{eq:fitpar}) the bare bubble gives no drop of the resistivity below $\rho(0)$. A refit of the four parameters gives a drop, but a shallower one and of a different shape: the best fit lowers $\delta$ nearly to zero and $s_\mu$ to 5\%, its minimum, at 6.3~T, is 21\% below $\rho(0)$, against 47\% in the data, and lies 50\% above the measured minimum, and $\chi^2/{\rm point}=51$ against 0.070 (Fig.~\ref{fig:rta} and Table~\ref{tab:fitsum}). Within the model of the sample (in particular, for a nearly uniform injection of the current, Section~\ref{sec:fit}) the depth and the shape of the drop therefore require the vertex correction. Removing the whole vertex correction removes the slow axial mode together with the contributions of the other modes of the kernel, and the difference cannot be assigned to the axial pole alone; in the quantum limit, where the axial group is isolated, its pole gives the median fraction 0.6--0.8 of $\sigma_{zz}$ (Table~\ref{tab:pinch}).}}

{\begin{figure}[t]
\centering
\includegraphics[width=\columnwidth]{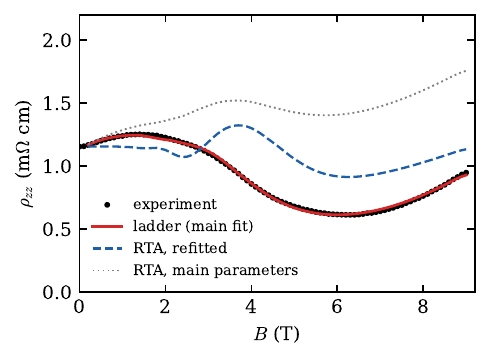}
\caption{Control without the vertex correction. Points: data at 5~K. Solid: the main fit with the full ladder. Dotted: the bare bubble (relaxation-time approximation) with the parameters of the main fit. Dashed: the bare bubble with the four parameters of the sample refitted (Table~\ref{tab:fitsum}).}
\label{fig:rta}
\end{figure}}

A uniform distribution of $\mu_0$ with nearly the same mean and spread gives nearly the same quality (Table~\ref{tab:fitsum}): the data fix the mean and the width of the distribution, not its shape. The measured curve is an average over the regions, and the details of the distribution are smoothed out by the thermal average and by the domains.

The temperature factor of the oscillations, $X/\sinh X$ with $X=2\pi^2k_BT/\hbar\omega_c$ and the level spacing $\hbar\omega_c=\hbar|e|Bv_\perp^2/\mu$, is 0.01 at 1~T, 0.2 at 2~T, and 0.5 at 3~T (for $\mu=11$~meV); the absence of oscillations therefore requires the distribution of $\mu_0$ only above $\approx2$~T. Here $X/\sinh X$ is the Lifshitz--Kosevich factor of the thermal suppression of the oscillations.

{\textit{Distribution of $\mu_0$ or quantum broadening?} The thresholds can also be smoothed by a broadening of the levels beyond the calibrated width, for example by smooth disorder, which shortens the quantum lifetime $\tau_q$ but not the transport time (Section~\ref{sec:params}). The quantum lifetime measured for the orbits in the $b$--$c$ plane corresponds to $\Gamma_q=\hbar/2\tau_q\approx2$~meV, of the same order as the width of the fitted distribution, $s_\mu\bar\mu_0=1.3$~meV, so that $s_\mu$ may partly represent such broadening. To test this, we convolved the conductivity of the regions with a Lorentzian of the half-width $\Gamma_q$ in $\mu_0$, which broadens all thresholds at fixed transport, and refitted the four parameters. With $\Gamma_q=1$~meV the fit reduces $s_\mu$ from 12\% to 3\%, i.e., the Lorentzian takes over most of the spread, but $\chi^2$ is five times larger; with $\Gamma_q=2$~meV $s_\mu$ falls to 1\% and $\chi^2$ is forty times larger, with the root-mean-square deviation 6\% of $\rho(0)$ (Table~\ref{tab:fitsum}). The data therefore prefer the Gaussian spread to a Lorentzian broadening of the measured size. A smooth potential on scales larger than the cyclotron radius is, on the other hand, the same physics as the distribution of $\mu_0$: it shifts the local chemical potential, and in the Dingle analysis it appears as a short $\tau_q$. The value of $\tau_q$ measured in other samples is therefore not in conflict with the fitted $s_\mu$, but the fit does not distinguish a Gaussian distribution of the density on large scales from a Gaussian broadening on smaller scales; it excludes a Lorentzian broadening of 2~meV.}

\textit{Sensitivity to the transverse Wilson term.} {The transverse Wilson term fixes the measured $g$ factor, Eq.~(\ref{eq:gsdh}), and enters $M_0$ through the field term. Changing $g$ by $\pm30\%$ through $r_\perp$, with the regulator, changes the conductivity of a homogeneous region in the quantum limit (8--9~T, $\mu_0=9$--13~meV) by the factors 1.12--1.17 ($g\times0.7$) and 0.86--0.89 ($g\times1.3$). Since a change of the gap by 1~meV changes this conductivity by about 28\%, this corresponds to an uncertainty of $\pm0.5$~meV of the fitted gap (Table~\ref{tab:budget}).} The real part of the self-energy, Section~\ref{sec:SE}, also renormalizes the coefficient $b_W$ of the splitting of the degenerate states, Eq.~(\ref{eq:dHN}). The LLL contributes $-\epsilon/2$ ($\epsilon$ is the disorder width (\ref{eq:eps})), i.e., 22\% of $v_Fb_W$ for $\mu_0=11$~meV; the levels $N\ge1$ contribute terms of either sign that are comparable with it (38\% from the occupied branch of $N=1$ at 4~T) {and a lattice-scale part. The net term is calculated in Section~\ref{sec:resig}: its part linear in $B$ does not oscillate and has the form of the splitting term and of the Zeeman term, so that it is contained in the splitting taken from experiment, while the remainder, which oscillates and varies near the thresholds, is included there and changes the parameters of the fit by the amounts given in Table~\ref{tab:syst}.} 

{For comparison, a reduction of $b_W$ by 22\% (the LLL term alone, without the levels $N\ge1$ and without the part contained in the measured splitting) would lower $\sigma_{zz}$ of the homogeneous crystal by up to 16\% between 4 and 5~T and raise it by 7--10\% above 5.6~T; the complete net term has much smaller effects (Table~\ref{tab:resig}).}

{\textit{Projected Zeeman coupling.} The term $c_1\mu_B|B|\tau$ of Section~\ref{sec:zeeman}, the part of the projected Zeeman coupling that commutes with $\gamma_5$, is not fixed by the measured spin splitting. To estimate its effect we repeated the calculation of the regions with $c_1=\pm1$, the largest value that the spin alone can give, for both signs, since the sign of $c_1$ relative to the Wilson term is not known. The term is included in all levels, in the SCBA widths, in the ladder, and in the bands that fix $\mu(B)$ at constant density.

Two variants are considered: with the same $a_\perp$, and with $a_\perp$ changed so that the splitting at the bottom of the level $N=1$ near its threshold keeps the measured value $g=3.19$; the second variant changes also the orbital term $r_\perp|B|N$ of the mass function $C_N$ and the field term of $M_0$. The regions were computed on the grid of $\mu_0$ with the step 0.5~meV, and the disorder law $\mathcal L$ was taken from the main calculation.

The results are collected in Table~\ref{tab:zeeman}. {Each row is one variant of the calculation: the main one, and the four combinations of the sign of $c_1$ and of the two ways of fixing $a_\perp$. The columns $B_1$ and $\max|\delta\sigma/\sigma|$ show the effect of the term on the homogeneous crystal. The column $\chi^2_{\rm fix}$ is the quality of the description when the four parameters of the sample are kept at the values of the main fit, and the remaining columns are the result of a new fit. The comparison of the last four columns with the first row shows how much the parameters of the sample would change if the term were present.}

In the homogeneous crystal the term $c_1$ changes the axial loss of the levels $N\ge1$, and shifts the depopulation of the level $N=1$; in the quantum limit it is a constant shift of the LLL and does not change the conductivity, except through $r_\perp$ in the second variant. The axial loss changes mainly because the term $\delta\tilde E_N$, which flips the chirality, changes by the fraction $2|c_1M_N|/g_W$ (Section~\ref{sec:zeeman}), about 0.2 for $|M_N|\approx0.3$. The change of the detuning $h_N$ has little effect, since at the leading order in $\delta\tilde E_N$ it enters Eq.~(\ref{eq:retainZ}) only through the factor $w^2/(w^2+h_N^2)$, where $w$ is the mean width of the two states of the pair, and for $\mu_0=11$~meV $h_N^2$ is at most $0.25\,w^2$. For example, at 3~T the distance of the axial eigenvalue from the dc pole is $|1-q_5|=0.62$ for $c_1=0$, 0.55 for $c_1=+1$, and 0.67 for $c_1=-1$ {(variant with a sharp cutoff in the number of levels, which changes the conductivity of the homogeneous regions by a few per cent)}. If only $\delta\tilde E_N$ is changed, it is 0.55 and 0.68 for $c_1=\pm1$; if only $h_N$ is changed, it is 0.62 and 0.61. 

With the parameters of the sample of the main fit the agreement with the data deteriorates{, for different reasons in the different variants. With the same $a_\perp$ and $c_1=-1$ the calculated resistivity between 2 and 6~T is higher by 3--10\%. With $g$ kept, the main change is in the quantum limit, where $r_\perp$ changes $M_0$: the resistivity at 9~T changes by $+10\%$ for $c_1=+1$ and by $-8\%$ for $c_1=-1$, and in the latter case the resistivity between 2 and 5~T also grows, by {up to 8\%}}. 

A refit of the four parameters of the sample restores the quality of the fit, with small changes of $\bar\mu_0$ and $s_\mu$ and with {$\delta=0.67$--0.77 and $a_d=2.2$--3.2, and $\chi^2/{\rm point}=0.110$--0.128 instead of 0.106} (Table~\ref{tab:zeeman}). For $|c_1|\le1$ the quality of the description after the refit therefore does not depend on $c_1$, and the comparison does not determine $c_1$. Larger values of $|c_1|$, which the orbital moments of the remote bands may produce, {are considered below (Table~\ref{tab:order})}.} Below the quantum limit the effects of $c_1$ are smoothed by the distribution of $\mu_0$ and by the domains, and the refit absorbs them. In the variants with $g$ kept, the field term (\ref{eq:pVIII-M0g}) of $M_0$ also changes, and the refit compensates this by a shift of $\bar\mu_0$ (a larger $r_\perp$ with a larger $\bar\mu_0$).

{\textit{Origin of the measured $g$ factor and band ordering.} Two further variants test the assumptions on the band parameters (Table~\ref{tab:order}); in both the gap is varied and the four parameters of the sample are refitted with the procedure of Table~\ref{tab:gap}. (i) The opposite extreme to the main calculation: the measured $g$ comes entirely from the chirality-conserving term, {$c_1$ chosen so that the splitting at the bottom of $N=1$ at 4.4~T is the measured $g$; since $c_1$ enters this splitting as $2|c_1|C_1/(C_1^2+\kappa_1^2)^{1/2}$ with $C_1/(C_1^2+\kappa_1^2)^{1/2}\approx0.25$, this requires $|c_1|\approx6$} {at 6~meV; since $C_1$ depends on the gap, $c_1$ is recalibrated at each gap ($c_1=+9.38$, $+6.35$, $+4.90$ or $-8.20$, $-5.57$, $-4.30$ at 4, 6, 8~meV)} (beyond the bound $|c_1|+|c_2|\le1$ of the spin coupling, i.e., from orbital moments of the remote bands), and the transverse Wilson term takes its isotropic value $r_\perp=v_\perp^2/v_F^2=0.044$. Then the splitting no longer mixes the chiralities, the field term of $M_0$ is about 15 times smaller, and a larger gap is needed for the same quantum-limit level. With $g$ from $c_1$ the term changes the homogeneous crystal strongly: between 2 and 4.9~T the conductivity changes by factors up to 3.6--4.2, and with the parameters of the main fit $\chi^2/{\rm point}$ is 35 at 6~meV. {After the refit, for $c_1>0$ the best descriptions are obtained at the two largest computed gaps, with $\chi^2/{\rm point}=0.244$ and 0.243 at 6 and 8~meV, about twice that of the main fit; at 4~meV the best of three bounded fits reaches $\chi^2/{\rm point}=2.3$, with the parameter $\delta$ at the end of its range. For $c_1<0$ the best description is at 6~meV, $\chi^2/{\rm point}=0.34$, against 0.94 at 8~meV and 0.93 for the best of three bounded fits at 4~meV. The bounded fits give upper bounds, so the values at 4~meV do not prove that the optimum there is worse; they show that no good description was found. In this extreme the data thus prefer a larger gap, 6~meV or more for $c_1>0$ (larger gaps were not computed) and about 6~meV for $c_1<0$, and are described two to three times worse than in the main fit.} (ii) Inverted band ordering, $\Delta<0$ with the Wilson terms of the main calculation: the Dirac mass and the field term of $M_0$ partly cancel. With the inverted ordering the description is worse at all computed gaps: $\chi^2/{\rm point}=0.58$ at 8~meV, {about 1.5} {(best of three bounded fits)} at 6~meV, and {about 17 at 4~meV (best of three bounded fits)}, with a density lower by about a quarter at 8~meV. Within the model the data therefore favour the non-inverted ordering, unless the gap is larger than 8~meV. The conclusions on the chiral magnetic effect in the quantum limit do not depend on these assumptions, but the value of the gap does: the gap of Table~\ref{tab:gap} is the gap of the non-inverted model with $g$ carried by the splitting term.}

{\begin{table*}[t]
\caption{Origin of the measured $g$ factor and band ordering: refits of the sample (step 0.5~meV of $\mu_0$, procedure of Table~\ref{tab:gap}). ``$g$ from $c_1$'': {$c_1$ recalibrated at each gap to $g=3.19$ at the bottom of $N=1$ at 4.4~T, $c_1=+9.38$, $+6.35$, $+4.90$ or $-8.20$, $-5.57$, $-4.30$ for $2\Delta=4$, 6, 8~meV} (sign of the Zeeman coupling relative to the splitting term), $r_\perp=0.044$; ``inverted'': $\Delta<0$, $r_\perp=0.676$. $\chi^2_{\rm fix}$: at the parameters of the main fit of Table~\ref{tab:gap}, $2\Delta=6$~meV ($\chi^2/{\rm point}=0.106$). {All fits reuse the disorder law $\mathcal L$ of the main tables.} $^*$Bounded local fit{, best of three starts (fits of the neighbouring gaps and of the main fit), at most 150 Nelder--Mead iterations each}: an upper bound{; $^\dagger$$\delta$ at the end of its range}.}
\label{tab:order}
\centering\small
\begin{tabular}{@{}lcccccccc@{}}
\toprule
variant & $2|\Delta|$ (meV) & $\chi^2_{\rm fix}$ & $\chi^2_{\rm fit}$ & rms (m$\Omega$\,cm) & $\bar\mu_0$ (meV) & $s_\mu$ & $\delta$ & $a_d$ \\
\midrule
$g$ from $c_1>0$ & 4 & {144} & {${\le}2.3^{*\dagger}$} & {0.053} & {9.97} & {16.4\%} & {2.0} & {5.0}\\
 & 6 & 35.4 & 0.244 & 0.017 & 10.41 & 13.0\% & 1.31 & 7.3\\
 & 8 & {1.59} & {0.243} & {0.017} & {10.75} & {11.6\%} & {0.68} & {1.9}\\
$g$ from $c_1<0$ & {4} & {57} & {${\le}0.93^*$} & {0.034} & {9.16} & {14.6\%} & {1.46} & {11.2}\\
 & 6 & 15.1 & 0.344 & 0.021 & 9.75 & 11.9\% & 0.71 & 4.0\\
 & {8} & {24.0} & {0.943} & {0.039} & {10.49} & {9.1\%} & {0.51} & {0.39}\\
inverted & 4 & 166 & {${\le}17^{*\dagger}$} & {0.16} & {8.4} & {12\%} & {2.0} & {7.9}\\
 & 6 & 74 & ${\le}1.48^*$ & 0.042 & 9.18 & 13.6\% & 1.31 & 9.0\\
 & 8 & 16.9 & 0.577 & 0.026 & 9.83 & 11.3\% & 0.71 & 3.8\\
\bottomrule
\end{tabular}
\end{table*}}

\begin{table*}[t]
\caption{{Effect of the projected Zeeman term $c_1\mu_B|B|\tau$, Section~\ref{sec:zeeman}, $2\Delta=6$~meV, grid of $\mu_0$ with the step 0.5~meV. $a_\perp$ fixed: $r_\perp=0.676$ as in Table~\ref{tab:input}; $g$ kept: $r_\perp$ changed so that the splitting at the bottom of $N=1$ at 4.4~T is $g=3.19$. $B_1$: interval of the grid of fields in which $\sigma_{zz}$ jumps at the depopulation of $N=1$, and $\max|\delta\sigma/\sigma|$: largest relative change of $\sigma_{zz}$ between 2 and 4.9~T, in the homogeneous crystal with $\mu_0=11$~meV at $T=0$. $\chi^2_{\rm fix}$: $\chi^2$/point at the parameters of the main fit (step 0.5~meV); $\chi^2_{\rm fit}$ and the last four columns: refit of the sample at 5~K.} {All rows were computed with the regulator and the procedure of Table~\ref{tab:gap}; the row ``main'' is the fit of Table~\ref{tab:gap} for $2\Delta=6$~meV and the step 0.5~meV.}}
\label{tab:zeeman}
\centering\small
\begin{tabular}{@{}lcccccccccc@{}}
\toprule
 variant & $c_1$ & $r_\perp$ & $B_1$ (T) & $\max|\delta\sigma/\sigma|$ & {$\chi^2_{\rm fix}$} & {$\chi^2_{\rm fit}$} & $\bar\mu_0$ (meV) & $s_\mu$ & $\delta$ & $a_d$\\
\midrule
{main} & {0} & {0.676} & {5.1--5.2} & {--} & {0.106} & {0.106} & {10.64} & {12.1\%} & {0.72} & {2.7}\\
{$a_\perp$ fixed} & {$+1$} & {0.676} & {4.9--5.0} & {10\%} & {0.47} & {0.121} & {10.71} & {12.4\%} & {0.77} & {2.9}\\
{$a_\perp$ fixed} & {$-1$} & {0.676} & {5.2--5.3} & {11\%} & {0.50} & {0.113} & {10.57} & {12.1\%} & {0.67} & {2.3}\\
{$g$ kept} & {$+1$} & {0.821} & {4.9--5.0} & {31\%} & {1.40} & {0.110} & {10.83} & {12.2\%} & {0.72} & {2.2}\\
{$g$ kept} & {$-1$} & {0.541} & {5.2--5.3} & {11\%} & {1.04} & {0.128} & {10.47} & {12.2\%} & {0.73} & {3.2}\\
\bottomrule
\end{tabular}
\end{table*}

\subsection{{Net real part of the self-energy and the {broadened} count of the carriers}}
\label{sec:resig}
{The calculation of the preceding sections keeps two approximations: the field-dependent Hermitian part of the self-energy is dropped, and the carriers are counted with the clean spectrum. Both are {relaxed here, approximately (see below),} in one calculation, which is then used for a new fit at 5~K and a new prediction at 20~K.}

{\textit{Net real part.} The Hermitian part of the Born self-energy in the field, net of its value at zero field at the same chemical potential and with the same widths,
\begin{equation}
\Delta R={\rm Herm}\big[\Sh^R_B(\mu)-\Sh^R_{0}(\mu)\big]=a+g\,\gamma_0+c\,\tau+h\,\tau\gamma_0,
\label{eq:netR}
\end{equation}
is added to the Hamiltonian of the levels. Its four components shift the chemical potential ($a$) and the mass ($g$) and have the forms of the Zeeman term $c_1\mu_B|B|\tau$ ($c$) and of the splitting term (\ref{eq:dHN}) ($h$, which changes $v_Fb_W$ into $v_Fb_W-h$). The subtraction of the zero-field value removes the lattice-scale part, which is absorbed into $m$ and the quasiparticle weight (Section~\ref{sec:SE}). The levels near the Fermi level are summed with their widths and are iterated together with the widths, Eq.~(\ref{eq:SCBA}); the levels far from it, beyond a smooth partition between two and three Fermi momenta, are taken from a table of the field-dependent part of their sum. Since $\Delta R$ is Hermitian, the Ward identity is not affected.}

{\textit{The part contained in the measured splitting.} At weak field $c$ and $h$ are linear in $B$ and do not oscillate (Table~\ref{tab:resig}). They have the forms of the two terms of the model whose coefficients are taken from experiment: the splitting of the degenerate states, through $a_\perp$ inferred with $c_1=c_2=0$ (Table~\ref{tab:input}), represents the total splitting, which already contains these field-linear parts. They are therefore subtracted; they are evaluated as the average over seven fields, uniformly spaced in $1/B$ between 0.45 and 1~T, with three times the zero-field widths, where the oscillations average out. The remainder, which oscillates with the field and varies near the thresholds, is included. Adding the complete $\Delta R$ would count the field-linear part twice; it would be appropriate only if the splitting coefficients were calculated from a microscopic model of the bands.}

{\textit{Count of the carriers.} At fixed field the density is calculated from the same spectral functions as the conductivity{, with the self-energy taken at the Fermi level: 
\begin{equation}
\begin{aligned}
n&=n_{\rm cl}(\mu,B)+\big[\delta n_B(\mu)-\delta n_0(\mu)\big],\\ \delta n&=\sum_{\rm states}\Big\{\sum_z\Big[1-\frac1\pi\arg(\mu-z)\Big]-\sum_e\theta(\mu-e)\Big\},
\end{aligned}
\label{eq:broadcount}
\end{equation}
where $n_{\rm cl}$ is the clean count, $z$ are the complex eigenvalues of $H+\Delta R-i\G$ and $e$ the eigenvalues of $H+\Delta R$ at each state of the levels near the Fermi level (the partition of the preceding paragraph), $\delta n_B$ is this excess in the field and $\delta n_0$ the same excess at zero field, with the same $\mu$, $\G$, and partition. The levels far from the Fermi level are counted clean.} The subtraction of $\delta n_0$ makes the reference density the zero-field clean density of $\mu_0$ used throughout; the calibration of the widths to $\sigma(0)$ is unchanged. {This is an approximate count: the self-energy is not evaluated at the energy of each state, and the broadening is included only near the Fermi surface.}}

{\textit{Convergence.} {At about one field per curve, at the entrance of a level into the quantum limit, the outer iteration does not converge within 40 steps: the occupation of the level alternates between two states. This shows a failure of the iteration, not a discontinuity of the physical solution. These fields are kept at the value of the last iteration; in a second set of tables they are replaced by the value at the next field above, and the difference of the two fits is a sensitivity check, not a bound. When the bracketing of the density equation fails, the solver returns its starting value, which can mimic convergence. We therefore evaluated the final density residual $|n(\mu)-n|/n$, Eq.~(\ref{eq:broadcount}), at all stored points with $\lambda=1$ and at all points where the iteration did not converge. At 5~K it is below $4\times10^{-4}$ at all converged points, and at the 90 non-converged points of 9360 (1\%) its median is 3\%, with a maximum of the order of unity; these are the points {flagged for replacement} in the second set{ (at the ends of the field sweeps the last iterate is kept, Table~\ref{tab:fitsum})}. At 20~K it is below $2\times10^{-4}$ at all converged points of the regions with $\mu_0\ge6.75$~meV{ (at 6.5~meV it reaches $2.7\times10^{-4}$ at 7.6~T)}, but for $\mu_0=4$--6~meV at high fields the density equation was not solved, although the iteration stopped: at 124 points the residual is of the order of unity (Section~\ref{sec:20K}). {In the regions with $\mu_0\ge6.5$~meV the iteration reached its limit at 50 points (35 distinct fields, all three disorder factors), and at 29 of them the residual exceeds 1\%, up to 103\% at 6.5~meV, $\lambda=0.4$, 8.0--8.1~T. The replacement of the second set uses the next field above at which the iteration converged; where there is none, at the end of the field sweep, the last iterate is kept, at 7 points at 5~K and at 9 points at 20~K (among them 8.7--9~T at 6.5~meV and $\lambda=1$). The archived residuals cover $\lambda=1$ and, for $\lambda=0.4$ and 2.5, only the non-converged points, so that convergence is not established for all disorder factors.}}}

{\textit{Results.} The field-linear parts are nearly the same for the three densities (Table~\ref{tab:resig}); the splitting component has the sign opposite to that of the LLL term alone, since the levels $N\ge1$ contribute more than the LLL. The remainder of the real part moves the largest step of $\sigma_{zz}$, i.e., the entrance into the quantum limit, up and lowers $\sigma_{zz}$ in the quantum limit. The broadened count moves the step down and starts the rise of $\sigma_{zz}$ before it, since the states at the bottom of the last excited band are emptied gradually; it also raises $\sigma_{zz}$ below the quantum limit. Together the two corrections nearly compensate each other in the position of the step and in the quantum limit, but they smooth the entrance into the quantum limit. In the fit to the 5~K curve these changes are compensated by the parameters of the sample: the {four} parameters{ of the sample}, refitted, describe the data nearly as well as in the main fit (Table~\ref{tab:fitsum}), with $\bar\mu_0$, $\delta$ and $a_d$ shifted by amounts given in Table~\ref{tab:syst}. Without the refit, at the parameters of the main fit, the description is considerably worse; the changes of the parameters are therefore a systematic uncertainty of the main fit and not a test of the theory.}

\begin{table*}[t]
\caption{{Net real part of the self-energy and broadened count for homogeneous regions ($\lambda=1$, $2\Delta=6$~meV). $c/\epsilon$, $h/\epsilon$: low-field limits of the components of Eq.~(\ref{eq:netR}) in units of the disorder width $\epsilon$, Eq.~(\ref{eq:eps}) (the LLL term alone gives $h/\epsilon=1/2$, $c=0$). $B_{\rm st}$: interval of the field grid (step 0.1~T) with the largest increase of $\sigma_{zz}$, i.e., the entrance into the quantum limit; $B^{(0)}_{\rm st}$ is its lower end without corrections. Last three columns: $\sigma_{zz}$ with the indicated corrections divided by $\sigma_{zz}$ of the main calculation, at 2~T, 0.3~T below the step, and 9~T. ``Real part'': net real part with the subtraction of the field-linear part; ``count'': broadened count alone; ``both'': the two together, as in the fit.}}
\label{tab:resig}
\centering\small
\begin{tabular}{@{}cccccccc@{}}
\toprule
$\mu_0$ (meV) & $c/\epsilon$ & $h/\epsilon$ & correction & $B_{\rm st}$ (T) & $2$~T & $B^{(0)}_{\rm st}-0.3$~T & 9~T\\
\midrule
9 & $-0.051$ & $-0.38$ & none & 3.2--3.3 & 1 & 1 & 1\\
 & & & real part & 3.3--3.4 & 1.00 & 0.87 & 1.02\\
 & & & count & 3.1--3.2 & 1.08 & 1.18 & 0.99\\
 & & & both & 3.2--3.3 & 1.07 & 1.19 & 1.01\\
11 & $-0.063$ & $-0.37$ & none & 5.1--5.2 & 1 & 1 & 1\\
 & & & real part & 5.2--5.3 & 0.99 & 1.00 & 0.96\\
 & & & count & 4.9--5.0 & 1.03 & 1.65 & 1.05\\
 & & & both & 5.1--5.2 & 1.02 & 1.48 & 1.01\\
13 & $-0.075$ & $-0.37$ & none & 7.3--7.4 & 1 & 1 & 1\\
 & & & real part & 7.5--7.6 & 1.00 & 1.02 & 0.95\\
 & & & count & 7.2--7.3 & 1.06 & 1.96 & 1.02\\
 & & & both & 7.4--7.5 & 1.06 & 1.59 & 0.97\\
\bottomrule
\end{tabular}
\end{table*}

\begin{table*}[t]
\caption{{Systematic uncertainties of the parameters of the sample. Each row gives the parameters of the 5~K fit (four parameters refitted) when one element of the calculation is changed; the main fit is in the first row. $n$: carrier density that corresponds to $\bar\mu_0$ (for the rows other than the gap, estimated from the change of $\bar\mu_0$ with ${\rm d}n/{\rm d}\bar\mu_0$ of the main fit). Not refitted, and therefore not listed: the treatment of the thermal window below the computed range ($\chi^2/{\rm point}=0.068$ at the main parameters, Table~\ref{tab:fitsum}) and the effective-medium approximation, which underestimates $\sigma_{zz,e}$ by 3--4\% at 9~T (Section~\ref{sec:inhom}). The last two rows give the ranges with $2\Delta=6$~meV and with all rows.}}
\label{tab:syst}
\centering\small
\begin{tabular}{@{}lccccc@{}}
\toprule
change & $\bar\mu_0$ (meV) & $s_\mu$ & $\delta$ & $a_d$ & $n$ ($10^{16}$~cm$^{-3}$)\\
\midrule
main fit & 10.70 & 12.0\% & 0.75 & 2.3 & 0.87\\
net real part and broadened count (Section~\ref{sec:resig}) & 10.61--10.63 & 12.1--12.3\% & 0.69--0.70 & 2.1--2.2 & 0.85--0.86\\
Zeeman term $c_1=\pm1$ (Table~\ref{tab:zeeman}) & {10.47--10.83} & {12.1--12.4\%} & {0.67--0.77} & {2.2--3.2} & 0.81--0.90\\
input grid of $\mu_0$ with the step 0.5~meV & 10.64 & 12.1\% & 0.72 & 2.7 & 0.86\\
no thermal shift of $\mu$ & 10.57 & 12.4\% & 0.68 & 1.7 & 0.84\\
uniform $P(\mu_0)$ & 10.72 & 10.5\% & 0.77 & 2.7 & 0.88\\
{uniform weights $\delta\rho=0.01$~m$\Omega$\,cm} & {10.70} & {12.2\%} & {0.75} & {2.0} & {0.87}\\
common $u_0^2n_{\rm imp}$ & 10.63 & 12.3\% & 0.75 & 2.3 & 0.85\\
sharp cutoff instead of the regulator & 10.7 & 12\% & 0.75 & 1.8 & 0.87\\
fit to 0.2--7~T & 10.75 & 12.5\% & 0.74 & 2.1 & 0.88\\
gap $2\Delta=5$ and 7~meV (Table~\ref{tab:gap}) & 10.49--10.97 & 11.0--12.6\% & 0.65--0.99 & 0.8--4.5 & 0.86--0.90\\
\midrule
range, $2\Delta=6$~meV & {10.47--10.83} & 10.5--12.5\% & {0.67--0.77} & {1.7--3.2} & 0.81--0.90\\
range, all rows & {10.47--10.97} & 10.5--12.6\% & 0.65--0.99 & 0.8--4.5 & 0.81--0.90\\
\bottomrule
\end{tabular}
\end{table*}

\subsection{The curve at 20~K}
\label{sec:20K}

The curve at 20~K tests the description without a new fit: the thermal window is four times wider than at 5~K, while the band structure, the gap, and the inhomogeneity of the sample are expected to be the same.

Figure~S1(a) of Ref.~\cite{CMEZrTe5} also shows the raw curve at $T=20$~K, without offset. With the level of Section~\ref{sec:zrte5}\,A its zero-field resistivity is $\rho(0)=1.268$~m$\Omega$\,cm, the value of the labeled Fig.~S1(b); we symmetrize it and assign the uncertainty (\ref{eq:errband}) as at 5~K. Compared with 5~K, the minimum is higher, 0.753~m$\Omega$\,cm at 6.5~T instead of 0.614~m$\Omega$\,cm at 6.2~T, the growth above it is weaker, to 0.843~m$\Omega$\,cm at 9~T, and the low-field maximum is 5\% above $\rho(0)$.

\textit{What is changed.} We keep the band parameters, the gap, and the four parameters (\ref{eq:fitpar}) of the sample, and change only what the measurement fixes: the temperature, $k_BT=1.72$~meV, in the thermal average at fixed density, and $\rho(0)$, which recalibrates $u_0^2n_{\rm imp}$, Eq.~(\ref{eq:calib}), and, through the Drude relation, the transverse mobility $\mu_\perp$.

The rise of $\rho(0)$ by 10\% requires no additional scattering: at fixed $u_0^2n_{\rm imp}$ and density the thermal average alone raises it by 12\%, to 1.30~m$\Omega$\,cm, since the chemical potential $\mu_T$ that keeps the density fixed at the temperature $T$ decreases and the conductivity falls {toward} the band bottom. The recalibration changes $u_0^2n_{\rm imp}$ by only 2\%. The gap is nearly independent of temperature in this range~\cite{Jiang2023}. The rise of the zero-field resistivity on warming is thus explained by the band structure, and the impurity strength is nearly the same at the two temperatures, as it should be for elastic scattering on impurities.

Since the thermal window is four times wider than at 5~K, the regions were recomputed for $4\le\mu_0\le20$~meV with the step 0.25~meV, as at 5~K. {The calculation with the net real part and the {broadened} count of Section~\ref{sec:resig} uses the step 0.5~meV; it is compared with the main calculation on the same grid.}

\begin{figure}[t]
\centering
\includegraphics[width=\columnwidth]{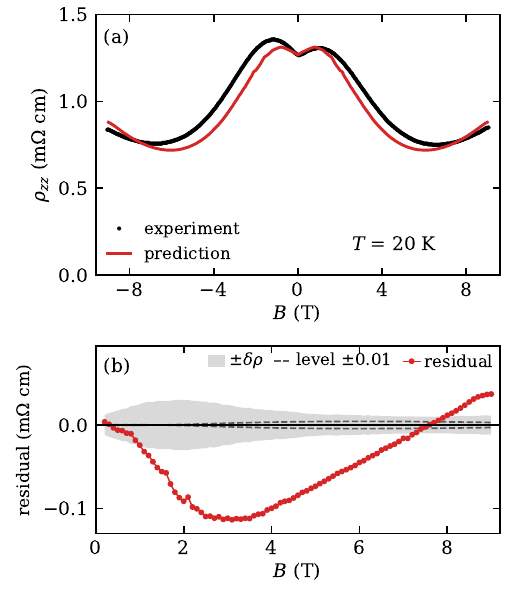}
\caption{(a) Longitudinal resistivity of \ZrTe{} at $T=20$~K, $\mathbf B\parallel\mathbf I\parallel a$. Points: raw data of Ref.~\cite{CMEZrTe5} [Fig.~S1(a) there, absolute level as in Fig.~\ref{fig:data}], both field directions. Line: prediction with the parameters of the 5~K fit, Table~\ref{tab:input}, with only the temperature and $\rho(0)$ changed. (b) Residual $\rho_{\rm th}-\rho_{\rm sym}$ of the prediction, the uncertainty band $\pm\delta\rho$, Eq.~(\ref{eq:errband}), and (dashed) the change of the residual produced by the uncertainty $\pm0.01$~m$\Omega$\,cm of the common vertical level of the data, which also changes the calibration to $\rho(0)$. {The dashed lines are defined as in Fig.~\ref{fig:data}(b); the vertical scale of panel (b) is larger than in Fig.~\ref{fig:data}(b), since the residuals at 20~K are larger.} {Most of the points (82\%) lie outside the band: the prediction reproduces the changes on both sides of the drop but not the position of the drop.}}
\label{fig:20K}
\end{figure}

\textit{Result.} The prediction (Fig.~\ref{fig:20K}) reproduces the changes between 5 and 20~K: the higher minimum, the weaker growth in the quantum limit, the {smaller relative} low-field maximum, and the dip at $B=0$ (Table~\ref{tab:fitsum}). Over the fitted interval 0.2--9~T its root-mean-square deviation is 5.3\% of $\rho(0)$, against 0.8\% at 5~K.

Two discrepancies have to be distinguished. (i) The flank of the drop is predicted too early: the shift of the calculated curve along the field that best matches the data is 0.6~T between 1.5 and 3.5~T and 0.7~T between 2.5 and 5.5~T, and the largest deviation, $6\,\delta\rho$, is at 4.8~T. (ii) The minimum moves differently: on warming the measured minimum moves up in field by 0.3~T, while the calculated one stays at 6.0~T. {In the main calculation} the flank offset {follows} the decrease of $\mu$ at fixed density on warming, $\approx0.9$~meV for $\mu_0\approx10.5$~meV. Without this shift the root-mean-square deviation is 2.4\% of $\rho(0)$ and the flank offset is below 0.2~T, but the resistivity at 9~T is then too high (Table~\ref{tab:fitsum}). {On the grid 0.5~meV the main calculation gives a smaller deviation than on the grid 0.25~meV, with {nearly} the same position of the minimum (Table~\ref{tab:fitsum}): at 20~K the thermal window samples the regions near their thresholds, and the result is sensitive to the grid.}

{\textit{Is the density higher at 20~K?} The fields of the drop scale with the density, and the upward shift of the measured minimum by 0.3~T would correspond to a density higher by about 7\% at 20~K, for example by thermal ionization of shallow donors or of carriers trapped in the regions of low $\mu_0$. We tested this by refitting $\bar\mu_0$ alone at 20~K, with $s_\mu$, $\delta$, and $a_d$ kept at their 5~K values. The refit raises $\bar\mu_0$ by only 0.04~meV, i.e., the density by 1.3\%, and leaves $\chi^2$ nearly unchanged (Table~\ref{tab:fitsum}); the calculated minimum moves from 6.0 to 6.1~T. A larger increase moves the drop to the measured fields: with $\bar\mu_0=11.2$--11.5~meV (a density higher by 16--26\%) the midpoint of the flank and the minimum come to 3.5--3.6~T and 6.6--7.0~T, as measured (3.6 and 6.5~T), but the resistivity above the drop is then too low (0.67--0.69~m$\Omega$\,cm at the minimum and 0.73--0.78~m$\Omega$\,cm at 9~T, against 0.753 and 0.843), and $\chi^2$/point grows to 23--35. This is also more than the 7\% suggested by the scaling of the minimum, since the thermal shift of $\mu$ at fixed density moves the calculated drop down. A higher density on warming can therefore explain the position of the drop, but not together with the level of the resistivity in the quantum limit, within the present model. The 20~K curve is thus described only in part.}

{\textit{Magnetic freeze-out.} A field-induced metal--insulator transition in the quantum limit of low-density \ZrTe{} has been attributed to the magnetic freeze-out of the carriers on ionized impurities~\cite{Gourgout2022}, and a field-induced metal--insulator transition in the quantum limit was also observed in Ref.~\cite{Tang2019}. A density that decreases with the field would also raise the resistivity in the quantum limit. For $\mathbf B\parallel a$ the binding along the field involves the light longitudinal mass $\mu/v_F^2\approx4\times10^{-3}m_e$. With the mean mass $(m_\parallel m_\perp^2)^{1/3}\approx0.03\,m_e$ and $\varepsilon=80$, the effective Rydberg energy is 0.06~meV and the Bohr radius 140~nm, so that $n^{1/3}a_B^*\approx2.9$, far above the Mott value 0.26; at 9~T, with $l_B=8.6$~nm, the binding energy in the quantum limit, of the order of ${\rm Ry}^*\ln^2(a_B^*/l_B)\approx0.5$~meV (0.2~meV with the longitudinal mass in both ${\rm Ry}^*$ and $a_B^*$), is several times smaller than the kinetic energy of the LLL electrons at the Fermi level, $\mu-\Delta-g_W\mu_B|B|/2\approx3$~meV for $\mu_0=10.5$--11~meV. For $\varepsilon=500$ freeze-out is even weaker. We conclude that freeze-out is not expected below 9~T for this density and field direction; it would, moreover, be weaker at 20~K than at 5~K and therefore cannot explain a discrepancy that appears only at 20~K.}

{\textit{With the net real part and the {broadened} count.} The calculation of Section~\ref{sec:resig}, with the parameters of its 5~K refit, does not remove the discrepancies (Table~\ref{tab:fitsum}). The minimum stays at 5.9--6.0~T, the resistivity at 9~T is higher than in the main calculation and than the measured one, and switching off the thermal shift of $\mu$ improves the description only slightly. The discrepancy is therefore not due to the thermal shift of $\mu$ alone. The prediction now depends on the regions with {$\mu_0<6.5$}~meV, which lie outside the distribution of $\mu_0$ fitted at 5~K and enter only through the thermal window at 20~K. In the quantum limit the {broadened} count puts their chemical potential below the lowest level, into the gap. The self-consistent Born approximation has a sharp band edge and no tail of localized states, so the width vanishes there and these regions stop conducting; the iteration does not converge, the calculated chemical potential scatters, and a few values of the conductivity come out negative{; for $\mu_0=4$--6~meV the density equation is not solved at most fields of the quantum limit (residual of the order of unity, Section~\ref{sec:resig}), so that these regions are not described at all}. We use two treatments of these regions. In the first, the regions with $\mu_0<6.5$~meV are dropped, as at 5~K, and the conductivity below the computed range is held constant or set to zero, as in Section~\ref{sec:fit}. In the second, all regions are kept, the conductivity is bounded below by zero, and the chemical potential is made non-decreasing with the density at each field. The treatments differ by more than a factor of two in $\chi^2$, which is more than the change produced by the {broadened} count itself. {The second treatment contains the unsolved regions and is therefore not a test of the corrected calculation{; in the first one the density equation is not solved at 29 points near the lower boundary of the retained regions and at the ends of the field sweeps (Section~\ref{sec:resig}). Both corrected curves are therefore sensitivity tests with unresolved points near the lower boundary, not converged predictions, and we draw no conclusion on which of the two treatments is preferable.}} With the {broadened} count the 20~K prediction is thus limited by the description of the band edge in the self-consistent Born approximation, and the main calculation remains the reference prediction.}

The changes in the quantum limit come from the temperature: with the 20~K calibration but the thermal average at 5~K the minimum would be lower than in the prediction, and the resistivity at 9~T higher than the measured one at both temperatures (Table~\ref{tab:fitsum}). No additional mechanism of chirality relaxation is needed to describe the weaker growth in the quantum limit at 20~K. In Fig.~\ref{fig:20K} the points are the raw 20~K data for both directions of the field, and the line is the prediction; apart from the recalibration to the measured $\rho(0)$, no parameter is adjusted to these data. The chemical potential decreases on warming at fixed density, since the density of states grows with energy: the thermal smearing populates more states above $\mu$ than it empties below, and $\mu$ has to decrease to keep the number of carriers. The regions then reach their thresholds at lower fields. The discrepancy at 20~K is therefore mainly in the position of the drop, while the changes of the resistivity on both sides of the drop are reproduced.

\subsection{Accuracy of the pinch approximation and the anomalous part of the conductivity}
\label{sec:pinchacc}

\textit{Method.} The pinch approximation is the leading term of the conductivity in the inverse width. We obtain it from the same equations (\ref{eq:SCBA}), (\ref{eq:BS}), (\ref{eq:sigzz}) by dividing the disorder strength $u_0^2n_{\rm imp}$ by $\lambda=1000$ and multiplying the conductivity by $1/\lambda$: the pinch part scales as $1/(u_0^2n_{\rm imp})$, and all other parts vanish in this limit. With the splitting of the degenerate states there are two such limits. In the first one the splitting is kept fixed. The thresholds of the levels are then those of the material, but the two states of a split pair are resolved, since their splitting is much larger than the width. In the second one the splitting term is divided by $\lambda$ as well. The ratio of the splitting to the width, which controls the chirality relaxation in a split pair (Section~\ref{sec:split}), is then that of the material, but the thresholds of the two split states coincide. The pinch theory of Section~\ref{sec:split} combines the two: it keeps the spectrum with the splitting and the ratio of the splitting to the width. Where the two limits agree, they give the pinch approximation; where they differ, the difference shows the size of the effects of the splitting.

We compare both limits with the finite-width ladder of Fig.~\ref{fig:micro} for a homogeneous crystal with $\mu_0=9$, 11, and 13~meV, over three field ranges: below 2~T, from 2~T to the entrance into the quantum limit $B_{\rm QL}$, and in the quantum limit. Here $B_{\rm QL}$ is defined by the band crossing $E_0(\theta_F)=E_{1,-}(0)$ of Appendix~\ref{app:num}. We record the bare-bubble part of the conductivity and the spectral data of the axial group of the kernel: its modal attenuation per ladder iteration $1-|q_5|$, its isolation, Eq.~(\ref{eq:diso}), and, where it is isolated, its pole part, Eq.~(\ref{eq:spectral}). The pinch limits are computed with $\lambda=1000$ and checked with $\lambda=100$. Two statistics of this check are given in Table~\ref{tab:qlacc}: the change of the medians of Table~\ref{tab:pinch}, and the median change of the pinch conductivity itself, $|\sigma^{(100)}/\sigma^{(1000)}-1|$. The second one is small in all ranges; the first one is larger, since near the thresholds the deviation from the finite-width ladder depends on $\lambda$. Table~\ref{tab:qlacc} also gives the field-resolved accuracy in the quantum limit and the diagnostics of the identification of the axial group.

\begin{figure*}
\includegraphics[width=\textwidth]{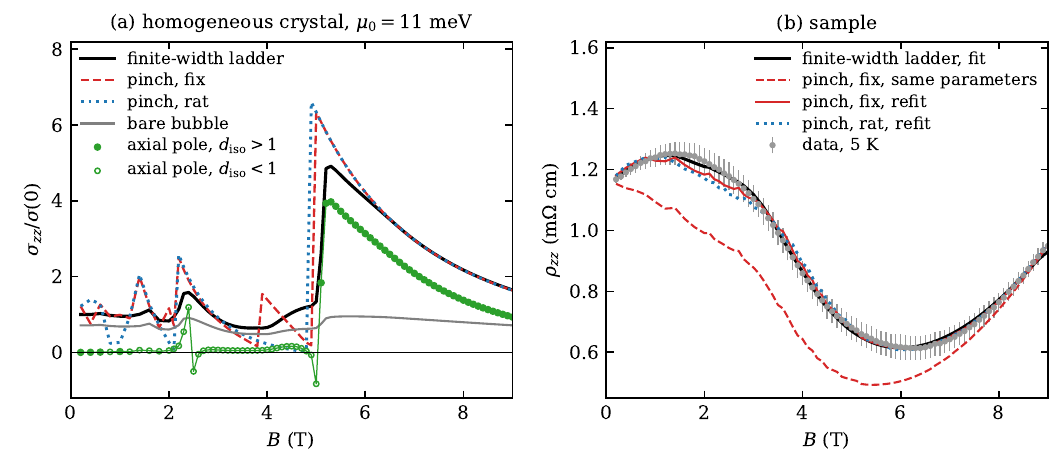}
\caption{Pinch approximation versus the finite-width retarded--advanced ladder. (a) Conductivity of a homogeneous crystal with $\mu_0=11$~meV: finite-width ladder (as in Fig.~\ref{fig:micro}), the two pinch limits of Section~\ref{sec:pinchacc}, the bare bubble, and the axial-pole part of the finite-width conductivity, Eq.~(\ref{eq:spectral}), signed and not clipped; filled circles: the axial group is isolated, $d_{\rm iso}>1$, Eq.~(\ref{eq:diso}); open circles: it is not, and the pole part has no definite meaning. (b) Resistivity of the sample at 5~K: the data, the fit with the finite-width ladder, and the pinch approximation {(on-shell propagators, step 0.031~meV)} with the parameters (\ref{eq:fitpar}) and after the refit (Table~\ref{tab:pinch}).}
\label{fig:pinch}
\end{figure*}

For the sample, the tables of the local conductivity of Section~\ref{sec:fit} are replaced by those of the pinch limits. Each limit has its own dependence on the local disorder: in the limit with the splitting fixed the conductivity is exactly proportional to $1/(u_0^2n_{\rm imp})$, so that the conductivity of a domain is proportional to its disorder factor $\lambda$ of Eq.~(\ref{eq:lambda}), and $\mathcal L=\ln\lambda$; in the limit with the ratio fixed, $\mathcal L$ is calculated as in Section~\ref{sec:inhom}. {The pinch conductivity drops to zero and jumps at every threshold, so that the average over $\mu_0$ requires a much finer grid than for the finite width. For the sample the pinch equations are therefore solved directly with the on-shell propagators, i.e., in the limit of a vanishing width, on a grid of $\mu_0$ with the step 0.031~meV. Away from the thresholds the result agrees with that for the disorder strength divided by $\lambda=1000$; next to them $\lambda=1000$ is not yet the limit (for $\mu_0=10$~meV at 4.0~T it gives about three times the limiting value, which is reached at $\lambda\approx10^5$). The finite-width ladder is used with the step 0.25~meV of the main fit; its refitted $\chi^2$/point changes little with the step, while that of the pinch limits decreases strongly as the grid is refined (Table~\ref{tab:pinch}).} The resistivity is computed with the fitted parameters (\ref{eq:fitpar}) and after a refit of $\bar\mu_0$, $s_\mu$, $\delta$, $a_d$ at fixed gap. The results are given in Table~\ref{tab:pinch} and Fig.~\ref{fig:pinch}.

\begin{table*}

\caption{Accuracy of the pinch approximation and the spectral analysis of the kernel for \ZrTe{} (parameters of Table~\ref{tab:input}, $2\Delta=6$~meV). Upper part, homogeneous crystal at $T=0$: $B_{\rm QL}$ is the entrance into the quantum limit (band crossing, Appendix~\ref{app:num}); the quantum-limit range (QL) starts 0.25~T above it and ends at 9~T. $\epsilon_{\rm p}$ is the median, over the fields of the range (step 0.2~T below 2~T, 0.1~T above), of $|\sigma^{\rm pinch}_{zz}/\sigma_{zz}-1|$, with the maximum in brackets; ``fix'' and ``rat'' denote the pinch limits with the splitting fixed and with the ratio of the splitting to the width fixed, at $\lambda=1000$, and ``fw'' the finite-width ladder. $f_0$: median fraction of $\sigma_{zz}$ given by the bare bubble; ``iso'': fraction of the fields at which the axial group is isolated, $d_{\rm iso}>1$, Eq.~(\ref{eq:diso}); $f_5$: median fraction of $\sigma_{zz}$ given by the axial pole, over the fields where the axial group is isolated (--: nowhere isolated); $1-|q_5|$: median modal attenuation of the axial group per ladder iteration (not the chirality retained along the initial axis, Section~\ref{sec:full}). Lower part, sample at 5~K{: finite-width ladder with the step 0.25~meV of $\mu_0$ (main fit); pinch limits with the on-shell propagators and the step 0.031~meV; and, as a check of the convergence in the grid, the limit with the splitting fixed, computed with $\lambda=10^5$, which agrees with the on-shell result, with the steps 0.5, 0.25, 0.125, and 0.0625~meV}: $\chi^2$ per point, Eq.~(\ref{eq:pVIII-chi2}), and the root-mean-square deviation after the refit{ of the four parameters of the sample}.}
\label{tab:pinch}
\resizebox{\textwidth}{!}{%
\begin{tabular}{lllcccccccccc}
\hline\hline
\multicolumn{13}{l}{Homogeneous crystal}\\
$\mu_0$ (meV) & $B_{\rm QL}$ (T) & range & $\epsilon_{\rm p}^{\rm fix}$ & $\epsilon_{\rm p}^{\rm rat}$ & $f_0^{\rm fw}$ & iso$^{\rm fw}$ & $f_5^{\rm fw}$ & $1-|q_5|^{\rm fw}$ & $1-|q_5|^{\rm fix}$ & iso$^{\rm rat}$ & $f_5^{\rm rat}$ & $1-|q_5|^{\rm rat}$\\
\hline
 9 & 3.19 & 0.2--2 T & 11\% (137\%) & 14\% (142\%) & 0.73 & 10\% & 0.00 & 0.43 & 0.90 & 30\% & 0.03 & 0.41\\
   &      & 2 T--$B_{\rm QL}$ & 55\% (140\%) & 64\% (96\%) & 0.77 & 0 & -- & 0.48 & 0.98 & 82\% & 0.09 & 0.32\\
   &      & QL & 1\% (9\%) & 1\% (9\%) & 0.55 & 41\% & 0.62 & 0.55 & 0.55 & 41\% & 0.62 & 0.55\\
11 & 4.98 & 0.2--2 T & 22\% (99\%) & 32\% (104\%) & 0.71 & 40\% & 0.01 & 0.37 & 0.92 & 80\% & 0.02 & 0.25\\
   &      & 2 T--$B_{\rm QL}$ & 35\% (141\%) & 45\% (441\%) & 0.67 & 0 & -- & 0.47 & 0.96 & 55\% & 0.11 & 0.34\\
   &      & QL & 0\% (14\%) & 0\% (14\%) & 0.31 & 100\% & 0.69 & 0.31 & 0.31 & 100\% & 0.69 & 0.31\\
13 & 7.14 & 0.2--2 T & 28\% (97\%) & 32\% (105\%) & 0.70 & 70\% & 0.01 & 0.20 & 0.92 & 70\% & 0.02 & 0.21\\
   &      & 2 T--$B_{\rm QL}$ & 35\% (125\%) & 48\% (520\%) & 0.67 & 0 & -- & 0.44 & 0.95 & 59\% & 0.11 & 0.31\\
   &      & QL & 8\% (69\%) & 8\% (69\%) & 0.19 & 100\% & 0.81 & 0.17 & 0.18 & 100\% & 0.82 & 0.18\\
\hline
\multicolumn{13}{l}{Sample, 5 K}\\
local $\sigma_{zz}$ & \multicolumn{3}{l}{$\chi^2$/pt, Eq.~(\ref{eq:fitpar})} & \multicolumn{2}{l}{$\chi^2$/pt, refit} & rms & $\bar\mu_0$ (meV) & $s_\mu$ & $\delta$ & $a_d$ & & \\
\hline
{finite width, step 0.25~meV} & \multicolumn{3}{l}{{0.070}} & \multicolumn{2}{l}{{0.070}} & {0.010} & {10.70} & {12.0\%} & {0.75} & {2.3} & & \\
{pinch, fix, on shell, step 0.031~meV} & \multicolumn{3}{l}{{16}} & \multicolumn{2}{l}{{0.22}} & {0.018} & {11.17} & {12.5\%} & {1.06} & {1.2} & & \\
{pinch, rat, on shell, step 0.031~meV} & \multicolumn{3}{l}{{30}} & \multicolumn{2}{l}{{0.40}} & {0.025} & {11.50} & {11.9\%} & {1.24} & {1.3} & & \\
{pinch, fix, $\lambda=10^5$, step 0.5~meV} & \multicolumn{3}{l}{{9.5}} & \multicolumn{2}{l}{{5.2}} & {0.061} & {10.91} & {14.4\%} & {0.90} & {2.4} & & \\
{pinch, fix, $\lambda=10^5$, step 0.25~meV} & \multicolumn{3}{l}{{9.7}} & \multicolumn{2}{l}{{1.05}} & {0.030} & {10.99} & {13.2\%} & {0.97} & {1.3} & & \\
{pinch, fix, $\lambda=10^5$, step 0.125~meV} & \multicolumn{3}{l}{{12.1}} & \multicolumn{2}{l}{{0.38}} & {0.022} & {11.08} & {12.8\%} & {1.02} & {1.2} & & \\
{pinch, fix, $\lambda=10^5$, step 0.0625~meV} & \multicolumn{3}{l}{{14.2}} & \multicolumn{2}{l}{{0.28}} & {0.019} & {11.16} & {12.5\%} & {1.05} & {1.3} & & \\
\hline\hline
\end{tabular}}
\end{table*}

\begin{table*}
\caption{Accuracy of the pinch approximation in the quantum limit, convergence in $\lambda$, and identification of the axial group (homogeneous crystal, $T=0$, $2\Delta=6$~meV). $\epsilon_{\rm p}=|\sigma^{\rm pinch}_{zz}/\sigma_{zz}-1|$ for the limit with the splitting fixed (in the quantum limit the two limits coincide): fields of the tested range ($B\le9$~T) where $\epsilon_{\rm p}<2\%$, and its values at the sampled field nearest to $B_{\rm QL}+1$~T (in brackets) and at 9~T. $\Delta_{\rm med}$: largest change, over the ranges and the two limits of Table~\ref{tab:pinch}, of the median $\epsilon_{\rm p}$ between $\lambda=100$ and 1000, in percentage points (pp), with the range where it occurs; $\delta_\lambda$: largest median of $|\sigma^{(100)}/\sigma^{(1000)}-1|$. $O_{\min}$: smallest overlap of the selected axial subspace with the trial vector, for the finite-width ladder (fw) and the two pinch limits at $\lambda=1000$ (fix, rat); the values at $\lambda=100$ are within 0.1. Near ties: fields where the second-best group has more than 0.8 of the best overlap; for the limit with the splitting fixed, their number and the range in which they occur (not all fields of the range are ties). Switch: fields where the overlap with the axial subspace at the previous field falls below 0.5. {$q_5$: axial eigenvalue of the finite-width kernel (real at these fields), with the enhancement factor $1/(1-q_5)$ in brackets, at the sampled field nearest to $B_{\rm QL}+1$~T, at 7~T, and at 9~T.}}
\label{tab:qlacc}
\resizebox{\textwidth}{!}{%
\begin{tabular}{ccccccccccccc}
\hline\hline
$\mu_0$ (meV) & $B_{\rm QL}$ (T) & $\epsilon_{\rm p}<2\%$ & $\epsilon_{\rm p}(\approx B_{\rm QL}+1\,{\rm T})$ & $\epsilon_{\rm p}(9\,{\rm T})$ & $\Delta_{\rm med}$ & $\delta_\lambda$ & $O_{\min}$ (fw / fix / rat) & near ties, fw & near ties, fix & near ties, rat & switch, fix & {$q_5$ [$1/(1-q_5)$]: $B_{\rm QL}+1$~T / 7~T / 9~T}\\
\hline
 9 & 3.19 & 4.0--7.1 T & 0.1\% (4.2 T) & 8.5\% & 2.2 pp (2 T--$B_{\rm QL}$) & 0.8\% & 0.84 / 0.72 / 0.73 & none & 9 (1.4--2.6 T) & 1.6 T & 3.2 T & {0.67 [3.0] / 0.39 [1.6] / 0.26 [1.35]}\\
11 & 4.98 & 6.2--9.0 T & 3.5\% (6.0 T) & 0.6\% & 10.1 pp (0.2--2 T) & 1.2\% & 0.72 / 0.73 / 0.74 & 2.4 T & 19 (2.2--4.2 T) & 2.4, 2.5 T & 5.0 T & {0.77 [4.4] / 0.70 [3.4] / 0.57 [2.3]}\\
13 & 7.14 & 8.9--9.0 T & 8.5\% (8.1 T) & 1.4\% & 1.3 pp (2 T--$B_{\rm QL}$) & 0.6\% & 0.76 / 0.67 / 0.72 & 3.4, 7.2 T & 29 (3.2--6.7 T) & 3.4--3.6 T & 7.2 T & {0.83 [5.9] / -- / 0.79 [4.7]}\\
\hline\hline
\end{tabular}}
\end{table*}

\textit{Results.} (i) In the quantum limit the two pinch limits coincide, since the LLL is not split, and the accuracy of the pinch approximation depends on the distance from $B_{\rm QL}$ and on the density (Table~\ref{tab:qlacc}). The deviations are largest just above $B_{\rm QL}$, where the Fermi level is close to the bottom of the lower split band $E_{1,-}$ of $N=1$, the last branch to empty, which is broadened in the finite-width ladder and sharp in the pinch approximation. They decrease with the field, the faster the smaller $\mu_0$: for 9 and 11~meV they are below 2\% over the fields of Table~\ref{tab:qlacc}, while for 13~meV, where the tested quantum-limit range ends 1.9~T above $B_{\rm QL}$, they reach 2\% only at its upper end. For 9~meV they grow again at the highest fields, where $\mu$ approaches the bottom of the LLL. Here the axial group is real. It is isolated at all sampled fields with $B\ge B_{\rm QL}+0.25$~T for 11 and 13~meV, and there the anomalous part of the conductivity is the axial pole, the fraction $f_5\simeq q_5$ of $\sigma_{zz}$, the same in all three calculations. {The enhancement is moderate: $1/(1-q_5)$ is between 2 and 6 in the quantum limit of the regions with 11 and 13~meV, and it decreases with the field as $\mu$ approaches the bottom of the LLL (Table~\ref{tab:qlacc}). The drop of the resistivity is thus the entrance of the regions into the conduction by the LLL, whose current is moderately enhanced by the slow axial relaxation.} For 9~meV it is isolated at 41\% of the quantum-limit fields only; deeper in the quantum limit $1-|q_5|$ exceeds 0.5, and there is no anomalous enhancement to separate.

(ii) Below the quantum limit the pinch approximation fails over most of the field range, and the two pinch limits differ from each other. The levels $N\ge1$ then have Fermi points close to their band bottoms over a large part of the range, and for the calibrated disorder the widths are not small compared with $\mu-E_{N,\min}$. In the pinch approximation the conductivity drops to zero before each threshold and jumps after it, while in the finite-width ladder these features are smeared over about 1~T. {Between the thresholds the deviation changes sign, and it is a few per cent only in a narrow range of fields around this point (for $\mu_0=11$~meV, at 2.7--3.0~T with the splitting fixed).}

{(iii) For the sample the pinch approximation with the parameters (\ref{eq:fitpar}) deviates strongly from the data, in both limits. The refit absorbs most of this deviation: the refitted pinch curves follow the data within about the uncertainty $\delta\rho$ (Fig.~\ref{fig:pinch}b), but their $\chi^2$/point is about 3 and 6 times that of the finite-width ladder, and the parameters of the sample change, $\bar\mu_0$ and $\delta$ being larger (Table~\ref{tab:pinch}). On a coarse grid of $\mu_0$ the drops and jumps of the pinch conductivity are not averaged out, and the refitted $\chi^2$/point is much larger. The finite width therefore improves the description and is needed to obtain the parameters of the sample, but the data of this inhomogeneous sample alone do not exclude the pinch approximation: the distribution of $\mu_0$, the domains, and the thermal average mask the large deviations of the homogeneous crystal. In the quantum limit the pinch approximation, and with it the closed form (\ref{eq:singleres}), describes the homogeneous regions with the accuracy given in item (i).}{ The leading-order closed form (\ref{eq:main}) is accurate only for small $M_N$: its axial-pole part agrees with the numerical one within 14\% at $M_N\approx0.2$ (Appendix~\ref{app:num}, check (iii)), while in the quantum limit of \ZrTe{} $M_0\approx0.4$--0.5. For \ZrTe{} we therefore use the quantum-limit form (\ref{eq:singleres}) with its factors $1-M_0^2$, or the numerical pinch limit, and not the leading-order expression.}

{\textit{Crossed diagrams in the quantum limit.} The self-consistent Born and ladder approximations neglect the crossed diagrams, whose relative size is $1/(k_Fl)$. At zero field $k_Fl\approx21$. In the quantum limit the relevant parameter is $k_{F,z}l$, with the Fermi momentum of the LLL along the field and the mean free path $l=v_F\sigma_0/(2w_0)$ of its states, $w_0$ being their width{, the projection of $\G$ onto the state (it contains the part of $\G$ proportional to $\gamma_0$, weighted by $M_0$)}. From the calculated widths, $k_{F,z}l={3.4}$ and {1.5} at 7 and 9~T for $\mu_0=9$~meV, {10} and {5.1} for 11~meV, and 11 and {11} for 13~meV{; the decay length obtained from the complex pole of the propagator gives the same values}. For the regions {with $\mu_0\gtrsim11$~meV} the crossed diagrams and the weak-localization correction are thus of the order of {10--20\%}, and they grow at {lower densities, to about one third for 10~meV at 9~T}. This uncertainty of the quantum-limit conductivity is included in the error budget of the gap (Table~\ref{tab:budget}).}

(iv) The anomalous part. Between 2~T and $B_{\rm QL}$ the axial group of the finite-width kernel is complex at nearly all fields and is not isolated at any of them, and its pole part changes sign and magnitude from one field to the next [Fig.~\ref{fig:pinch}(a)]. There the conductivity is not divided into an anomalous and a non-anomalous part; the bare bubble gives two thirds of it, and no isolated, strongly enhanced axial pole is found. The bare bubble is a useful comparison, but its size alone does not identify the origin of the rest of the response. In the pinch limit with the splitting fixed the split pairs are resolved, and the axial group is strongly attenuated, $1-|q_5|\simeq0.9$--1 per ladder iteration; there its identification is also ambiguous, with near ties with the second group over most of the range and a switch of the continuity at $B_{\rm QL}$ (Table~\ref{tab:qlacc}). In the pinch limit with the ratio fixed the axial group is isolated at part of the fields and gives about 10\% of $\sigma_{zz}$. Below 2~T, where the axial group of the finite-width kernel is isolated at part of the fields, its pole gives about 1\% of $\sigma_{zz}$, the expected small $B^2$ correction. In the quantum limit the current of the LLL is tied to its axial charge, $J_{3,0}={\rm sign}(B)v_FD_0\rho_5^{(N=0)}$: every part of it is carried by an imbalance of the two Fermi points, but only the isolated axial pole is enhanced.

Thus whether the anomalous part dominates the conductivity depends on the field range and not on the approximation for the propagators. In the quantum limit the chiral magnetic effect of the pinch theory is confirmed by the finite-width ladder at the fields where the conductivity agrees with the pinch approximation (Table~\ref{tab:qlacc}) and the axial group is isolated: there its enhanced part is the axial pole. Below the quantum limit the calculation finds a substantial bare response and no isolated, strongly enhanced axial pole, and no unique anomalous fraction is defined; the large deviations from the pinch approximation near the thresholds {are seen in the homogeneous crystal, while in the sample they are masked by the distribution of $\mu_0$; the finite-width ladder describes the data best.}

\subsection{Predictions and tests}

(i) Above 9~T the resistivity continues to grow: at fixed density $\mu$ approaches the bottom of the LLL, $v_FC_0(0)=\Delta+g_W\mu_B|B|/2$ (with the $g$ factor $g_W$ of the spin splitting, Eq.~(\ref{eq:gsdh})), the chirality-mixing amplitude $M_0$ approaches 1, and in a homogeneous region $\rho\simeq2\zeta M_0^2\rho(0)/(1-M_0^2)$ (with the calibration factor $\zeta$, Eq.~(\ref{eq:calib})) grows; for $\mu_0=11$~meV this expression reproduces the calculated resistivity of the homogeneous crystal between 6 and 9~T within 3\%. At the bottom of the LLL $\theta_0\to0$, $M_0\to1$, and the velocity $v_F\sigma_0=v_F(1-M_0^2)^{1/2}$ vanishes, so that the anomalous enhancement disappears. The growth is fixed by the gap, the $g$ factor, and the density, without further parameters, and the measurement above 9~T tests the quantum-limit part of the theory.{ A continued growth would also follow from a freeze-out of the carriers at higher fields~\cite{Gourgout2022}; a simultaneous measurement of the Hall resistivity, which gives the density, would distinguish the two mechanisms.}

(ii) {At temperatures of about 1~K and below, nearly homogeneous samples with the same density (with a spread of $\mu_0$ of about 1\%, instead of $s_\mu\approx12\%$ here)} should show the thresholds of Fig.~\ref{fig:micro}: for $\mu_0=11$~meV the depopulation of $N=2$ {in two steps at {1.95 and 2.17}~T} and the two-step entrance into the quantum limit at {3.84 and 4.98}~T, separated by the spin splitting $g_W\mu_B|B|$ of Eq.~(\ref{eq:gsdh}). {At 5~K the thermal width $3.5k_BT\approx1.5$~meV exceeds this splitting, 0.7--0.9~meV, and the two steps merge into one smooth rise even in a homogeneous crystal.} The positions of the thresholds follow from the spectrum (\ref{eq:Esplit}) at fixed density, while the shape of the conductivity in their vicinity depends on the field-dependent real part of the self-energy (Section{s~\ref{sec:SCBA} and \ref{sec:resig}}). The positions of the thresholds test the density, the gap, and the transverse velocity, Eq.~(\ref{eq:pVIII-B1}). The separation of the two steps of the entrance into the quantum limit tests the identification of the measured spin splitting with the splitting produced by the transverse Wilson term, Eq.~(\ref{eq:gsdh}), which fixes $a_\perp$ in the present comparison. The rapid rise of the conductivity at the second step, and the conductivity above it, test the conductivity of the quantum limit, Eq.~(\ref{eq:pVIII-QL}), directly, without the averaging over the regions.

(iii) Independent measurements on the same crystal, of the carrier density (Section~\ref{sec:fit}), of the gap, and of the spin splitting, would leave only the parameters of the inhomogeneity, $s_\mu$, $\delta$, and $a_d$, to the fit (Section~\ref{sec:concl}).

\subsection{Other Dirac semimetals}

The anomalous conductivity in the quantum limit is set by the chirality-mixing amplitude $M_0$, Eq.~(\ref{eq:pVIII-QL}), which contains the Dirac mass and the longitudinal and transverse lattice terms. In Cd$_3$As$_2$ and Na$_3$Bi the Dirac points are protected by the rotational symmetry, $\Delta=0$, and the chirality-mixing amplitude $M_N$ is exhausted by the lattice terms. In the magnetotransport experiments the field and the current lie in the basal plane, perpendicular to the axis of the Dirac points: in the $a$--$b$ plane of Na$_3$Bi~\cite{XiongNa3BiChiralAnomaly2015} and along the axis $[110]$ of the Cd$_3$As$_2$ ribbons~\cite{li2016negative}. The longitudinal lattice term of Eq.~(\ref{eq:MNSI}) therefore contains the parameters along the field in this plane, not those along the node axis.

{The following estimate is conditional: it assumes that the measured $g$ factor is produced by the chirality-mixing term, the assumption that for \ZrTe{} is tested in Section~\ref{sec:fit}, and for $g\approx20$ the orbital moments of the remote bands may well dominate.} For Na$_3$Bi, $E_F\approx29$~meV and $k_F\approx0.013$~\AA$^{-1}$~\cite{XiongNa3BiChiralAnomaly2015} give $\hbar v_F\approx2.2$~eV\,\AA, and with $a=5.45$~\AA{} this term is $\mu a/(2\hbar v_F)\approx0.035$. If, as for \ZrTe{}, the measured spin splitting, $g\approx20$~\cite{XiongNa3BiChiralAnomaly2015}, is attributed to the transverse term $g_W\mu_B|B|/(2\mu)$ of $M_0$, this term is 0.18 at 9~T for $\mu=29$~meV, and larger at the lower $\mu$ of the quantum limit; it controls $M_0$ and limits the quantum-limit value $1/(2M_0^2)$ to $\lesssim11$. Thus, even without a gap, a large measured $g$ factor, if it is produced by the transverse lattice term as assumed here for \ZrTe{}, implies a strong chirality mixing in the quantum limit and limits the anomalous enhancement. Whether this attribution holds depends on the projected Zeeman coupling, which the lattice model does not contain (Section~\ref{sec:zeeman}); for \ZrTe{} the {quality of the} comparison does not depend on it {for $|c_1|\le1$} (Table~\ref{tab:zeeman}){, while a $g$ carried entirely by $c_1$ moves the preferred gap to {about 6~meV or more} (Table~\ref{tab:order})}, but for materials with large $g$ factors this has to be checked separately. A quantitative comparison requires the calculation of Section~\ref{sec:full} with the anisotropic parameters of these materials.

\section{Conclusion}
\label{sec:concl}

{We extended the Keldysh calculation of the chiral magnetic conductivity of the tight-binding model of a Dirac semimetal~\cite{BZZ_CA} to many occupied Landau levels and compared the finite-width retarded--advanced conductivity with the magnetoresistance of \ZrTe{}. In the symmetric gauge the level $N\ge1$ is a four-band one-dimensional lattice model with doubly degenerate bands, and the LLL is the SSH-type chain of Ref.~\cite{BZZ_CA}. The disorder-averaged propagator and response contain no coherences between different levels, by the translation and rotation invariance of the ensemble of impurities in the plane orthogonal to the field; the scattering between the levels is kept in the widths and in the ladder. The self-energy is one local matrix that pools all occupied levels and splits the widths of the two degenerate states of each level $N\ge1$ according to their chirality.}

{\textit{(1) The chiral magnetic effect is confirmed in the pinch approximation.} At the leading order in the chirality-mixing amplitudes $M_N$ and in the axial loss $1-q_5$, and for a negligible splitting of the degenerate states, the impurity ladder conserves the axial charge in the massless limit, the electric field pumps it into the LLL only, and the scattering between the levels shares it among all occupied levels. The steady state is a semi-equilibrium state with one chiral chemical potential at the Fermi level of all levels, and the anomalous conductivity is $\sigma_{\rm CME}=B^2\tau_5/(4\pi^4\chi)$, Eq.~(\ref{eq:main}), with the Landau-quantized susceptibility (\ref{eq:chi}) and the relaxation time (\ref{eq:heur}); neither $\mu_5$ nor $\tau_5$ is assumed. Here $\tau_5$ is the balance time of the steady state; it is the physical decay time of the axial charge only at this leading order, where the axial mode is the only slow mode. For many levels and $M^2\ll1$ the semiclassical $B^2$ law is recovered, and in the quantum limit the result of Ref.~\cite{BZZ_CA}.{ The numerical ladder confirms the $B^2$ law without the splitting term; with it, {at 0.05--0.6~T, at the fields at which the axial mode of \ZrTe{} is isolated, the coefficient is about half of that without the splitting; {the distance $1-q_5$ of the axial eigenvalue from the pole} is unchanged at the weakest fields and grows by up to 19\% at 0.6~T, so that the reduction comes from the coupling of the mode to the current} (Table~\ref{tab:weak}).} The relaxation-time approximation misses the anomalous part, since it omits the scattering into a state.}

{Beyond these conditions the result is numerical. In the quantum limit of \ZrTe{} the finite-width conductivity {agrees with the pinch result within 9\% from about 1~T above the entrance into the quantum limit up to 9~T for $9\le\mu_0\le13$~meV} (Table~\ref{tab:qlacc}), and where the axial group is isolated its enhanced part is the axial pole. The isolation identifies this part; its size is set by $q_5$, and the enhancement is moderate, $1/(1-q_5)\approx1.4$--6. Below the quantum limit the transverse Wilson term splits the degenerate states, the splitting is comparable with the width, and the calculation finds a substantial bare response and no isolated, strongly enhanced axial pole; the modal attenuation $1-|q_5|$ of the kernel is then not the physical loss of chirality, and no unique anomalous fraction is defined. This statement refers to short-range disorder with the calibrated widths (Section~\ref{sec:params}). The drop of the resistivity of \ZrTe{} is thus the entrance of the regions of the sample into the conduction by the LLL, with a moderate axial enhancement.}

{\textit{(2) The 5~K magnetoresistance of \ZrTe{} is described by the theory with five parameters adjusted to the data:}} {\textit{to our knowledge, for the first time}} {\textit{the complete field dependence of the measured resistivity is described quantitatively by a theoretical model: its rise at weak field, its drop to a minimum near 6~T, and its rise again up to 9~T.}} {The parameters are a representative gap $2\Delta=6$~meV, chosen among the tested gaps {(the data prefer 4--7~meV, with the best scores at 5 and 6~meV, and disfavour 3~meV or less; finite-range disorder can raise the gap{, by up to 5--10~meV in an extreme example,} and a measured $g$ carried by the chirality-conserving term would require {about 6~meV or more}, Tables~\ref{tab:gap}, \ref{tab:budget}, and \ref{tab:order})}, and four parameters of the inhomogeneous sample. With the impurity strength calibrated to $\rho(0)$, the velocities from optics, and $a_\perp$ inferred from the measured spin splitting, the root-mean-square deviation is 0.8\% of $\rho(0)$ between 0.2 and 9~T; it measures the flexibility of the description as well as its adequacy. The weak-field rise comes from the current paths through the poorly conducting domains, the smooth drop from the successive entrance of the regions into the quantum limit{ (the drop between 1.4 and 6.2~T is therefore not the semiclassical $B^2$ effect, Eq.~(\ref{eq:B2}))}, and the growth in the quantum limit from the decrease of $\mu$ at fixed density.{ Without the vertex correction, i.e., in the relaxation-time approximation with the same widths, {a refit of the sample gives a drop of only 21\% of $\rho(0)$, against 47\% in the data, and of a different shape (Fig.~\ref{fig:rta}): within the model of the sample, with a nearly uniform injection of the current, the depth and shape of the drop require the vertex correction. Since this control removes all modes of the vertex, it does not assign the difference to the axial pole alone.}} The field-dependent real part of the self-energy and the {approximate broadened} count of the carriers change the fitted parameters within their systematic uncertainty (Table~\ref{tab:syst}), with nearly the same quality of the description. The 20~K curve is a partial success: with only the temperature and $\rho(0)$ changed, the changes of the resistivity on both sides of the drop are reproduced, but the drop is predicted too early (Section~\ref{sec:20K}). The net real part and the {broadened} count do not remove this discrepancy; at 20~K they make the prediction depend on the regions near the band edge, where the self-consistent Born approximation is least reliable.}

Two recent works on \ZrTe{} are related to these results. In Ref.~\cite{WangZrTe5CommPhys2026} the negative longitudinal magnetoresistance of the nodal-line state, which has no Weyl points, is explained by the one-dimensional channels of the LLL. As in Ref.~\cite{BZZ_CA} and here, in the quantum limit only the backscattering between the two Fermi points of the LLL relaxes the current, so that the vertex correction increases the conductivity. The resistivity grows at high field there because the LLL becomes flat, and here because $\mu$ approaches the bottom of the LLL at fixed density.

In Ref.~\cite{KaufmannRibeiro2026} the oscillations observed beyond the quantum limit, for $\mathbf B\parallel b$ and up to 60~T, are attributed to reentrant Landau levels, which the Zeeman energy with $g=27$ bends back to the Fermi level. For $\mathbf B\parallel a$, considered here, $g=3.19$~\cite{Liu2016}: at 9~T half of the spin splitting, $g\mu_B|B|/2\approx0.8$~meV, is much smaller than the cyclotron energy $v_\perp(2\hbar|e||B|)^{1/2}\approx16$~meV of the level $N=1$, so that at these fields the splitting does not bend the levels back to the Fermi level.

{\textit{Approximations and systematic uncertainties.} (a) The model: the lattice Dirac Hamiltonian with Wilson terms expanded to the second order in the transverse kinetic momenta, isotropic in the plane orthogonal to the field, without the Zeeman coupling (estimated in Table~\ref{tab:zeeman}{; the opposite extreme in Table~\ref{tab:order}}); $a_\perp$ is inferred under the assumption that the measured splitting comes from the Wilson term. (b) The disorder: point-like scalar impurities in the self-consistent Born and ladder approximations, without phonons, long-range disorder, and interactions. (c) The numerical conductivity: the retarded--advanced ladder, without the products of two retarded or two advanced functions (Section~\ref{sec:full}). (d) The sample: the four assumptions collected in Section~\ref{sec:inhom}. The fitted density and $\bar\mu_0$ carry the systematic uncertainty collected in Table~\ref{tab:syst}.}

{The domains of different disorder are a phenomenological description of the inhomogeneity; a microscopic model of the charged defects that produce the distribution of $\mu_0$ and of the defects that produce the domains would relate their parameters to the properties of the defects. The scattering on phonons, the long-range impurities, the anisotropy of the Fermi velocity in the plane orthogonal to the field, and a calculation of the splitting coefficients from a microscopic model of the bands are left for future work.}

{\textit{Outlook.} The results can be used in the following ways. (1) The relaxation time (\ref{eq:heur}) is expressed through the gap, the velocities, the lattice terms, the magnetic field, the chemical potential, and the impurity strength. The carrier density fixes the chemical potential, and the zero-field resistivity then fixes the impurity strength. Within the conditions of validity of Eq.~(\ref{eq:heur}), $\tau_5$ can then be estimated for a given material instead of being fitted. (2) When the Landau levels are resolved and their spin splitting is comparable with the widths, a fit of the data by Eq.~(\ref{eq:B2}) does not determine $\tau_5$, and the complete longitudinal conductivity has to be compared with the experiment. (3) A large anomalous conductivity in the quantum limit requires a small chirality-mixing amplitude $M_0$, i.e., a small gap and, if the spin splitting is produced by the transverse lattice term, a small $g$ factor. This can guide the choice of materials. (4) The chirality relaxation also matters for a proposed quantum device. In the chiral qubit of Ref.~\cite{KharzeevLi2019}, a ring made of a Dirac or Weyl semimetal, the coherence time is limited by the chirality flips, and the flip rate used there was inferred from magnetotransport experiments, among them the one on \ZrTe{}~\cite{CMEZrTe5}; the restriction (2) is important for this estimate. The present theory relates the rate of the flips caused by impurities to the gap, the lattice terms, the carrier density, and the strength of the disorder; a small gap and weak disorder are favorable. The geometry and the phase coherence of such a device are not considered here.}

{Measurements of the carrier density, the gap, and the spin splitting on the same crystal would leave only the parameters of the inhomogeneity to the fit, and the magnetoresistance above 9~T would test the quantum-limit part of the theory. Within the approximations listed above, the heuristic chain of the chiral magnetic effect is a consequence of the Keldysh dynamics of the tight-binding model with impurities.}

{\begin{acknowledgments}
{This research received no external funding.}
\end{acknowledgments}}

{\section*{Data Availability}
The data and the programs that support the findings of this article are available from the authors upon reasonable request. The experimental curves were digitized from Ref.~\cite{CMEZrTe5}.}

{\section*{Conflicts of Interest}
The authors declare no conflict of interest.}

{\section*{AI Use Disclosure}
The authors used Claude (Anthropic; versions Opus~5.5 and Opus~5.6) and GPT-6.2 Astra (OpenAI) for writing and testing the numerical programs, for the numerical calculations and the figures made with them, for checking the analytical derivations, and for drafting and revising parts of the text. The authors directed this work and checked the programs and the results, in particular by comparing the numerical results with the closed-form limits (Appendix~\ref{app:num}) and by repeating the main fit with separately written programs. The authors take full responsibility for the content of this publication.}

\appendix

\section{Eigenstates of $H_N$}
\label{app:eig}

In this Appendix we derive the matrix form (\ref{eq:HN}) of the Hamiltonian of the level $N$ in the basis (\ref{eq:basis}), its eigenvectors, the exact spectrum (\ref{eq:Esplit}) of $H_N+\delta H_N$ and its band bottoms (\ref{eq:Ebottom}), and the projections (\ref{eq:pairproj}) of $\gamma_5$, $\tau$, and $\tau\gamma_0$ on the two degenerate states of a level $N\ge1$ at one Fermi point. We recall that $\delta H_N=-v_Fb_W\tau\gamma_0$, $b_W=r_\perp|B|/2$, is the part of the transverse Wilson term that splits the degenerate states, Eq.~(\ref{eq:dHN}), and that $\nu_B$ is the filling parameter (\ref{eq:disp}).

In the chiral representation for $B>0$ the operators $\alpha_\pm$ act on the unit spinors $|\sigma,\xi\rangle$ ($\xi=\pm1$ is the eigenvalue of $\tau=i\gamma_1\gamma_2$) as $\alpha_+|+,-\rangle=-2|+,+\rangle$, $\alpha_+|-,-\rangle=2|-,+\rangle$, $\alpha_-|+,+\rangle=-2|+,-\rangle$, $\alpha_-|-,+\rangle=2|-,-\rangle$; all other actions vanish, $\alpha_3={\rm diag}(-1,1,1,-1)$, and $\gamma_0$ exchanges $|+,\xi\rangle\leftrightarrow|-,\xi\rangle$. With $\hat a\phi_{N,l}=\sqrt N\phi_{N-1,l}$, $\hat a^\dagger\phi_{N-1,l}=\sqrt N\phi_{N,l}$, and with $s\equiv\sin\theta$, $C\equiv C_N(\theta)$, $k\equiv\kappa_N=v_\perp\sqrt{2|B|N}/v_F$,
\begin{equation}
\begin{aligned}
H_N\psi_1&=v_F(-s\,\psi_1-k\,\psi_2+C\,\psi_3),\\ H_N\psi_2&=v_F(-k\,\psi_1+s\,\psi_2+C\,\psi_4),\\
H_N\psi_3&=v_F(C\,\psi_1+s\,\psi_3+k\,\psi_4),\\ H_N\psi_4&=v_F(C\,\psi_2+k\,\psi_3-s\,\psi_4).
\end{aligned}
\end{equation}
Each relation follows from the three terms of $H_N$: $H_\parallel$, the linear transverse term $v_\perp\sqrt{|B|/2}\,(\alpha_+\hat a+\alpha_-\hat a^\dagger)$, and the part $v_Fr_\perp|B|N\gamma_0$ of Eq.~(\ref{eq:quad}). For example, on $\psi_1=\phi_{N-1,l}|+,+\rangle$ the longitudinal terms give $v_F\sin\theta\,\alpha_3\psi_1=-v_Fs\,\psi_1$ and $v_FC_N\gamma_0\psi_1=v_FC\,\psi_3$, and of the transverse term only $\alpha_-\hat a^\dagger$ acts, since $\alpha_+|+,+\rangle=0$:
\begin{equation*}
\begin{aligned}
v_\perp\sqrt{\tfrac{|B|}2}\,\alpha_-\hat a^\dagger\psi_1&=v_\perp\sqrt{\tfrac{|B|}2}\,\sqrt N\,(-2)\,\psi_2\\
&=-v_Fk\,\psi_2 .
\end{aligned}
\end{equation*}
The opposite signs of the couplings $\psi_1\leftrightarrow\psi_2$ and $\psi_3\leftrightarrow\psi_4$ come from the opposite signs with which $\alpha_\pm$ act on the upper ($\sigma=+$) and lower ($\sigma=-$) blocks. The abbreviations $s$, $C$, $k$, and $\lambda_0$, $\nu$, $\eta$, $\beta$ {introduced} below are used only in this Appendix: $s$ is not one of the Pauli matrices $s_{x,y,z}$ of the degenerate pair, $k$ is not a momentum, $\nu$ is not the filling parameter $\nu_B$, and $\eta$ is not the $\eta_N$ of Appendix~\ref{app:long}.

The coefficients of $s$ form the matrix $\alpha_3$, those of $C$ the matrix $\gamma_0$, and those of $k$ the matrix $\alpha_1=\gamma_0\gamma_1$ of the chiral representation, which gives Eq.~(\ref{eq:HN}). The term $r_\perp|B|N$ of $C_N$ comes from the first part of Eq.~(\ref{eq:quad}), the operator $v_Fr_\perp|B|\hat N\gamma_0$, in which $\hat N$ is replaced by its eigenvalue $N$ on the states (\ref{eq:basis}). The quadratic term does not change the oscillator functions, since $\hat N$ and $\tau$ act on each $\psi_i$ as numbers; through $\gamma_0$ it contributes only to the couplings $\psi_1\leftrightarrow\psi_3$ and $\psi_2\leftrightarrow\psi_4$. Its second part, $-v_Fr_\perp|B|\tau\gamma_0/2$, is $\delta H_N$ and is considered below.

\textit{Eigenvectors.} The block structure is $v_F\big(\begin{smallmatrix}A&C\,I_2\\C\,I_2&-A\end{smallmatrix}\big)$ with $A=\big(\begin{smallmatrix}-s&-k\\-k&s\end{smallmatrix}\big)$. With $\lambda_0=\sqrt{s^2+k^2}$ the eigenvectors of $A$ are $u_\nu=(k,-(s+\nu\lambda_0))^T$, $Au_\nu=\nu\lambda_0u_\nu$, $\nu=\pm1$. The ansatz $\Psi=(u_\nu,\beta u_\nu)$ gives $E=\eta E_N$, $\eta=\pm1$, and $\beta_{\eta\nu}=(\eta\sqrt{\kappa_N^2+s^2+C^2}-\nu\lambda_0)/C$; the two values of $\nu$ at fixed $\eta$ realize the double degeneracy. The ansatz works because the off-diagonal blocks are proportional to the unit matrix: on the vectors $(u_\nu,\beta u_\nu)$ the two block equations read $\nu\lambda_0+C\beta=E/v_F$ and $C-\nu\lambda_0\beta=\beta E/v_F$, i.e., the $4\times4$ problem reduces to the $2\times2$ matrix $v_F\big(\begin{smallmatrix}\nu\lambda_0&C\\C&-\nu\lambda_0\end{smallmatrix}\big)$ acting on $(1,\beta)$. Its eigenvalues $\pm v_F(\lambda_0^2+C^2)^{1/2}=\pm E_N$ do not depend on $\nu$, which is the origin of the degeneracy, and the second equation gives $\beta=C/(E/v_F+\nu\lambda_0)$, i.e., the above $\beta_{\eta\nu}$. The four vectors are mutually orthogonal: $u_+\perp u_-$, and for equal $\nu$ and opposite $\eta$, $1+\beta_{+\nu}\beta_{-\nu}=1+(\lambda_0^2-E_N^2/v_F^2)/C^2=0$. The factor $1/C$ in $\beta_{\eta\nu}$ makes the unnormalized vectors singular at $C=0$, but the normalized eigenvectors are continuous there. With $E_N/v_F=(\lambda_0^2+C^2)^{1/2}$ one has $\beta_{\nu\nu}=\nu C/(E_N/v_F+\lambda_0)\to0$ and $\beta_{-\nu,\nu}=-\nu(E_N/v_F+\lambda_0)/C\to\mp\infty$, so that for $C\to0$
\begin{equation*}
\begin{aligned}
\frac{(u_\nu,\beta_{\nu\nu}u_\nu)}{|u_\nu|(1+\beta_{\nu\nu}^2)^{1/2}}&\to\frac{(u_\nu,0)}{|u_\nu|},\\
\frac{(u_\nu,\beta_{-\nu,\nu}u_\nu)}{|u_\nu|(1+\beta_{-\nu,\nu}^2)^{1/2}}&\to-\nu\,{\rm sign}(C)\frac{(0,u_\nu)}{|u_\nu|}.
\end{aligned}
\end{equation*}
Multiplying the second vector by $C$ before the normalization, $(C\,u_\nu,-\nu(E_N/v_F+\lambda_0)u_\nu)$, gives a form that is regular at all $C$; $u_\nu\ne0$ for $N\ge1$, since $k>0$.

At $N=0$ only $\psi_2$, $\psi_4$ survive and the matrix reduces to $v_F\big(\begin{smallmatrix}s&C\\C&-s\end{smallmatrix}\big)$, which is $H_{\rm LLL}$ of Ref.~\cite{BZZ_CA} in the representation with $\gamma_0$ off-diagonal. 

\textit{Splitting term.} The second part of Eq.~(\ref{eq:quad}), $\delta H_N=-v_Fb_W\tau\gamma_0$ of Eq.~(\ref{eq:dHN}), is not included in $H_N$. It does not act on the oscillator functions; since $\gamma_0$ exchanges $\psi_1\leftrightarrow \psi_3$ and $\psi_2\leftrightarrow \psi_4$, and $\tau=\xi$ on $|\sigma,\xi\rangle$, \begin{equation} \begin{aligned} \delta H_N\psi_1&=-v_Fb_W\,\psi_3,&\delta H_N\psi_2&=v_Fb_W\,\psi_4,\\ \delta H_N\psi_3&=-v_Fb_W\,\psi_1,&\delta H_N\psi_4&=v_Fb_W\,\psi_2 . \end{aligned} \end{equation} Hence in $H_N+\delta H_N$ the coefficient $C$ of the relations above is replaced by $C-b_W$ in the couplings $\psi_1\leftrightarrow \psi_3$ ($\xi=+1$) and by $C+b_W$ in the couplings $\psi_2\leftrightarrow \psi_4$ ($\xi=-1$).

\textit{Exact spectrum with the splitting.} The matrix $\alpha_3$ anticommutes with all other terms of $H_N+\delta H_N$ (with $\gamma_0$, $\alpha_1$, and $\tau\gamma_0$), so that $(H_N+\delta H_N)^2=v_F^2(s^2+K^2)$ with $K=C\gamma_0+k\alpha_1-b_W\tau\gamma_0$ ($K$ and $X$ are $4\times4$ matrices). Using $\{\gamma_0,\alpha_1\}=0$, $\{\gamma_0,\tau\gamma_0\}=2\tau$, and $\{\alpha_1,\tau\gamma_0\}=2\alpha_1\tau\gamma_0$ ($\alpha_1$ anticommutes with $\tau$ and with $\gamma_0$, and therefore commutes with $\tau\gamma_0$),
\begin{equation}
\begin{aligned}
K^2&=C^2+k^2+b_W^2-2b_W\sqrt{C^2+k^2}\,X,\\
X&\equiv\frac{C\,\tau+k\,\alpha_1\tau\gamma_0}{\sqrt{C^2+k^2}} .
\end{aligned}
\label{eq:pA-X}
\end{equation}

The matrices $\tau$ and $\alpha_1\tau\gamma_0$ square to unity and anticommute, so that $X^2=1$. The matrix $X$ is traceless and commutes with $\alpha_3$, with $\tau\gamma_0$, and with $C\gamma_0+k\alpha_1$ (the commutators of the two terms of the last combination with $X$ cancel each other), i.e., with $H_N+\delta H_N$. On each eigenspace $X=\mp1$, which is two-dimensional, $K^2=(\sqrt{C^2+k^2}\pm b_W)^2$; since $\tr(H_N+\delta H_N)=\tr[X(H_N+\delta H_N)]=0$, the Hamiltonian is traceless on each eigenspace, and its eigenvalues there are $\pm E_{N,\pm}$ with $E_{N,\pm}$ of Eq.~(\ref{eq:Esplit}). At a Fermi point the two conduction bands are split by
\begin{equation*}
\begin{aligned}
\delta E_N&\simeq\frac{E_{N,+}^2-E_{N,-}^2}{2E_N}=\frac{2v_F^2b_W\sqrt{C_N^2+\kappa_N^2}}{E_N}\\
&=v_Fr_\perp|B|\big(M_N^2+\bar\kappa_N^2\big)^{1/2},
\end{aligned}
\end{equation*}
which is the value quoted after Eq.~(\ref{eq:Esplit}) (at $\omega=\mu$, $\bar\kappa_N^2=N/\nu_B$).

\textit{Band bottoms.} At $\theta=0$ the matrix $\tau\gamma_0$ commutes with $\gamma_0$ and $\alpha_1$, i.e., with all terms of $H_N+\delta H_N$. On its eigenspace $\tau\gamma_0=\eta$ the Hamiltonian becomes $v_F[C_N\gamma_0+\kappa_N\alpha_1-\eta\,b_W]$; since $\gamma_0$ and $\alpha_1$ anticommute and square to unity, the eigenvalues are $v_F[\pm\sqrt{C_N^2+\kappa_N^2}-\eta\,b_W]$; the conduction band with $\eta=\mp1$ is the branch $E_{N,\pm}$ of Eq.~(\ref{eq:Esplit}), which gives Eqs.~(\ref{eq:Ebottom}) and (\ref{eq:gsdh}). Here $\eta$ denotes the eigenvalue of $\tau\gamma_0$, not the sign of the energy as in the eigenvectors above. The same result follows from Eq.~(\ref{eq:pA-X}): since $\tau\gamma_0$ commutes with $\gamma_0$ and $\alpha_1$, $X=\tau\gamma_0\,(C_N\gamma_0+\kappa_N\alpha_1)/\sqrt{C_N^2+\kappa_N^2}$, and in the conduction band at $\theta=0$ the last factor equals $+1$ (the gap $2v_F\sqrt{C_N^2+\kappa_N^2}$ exceeds $2v_Fb_W$), so that $X=\tau\gamma_0$ there. The conserved matrix $X$ is thus the continuation of $\tau\gamma_0$ to $\theta\ne0$, and the two bands $E_{N,\pm}$ are labeled by $X=\mp1$ at all $\theta$.

\textit{Projections on the degenerate pair.} At a Fermi point $P=(1+\bar H)/2$ with $\bar H=H_N/E_N=\sigma_\pm\alpha_3+M_N\gamma_0+\bar\kappa_N\alpha_1$, $\sigma_\pm=\pm\sigma_N$, and $\sigma_\pm^2+M_N^2+\bar\kappa_N^2=1$ by Eq.~(\ref{eq:disp}); $\sigma_N$, $M_N$, and $\bar\kappa_N$ are the longitudinal velocity, the chirality-mixing amplitude, and the transverse part, Eq.~(\ref{eq:sigmaM}). Here $P=P_N(\pm\theta_N)$ is the rank-two projector of a level $N\ge1$ at one Fermi point, $E_N=\omega$ there, $\sigma_\pm$ refers to the Fermi point $\theta=\pm\theta_N$, and $\tr$ is the $4\times4$ trace; for matrices of the form $PXP$ it coincides with the trace on the two-dimensional range of $P$. 

Each of the matrices $X\in\{\gamma_5,\tau,\tau\gamma_0\}$ {(in this paragraph $X$ is a generic matrix, not that of Eq.~(\ref{eq:pA-X}))} squares to unity and either commutes or anticommutes with each of $\alpha_3$, $\gamma_0$, $\alpha_1$: $\gamma_5$ anticommutes only with $\gamma_0$, $\tau$ only with $\alpha_1$, and $\tau\gamma_0$ only with $\alpha_3$. Hence $X(1+\bar H)X=1+\bar H_X$, where $\bar H_X$ is $\bar H$ with the signs of the anticommuting terms reversed, and the traces $\tr(PXPY)=\frac14\tr[(1+\bar H)X(1+\bar H)Y]$ follow from the trace rule of Section~\ref{sec:ladder}. Indeed, $X(1+\bar H)=(1+\bar H_X)X$, so that $\tr(PXPY)=\frac14\tr[(1+\bar H)(1+\bar H_X)XY]$, and only the parts of $(1+\bar H)(1+\bar H_X)$ proportional to $XY$ survive the trace. For $Y=X$, $XY=1$, and the trace is $1+\sum_i(\pm c_i^2)$, where $c_i\in\{\sigma_\pm,M_N,\bar\kappa_N\}$ are the coefficients of $\bar H$ and the minus sign stands for the terms that anticommute with $X$. For ${\rm sign}(B)=+1$,
\begin{equation}
\begin{aligned}
&\tr(P\gamma_5P\gamma_5)=2(1-M_N^2),\quad\tr(P\tau P\tau)=2(1-\bar\kappa_N^2),\\
&\tr(P\tau\gamma_0P\tau\gamma_0)=2(M_N^2+\bar\kappa_N^2),\quad\tr(P\gamma_5P\tau)=2\sigma_\pm,\\
&\tr(P\gamma_5P\tau\gamma_0)=2\sigma_\pm M_N,\quad\tr(P\tau P\tau\gamma_0)=2M_N .
\end{aligned}
\label{eq:gram}
\end{equation}
{For ${\rm sign}(B)=-1$, $\gamma_5=-\tau\alpha_3$, and the traces that contain $\gamma_5$ once change sign; in Eq.~(\ref{eq:pairproj}) this amounts to $\sigma_\pm\to-\sigma_\pm$ in the $s_z$ components of $P\tau P$ and $P\tau\gamma_0P$, i.e., to the exchange of the two Fermi points.}
For example, $\gamma_5(1+\bar H)\gamma_5=1+\sigma_\pm\alpha_3-M_N\gamma_0+\bar\kappa_N\alpha_1$, and $\frac14\tr[(1+\bar H)(1+\bar H_{\gamma_5})]=1+\sigma_\pm^2-M_N^2+\bar\kappa_N^2=2(1-M_N^2)$. {For a mixed trace, e.g., $\tr(P\gamma_5P\tau)$, one has $\gamma_5\tau=\alpha_3$ for ${\rm sign}(B)=+1$, and the parts proportional to $\alpha_3$ are the terms $\sigma_\pm\alpha_3$ of $\bar H$ and of $\bar H_{\gamma_5}$, so that $\tr(P\gamma_5P\tau)=\frac14\cdot2\sigma_\pm\tr(\alpha_3^2)=2\sigma_\pm$. Moreover, $\tr(P\gamma_5)=\tr(P\tau)=\tr(P\tau\gamma_0)=0$, because $\tr X=0$ and every term of $\bar HX$ is a product of the matrices $\alpha_3$, $\gamma_0$, $\alpha_1$, $\tau$ different from the unit matrix: the three projected matrices are traceless on the pair.}

The range of $P$ is two-dimensional, and $P\gamma_5P/\sqrt{1-M_N^2}$ has the eigenvalues $\pm1$ (a traceless $2\times2$ matrix whose square has the trace 2); in its eigenbasis we use the Pauli matrices $\vec s$, so that $P\gamma_5P=\sqrt{1-M_N^2}\,s_z$. The traces with $\gamma_5$ give the $s_z$ components of $P\tau P$ and $P\tau\gamma_0P$, $\sigma_\pm/\sqrt{1-M_N^2}$ and $\sigma_\pm M_N/\sqrt{1-M_N^2}$ (for a traceless matrix $\vec a\cdot\vec s$ on the pair, $\frac12\tr[\sqrt{1-M_N^2}\,s_z\,\vec a\cdot\vec s]=\sqrt{1-M_N^2}\,a_z$). Their squares then give the squared lengths of the transverse components, $(1-\bar\kappa_N^2)-\sigma_\pm^2/(1-M_N^2)=M_N^2\bar\kappa_N^2/(1-M_N^2)$ and $(M_N^2+\bar\kappa_N^2)-\sigma_\pm^2M_N^2/(1-M_N^2)=\bar\kappa_N^2/(1-M_N^2)$ (we used $\frac12\tr[(\vec a\cdot\vec s)^2]=\vec a^{\,2}$ and $\sigma_\pm^2=1-M_N^2-\bar\kappa_N^2$).

Finally, the mixed trace $\tr(P\tau P\tau\gamma_0)=2M_N$ requires the two transverse components to be parallel (antiparallel for $M_N<0$; Eq.~(\ref{eq:pairproj}) covers both cases). Indeed, $\frac12\tr(P\tau P\tau\gamma_0)=M_N$ is the scalar product of the two vectors; its $s_z$ part is $\sigma_N^2M_N/(1-M_N^2)$, so that the scalar product of the transverse parts is $M_N(1-M_N^2-\sigma_N^2)/(1-M_N^2)=M_N\bar\kappa_N^2/(1-M_N^2)$, which equals, up to the sign of $M_N$, the product of their lengths: the Cauchy--Schwarz inequality is saturated.

Choosing their direction as $s_x$ gives Eq.~(\ref{eq:pairproj}), and $-v_Fb_W P\tau\gamma_0P$ gives the pair Hamiltonian (\ref{eq:hpair}). The choice of $s_x$ fixes the relative phase of the two chirality states; $s_y$ does not appear, since all matrices are real in the basis (\ref{eq:basis}) and the eigenbasis of $P\gamma_5P$ can be chosen real. The pair Hamiltonian is the projection of $\delta H_N$ on the degenerate pair, i.e., the first order of the degenerate perturbation theory in $b_W$; the corrections through the valence band are smaller by a factor of the order of $v_Fb_W/\mu$. As a check, the eigenvalues of $h$ are
\begin{equation*}
\begin{aligned}
\pm\Big(h_N^2+\frac{\delta\tilde E_N^2}4\Big)^{1/2}&=\pm v_Fb_W\Big(\frac{\sigma_N^2M_N^2+\bar\kappa_N^2}{1-M_N^2}\Big)^{1/2}\\
&=\pm v_Fb_W\big(M_N^2+\bar\kappa_N^2\big)^{1/2},
\end{aligned}
\end{equation*}
by Eq.~(\ref{eq:disp}); their difference is the splitting $\delta E_N$ derived above at the first order in $b_W$. The exact splitting at a common momentum, $E_{N,+}-E_{N,-}=4v_F^2b_W(C_N^2+\kappa_N^2)^{1/2}/(E_{N,+}+E_{N,-})$, differs from it by the relative amount of the order of $(v_Fb_W/\mu)^2$, which is the order of the valence-band admixture neglected in $h$.

\section{Transverse kernel}
\label{app:kernel}

This Appendix derives the transverse kernels $\mathcal K_{n,n'}$ of the propagator (\ref{eq:Gxy}) and their Fourier transforms (\ref{eq:Stilde}). All of them follow from the LLL kernel by the action of the raising operators on its two arguments; a generating function does this for all $n$, $n'$ at once. We take $B>0$, as in Eq.~(\ref{eq:Stilde}); $\ell$ and $w$ below are the complex coordinates of the two arguments $x$ and $y$ of the kernel, and $f$ stands for either of them.

In the complex coordinates $f={x_1+ix_2}$ ($B>0$) the ladder operators are $\hat a=-i\sqrt{2/B}\,\partial_f-i\sqrt{B/8}\,\bar f$ and $\hat a^\dagger=i\sqrt{B/8}\,f-i\sqrt{2/B}\,\partial_{\bar f}$. These forms follow from Eq.~(\ref{eq:ladderops}) with $\Pi_j=-i\partial_j+A_j$, {$A_1=-Bx_2/2$, $A_2=Bx_1/2$}, and {$\partial_1\mp i\partial_2$}$=2\partial_f$, $2\partial_{\bar f}$: {$\Pi_1-i\Pi_2$}$=-2i\partial_f-\frac{iB}2\bar f$ and {$\Pi_1+i\Pi_2$}$=-2i\partial_{\bar f}+\frac{iB}2f$.

\textit{LLL kernel.} The LLL kernel is $\mathcal K_{0,0}(x,y)=\frac B{2\pi}\exp[-\frac B4(|\ell|^2+|w|^2)+\frac B2\bar\ell w]$, $\ell=x_1+ix_2$, $w=y_1+iy_2$. It is annihilated by $\hat a$ acting on $x$: the derivative $\partial_\ell$ of its exponent is $-\frac B4\bar\ell$, and $-i\sqrt{2/B}\,(-\frac B4\bar\ell)-i\sqrt{B/8}\,\bar\ell=0$. Its value at coincident points, $B/(2\pi)$, is the number of LLL states per unit area; as a function of $x$ and $y$ it is the projector $\sum_l\phi_{0,l}(x)\phi^*_{0,l}(y)$ onto the LLL.

\textit{Higher levels.} The kernels of higher levels are obtained from the generating function
\begin{equation}
\begin{aligned}
\mathcal G(z,z')&=e^{z\hat a_x^\dagger}e^{z'\hat c_y}\mathcal K_{0,0}\\
&=\sum_{n,n'}\frac{z^nz'^{n'}}{\sqrt{n!n'!}}\mathcal K_{n,n'},
\end{aligned}
\end{equation}
where $\hat c$ is the complex conjugate of $\hat a^\dagger$ acting on $y$. Both exponentials shift $\bar\ell$ (respectively $w$), and $\mathcal G=\mathcal K_{0,0}\exp[iz\sqrt{B/2}(\ell-w)+iz'\sqrt{B/2}(\bar\ell-\bar w)+zz']$. The second line of the definition holds because $(\hat a^\dagger)^n\phi_{0,l}=\sqrt{n!}\,\phi_{n,l}$, and $\hat c$ does the same for $\phi^*_{0,l}(y)$. In detail, $e^{z\hat a^\dagger_x}=e^{iz\sqrt{B/8}\,\ell}\,e^{-iz\sqrt{2/B}\,\partial_{\bar\ell}}$, since $\ell$ and $\partial_{\bar\ell}$ commute; the second factor shifts $\bar\ell\to\bar\ell-iz\sqrt{2/B}$ in $\mathcal K_{0,0}$, which multiplies it by $\exp[iz\sqrt{B/8}\,\ell-iz\sqrt{B/2}\,w]$, and the first factor doubles the term with $\ell$. In the same way $e^{z'\hat c_y}$, with $\hat c=-i\sqrt{B/8}\,\bar w+i\sqrt{2/B}\,\partial_w$, shifts $w\to w+iz'\sqrt{2/B}$; the cross term $zz'$ arises because the exponent of $\mathcal K_{0,0}$ contains $\frac B2\bar\ell w$.

Extracting the coefficient of $z^nz'^{n'}$ gives the associated Laguerre polynomial,
\begin{equation}
\mathcal K_{n,n'}=\sqrt{\frac{n'!}{n!}}\,u^{n-n'}L_{n'}^{(n-n')}\Big(\frac B2|\ell-w|^2\Big)\mathcal K_{0,0}\quad(n\ge n'),
\end{equation}
$u=i\sqrt{B/2}(\ell-w)$. Indeed, with $u'=i\sqrt{B/2}\,(\bar\ell-\bar w)$ one has $uu'=-\frac B2|\ell-w|^2$, and the coefficient of $z^nz'^{n'}$ in $e^{zu+z'u'+zz'}$ is
\begin{equation*}
\begin{aligned}
&\sum_{j=0}^{n'}\frac{u^{n-n'+j}\,u'^{\,j}}{(n-n'+j)!\,j!\,(n'-j)!}\\
&\qquad=\frac{u^{n-n'}}{n!}\,L_{n'}^{(n-n')}\Big(\frac B2|\ell-w|^2\Big),
\end{aligned}
\end{equation*}
where $n'-j$ is the power of $zz'$, and the last step is the series $L_{n'}^{(\alpha)}(x)=\sum_j\binom{n'+\alpha}{n'-j}(-x)^j/j!$ with $\alpha=n-n'$. Multiplied by $\sqrt{n!\,n'!}$, this gives the prefactor $\sqrt{n'!/n!}$.

\textit{Fourier transform.} The exponent of $\mathcal K_{0,0}$ equals $-\frac B4|\ell-w|^2+\frac{iB}2(\mathbf x\times\mathbf y)_z$; the second term is the gauge link of the symmetric gauge, and the rest gives the gauge-invariant kernel whose Fourier transform is Eq.~(\ref{eq:Stilde}). The first statement follows from $|\ell-w|^2=|\ell|^2+|w|^2-\bar\ell w-\ell\bar w$ and $\bar\ell w-\ell\bar w=2i(\mathbf x\times\mathbf y)_z$. The phase $e^{iB(\mathbf x\times\mathbf y)_z/2}$ equals $\exp[-i\int_{\mathbf y}^{\mathbf x}\mathbf A\cdot d\mathbf l]$ along the straight line; it transforms under the gauge transformations as the kernel itself and carries its whole dependence on the absolute position, while the rest depends only on $\mathbf r=\mathbf x-\mathbf y$. The Fourier transform is taken in this relative coordinate, $\tilde{\mathcal S}(\mathbf k)=\int d^2r\,e^{-i\mathbf k\cdot\mathbf r}\mathcal S(\mathbf r)$. For all $n$, $n'$ at once the transform of the generating function is a Gaussian integral,
\begin{equation*}
\begin{aligned}
&\int d^2r\,e^{-i\mathbf k\cdot\mathbf r}\,\frac B{2\pi}\,e^{-\frac B4r^2+zu+z'u'+zz'}\\
&\qquad=2\,e^{-k^2/B}\exp\Big[\sqrt{\tfrac2B}\,(z\,g_k+z'\bar g_k)-zz'\Big].
\end{aligned}
\end{equation*}
It has the same form as before, with $u\to\sqrt{2/B}\,g_k$, $u'\to\sqrt{2/B}\,\bar g_k$, and the opposite sign of $zz'$. The coefficient of $z^nz'^{n'}$ therefore gives $L_{n'}^{(n-n')}(2k^2/B)$ with the factor $(-1)^{n'}$, i.e., Eq.~(\ref{eq:Stilde}).

At coincident points, $\mathbf r=0$, the factor $u^{n-n'}$ vanishes for $n\ne n'$, and $L_n^{(0)}(0)=1$, so that $\mathcal K_{n,n'}(x,x)=\delta_{nn'}B/(2\pi)$; this is the value of $\int\frac{d^2k}{(2\pi)^2}\tilde{\mathcal S}_{n,n'}$ used in Eq.~(\ref{eq:Gint}).

\section{Longitudinal integrals}
\label{app:long}

This Appendix evaluates the integrals over the longitudinal momentum $\theta$ that enter the retarded self-energy of a level, Eq.~(\ref{eq:SigmaR}), the real parts of the self-energy produced by the levels above the Fermi level (Section~\ref{sec:SE}), and the retarded field-induced self-energy (\ref{eq:SdR}). Since $E_N^2$ is linear in $\cos\theta$, all of them reduce to contour integrals over the unit circle with two simple poles. We recall that $\kappa_N=v_\perp\sqrt{2|B|N}/v_F$ and $D_N=1+m+r_\perp|B|\nu_N$, so that $C_N(\theta)=D_N-\cos\theta$, and that $\epsilon$ is the disorder width (\ref{eq:eps}). Here $B_N^+=\kappa_N^2+1+D_N^2-\omega_+^2/v_F^2$ of Section~\ref{sec:SE} is a complex number and not the magnetic field, $J[\varphi]$ are the integrals defined there (not the current), and $\Gamma$ in $\omega_\pm=\omega\pm i\Gamma$ is a scalar width.

With $z=e^{i\theta}$, $\omega_+^2-E_N^2=v_F^2(2D_N\cos\theta-B_N^+)$ and $z(2D_N\cos\theta-B_N^+)=D_N(z-z_{\rm in})(z-z_{\rm out})$,
\begin{equation}
J[1]=\frac{z_{\rm in}}{D_Nv_F^2(z_{\rm in}^2-1)},\qquad J[\cos\theta]=\frac{z_{\rm in}^2}{D_Nv_F^2(z_{\rm in}^2-1)},
\end{equation}
where $z_{\rm in}$ is the root inside the unit circle. {The {relation $\omega_+^2-E_N^2=v_F^2(2D_N\cos\theta-B_N^+)$} follows from $\sin^2\theta+C_N^2=1+D_N^2-2D_N\cos\theta$, since $C_N=D_N-\cos\theta$. The roots of $D_Nz^2-B_N^+z+D_N=0$ obey $z_{\rm in}z_{\rm out}=1$, so that one of them lies inside and the other outside the unit circle. With $d\theta=dz/(iz)$ and $\cos\theta=(z+z^{-1})/2$,
\begin{equation*}
\begin{aligned}
J[1]&=\oint\frac{dz}{2\pi i}\,\frac{1}{D_Nv_F^2(z-z_{\rm in})(z-z_{\rm out})}\\
&=\frac{1}{D_Nv_F^2(z_{\rm in}-z_{\rm out})},
\end{aligned}
\end{equation*}
which is the first expression above. For $J[\cos\theta]$ the integrand $(z^2+1)/[2zD_Nv_F^2(z-z_{\rm in})(z-z_{\rm out})]$ has, in addition, the pole at $z=0$ with the residue $1/(2D_Nv_F^2)$, and the two residues add up to $z_{\rm in}^2/[D_Nv_F^2(z_{\rm in}^2-1)]$.}

\textit{Levels with Fermi points.} For a level with Fermi points at the energy $\omega$, $z_{\rm in}\to e^{i\theta_N}$ as the width tends to zero for the retarded component (and $e^{-i\theta_N}$ for the advanced one), which gives the expressions of Section~\ref{sec:SE}. {To see which root moves inside, note that at $\Gamma=0$ the roots are $e^{\pm i\theta_N}$ by Eq.~(\ref{eq:thetaN}), and that $\omega\to\omega+i\Gamma$ changes $B_N^+$ by $-2i\omega\Gamma/v_F^2$. With $dz/dB_N^+=z^2/[D_N(z^2-1)]$, which follows from the quadratic equation, the root $e^{i\theta_N}$, $0<\theta_N<\pi$, moves by $dz/z=-\omega\Gamma/(D_Nv_F^2\sin\theta_N)<0$, i.e., into the unit circle. At $z_{\rm in}=e^{i\theta_N}$, $z_{\rm in}^2-1=2iz_{\rm in}\sin\theta_N$, and
\begin{equation*}
J[1]=\frac{-i}{2D_Nv_F^2\sin\theta_N},\qquad J[\cos\theta]=\frac{1-i\cot\theta_N}{2D_Nv_F^2}.
\end{equation*}
In Eq.~(\ref{eq:Sigma}) $\PP$ removes the term $\kappa_N\alpha_1$ of the numerator of Eq.~(\ref{eq:GRA}), and the term $\sin\theta\,\alpha_3$ integrates to zero, so that $\Sh^R_N=2v_F\epsilon\{\omega J[1]+v_F\gamma_0(D_NJ[1]-J[\cos\theta])\}$, with $u_0^2n_{\rm imp}|B|/(2\pi)=2v_F\epsilon$. With $(D_N-\cos\theta_N)/\sin\theta_N=M_N/\sigma_N$ this gives, exactly in the limit $\Gamma\to0$,
\begin{equation*}
\Sh^R_N=\frac1{D_N}\Big[-i\frac\epsilon{\sigma_N}\big(1+M_N\gamma_0\big)-\epsilon\gamma_0\Big],
\end{equation*}
with $\sigma_N$ and $M_N$ of Eq.~(\ref{eq:sigmaM}) at the energy $\omega$: Eq.~(\ref{eq:SigmaR}) differs from it only by the factor $1/D_N=1+O(m,|B|)$.}

\textit{Levels without Fermi points.} For a level whose band lies above $\omega$ the right-hand side $c_N$ of Eq.~(\ref{eq:thetaN}) exceeds unity; with $\cosh\eta_N=c_N$, $z_{\rm in}=e^{-\eta_N}$, $J[1]=-1/(2D_Nv_F^2\sinh\eta_N)$, and $J[\cos\theta]=(1-\coth\eta_N)/(2D_Nv_F^2)$. For such a level the roots $e^{\pm\eta_N}$ are real, both integrals are real, and the level contributes only to the real part of the self-energy,
\begin{equation*}
\Sh^R_N=-\frac{\epsilon}{D_N\sinh\eta_N}\Big[\frac\omega{v_F}+\big(D_N-e^{-\eta_N}\big)\gamma_0\Big].
\end{equation*}
It is a shift of the energy and of the mass term, and it does not broaden the states.

For $\nu_B\ll N\ll1/(a_\perp^2|B|)$ the coefficient of the unit matrix in $\Sh^R_N$ decays as $N^{-1/2}$, while the coefficient of $\gamma_0$ tends to $-\epsilon/D_N$; this produces the tail of the real part discussed in Section~\ref{sec:SE}. Indeed, $c_N-1=[(D_N-1)^2+\kappa_N^2-\omega^2/v_F^2]/(2D_N)$. The lower limit, $\kappa_N\gg\omega/v_F$, and the upper limit, which ensures $D_N-1=m+r_\perp|B|N\ll\kappa_N$, give $c_N-1\simeq\kappa_N^2/2\ll1$, so that $\eta_N\simeq\kappa_N\propto N^{1/2}$ and $D_N-e^{-\eta_N}\simeq\eta_N$. The coefficient of the unit matrix, $-\epsilon\omega/(D_Nv_F\sinh\eta_N)\simeq-\epsilon\omega/(v_F\kappa_N)$, therefore decays as $N^{-1/2}$, and the coefficient of $\gamma_0$ tends to $-\epsilon/D_N$. The sum of the latter over the levels grows linearly with the number of levels up to the lattice scale $N_{\max}\sim1/(a_\perp^2|B|)$; since $\epsilon\propto|B|$, its leading part does not depend on $B$, as stated in Section~\ref{sec:SE}.

\textit{Squared denominators.} The integrals with the squared denominator, $J_2[\varphi]=v_F^{-2}\partial_{B^+}J[\varphi]$, are obtained with $dz_{\rm in}/dB_N^+=z_{\rm in}^2/[D_N(z_{\rm in}^2-1)]$: $J_2[1]=-i\cos\theta_N/(4D_N^2v_F^4\sin^3\theta_N)$ and $J_2[\cos\theta]=-i/(4D_N^2v_F^4\sin^3\theta_N)$ for the retarded component, which together with $\PP([H_N,H_N'])=-2v_F^2(\sin^2\theta-C_N\cos\theta)\gamma_3$ gives Eq.~(\ref{eq:SdR}). {Here $J_2[\varphi]=\int\frac{d\theta}{2\pi}\varphi/(\omega_+^2-E_N^2)^2$, and the derivative of $1/(2D_N\cos\theta-B_N^+)$ with respect to $B_N^+$ produces the squared denominator. Differentiating the expressions for $J[1]$ and $J[\cos\theta]$ with respect to $z_{\rm in}$,
\begin{equation*}
\begin{aligned}
\partial_{B^+}J[1]&=-\frac{z_{\rm in}^2(z_{\rm in}^2+1)}{D_N^2v_F^2(z_{\rm in}^2-1)^3},\\
\partial_{B^+}J[\cos\theta]&=-\frac{2z_{\rm in}^3}{D_N^2v_F^2(z_{\rm in}^2-1)^3},
\end{aligned}
\end{equation*}
and $z_{\rm in}^2+1=2z_{\rm in}\cos\theta_N$, $z_{\rm in}^2-1=2iz_{\rm in}\sin\theta_N$ give the above values of $J_2$. The commutator follows from $[\alpha_3,\gamma_0]=-2\gamma_3$; its terms with $\alpha_1$ are $\tau$-odd and are removed by $\PP$. The retarded component of the gradient term is fixed by the $n(\omega)$ part of Eq.~(\ref{eq:Gd}), which equals $n(\omega)(G^A_d-G^R_d)$: $G^R_d=\frac{iE_3}2(\Gt^R)^2[H_N,H_N'](\Gt^R)^2$. Since $[H_N,H_N']$ anticommutes with $H_N$ and $H_N^2=E_N^2$, $(\omega_++H_N)^2[H_N,H_N'](\omega_++H_N)^2=[H_N,H_N'](\omega_+^2-E_N^2)^2$, so that $(\Gt^R)^2[H_N,H_N'](\Gt^R)^2=[H_N,H_N']/(\omega_+^2-E_N^2)^2$, and only the integrals $J_2$ appear. With $\sin^2\theta-C_N\cos\theta=1-D_N\cos\theta$,
\begin{equation*}
\int\frac{d\theta}{2\pi}\,\frac{1-D_N\cos\theta}{(\omega_+^2-E_N^2)^2}=\frac{iC_N(\theta_N)}{4D_N^2v_F^4\sin^3\theta_N},
\end{equation*}
and
\begin{equation*}
\Sh^R_{d,N}=2v_F\epsilon\int\frac{d\theta}{2\pi}\PP(G^R_d)=\frac{\epsilon E_3C_N(\theta_N)}{2D_N^2v_F\sin^3\theta_N}\,\gamma_3 .
\end{equation*}
With $v_FC_N(\theta_N)=M_N\omega$ and $v_F\sin\theta_N=\sigma_N\omega$ this is Eq.~(\ref{eq:SdR}) at $\omega=\mu$ and $D_N=1$.}

\section{Products of level-$N$ operators}
\label{app:star}

This Appendix derives the position-space rules (\ref{eq:prodrule}), (\ref{eq:coinc}) and explains why the ordinary products of the momentum-space symbols (\ref{eq:Stilde}) cannot be used instead.

For a transverse operator with the kernel $O(x,y)=e^{i\Phi(x,y)}\mathcal S_O(x-y)$, $\Phi$ being the gauge link, the Weyl symbol is the Fourier transform $\tilde{\mathcal S}_O(\mathbf k)$, and the coincident-point value is its momentum integral. The symbol of a product is the magnetic star product~\cite{Suleymanov2019},
\begin{equation}
\begin{aligned}
&\tilde{\mathcal S}_{AB}=\tilde{\mathcal S}_A\star\tilde{\mathcal S}_B,\\
&\star=\exp\Big[-\frac{iB}2\big(\overleftarrow\partial_{k_x}\overrightarrow\partial_{k_y}-\overleftarrow\partial_{k_y}\overrightarrow\partial_{k_x}\big)\Big],
\end{aligned}
\end{equation}
consistent with $[\Pi_x,\Pi_y]=-iB$. Indeed, only the first order of the exponential contributes to $k_x\star k_y-k_y\star k_x=-iB$, the commutator of the kinetic momenta. The star product is the momentum-space form of the composition of kernels, $\int d^2z\,O_A(x,z)O_B(z,y)$; the gauge links of the two factors combine into the link of the product and a flux factor, which produces the gradient terms of the expansion.

The momentum integral of a product of two symbols equals that of their star product, but this is not true for three or more factors. Every term of the expansion of the exponential beyond the zeroth order is a total derivative under the integral; at the first order, e.g., $\partial_{k_x}A\,\partial_{k_y}B-\partial_{k_y}A\,\partial_{k_x}B=\partial_{k_x}(A\partial_{k_y}B)-\partial_{k_y}(A\partial_{k_x}B)$. Hence $\int A\star B=\int AB$. For three factors $\int A\star B\star C=\int(A\star B)\,C$, which differs from $\int ABC$ by the gradient terms of $A\star B$, multiplied by $C$, and these are not total derivatives. For example, $\tilde{\mathcal S}_{0,0}\star\tilde{\mathcal S}_{0,0}=\tilde{\mathcal S}_{0,0}$, since the LLL kernel is a projector, while the ordinary product gives $\int\tilde{\mathcal S}_{0,0}^n\frac{d^2k}{(2\pi)^2}=\frac{2^{n-1}}n\frac{|B|}{2\pi}$. Explicitly, $\int\frac{d^2k}{(2\pi)^2}2^ne^{-nk^2/|B|}=\frac{2^n|B|}{4\pi n}$. For $n=2$ this coincides with the correct value $|B|/(2\pi)$ (two factors), while for $n=3$ it is $\frac43\frac{|B|}{2\pi}$, i.e., wrong by one third.

The rules (\ref{eq:prodrule}), (\ref{eq:coinc}) are the position-space form of the star product for the level-$N$ operators: in the product $\hat A_1X_1\hat A_2\cdots$ the intermediate integrals over the coordinates collapse the kernels by $\int d^2z\,\mathcal K_{ab}(x,z)\mathcal K_{cd}(z,y)=\delta_{bc}\mathcal K_{ad}(x,y)$, and since $n_+\ne n_-$ the spinor projectors combine into $\sum_\xi\frac{1+\xi\tau}2X\frac{1+\xi\tau}2=\PP(X)$. In detail, $\hat A_1X\hat A_2$ contains the terms
\begin{equation*}
\begin{aligned}
&\mathcal K_{n_\xi n_{\xi'}}\circ\mathcal K_{n_{\xi''}n_{\xi'''}}\\
&\quad\otimes\frac{1+\xi\tau}2A_1\frac{1+\xi'\tau}2X\frac{1+\xi''\tau}2A_2\frac{1+\xi'''\tau}2,
\end{aligned}
\end{equation*}
where $\circ$ is the integration over the intermediate point. It gives $\delta_{n_{\xi'}n_{\xi''}}$, i.e., $\xi'=\xi''$, because the two states of the level carry different orbitals, and the sum over $\xi'$ produces $A_1\PP(X)A_2$ between the outer projectors. Without $X$ the same sum gives $\sum_{\xi'}(1+\xi'\tau)/2=1$, i.e., $\hat A\hat B=\widehat{AB}$. At coincident points the outer kernel, $\mathcal K_{n_\xi n_{\xi'''}}(x,x)=\delta_{\xi\xi'''}|B|/(2\pi)$, projects the whole product once more, which is the outer $\PP$ of Eq.~(\ref{eq:coinc}). The rules are therefore exact for the level-$N$ operators; the integration of the ordinary products of the symbols would be correct only for two factors. For the LLL the orbital $n_+=-1$ does not exist, and the rules hold with the projector $(1-\tau)/2$.

\section{Evaluation of the axial loss}
\label{app:axloss}

This Appendix derives the axial loss (\ref{eq:q5}) from the Rayleigh quotient (\ref{eq:Rayleigh}). The quotient requires $\tr(\hat A_5^2)$ and $\tr(\hat A_5\Fh[\hat A_5])$. By Eq.~(\ref{eq:kernel}), the second trace is a sum over the levels and their two Fermi points of the traces of $P\hat A_5P$ with the solution $Z$ of the Lyapunov equation (\ref{eq:Lyap}) on the on-shell states, which is a $2\times2$ problem for a level $N\ge1$ and a number for the LLL. We recall that $\hat A_5$ is the axial mode (\ref{eq:A5}), $\Fh$ the ladder kernel, $\G$ the matrix of the widths, $P$ the projector onto the on-shell states at one Fermi point, $M_N$ the chirality-mixing amplitudes, $\epsilon$ the disorder width (\ref{eq:eps}), and $S=\sum_{N\ge1}\sigma_0/\sigma_N$, Eq.~(\ref{eq:S}).

In this Appendix $\epsilon_0\equiv\epsilon/\sigma_0$, and the width matrix (\ref{eq:Gammatau}) is written as $\G=p_0+p_1\gamma_0-\frac12\epsilon_0\tau-\frac12\epsilon_0M_0\gamma_0\tau$, with
\begin{equation}
\begin{aligned}
p_0&=\epsilon_0\Big(\frac12+S\Big),\qquad p_1=\frac{\epsilon_0M_0}2+\epsilon\sum_{N\ge1}\frac{M_N}{\sigma_N},\\
p_2&\equiv\frac{\epsilon_0M_0^2}2+\epsilon\sum_{N\ge1}\frac{M_N^2}{\sigma_N}.
\end{aligned}
\end{equation}
The coefficients $p_i$ are numbers, not momenta; $\epsilon_0$ differs from $\epsilon$ only at the order $M_0^2$, and ``$O(M^k)$'' denotes the order $k$ in the amplitudes $M_N$ of all levels jointly, while $\sigma_N$ and $S$ are of the order of unity. The scalar part $p_0$ is the mean width of the two states of a level $N\ge1$ in the massless limit, $p_1$ is the coefficient of $\gamma_0$, of the first order in $M$, and $p_2$ is an auxiliary combination of the second order. They follow from Eq.~(\ref{eq:Gammatau}) with $\epsilon_0S=\epsilon\sum_{N\ge1}1/\sigma_N$; the same relation gives the sums $\sum_{N\ge1}\epsilon/\sigma_N=p_0-\frac12\epsilon_0$, $\sum_{N\ge1}\epsilon M_N/\sigma_N=p_1-\frac12\epsilon_0M_0$, and $\sum_{N\ge1}\epsilon M_N^2/\sigma_N=p_2-\frac12\epsilon_0M_0^2$, which are used below.

\textit{Axial mode and its norm.} The axial mode (\ref{eq:A5}) is $\hat A_5={\rm sign}(B)[p_3\,\tau\alpha_3+p_4\,\alpha_3]$ with $p_3=p_0-p_2$ and $p_4=-\frac12\epsilon_0(1-M_0^2)$, so that $\tr(\hat A_5^2)=4(p_3^2+p_4^2)=2\epsilon_0^2[(1+S)^2+S^2]+O(M^2)$. Indeed, writing $(1-\tau)/2=\frac12-\frac12\tau$ in Eq.~(\ref{eq:A5}) and using $\tau^2=1$, the coefficient of $\tau\alpha_3$ is $\epsilon\sigma_0/2+\epsilon\sum_{N\ge1}(1-M_N^2)/\sigma_N$, which equals $p_0-p_2$ by $\sigma_0^2=1-M_0^2$, and the coefficient of $\alpha_3$ is $-\epsilon\sigma_0/2=p_4$. The trace uses $\tr[(\tau\alpha_3)^2]=\tr(\alpha_3^2)=4$ and $\tr(\tau\alpha_3\alpha_3)=\tr\tau=0$. At $M=0$, $p_3=\epsilon(\frac12+S)$, $p_4=-\frac12\epsilon$, and $4(p_3^2+p_4^2)=\epsilon^2[(1+2S)^2+1]=2\epsilon^2[(1+S)^2+S^2]$. 

\textit{Contribution of the levels $N\ge1$.} On the degenerate pair of a level $N\ge1$ at a Fermi point we write $P\G P=g_0+\vec g\cdot\vec s$ and $P\hat A_5P=\alpha_0+\vec\alpha\cdot\vec s$, where $\vec s$ are the Pauli matrices on the pair. Here $g_0$, $\vec g$, $\alpha_0$, $\vec\alpha$ are numbers for each level and each Fermi point; $\alpha_0$, $\vec\alpha$ are not the Dirac matrices $\alpha_i$. In the following equation $P\G P$, $A=P\hat A_5P$, and the solution $Z$ are $2\times2$ matrices on the pair, and $\tr$ is the trace on the pair. The equation $P\G P\,Z+Z\,P\G P=A$ is solved exactly,
\begin{equation}
\tr(AZ)=\frac{\vec\alpha^2}{g_0}+\frac{(g_0\alpha_0-\vec g\cdot\vec\alpha)^2}{g_0(g_0^2-\vec g^2)} .
\label{eq:E2}
\end{equation}
With $Z=z_0+\vec z\cdot\vec s$ the anticommutator contains no vector product, $P\G P\,Z+Z\,P\G P=2(g_0z_0+\vec g\cdot\vec z)+2(g_0\vec z+z_0\vec g)\cdot\vec s$, so that $g_0z_0+\vec g\cdot\vec z=\alpha_0/2$ and $g_0\vec z+z_0\vec g=\vec\alpha/2$. Eliminating $\vec z$ gives $z_0=(g_0\alpha_0-\vec g\cdot\vec\alpha)/[2(g_0^2-\vec g^2)]$, and $\tr(AZ)=2(\alpha_0z_0+\vec\alpha\cdot\vec z)$ gives Eq.~(\ref{eq:E2}). For a scalar width, $\vec g=0$, Eq.~(\ref{eq:E2}) gives $\tr(AZ)=(\alpha_0^2+\vec\alpha^2)/g_0$: the first term is the contribution of the traceless part $\vec\alpha\cdot\vec s$ of $A$, and the second term contains the contribution $\alpha_0^2/g_0$ of its trace part together with the effect of the difference $2|\vec g|$ of the widths $g_0\pm|\vec g|$ of the two states. In the eigenbasis of $P\G P$, $\tr(AZ)=\sum_{jk}|A_{jk}|^2/(\Gamma_j+\Gamma_k)$ with $\Gamma_{1,2}=g_0\pm|\vec g|$; the coherences between the two states, $A_{12}$, contribute $\vec\alpha_\perp^2/g_0$, where $\vec\alpha_\perp$ is the component of $\vec\alpha$ orthogonal to $\vec g$, and the populations give the rest.

The coefficients follow from $\frac12\tr$ of products of the projected matrices, Eq.~(\ref{eq:PXP}), and the trace rule of Section~\ref{sec:ladder} (for ${\rm sign}(B)=+1$):
\begin{equation}
\begin{aligned}
g_0&=p_0+p_1M_N,\qquad\alpha_0=p_4\,\sigma_\pm,\\
\vec\alpha^2&=p_3^2(1-M_N^2),\\
\vec g^2&=\frac{\epsilon_0^2}4\big[\sigma_\pm^2+M_N^2+2M_0M_N+M_0^2(1-\sigma_\pm^2)\big],\\
\vec g\cdot\vec\alpha&=-\frac{\epsilon_0p_3}2\,\sigma_\pm(1+M_0M_N),
\end{aligned}
\end{equation}
with $\sigma_\pm=\pm\sigma_N$ at $\theta=\pm\theta_N$; $g_0\pm|\vec g|$ are the widths (\ref{eq:widthsN}). In $P\G P$ the terms $p_0$ and $p_1\gamma_0$ give the scalar $g_0$, since $P\gamma_0P=M_NP$, while $\tau$ and $\gamma_0\tau$ are traceless on the pair and, by Eq.~(\ref{eq:pairproj}), give
\begin{equation*}
\vec g=-\frac{\epsilon_0\big((M_N+M_0)\bar\kappa_N,\,0,\,\sigma_\pm(1+M_0M_N)\big)}{2\sqrt{1-M_N^2}}
\end{equation*}
in the components $(s_x,s_y,s_z)$; with $\bar\kappa_N^2=1-M_N^2-\sigma_\pm^2$ its square is the above $\vec g^2$. In $P\hat A_5P$, $P\alpha_3P=\sigma_\pm P$ gives $\alpha_0=p_4\sigma_\pm$, and $P\tau\alpha_3P=P\gamma_5P=\sqrt{1-M_N^2}\,s_z$ gives $\vec\alpha=p_3\sqrt{1-M_N^2}\,\hat s_z$.

Then $g_0\alpha_0-\vec g\cdot\vec\alpha$ is of the order of $\epsilon^2M^2$, and the second term of Eq.~(\ref{eq:E2}) is $O(M^4)$. Indeed, at $M=0$, $g_0\alpha_0-\vec g\cdot\vec\alpha=\sigma_\pm(p_0p_4+\frac12\epsilon_0p_3)=\sigma_\pm\epsilon^2[-\frac12(\frac12+S)+\frac12(\frac12+S)]=0$, and all corrections contain $M_N^2$, $M_0^2$, $M_0M_N$, or $p_1M_N$. Since $g_0^2-\vec g^2$, the product of the two widths, is of the order of $\epsilon^2$, the second term is of the order of $\epsilon M^4$, while the first one is of the order of $\epsilon$. The second term is small not because the trace part of $A$ is small ($\alpha_0=p_4\sigma_\pm$ is of the order of $\epsilon$), but because its contribution $\alpha_0^2/g_0$ is cancelled by the width difference of the two states at $M=0$.

\textit{Contribution of the LLL.} For the LLL there is one state per Fermi point, with the width $\Gamma_L$ (a number) of Eq.~(\ref{eq:widthLLL}), and $\sum_\pm2\epsilon_0[\tr(P\hat A_5)]^2/(2\Gamma_L)=2\epsilon_0(p_3-p_4)^2(1-M_0^2)/\Gamma_L$. {Here the range of $P$ is one-dimensional, $Z=\tr(P\hat A_5)P/(2\Gamma_L)$, and the weight of the LLL in Eq.~(\ref{eq:kernel}) is $2\epsilon/\sigma_0=2\epsilon_0$. On the LLL $\tau=-1$, so that $P\hat A_5P=(p_4-p_3)P\alpha_3P=\mp(p_3-p_4)\sigma_0P$ at $\theta=\pm\theta_0$ (for ${\rm sign}(B)=+1$), and $\sigma_0^2=1-M_0^2$. In terms of the $p_i$, $\Gamma_L=p_0+\frac12\epsilon_0+M_0p_1+\frac12\epsilon_0M_0^2$, which is Eq.~(\ref{eq:widthLLL}).} 

\textit{Sum of all contributions.} Collecting all terms in $\tr(\hat A_5^2)-\tr(\hat A_5\Fh[\hat A_5])$, the terms of the order $M^0$ cancel, there is no term linear in $M$, and the dependence on the $O(M^2)$ parts of the amplitudes $p_3$ and $p_4$ cancels identically: an $O(M^2)$ error of the trial mode shifts the Rayleigh quotient only at $O(M^4)$. {Explicitly, the numerator of Eq.~(\ref{eq:Rayleigh}) is $T_1-T_2-T_3$, with
\begin{equation}
\begin{aligned}
T_1&=4(p_3^2+p_4^2),\qquad T_2=\frac{2\epsilon_0(p_3-p_4)^2(1-M_0^2)}{\Gamma_L},\\
T_3&=\sum_{N\ge1}\frac{4\epsilon}{\sigma_N}\,\frac{p_3^2(1-M_N^2)}{p_0+p_1M_N}+O(M^4):
\end{aligned}
\label{eq:pA-T}
\end{equation}
$T_1=\tr(\hat A_5^2)$, and $T_2$ and $T_3$ are the contributions of the LLL and of the levels $N\ge1$ (both Fermi points, the first term of Eq.~(\ref{eq:E2})) to $\tr(\hat A_5\Fh[\hat A_5])$.

The two statements above have a simple origin. First, the conjugation by $\gamma_5$, which anticommutes with $\gamma_0$ and commutes with $\alpha_3$, $\alpha_1$, and $\tau$, reverses the signs of all amplitudes $M_N$ in $H_N$ and in $\G$ and leaves $\hat A_5$ invariant; therefore the numerator is even in the amplitudes. Second, the numerator is the quadratic form $\tr[X(1-\Fh)X]$ of the symmetric operator $1-\Fh$ at $X=\hat A_5$. For the trial mode $X_0={\rm sign}(B)[p_0\tau\alpha_3-\frac12\epsilon_0\alpha_3]$, which has the structure of $\gamma_5\G$ at $M=0$, $(1-\Fh)X_0$ vanishes at $M=0$, and its component along the $\gamma_5$-even matrices $\alpha_3$ and $\tau\alpha_3$ is of the order of $M^2$ by the first argument. A change $\delta X=O(M^2)$ of the trial mode along these matrices changes the form by $2\tr[\delta X(1-\Fh)X_0]+\tr[\delta X(1-\Fh)\delta X]=O(M^4)$.

We may therefore set $p_3=p_0$ and $p_4=-\frac12\epsilon_0$ in Eq.~(\ref{eq:pA-T}). Expanding $T_2$ and $T_3$ to the order $M^2$ with the above $\Gamma_L$ and the sums over the levels,
\begin{equation*}
\begin{aligned}
T_1&=4p_0^2+\epsilon_0^2,\\
T_2&=2\epsilon_0\big(p_0+\tfrac12\epsilon_0\big)(1-M_0^2)\\
&\quad-2\epsilon_0\big(M_0p_1+\tfrac12\epsilon_0M_0^2\big),\\
T_3&=4p_0^2-2\epsilon_0p_0-4p_1^2+2\epsilon_0M_0p_1\\
&\quad-4p_0p_2+2\epsilon_0p_0M_0^2,
\end{aligned}
\end{equation*}
up to $O(M^4)$. In $T_1-T_2-T_3$ the terms $4p_0^2$, $\epsilon_0^2$, $2\epsilon_0p_0$, $2\epsilon_0M_0p_1$, and $2\epsilon_0p_0M_0^2$ cancel.}

The remainder is $4p_0p_2+4p_1^2+2\epsilon_0^2M_0^2$, and with $\tr(\hat A_5^2)=2\epsilon_0^2[(1+S)^2+S^2]$ and $\epsilon_0=\epsilon$ at this order the Rayleigh quotient (\ref{eq:Rayleigh}) gives Eq.~(\ref{eq:q5}). Indeed, $4p_0p_2=\epsilon^2(1+2S)[M_0^2+2\sum_{N\ge1}M_N^2/\sigma_N]$ and $4p_1^2=\epsilon^2(M_0+2\sum_{N\ge1}M_N/\sigma_N)^2$, so that the remainder is $\epsilon^2$ times the square brackets of Eq.~(\ref{eq:q5}).

\section{Semi-equilibrium form of the steady state}
\label{app:semi}

In this Appendix we show that at the leading order in $1/(1-q_5)$ the steady state of Section~\ref{sec:ladder} is a semi-equilibrium (generalized Gibbs) state with a single chiral chemical potential $\mu_5$ of the quasiparticles at the Fermi level, that $\rho_5=\chi\mu_5$ with $\chi$ of Eq.~(\ref{eq:chi}), and that $J=\mu_5B/(2\pi^2)$ in this state. First we identify the conserved axial charge of the quasiparticles and calculate $\rho_5$ and $J_3$ of the state with a chiral chemical potential $\mu_5$. Then we show that the Keldysh steady state of Section~\ref{sec:ladder} has exactly this form. We recall that $1-q_5$ is the fraction of the axial charge lost per scattering event, Eq.~(\ref{eq:q5}), $\chi$ is the axial susceptibility, Eq.~(\ref{eq:chi}), and $\tau_5$ is the relaxation time of the axial charge, Eq.~(\ref{eq:heur}).

\textit{Axial charge of the quasiparticles.} The chirality $\gamma_5$ does not commute with $H_N$, because of the term $C_N\gamma_0$. The conserved quantity is its band-diagonal part. Let $P_N^\pm(\theta)=(E_N\pm H_N)/2E_N$ be the band projectors (for the LLL multiplied by $(1-\tau)/2$), and
\begin{equation}
\bar\gamma_5^{(N)}(\theta)=\sum_{s=\pm}P_N^s(\theta)\,\gamma_5\,P_N^s(\theta).
\end{equation}
The band-diagonal part removes from $\gamma_5$ its matrix elements between the conduction and valence bands, which in the Heisenberg picture oscillate with the frequency $2E_N$ and average to zero; what remains is the chirality of the band states. Since $P_N^\pm$ are functions of $H_N$, $[H_N,\bar\gamma_5^{(N)}]=0$. On the on-shell states $\bar\gamma_5$ coincides with $P\gamma_5P$; its eigenvalues are the chiralities of the quasiparticles at the Fermi level, $\mp{\rm sign}(B)\sigma_0$ for the LLL at $\theta=\pm\theta_0$ and $\pm(1-M_N^2)^{1/2}$ for the two states of a level $N\ge1$. {The first value follows from $\gamma_5(1-\tau)/2=-{\rm sign}(B)\alpha_3(1-\tau)/2$ and $P\alpha_3P=\pm\sigma_0P$, Eq.~(\ref{eq:PXP}); the second one is Eq.~(\ref{eq:pairproj}).} 

The corresponding second-quantized operator $\hat N_5$ is the axial charge of the quasiparticles. It commutes with $\hat H$ in the clean system, and the impurities conserve it at the Fermi level up to the chirality flips, which remove the fraction $1-q_5\ll1$ of it per scattering event. Here $1-q_5$ is the loss of the axial charge as a whole per scattering event, Eq.~(\ref{eq:q5}), averaged over all on-shell states, and not the loss of an individual state. It is a slow variable, and the corresponding chemical potential is well defined on the time scales long compared with the mean free time and short compared with $\tau_5$.

\textit{Grand potential and axial susceptibility.} The semi-equilibrium state is the generalized Gibbs state with the partition function $\Xi(\mu,\mu_5)={\rm Tr}\exp[-\beta(\hat H-\mu\hat{\mathcal N}-\mu_5\hat N_5)]$. Since $\hat H$, $\hat{\mathcal N}$ (the particle number), and $\hat N_5$ commute, the grand potential per unit volume is
\begin{equation}
\Omega=-T\frac{|B|}{2\pi}\sum_N\int_{-\pi}^\pi\frac{d\theta}{2\pi}\tr\ln\Big[1+e^{-\beta(H_N-\mu_5\bar\gamma_5^{(N)}-\mu)}\Big],
\end{equation}
and $\rho_5=-\partial\Omega/\partial\mu_5=\frac{|B|}{2\pi}\sum_N\int\frac{d\theta}{2\pi}\tr[\bar\gamma_5^{(N)}n(H_N-\mu_5\bar\gamma_5^{(N)})]$. Here $|B|/(2\pi)$ is the Landau degeneracy per unit area, and $\tr$ runs over the spinor components of the level $N$ (over the component $\xi=-1$ for $N=0$). The derivative of $\tr\ln[1+e^{-\beta(\ldots)}]$ can be taken as for a number, since $\bar\gamma_5^{(N)}$ commutes with $H_N$. The matrix $n(H_N-\mu_5\bar\gamma_5)$ is band-diagonal, so that $\bar\gamma_5$ may be replaced by $\gamma_5$: the thermodynamic $\rho_5$ coincides with the expectation value of $\psi^\dagger\gamma_5\psi$ used in Eq.~(\ref{eq:obs}). Indeed, $\tr(\bar\gamma_5Y)=\sum_s\tr(\gamma_5P^sYP^s)=\tr(\gamma_5Y)$ for every band-diagonal matrix $Y=\sum_sP^sYP^s$. At $\mu_5=0$ it vanishes by the symmetries of Section~\ref{sec:single}. At the first order, since $[H_N,\bar\gamma_5]=0$, $\partial n/\partial\mu_5=-n'(H_N)\bar\gamma_5$ exactly, without interband terms, and at $T=0$
\begin{equation}
\begin{aligned}
\chi&=\frac{|B|}{4\pi^2v_F}\sum_{N,\pm}\frac{\tr[(P\gamma_5P)^2]}{\sigma_N}\\
&=\frac{|B|}{2\pi^2v_F}\Big[\sigma_0+2\sum_{N\ge1}\frac{1-M_N^2}{\sigma_N}\Big],
\end{aligned}
\end{equation}
where we used $\gamma_5P\gamma_5=P-v_FC_N\gamma_0/E_N$ and $P\gamma_0P=M_NP$, so that $\tr[(P\gamma_5P)^2]=(1-M_N^2)\,{\rm rank}P$. The first form follows from $\chi=\partial\rho_5/\partial\mu_5=\frac{|B|}{2\pi}\sum_N\int\frac{d\theta}{2\pi}\tr[\bar\gamma_5(-n'(H_N))\bar\gamma_5]$ with $-n'(E)=\delta(E-\mu)$ at $T=0$ and $\int\frac{d\theta}{2\pi}\delta(E_N(\theta)-\mu)F(\theta)=\sum_\pm F(\pm\theta_N)/(2\pi|E_N'(\theta_N)|)$, $|E_N'(\theta_N)|\simeq v_F\sigma_N$; at the Fermi level only the conduction band contributes, where $\bar\gamma_5=P\gamma_5P$. The relation $\gamma_5P\gamma_5=P-v_FC_N\gamma_0/E_N$ holds because $\gamma_5$ reverses the sign of the term $C_N\gamma_0$ of $H_N$ only, and at the Fermi points $v_FC_N/E_N=M_N$. The rank of $P$ is 1 for the LLL, so that its two Fermi points give $2\sigma_0^2/\sigma_0=2\sigma_0$, and 2 for $N\ge1$, which gives $4(1-M_N^2)/\sigma_N$.

At the leading order in $M_N$ this is Eq.~(\ref{eq:chi}): every on-shell state contributes $\langle\gamma_5\rangle^2$ times the one-dimensional density of states $1/(2\pi v_F\sigma_N)$ of its level, times the Landau degeneracy $|B|/(2\pi)$. Here $1/(2\pi v_F\sigma_N)$ is the density of states of one band at one Fermi point; the on-shell states are counted separately at the two Fermi points, two for the LLL and four for a level $N\ge1$. The Fermi sea does not contribute. This is because $\bar\gamma_5$ commutes with $H_N$: the change of the occupation numbers is $-n'(H_N)\bar\gamma_5\mu_5$, concentrated at the Fermi level.

\textit{Lesser function and current.} The single-particle density matrix of the state is $n(H_N-\mu_5\bar\gamma_5)$, and at the first order in $\mu_5$
\begin{equation}
\begin{aligned}
\Gt^<_{N,\rm se}(\theta,\omega)=\;&2\pi i\,\delta\big(\omega-E_N(\theta)\big)\\
&\times\big[n(\omega)P_N-n'(\omega)\,\mu_5\,P_N\gamma_5P_N\big].
\end{aligned}
\label{eq:Fless}
\end{equation}
It follows from $\Gt^<=2\pi i\,\delta(\omega-H)\,n(H-\mu_5\bar\gamma_5)$ for the state with this density matrix, at zero width, expanded with $\partial n/\partial\mu_5=-n'\bar\gamma_5$; only the conduction band is shown, since $n'(\omega)=0$ in the valence band.

The $\mu_5$ term is concentrated at the Fermi level and contains the coherences between the two degenerate states of a level $N\ge1$. At $M_N=0$ it describes the right-handed and left-handed quasiparticles filled up to $\mu\pm\mu_5$. Inserting Eq.~(\ref{eq:Fless}) into the current (\ref{eq:obs}) we need $\tr(H_N'P\gamma_5P)=E_N'\tr(P\gamma_5)$. The integral over $\omega$ removes $\delta(\omega-E_N)$, and $n'(E_N(\theta))=-\delta(E_N(\theta)-\mu)$ reduces the $\theta$ integral to the two Fermi points with the weights $1/(2\pi v_F\sigma_N)$, which gives the prefactor of the following equation; the relation $\tr(H_N'P\gamma_5P)=\tr(PH_N'P\gamma_5)$ and $PH_N'P=E_N'P$, Eq.~(\ref{eq:PXP}), give the quoted trace. For $N\ge1$ this vanishes, since the matrix $U=\alpha_3\gamma_0\alpha_1$ of Section~\ref{sec:singleobs} commutes with $P$ and anticommutes with $\gamma_5$; the two chiralities of a level $N\ge1$ move in both directions. In other words, at each Fermi point of a level $N\ge1$ the two states have the same velocity $E_N'$ and opposite chiralities, so that the excess of one chirality carries no current. For the LLL $E_0'=\pm v_F\sigma_0$ and $\tr(P\gamma_5)=\mp{\rm sign}(B)\sigma_0$ at $\theta=\pm\theta_0$, and
\begin{equation}
J_3=-\mu_5\frac{|B|}{4\pi^2v_F}\sum_\pm\frac{E_0'\tr(P\gamma_5)}{\sigma_0}=\sigma_0\frac{\mu_5B}{2\pi^2}\simeq\frac{\mu_5B}{2\pi^2},
\end{equation}
which is Eq.~(\ref{eq:chain2}). The chiral magnetic current is carried by the LLL only, while the axial charge resides in all occupied levels.

\textit{A resolved pair with one occupied branch.} The cancellation of the current of a level $N\ge1$ shown above requires both states of the pair at the Fermi level. With the splitting, the conserved matrix $X$ of Eq.~(\ref{eq:pA-X}) labels the two branches $E_{N,\pm}$ by $X=\mp1$, and the chirality of a conduction-band state of the branch $E_{N,\pm}$ is, exactly,
\begin{equation}
\begin{aligned}
\langle\gamma_5\rangle_\pm&=\mp\,{\rm sign}(B)\,\frac{v_FC_N\sin\theta}{(C_N^2+\kappa_N^2)^{1/2}E_{N,\pm}(\theta)}\\
&\simeq\mp\,{\rm sign}(B)\frac{M_N\sigma_\pm}{(M_N^2+\bar\kappa_N^2)^{1/2}},
\end{aligned}
\label{eq:g5branch}
\end{equation}
where the second form refers to the Fermi points; we checked the first form numerically for random parameters of $H_N+\delta H_N$. It is the expectation value of $s_z$ in the eigenstates of the pair Hamiltonian $h$, Eq.~(\ref{eq:hpair}), times $(1-M_N^2)^{1/2}$. Between the depopulation fields of the two branches of a level (for $\mu_0=11$~meV between 3.8 and 5.0~T for $N=1$) only the lower branch has Fermi points. Its state at a Fermi point has a definite velocity and the chirality (\ref{eq:g5branch}), which is of the order of $M_N$ and odd in $\theta$, as for the LLL. An imbalance of the occupation of its two Fermi points is therefore an axial charge that carries a current, and the axial response of such a level need not cancel. This is a property of the readout of the axial charge and of its relaxation; the anomaly coefficient, i.e., the pumping rate $\mathbf E\cdot\mathbf B/(2\pi^2)$ of the axial charge, is topological and unchanged. The semi-equilibrium form of this Appendix assumes the unsplit pair, and it is not used where one branch of a pair is occupied.

\textit{Relation to the Bloch theorem.} The current does not contradict the Bloch theorem. The velocity of the generalized Gibbs Hamiltonian $H_N-\mu_5\bar\gamma_5$ averages to zero in this state, while the physical current is the velocity $\partial_\theta H_N$ of the Hamiltonian that generates the dynamics. The two differ by $\mu_5\partial_\theta\bar\gamma_5$, whose integral over the occupied interval of the LLL is $\mu_5$ times the difference of the chiralities at its ends. {The first statement is the Bloch theorem for $\tilde H=H_N-\mu_5\bar\gamma_5$: $\tr[\partial_\theta\tilde H\,n(\tilde H)]=\partial_\theta\tr\Phi(\tilde H)$ with $\Phi'=n$, whose integral over the Brillouin zone vanishes. The second one follows from $\tr(P\,\partial_\theta\bar\gamma_5)=\partial_\theta\tr(P\gamma_5P)$, since $\partial_\theta P$ has only interband matrix elements and its trace with the band-diagonal $\bar\gamma_5$ vanishes. The chiralities at the two ends of the occupied interval of the LLL, $\mp{\rm sign}(B)\sigma_0$, are opposite, and this difference is the current.}

\textit{The steady state is semi-equilibrium.} The Born self-energy of the state (\ref{eq:Fless}), with $u_0^2n_{\rm imp}|B|/(2\pi)=2v_F\epsilon$, has the $\mu_5$ term \[\begin{aligned}\delta\Sh^<_{\rm se}&=-2in'(\omega)\mu_5\sum_{N,\pm}(\epsilon/\sigma_N)\PP(P\gamma_5P)\\&=-2in'(\omega)\mu_5\hat A_5,\end{aligned}\] i.e., exactly the axial mode (\ref{eq:A5}). Here we used $\int\frac{d\theta}{2\pi}2\pi i\,\delta(\omega-E_N(\theta))F(\theta)=i\sum_\pm F(\pm\theta_N)/(v_F\sigma_N)$ in Eq.~(\ref{eq:Sigma}).

Conversely, we decompose the solution of Eq.~(\ref{eq:kernel}) as $\Sh^{(1)<}=-2in'(\omega)\mu_5\hat A_5+\hat R$, which defines $\mu_5$ as the component along $\hat A_5$. That is, $\hat R$ is orthogonal to $\hat A_5$, $\tr(\hat A_5\hat R)=0$; it remains to show that $\hat R$ is small. In the basis (\ref{eq:basis}) the matrices $H_N$, $P$, and $\G$ are real and symmetric; therefore $\Fh$ commutes with the transposition and with the reflection $X\to(\gamma_0\tau)X(\gamma_0\tau)$. For the transposition: if $Z$ solves $P\G P\,Z+Z\,P\G P=PXP$ with real symmetric $P\G P$ and $P$, then $Z^T$ solves the same equation with $X^T$, and $\PP$ commutes with the transposition, since $\tau$ is diagonal. The reflection is combined with $\theta\to-\theta$, which exchanges the two Fermi points (Section~\ref{sec:SCBA}). The drive is symmetric and odd under the reflection, and the only matrices that commute with $\tau$ and have these two properties are $\alpha_3$ and $\tau\alpha_3$. Among the four $\tau$-even matrices odd under the reflection, $\alpha_3$, $\tau\alpha_3$, $i\gamma_0\alpha_3$, $i\tau\gamma_0\alpha_3$ (Section~\ref{sec:SCBA}), the last two are antisymmetric under the transposition.

The drive and the solution therefore lie in a two-dimensional invariant subspace that contains the axial mode. In this subspace $\Fh$ has one more eigenvalue, which describes the relaxation of the ordinary current; {its largest value over all $\nu_B$, $0.5615$, is reached as $\nu_B\to2$ from below (Eq.~(\ref{eq:pF-q2}) below, evaluated numerically up to $\nu_B=2000$, including the vicinity of the thresholds; for $\nu_B>13$ it does not exceed 0.42 and tends to $\frac13$).} Hence $\hat R$ is of the order of the drive, while the axial component is enhanced by $1/(1-q_5)$, and with $Z[\hat A_5]=\frac12P\gamma_5P$ ($Z[X]$ is the change of the density matrix of the on-shell states caused by $X$, Eq.~(\ref{eq:kernel})) the anomalous part of the lesser function is $-2\pi in'(\omega)\mu_5\delta(\omega-E_N)P\gamma_5P$, the $\mu_5$ term of Eq.~(\ref{eq:Fless}), with one and the same $\mu_5$ for all levels and both Fermi points. The last step uses the pinch: near a Fermi point $\Gt^RY\Gt^A$ acts, as a function of $\omega$, as $2\pi\delta(\omega-E_N)\,\mathcal L^{-1}_{P\G P}(PYP)$, Eq.~(\ref{eq:Lyap}), so that the lesser function $\Gt^R\Sh^{(1)<}\Gt^A$ of the axial component is $-2in'\mu_5\cdot2\pi\delta(\omega-E_N)Z[\hat A_5]$. The relation $Z[\hat A_5]=\frac12P\gamma_5P$ is exact at $M_N=0$, where $\hat A_5=\gamma_5\G$ and $P\hat A_5P=\frac12\{P\G P,P\gamma_5P\}$ (Section~\ref{sec:ladder}), and holds at the leading order in $M_N$ otherwise.  The relative accuracy of the semi-equilibrium form is of the order of $1-q_5$. 

When the splitting of the degenerate states is not negligible, the coherences between them decay, Eq.~(\ref{eq:retain}), and the levels $N\ge1$ do not follow the form (\ref{eq:Fless}).

{\textit{Explicit solution of the ladder in the massless limit.} At $M_N=0$ the kernel on the subspace $\{\alpha_3,\tau\alpha_3\}$ is found in closed form. We take $B>0$, so that $\gamma_5=\tau\alpha_3$. At the Fermi point $\pm\theta_N$ of a level $N\ge1$ Eqs.~(\ref{eq:PXP}), (\ref{eq:pairproj}) give, on the pair, $P\alpha_3P=\sigma_\pm$ (a number), $P\tau\alpha_3P=s_z$, and $P\G P=\epsilon(\frac12+S)-\frac12\epsilon\sigma_\pm s_z$. All these $2\times2$ matrices are diagonal, and the pinch equation (\ref{eq:Lyap}) is solved by dividing each diagonal element by twice the width:
\begin{equation}
\begin{aligned}
Z[\alpha_3]&=\frac{\sigma_\pm}{2\epsilon}\,\frac{\frac12+S+\frac12\sigma_\pm s_z}{(\frac12+S)^2-\frac14\sigma_N^2},\\
Z[\tau\alpha_3]&=\frac1{2\epsilon}\,\frac{\frac12\sigma_\pm+(\frac12+S)s_z}{(\frac12+S)^2-\frac14\sigma_N^2}.
\end{aligned}
\end{equation}
In the $4\times4$ form the unit matrix on the pair is $P$ and $s_z$ is $\gamma_5P$. With $\sum_\pm\sigma_\pm P_N(\pm\theta_N)=\sigma_N^2\alpha_3$ and $\sum_\pm\PP(\gamma_5P)=\tau\alpha_3$ [Eq.~(\ref{eq:pV-Ppm}) at $M_N=0$] the sum over the two Fermi points gives the contribution of the level. In the LLL $\tau=-1$, $P\alpha_3P=-P\tau\alpha_3P=\pm P$, and the width is $\epsilon(1+S)$. The result is
\begin{equation}
\begin{aligned}
\Fh[\alpha_3]=\;&\Big[\frac1{2(1+S)}+\sum_{N\ge1}\frac{(\frac12+S)\sigma_N}{(\frac12+S)^2-\frac14\sigma_N^2}\Big]\alpha_3\\
&+\Big[-\frac1{2(1+S)}+\sum_{N\ge1}\frac{\frac12\sigma_N}{(\frac12+S)^2-\frac14\sigma_N^2}\Big]\tau\alpha_3,\\
\Fh[\tau\alpha_3]=\;&\Big[-\frac1{2(1+S)}+\sum_{N\ge1}\frac{\frac12\sigma_N}{(\frac12+S)^2-\frac14\sigma_N^2}\Big]\alpha_3\\
&+\Big[\frac1{2(1+S)}+\sum_{N\ge1}\frac{(\frac12+S)/\sigma_N}{(\frac12+S)^2-\frac14\sigma_N^2}\Big]\tau\alpha_3 .
\end{aligned}
\label{eq:pF-kernel2}
\end{equation}
The axial mode $\gamma_5\G=\epsilon[-\frac12\alpha_3+(\frac12+S)\tau\alpha_3]$ is an eigenvector with the eigenvalue 1, which is checked by substitution and confirms Eq.~(\ref{eq:axcons}). The sum of the two eigenvalues is the sum of the two diagonal coefficients of Eq.~(\ref{eq:pF-kernel2}), so that the second eigenvalue is
\begin{equation}
\frac1{1+S}-1+\sum_{N\ge1}\frac{(\frac12+S)(\sigma_N+1/\sigma_N)}{(\frac12+S)^2-\frac14\sigma_N^2}.
\label{eq:pF-q2}
\end{equation}
In the quantum limit it vanishes. For many levels, $S\simeq2\nu_B$ and $\sum_{N\ge1}\sigma_N\simeq\frac23\nu_B$, so that it tends to $\sum_N\sigma_N/S=\frac13$, and the ordinary current is enhanced by the factor $1/(1-\frac13)=\frac32$, the ratio $\tau_{\rm tr}/\tau_q$ of the transport time to the quasiparticle lifetime, as at zero field (Appendix~\ref{app:calib}). As $\nu_B\to2$ from below only $N=1$ is occupied, $\sigma_1=1/\sqrt2$, $S=\sqrt2$, and the second eigenvalue is 0.5615; the numerical evaluation of Eq.~(\ref{eq:pF-q2}) shows that this is its largest value for all $\nu_B${ (checked up to $\nu_B=2000$)}.}

\textit{Balance equation.} Here $\Sh^{(1)<}$ is the field-induced self-energy and $\Sh^<_d$ is the drive, Eq.~(\ref{eq:kernel}). The projection of Eq.~(\ref{eq:kernel}) onto $\hat A_5$ gives $(1-q_5)\tr(\hat A_5\Sh^{(1)<})=\tr(\hat A_5\Sh^<_d)$, and with $\tr(\hat A_5^2)=2\epsilon^2[(1+S)^2+S^2]$ and $\tr(\hat A_5\Sh^<_d)=-2\,{\rm sign}(B)iE_3n'v_F\epsilon$,
\begin{equation}
\mu_5=\frac{{\rm sign}(B)v_FE_3}{2\epsilon[(1+S)^2+S^2](1-q_5)},\qquad\frac{\chi\mu_5}{\tau_5}=\frac{\mathbf E\cdot\mathbf B}{2\pi^2}.
\end{equation}
{The projection uses the symmetry of the kernel, $\tr(\hat A_5\Fh[\Sh^{(1)<}])=\tr(\Fh[\hat A_5]\Sh^{(1)<})=q_5\tr(\hat A_5\Sh^{(1)<})$ at the leading order. With $\tr(\hat A_5\Sh^{(1)<})=-2in'\mu_5\tr(\hat A_5^2)$ the first relation follows; the projection of the drive, Eq.~(\ref{eq:pump}), comes from the LLL only. The second relation follows with $\chi$ of Eq.~(\ref{eq:chi}) and $\tau_5$ of Eq.~(\ref{eq:heur}), since $\chi\mu_5/\tau_5=\frac{|B|(1+2S)}{2\pi^2v_F}\,\mu_5\,\frac{2\epsilon[(1+S)^2+S^2](1-q_5)}{1+2S}={\rm sign}(B)|B|E_3/(2\pi^2)$.}

The left-hand side of the second relation is the rate of the relaxation of the axial charge $\rho_5=\chi\mu_5$: the quasiparticles are scattered at the rate equal to twice the mean width (\ref{eq:meanwidth}), and each event removes the fraction $1-q_5$ of the axial charge. The right-hand side is the rate at which the electric field pumps the axial charge into the LLL. Together with $\rho_5=\chi\mu_5$ and $J=\mu_5B/(2\pi^2)$ these are the three steps of the heuristic chain, and they reproduce Eq.~(\ref{eq:main}).

The existence of one common $\mu_5$ for all levels is a result of the calculation and not an assumption; it requires the ladder with the physical widths and with the coherences between the degenerate states. In the relaxation-time approximation the axial response of the levels $N\ge1$ has the sign opposite to that of the LLL, Eq.~(\ref{eq:rhoRTA}), which is not of the form (\ref{eq:Fless}).

\section{Chirality retained by a split pair}
\label{app:pair}

This Appendix derives the retained fraction (\ref{eq:retainZ}) of the chirality of the degenerate pair of a level $N\ge1$ at one Fermi point, when the two states are split by $\delta H_N$. The calculation is the pinch integral (\ref{eq:pinchsplit}) on the pair.

We solve Eq.~(\ref{eq:Lyapsplit}) for the chirality $Y=s_z$ on a pair with the Hamiltonian $h=h_Ns_z-\frac12\delta\tilde E_Ns_x$, Eq.~(\ref{eq:hpair}), and the matrix of the widths $P\G P=w+g_Ns_z$, whose chirality asymmetry $g_N$ is caused by the LLL term, Eq.~(\ref{eq:widthsN}) (at the leading order in $M_N$, where $P\G P$ is diagonal in the chirality basis). Here $w$, $g_N$, $h_N$, and $\delta\tilde E_N$ are numbers: $\delta\tilde E_N$ is the part of the splitting that flips the chirality, $h_N$ is the part that only shifts the energies of the two chirality states, $w$ is the mean width of the two states, $g_N$ is half the difference of their widths (not the $g$ factor $g_W$), and $Y=s_z$ is the projected chirality $P\gamma_5P=\sqrt{1-M_N^2}\,s_z$ at the leading order in $M_N$. In the notation of Appendix~\ref{app:axloss}, $w=g_0$ and $g_N$ is the $s_z$ component of $\vec g$, i.e., $w\simeq\epsilon(\frac12+S)$ and $g_N\simeq-\frac12\epsilon\sigma_\pm$; the $s_x$ component of $\vec g$ is of the first order in the amplitudes and is neglected. The solution $Z$ is the density-matrix response of the pair to one pinch with the input $s_z$; its component $z_z$ along $s_z$ is the chirality that is passed on to the next scattering event.

With $Z=z_0+\vec z\cdot\vec s$ and $[s_a,s_b]=2i\varepsilon_{abc}s_c$,
\begin{equation}
\begin{aligned}
P\G P\,Z&+Z\,P\G P\\
=\;&2w(z_0+\vec z\cdot\vec s)+2g_N(z_z+z_0s_z),\\
i[h,Z]=\;&-2h_N(z_xs_y-z_ys_x)\\
&-\delta\tilde E_N(z_zs_y-z_ys_z).
\end{aligned}
\end{equation}
The first line uses $s_zs_a+s_as_z=2\delta_{az}$; in the second line $i[s_z,\vec z\cdot\vec s]=-2(z_xs_y-z_ys_x)$ and $i[s_x,\vec z\cdot\vec s]=-2(z_ys_z-z_zs_y)$. The components of Eq.~(\ref{eq:Lyapsplit}) along $1$, $s_x$, $s_y$, $s_z$ are
\begin{equation}
\begin{aligned}
&2wz_0+2g_Nz_z=0,\qquad 2wz_x+2h_Nz_y=0,\\
&2wz_y-2h_Nz_x-\delta\tilde E_Nz_z=0,\\
&2wz_z+2g_Nz_0+\delta\tilde E_Nz_y=1 .
\end{aligned}
\end{equation}
These are the equations of a damped precession: $\delta\tilde E_N$ turns the chirality $z_z$ into the coherence $z_y$, $h_N$ turns $z_y$ into $z_x$, all components are damped at the rate $2w$, and $g_N$ couples $z_z$ to the total population $z_0$. The first three equations give $z_0=-g_Nz_z/w$, $z_x=-h_Nz_y/w$, and $z_y=\delta\tilde E_N\,w\,z_z/[2(w^2+h_N^2)]$. Inserting them into the last one,
\begin{equation}
z_z\Big[\frac{2(w^2-g_N^2)}w+\frac{\delta\tilde E_N^2\,w}{2(w^2+h_N^2)}\Big]=1 .
\end{equation}
At $\delta\tilde E_N=0$, $z_z(0)=w/[2(w^2-g_N^2)]$, and the ratio $z_z(\delta\tilde E_N)/z_z(0)$ is Eq.~(\ref{eq:retainZ}). The value $z_z(0)=\frac12[1/(2(w+g_N))+1/(2(w-g_N))]$ is the average of $1/(2\Gamma_j)$ over the two states: without the splitting the pair keeps its chirality. The ratio is $[1+z_z(0)\,\delta\tilde E_N^2w/(2(w^2+h_N^2))]^{-1}$, which gives Eq.~(\ref{eq:retainZ}).

For $g_N=h_N=0$ it reduces to Eq.~(\ref{eq:retain}). For $|h_N|\gg w$ and $|h_N|\gg\delta\tilde E_N$ the loss $1-z_z(\delta\tilde E_N)/z_z(0)\simeq\delta\tilde E_N^2w^2/[4(w^2-g_N^2)h_N^2]$ is small also when $\delta\tilde E_N$ exceeds $w$: the chirality precesses fast about the axis tilted from $s_z$ by the small angle $\simeq\delta\tilde E_N/(2|h_N|)$, and its component along $s_z$ is only slightly reduced. The component $z_z$ is the part of the chirality that survives one pinch on the pair, and the fraction lost per scattering event is $1-z_z(\delta\tilde E_N)/z_z(0)$. This is the loss of one pair with a fixed input $s_z$. In the full kernel the pairs of all levels and the LLL are coupled, the kernel is not symmetric with the splitting, and the axial eigenvalue $q_5$ becomes complex when the splitting is resolved (Section~\ref{sec:zrte5}). The precession found here, in which the chirality is turned into the coherence $z_y$ of the pair, is the origin of the complex $q_5$: one iteration of the ladder multiplies the axial amplitude by $|q_5|$ and rotates it by $\arg q_5$. The retained fraction $z_z(\delta\tilde E_N)/z_z(0)$ is, however, not $|q_5|$. For $g_N=h_N=0$ the equations above, in the plane $(z_z,z_y)$ and normalized by their value at $\delta\tilde E_N=0$, give the map $(1+x^2)^{-1}\left(\begin{smallmatrix}1&-x\\x&1\end{smallmatrix}\right)$ with $x=\delta\tilde E_N/2w$. Its eigenvalues are $q_\pm=1/(1\pm ix)$, with $|q_\pm|=(1+x^2)^{-1/2}$, while the chirality retained along the initial axis is $z_z/z_z(0)=1/(1+x^2)=\Rm q_\pm=|q_\pm|^2$; at $x=1$ the retained chirality is $\frac12$ and the modal amplitude $1/\sqrt2$. The modal attenuation $1-|q_5|$ and the retained chirality are therefore different observables; the identity with $|q|^2$ holds for this example only, and in the coupled ladder the retained chirality depends on the axial input and readout and on their projections on the modes (Section~\ref{sec:full}).

\section{Zero-field limit and the calibration of the disorder}
\label{app:calib}

{This Appendix gives the zero-field limit of the equations of Sections~\ref{sec:SCBA} and \ref{sec:full}, which is used to calibrate the strength of the disorder, Eq.~(\ref{eq:calib}), and it verifies analytically, in the massless limit, the Born width (\ref{eq:width0}), the ratio $\tau_{\rm tr}/\tau_q=\frac32$, and the conductivity (\ref{eq:sigD}).} {In this Appendix $u\equiv u_0^2n_{\rm imp}$, $J\equiv\partial_{k_z}H$ is the current vertex (not the integrals $J[\varphi]$ of Appendix~\ref{app:long}), $V$ is the dressed vertex and $\eta$ its enhancement factor in the massless limit, $\Gamma$ without a hat is the scalar width of the massless limit, where $\G$ is proportional to the unit matrix, and the conductivities $\sigma$, $\sigma_{\rm bare}$ are in the lattice units $e^2/(\hbar a)$.}

For $B\to0$ the Landau-level model becomes the three-dimensional lattice model: $\frac{|B|}{2\pi}\sum_N\to\int\frac{d^2k_\perp}{(2\pi)^2}$, $\sqrt{2|B|N}\to k_\perp$, $\kappa_N\to v_\perp k_\perp/v_F$, and $r_\perp|B|N\to r_\perp k_\perp^2/2$, so that
\begin{equation}
\begin{aligned}
H(\mathbf k)&=\sin k_z\,\alpha_3+M(\mathbf k)\gamma_0+v_\perp(k_x\alpha_1+k_y\alpha_2),\\
M(\mathbf k)&=m+1-\cos k_z+\frac{r_\perp}2k_\perp^2
\end{aligned}
\end{equation}
($v_F=1$, and $v_\perp$ in units of $v_F$). The level $N$, with $|B|/(2\pi)$ states per unit area, corresponds to the transverse momenta with $2|B|(N-\frac12)<k_\perp^2<2|B|(N+\frac12)$ (the LLL to $0<k_\perp^2<|B|$, since it has one state instead of two); since $\frac{|B|}{2\pi}\Delta N=\frac{\Delta(k_\perp^2)}{4\pi}=\frac{2\pi k_\perp\Delta k_\perp}{(2\pi)^2}$, the sum over the levels becomes the integral over the transverse plane. The splitting term $\delta H_N$ vanishes in this limit, since $b_W\propto|B|$, and the projection $\PP$, which removes the parts odd in the transverse term, is replaced by the integration over the direction of $\mathbf k_\perp$, which removes the terms odd in $\mathbf k_\perp$. With $u\equiv u_0^2n_{\rm imp}=\zeta\,u_B$ ($u_B$ is the Boltzmann value and $\zeta$ the calibration factor, Eq.~(\ref{eq:calib})), Eqs.~(\ref{eq:SCBA}), (\ref{eq:BS}), and (\ref{eq:sigzz}) become
\begin{equation}
\begin{aligned}
\G&=-\Imm\Big[u\int\frac{d^3k}{(2\pi)^3}G^R(\mathbf k)\Big],\\
G^R&=(\mu-H+i\G)^{-1},\\
V&=J+u\int\frac{d^3k}{(2\pi)^3}G^RVG^A,\qquad J=\partial_{k_z}H,\\
\sigma_{zz}(0)&=\frac{e^2}{\hbar a}\,\frac1{2\pi}\int\frac{d^3k}{(2\pi)^3}\tr\big[J\,G^R\,V\,G^A\big],
\end{aligned}
\end{equation}
where $\G$ is in the span of $\{1,\gamma_0\}$ by the rotational symmetry. Here $V=J+\Sh_1$ is the vertex of Eq.~(\ref{eq:sigzz}), and the prefactor follows from $\frac{|B|}{4\pi^2}\sum_N\int\frac{d\theta}{2\pi}\to\frac1{2\pi}\int\frac{d^3k}{(2\pi)^3}$.

The integrals run over all $k_\perp$ with the weight $W(k_\perp/k_F)$ of Eq.~(\ref{eq:Nlev}), its zero-field limit, and over the whole Brillouin zone in $k_z$; both hemispheres $\pm k_z$ are integrated, so that the odd terms cancel exactly. The equation $\sigma_{zz}(0;u)=\sigma(0)$ is solved for $\zeta$ iteratively, to a relative accuracy of $10^{-3}$; $\sigma_{zz}$ is not exactly proportional to $1/u$ at finite width. The factor $\zeta$ measures the deviation from the massless Boltzmann value $1/(\pi u)$, Eq.~(\ref{eq:sigD}): it contains the effects of the mass $\Delta$, of the lattice dispersion, of the {regulator $W$}, and of the finite width. 

\textit{Massless limit.} For $m=0$ and $\mu\ll1$ the Hamiltonian is $\vec\alpha\cdot\mathbf k$, the projector on the conduction band is $P=(1+\vec\alpha\cdot\hat{\mathbf n})/2$, $\hat{\mathbf n}=\mathbf k/k$, and its angular average is $\frac12$ times the $4\times4$ unit matrix ($P$ has rank two: the two Weyl cones). Near the Fermi surface $G^R\simeq P/(\mu-k+i\Gamma)$, so that $-\Imm G^R\to\pi\delta(\mu-k)P$ and, with $\int\frac{d^3k}{(2\pi)^3}\delta(\mu-k)=\mu^2/(2\pi^2)$,
\begin{equation}
\Gamma=u\,\pi\,\frac{\mu^2}{2\pi^2}\cdot\frac12=\frac{u\mu^2}{4\pi}.
\end{equation}
Here $H^2=k^2$, so that $G^R=\sum_\pm P_\pm/(\mu\mp k+i\Gamma)$ with the band projectors $P_\pm=(1\pm\vec\alpha\cdot\hat{\mathbf n})/2$, and only the conduction band has states at the Fermi level. In the massless limit the $\gamma_0$ component of $\G$, which is proportional to the mass, Eq.~(\ref{eq:SigmaB0}), vanishes, and the width is a number. This is Eq.~(\ref{eq:width0}) with $v_F=v_\perp=1$.
In the bubble the pinch gives $\int dk\,[(\mu-k)^2+\Gamma^2]^{-1}=\pi/\Gamma$, and $\tr(P\alpha_3P\alpha_3)=2n_z^2$, whose angular average is $\frac23$ (the density of states of the two cones, $\mu^2/\pi^2$, times $\langle v_z^2\rangle=\frac13$):
\begin{equation}
\sigma_{\rm bare}=\frac1{2\pi}\,\frac\pi\Gamma\,\frac{\mu^2}{2\pi^2}\,\frac23=\frac{\mu^2}{6\pi^2\Gamma}.
\end{equation}
The trace follows from $P\alpha_3P=n_zP$ (the projection of $\alpha_3$ on the conduction band is the velocity $n_z$, as $P\alpha_iP=n_iP$ for the anticommuting $\alpha_i$) and $\tr(P\alpha_3)=\frac12\tr(\alpha_3\,\vec\alpha\cdot\hat{\mathbf n})=2n_z$.

The vertex is $V=\eta\alpha_3$. With $P\alpha_3P=n_zP$ and $\langle n_zP\rangle=\alpha_3/6$, one rung of the ladder gives $u\frac{\mu^2}{2\pi^2}\frac\pi\Gamma\frac16=\frac13$, so that $\eta=1/(1-\frac13)=\frac32=\tau_{\rm tr}/\tau_q$: the scattering of a Weyl fermion has the angular weight $(1+\cos\vartheta)/2$, and $1-\langle\cos\vartheta\rangle_{\rm weighted}=\frac23$. {Here $\langle n_zP\rangle=\frac12\langle n_z\,\vec\alpha\cdot\hat{\mathbf n}\rangle=\frac12\langle n_z^2\rangle\alpha_3$, and with $\Gamma=u\mu^2/(4\pi)$ the rung equals $\frac{u\mu^2}{12\pi\Gamma}=\frac13$; the vertex equation $\eta=1+\frac13\eta$ then gives $\eta=\frac32$. The angular weight is the overlap of the spinors, $\tr(P_{\mathbf k}P_{\mathbf k'})/{\rm rank}P=(1+\hat{\mathbf n}\cdot\hat{\mathbf n}')/2$; with this weight $\langle\cos\vartheta\rangle=\int_{-1}^1\frac{1+c}2c\,\frac{dc}2\big/\int_{-1}^1\frac{1+c}2\frac{dc}2=\frac13$, and the transport rate is smaller than the out-scattering rate by the factor $\frac23$.} 

Therefore $\sigma=\frac32\sigma_{\rm bare}=\mu^2/(4\pi^2\Gamma)=1/(\pi u)$, which is Eq.~(\ref{eq:sigD}) in lattice units. The conductivity does not depend on $\mu$: the density of states $\propto\mu^2$ in the bubble is compensated by the width $\Gamma\propto\mu^2$. For $v_\perp\ne1$ the substitution $\mathbf k_\perp\to\mathbf k_\perp/v_\perp$ makes the Weyl dispersion isotropic and multiplies $d^3k$ by $1/v_\perp^2$: $\Gamma=u\mu^2/(4\pi v_\perp^2)$, the rung is again $\frac13$, and $\sigma=\mu^2/(4\pi^2v_\perp^2\Gamma)=1/(\pi u)$ is unchanged. The rung is unchanged because the factor $1/v_\perp^2$ appears both in the width and in the momentum integral of the rung, and the vertex $\alpha_3$ along the field is not affected by the substitution.

At $\mu=0.01$ and $\Gamma/\mu=1.6\times10^{-3}$ the numerical solution reproduces $\sigma=1/(\pi u)$ within 0.2\% for $v_\perp=v_F$ and within 0.5\% for $v_\perp/v_F=0.21$, $r_\perp=0.68$, with $\sigma=\frac32\sigma_{\rm bare}$; the Ward identity holds to $10^{-10}$, and doubling the quadrature changes $\zeta$ by less than $10^{-12}$.

\section{Numerical implementation and checks}
\label{app:num}

This Appendix describes the numerical solution of Eqs.~(\ref{eq:SCBA}), (\ref{eq:BS}), and (\ref{eq:sigzz}) used in Section~\ref{sec:zrte5}, and the checks of the numerical solution against the analytic results of the paper. {The numerical programs were written with the help of AI tools and checked by the authors (see the AI Use Disclosure).}

\textit{Chemical potential at fixed density.} The carrier density is fixed at its zero-field value, $n_0(\mu_0)=2\int\frac{d^3k}{(2\pi)^3}\Theta\big(\mu_0-E(\mathbf k)\big)$, where $E(\mathbf k)$ is the doubly degenerate conduction band of Eq.~(\ref{eq:Hlat}) with the transverse terms expanded as in Eq.~(\ref{eq:Hexp}). The factor 2 counts the two degenerate conduction bands. In the field $\mu(B)$ solves
\begin{equation}
n_0(\mu_0)=\frac{|B|}{2\pi}\sum_N\sum_{j}\int_{-\pi}^{\pi}\frac{d\theta}{2\pi}\,\Theta\big(\mu-E_{N,j}(\theta)\big),
\end{equation}
where $j$ runs over the exact conduction bands (\ref{eq:Esplit}) (two for $N\ge1$, one for the LLL); the $\theta$ integral is the length of the occupied interval between the Fermi points. A band with the Fermi points $\pm\theta_{N,j}$ contributes $\frac{|B|}{2\pi}\cdot\frac{\theta_{N,j}}\pi$.  The exact bands (\ref{eq:Esplit}) are used, so that the two bands of a level $N\ge1$ are emptied at different fields.

\textit{The count near a threshold.} The clean count puts the depopulation of the last level $N\ge1$ at the crossing $E_0(\theta_F)=E_{1,-}(0)$ of the LLL Fermi energy with the bottom of the lower split band of $N=1$, with $\theta_F=2\pi^2{n_0(\mu_0)}/|B|$; this gives $B_{\rm QL}=3.19$, 4.98, and 7.14~T for $\mu_0=9$, 11, and 13~meV. Near this field $\mu$ stays close to the band bottom over about 0.6~T, since the occupation of the band is small. With the disorder the states of the band bottom are broadened, and the count with the broadened spectral function differs from the clean one. To test the sensitivity of the threshold to the count we kept the scalar width $\Gamma=\tr\G/4$ at the clean chemical potential (frozen), replaced the step $\Theta(\mu-E_{1,-}(\theta))$ of the band $E_{1,-}$ only by its Lorentzian-broadened form $\frac12+\pi^{-1}\arctan[(\mu-E_{1,-}(\theta))/\Gamma]$, and solved the number equation directly for the field at which $\mu=E_{1,-}(0)$, without an expansion in $\mu$, which is delicate at a one-dimensional band edge where the clean derivative of the density is singular. With the exact endpoint of the LLL, $\theta_0=2\arcsin\{[(\mu^2-m_0^2)/{[}4(1+m_0){]}]^{1/2}\}$ with $m_0=m+r_\perp{|B|}/2$ in lattice units, the crossing then moves down by 0.42, 0.73, and 1.14~T for $\mu_0=9$, 11, and 13~meV (by 0.28--0.65, 0.49--1.14, and 0.77--1.77~T when $\Gamma$ is varied between $\Gamma/2$ and $2\Gamma$), and at the clean crossing field the broadened count requires a density higher by 21, 24, and 27\% (14--32, 16--37, and 18--41\% for the same range of $\Gamma$). These numbers measure the sensitivity of the threshold to the prescription for the count; they are not a bound. The width of the band edge differs from the scalar width at the clean $\mu$, and the Lorentzian is not the spectral function of the self-consistent problem with the omitted real part of the self-energy. This zero-temperature diagnostic neither predicts the refitted density of the sample nor establishes its temperature dependence. {The main fit uses the clean count; the {broadened} count with the spectral functions of the same calculation, together with the net real part of the self-energy, is calculated in Section~\ref{sec:resig}. There the step of the conductivity moves much less than in this diagnostic (Table~\ref{tab:resig}), since the real part moves it in the opposite direction, and the refitted density changes within the systematic uncertainty of Table~\ref{tab:syst}.}

\textit{Quadrature.} The $\theta$ integrals in Eqs.~(\ref{eq:SCBA}), (\ref{eq:BS}), and (\ref{eq:sigzz}) are computed with composite 12-point Gauss--Legendre rules on panels graded geometrically around $\theta=0$ and around the Fermi points, with the smallest panel set by the width; doubling the order of the rules and halving the smallest panels changes $s$ by less than $10^{-14}$. The grading resolves the peaks of the products $G^R\cdots G^A$ at the Fermi points, whose width in $\theta$ is $\sim\Gamma/|E_N'|$, and the band bottoms at $\theta=0$. Here $s=s(B;\mu_0)=\sigma_{zz}/\sigma(0)$ is the conductivity of a homogeneous region, Section~\ref{sec:inhom}. For the zero-field calibration the $k_\perp$ integral uses Gauss--Legendre rules clustered at $k_F$. The SCBA is iterated to a relative accuracy of $10^{-10}$.

The conductivity $s(B;\mu_0)$ was computed for $2\Delta=6$~meV and $6.5\le\mu_0\le16$~meV in steps of 0.25~meV (for $2\Delta=5$ and 7~meV in steps of 0.5~meV, complemented by the intermediate values for the resolution check of Table~\ref{tab:gap}; at 20~K, $4\le\mu_0\le20$~meV in steps of 0.25~meV) and $B=0.2$--$9$~T in steps of 0.2~T below 2~T and 0.1~T above; the integral over $P(\mu_0)$ is done as described in Section~\ref{sec:fit}.

\textit{Checks.} (i) The Ward identity $\Fh[\G]=\G$ holds to $10^{-10}$.

(ii) For weak disorder the quantum-limit conductivity agrees with $(1-M_0^2)/(2M_0^2)$ within 1\% {(in units of the Boltzmann conductivity $v_F^2/(\pi u_0^2n_{\rm imp})$ of the same disorder strength, Eq.~(\ref{eq:sigD}))}, and with the calibrated disorder of Section~\ref{sec:params} the homogeneous crystal agrees with $(1-M_0^2)/(2M_0^2\zeta)$ within 3\% between 6 and 9~T.

(iii) The axial-pole part of the conductivity agrees with Eq.~(\ref{eq:main}) within 1.5\% for $M_N\lesssim0.06$, 3.5\% for $M_N\approx0.1$, and 14\% for $M_N\approx0.2$, the difference being of higher order in $M_N$.

(iv) The massless zero-field limit gives Eq.~(\ref{eq:sigD}), $\tau_{\rm tr}/\tau_q=3/2$, and the Born width (Appendix~\ref{app:calib}).

(v) The spectrum (\ref{eq:Esplit}) agrees with the numerical diagonalization of $H_N+\delta H_N$ to $10^{-15}$, and the projections (\ref{eq:pairproj}) to $10^{-6}$.

(vi) The identity $G^R(\partial_\theta H)G^R=\partial_\theta G^R$ holds to $10^{-12}$, the first rung of the $RR$ ladder vanishes to $10^{-15}$, and {for $\mu_0=9$, 11, 13~meV and $\lambda=0.4$, 1, 2.5 the term $-\Rm\tr[vG^RvG^R]$, summed over the levels, is below $2\times10^{-3}$ of the $RA$ term between 0.2 and 9~T, including the thresholds; it is largest for the strongest disorder, $\lambda=0.4$. For a single branch near its edge the ratio of the two terms is of order one or larger, but the $RA$ term of such a branch is small.}

(vii) The regulator $W$ of Eq.~(\ref{eq:Nlev}), applied in the same way in the field and in the calibration, fixes the Lorentzian tails of the states away from the Fermi level that enter the self-consistent widths, a correction of the order of $\Gamma/\mu$. With $W$ the conductivity is a continuous function of the field: the level that leaves the window does so with a vanishing weight. The dependence on the window was checked for $\mu_0=11$~meV by moving it from $[1.2,1.6]\,k_F$ to $[1.5,1.9]\,k_F$ and $[2.0,2.4]\,k_F$. The calibration factor changes from $\zeta=0.80$ to 0.78 and 0.76, and $\sigma_{zz}/\sigma(0)$ changes by less than 1\% below 5~T, by up to 3\% between 5 and 6~T, and by 3\% and 6\% at 9~T, respectively. The last change corresponds, at fixed quantum-limit resistivity, to a change of $2\Delta$ by about 0.2~meV. {With a sharp cutoff in the number of levels the conductivity jumps by $+8\%$ at 2.67~T and by $+10\%$ at 5.49~T, where a level leaves the cutoff;} these jumps are absent with $W$.

(viii) Pinch limit. With $u_0^2n_{\rm imp}$ divided by $\lambda$, the conductivity tends to the pinch form, $\lambda^{-1}\sigma_{zz}\to$ const, at $\lambda\to\infty$. We use $\lambda=1000$ as the pinch limit {for the homogeneous crystal} in Section~\ref{sec:pinchacc}{; for the sample the limit itself is used, with the on-shell propagators}. For $\mu_0=11$~meV and the fields 0.2--9~T, $\lambda^{-1}\sigma_{zz}$ at $\lambda=100$ and 1000 agrees within 1\% at 80\% of the fields, in both pinch limits. The exceptions lie within about 0.5~T below the thresholds, where the two values differ by up to a factor 2.5. Two singular quantities have to be distinguished there. The density of states of the emptying level diverges as $1/\sigma_N$, and with it the pinch widths of all states, since this level contributes to the self-energy; the pinch conductivity of the other levels is therefore suppressed, {$\propto\sigma_N$,} and that of the emptying level, proportional to {$\sigma_N$} divided by the width, vanishes{ as $\sigma_N^2$}. The pinch form is reached only when the width is small compared with the distance of the Fermi level from the band bottom, $\Gamma\ll\mu\sigma_N^2/2$, which fails ever closer to the threshold as $\lambda$ grows. Therefore the maxima in Table~\ref{tab:pinch} depend on $\lambda$, and so do some of the medians: the median change of the pinch conductivity between $\lambda=100$ and 1000 is at most 1.2\%, but the medians of the deviation from the finite-width ladder change by up to 10 percentage points (for 11~meV below 2~T, in the limit with the ratio fixed), Table~\ref{tab:qlacc}. The axial eigenvalue changes between $\lambda=1$ and 1000 by 0.01 (median) in the limit with the ratio fixed and by 0.2 in the limit with the splitting fixed, where the split pairs become resolved. The graded quadrature grids are refined with the width, and in both pinch limits the Ward identity holds to $10^{-10}$, as in check (i).

The checks test different parts of the calculation. Check (i) tests that the self-energy and the ladder kernel are consistent with each other, with the complete matrix structure and with the splitting of the degenerate states; this consistency expresses the conservation of the particle number, Eq.~(\ref{eq:WardSCBA}). Check (ii) compares the quantum limit with the closed form (\ref{eq:singleres}) of the LLL. Check (iii) compares the anomalous part with the closed form (\ref{eq:main}); the axial-pole part is the contribution of the axial mode to the spectral decomposition (\ref{eq:spectral}). The deviation increases with $M_N$, as it must, since Eq.~(\ref{eq:main}) is the leading order in $M_N$. Check (v) tests the spectrum and the projections of Appendix~\ref{app:eig}.

In check (ii) the factor $\zeta$ appears because the Boltzmann conductivity (\ref{eq:sigD}) of the calibrated disorder is $\sD=\sigma(0)/\zeta$. Check (iv) is the calculation of Appendix~\ref{app:calib}, and check (vi) justifies the omission of the products of two retarded or two advanced functions (Section~\ref{sec:full}). In check (vii) a wider window includes more states far from the Fermi level, whose Lorentzian tails increase the widths, so that a smaller $\zeta$ is required to reproduce $\sigma(0)$.

\bibliography{refs_v31}

\end{document}